\documentclass[12pt]{report}
\usepackage{latexsym}
\usepackage{amsmath}
\usepackage{amssymb}
\usepackage{mathrsfs}
\usepackage{bbm}
\usepackage{graphicx}
\usepackage{subfigure}
\usepackage{dcolumn}
\usepackage{bm}
\usepackage{cite}
\usepackage[vcentermath]{youngtab}
\usepackage{marginnote}
\usepackage{mathtools}
\usepackage[utf8]{inputenc}

\usepackage{amsfonts}
\usepackage{tcolorbox}
\usepackage{import}
\usepackage[arrowdel]{physics}

\usepackage{etoolbox}
\usepackage{mathtools}
\usepackage{setspace}
\usepackage{array}
\usepackage[normalem]{ulem}

\usepackage{comment}
\usepackage{bbold}
\usepackage[per-mode=symbol]{siunitx}

\usepackage[colorlinks,linkcolor=magenta,anchorcolor=blue,citecolor=blue]{hyperref}

\usepackage{tikz}
\usepackage{geometry}
\usepackage{qcircuit}

\usepackage{overpic}

\usetikzlibrary{arrows}
\usepackage{fancyhdr}
\usepackage{xcolor}
\newsavebox\MBox

\numberwithin{equation}{section}

\usepackage{setspace}
\newcounter{ProblemNumber}[chapter]
\renewcommand{\theProblemNumber}{\thechapter.\arabic{ProblemNumber}}

\newcommand{\problem}{%
  \refstepcounter{ProblemNumber}%
  \noindent{\bfseries Problem \theProblemNumber: }%
}

\newcounter{ExerciseNumber}[chapter]
\renewcommand{\theExerciseNumber}{\thechapter.\arabic{ExerciseNumber}}

\newcommand{\exercise}{%
  \refstepcounter{ExerciseNumber}%
  \noindent{\bfseries Exercise \theExerciseNumber: }%
}

\newcommand{\be}{\begin{equation}}
\newcommand{\ee}{\end{equation}}
\newcommand{\bea}{\begin{eqnarray}}
\newcommand{\eea}{\end{eqnarray}}

\def\ket#1{\left| #1 \right\rangle}

\def\l:{\mathopen{:}\,}
\def\r:{\,\mathclose{:}}

 \newcommand{\PsiMist}{\makebox[0.8cm][r]{\raisebox{-0.8ex}{\includegraphics[width=0.05\columnwidth]{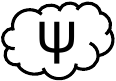}}}\hspace{0.15cm}}

 \newcommand{\PsiOneMist}{\makebox[0.8cm][r]{\raisebox{-0.8ex}{\includegraphics[width=0.05\columnwidth]{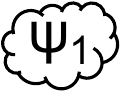}}}\hspace{0.15cm}}

 \newcommand{\PsiTwoMist}{\makebox[0.8cm][r]{\raisebox{-0.8ex}{\includegraphics[width=0.05\columnwidth]{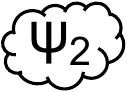}}}\hspace{0.15cm}}

 \newcommand{\WCircle}{\makebox[0.4cm][r]{\raisebox{-0.3ex}{\includegraphics[width=0.027\columnwidth]{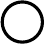}}}\hspace{0.17cm}}

 \newcommand{\BCircle}{\makebox[0.4cm][r]{\raisebox{-0.3ex}{\includegraphics[width=0.027\columnwidth]{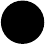}}}\hspace{0.17cm}}

 \newcommand{\WSquare}{\makebox[0.4cm][r]{\raisebox{-0.3ex}{\includegraphics[width=0.027\columnwidth]{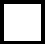}}}\hspace{0.17cm}}

 \newcommand{\BSquare}{\makebox[0.4cm][r]{\raisebox{-0.3ex}{\includegraphics[width=0.027\columnwidth]{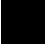}}}\hspace{0.17cm}}

 \newcommand{\WTriangle}{\makebox[0.4cm][r]{\raisebox{-0.15ex}{\includegraphics[width=0.027\columnwidth]{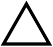}}}\hspace{0.17cm}}

 \newcommand{\BTriangle}{\makebox[0.4cm][r]{\raisebox{-0.15ex}{\includegraphics[width=0.027\columnwidth]{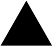}}}\hspace{0.17cm}}

 \newcommand{\WBCircle}{\makebox[1.8cm][r]{\raisebox{-1.2ex}{\includegraphics[width=0.12\columnwidth]{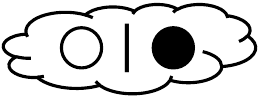}}}\hspace{0.15cm}}

 \newcommand{\WmBCircle}{\makebox[1.8cm][r]{\raisebox{-1.2ex}{\includegraphics[width=0.12\columnwidth]{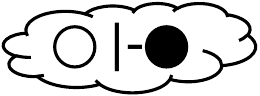}}}\hspace{0.15cm}}

\newcommand{\WBBBBCircle}{\makebox[3.7cm][r]{\raisebox{-1.2ex}{\includegraphics[width=0.25\columnwidth]{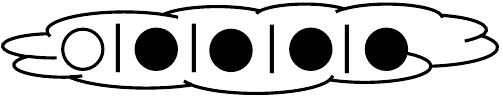}}}\hspace{0.35cm}}

 \newcommand{\WWBBBBCircle}{\makebox[3.5cm][r]{\raisebox{-2ex}{\includegraphics[width=0.35\columnwidth]{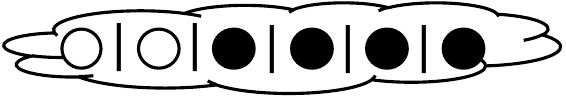}}}\hspace{0.15cm}}
 
 \newcommand{\WBSquare}{\makebox[1.8cm][r]{\raisebox{-1.2ex}{\includegraphics[width=0.12\columnwidth]{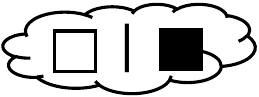}}}\hspace{0.15cm}}

 \newcommand{\WmBSquare}{\makebox[1.8cm][r]{\raisebox{-1.2ex}{\includegraphics[width=0.12\columnwidth]{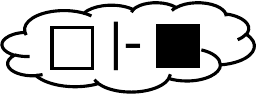}}}\hspace{0.15cm}}

\newcommand{\WBTriangle}{\makebox[1.8cm][r]{\raisebox{-1.2ex}{\includegraphics[width=0.12\columnwidth]{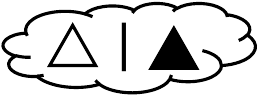}}}\hspace{0.15cm}}

 \newcommand{\WmBTriangle}{\makebox[1.8cm][r]{\raisebox{-1.2ex}{\includegraphics[width=0.12\columnwidth]{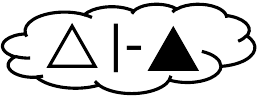}}}\hspace{0.15cm}}

 \newcommand{\WWBCircle}{\makebox[2.3cm][r]{\raisebox{-1ex}{\includegraphics[width=0.15\columnwidth]{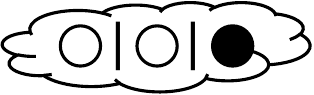}}}\hspace{0.15cm}}

 \newcommand{\WBmBCircle}{\makebox[2.5cm][r]{\raisebox{-2ex}{\includegraphics[width=0.17\columnwidth]{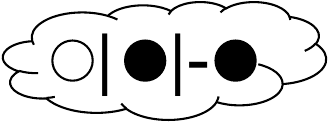}}}\hspace{0.15cm}}

 \newcommand{\WBBCircle}{\makebox[2.3cm][r]{\raisebox{-1.3ex}{\includegraphics[width=0.15\columnwidth]{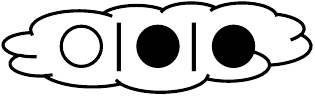}}}\hspace{0.15cm}}

\newcommand{\WDiamond}{\makebox[0.4cm][r]{\raisebox{-0.3ex}{\includegraphics[width=0.027\columnwidth]{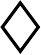}}}\hspace{0.17cm}}

\newcommand{\BDiamond}{\makebox[0.4cm][r]{\raisebox{-0.3ex}{\includegraphics[width=0.027\columnwidth]{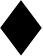}}}\hspace{0.17cm}}

\newcommand{\WWCircleSquare}{\makebox[1cm][r]{\raisebox{-0.3ex}{\includegraphics[width=0.06\columnwidth]{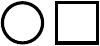}}}\hspace{0.19cm}}
\newcommand{\WBCircleSquare}{\makebox[1cm][r]{\raisebox{-0.3ex}{\includegraphics[width=0.06\columnwidth]{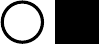}}}\hspace{0.19cm}}
\newcommand{\BWCircleSquare}{\makebox[1cm][r]{\raisebox{-0.3ex}{\includegraphics[width=0.06\columnwidth]{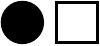}}}\hspace{0.19cm}}
\newcommand{\BBCircleSquare}{\makebox[1cm][r]{\raisebox{-0.3ex}{\includegraphics[width=0.06\columnwidth]{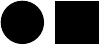}}}\hspace{0.19cm}}

\newcommand{\WWSquareTriangle}{\makebox[1cm][r]{\raisebox{-0.2ex}{\includegraphics[width=0.06\columnwidth]{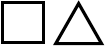}}}\hspace{0.19cm}}
\newcommand{\WBSquareTriangle}{\makebox[1cm][r]{\raisebox{-0.2ex}{\includegraphics[width=0.06\columnwidth]{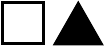}}}\hspace{0.19cm}}
\newcommand{\BWSquareTriangle}{\makebox[1cm][r]{\raisebox{-0.2ex}{\includegraphics[width=0.06\columnwidth]{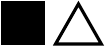}}}\hspace{0.19cm}}
\newcommand{\BBSquareTriangle}{\makebox[1cm][r]{\raisebox{-0.2ex}{\includegraphics[width=0.06\columnwidth]{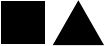}}}\hspace{0.19cm}}

\newcommand{\WWDiamondHeart}{\makebox[1cm][r]{\raisebox{-0.4ex}{\includegraphics[width=0.06\columnwidth]{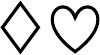}}}\hspace{0.19cm}}

\newcommand{\WWWCircleSquareTriangle}{\makebox[1.5cm][r]{\raisebox{-0.33ex}{\includegraphics[width=0.09\columnwidth]{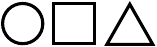}}}\hspace{0.19cm}}
\newcommand{\WWBCircleSquareTriangle}{\makebox[1.5cm][r]{\raisebox{-0.33ex}{\includegraphics[width=0.09\columnwidth]{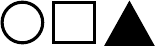}}}\hspace{0.19cm}}
\newcommand{\BWWCircleSquareTriangle}{\makebox[1.5cm][r]{\raisebox{-0.33ex}{\includegraphics[width=0.09\columnwidth]{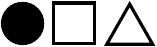}}}\hspace{0.19cm}}
\newcommand{\BWBCircleSquareTriangle}{\makebox[1.5cm][r]{\raisebox{-0.33ex}{\includegraphics[width=0.09\columnwidth]{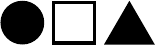}}}\hspace{0.19cm}}
\newcommand{\BBWCircleSquareTriangle}{\makebox[1.5cm][r]{\raisebox{-0.33ex}{\includegraphics[width=0.09\columnwidth]{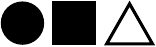}}}\hspace{0.19cm}}
\newcommand{\WBWCircleSquareTriangle}{\makebox[1.5cm][r]{\raisebox{-0.33ex}{\includegraphics[width=0.09\columnwidth]{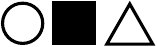}}}\hspace{0.19cm}}
\newcommand{\WBBCircleSquareTriangle}{\makebox[1.5cm][r]{\raisebox{-0.33ex}{\includegraphics[width=0.09\columnwidth]{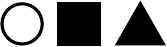}}}\hspace{0.19cm}}
\newcommand{\BBBCircleSquareTriangle}{\makebox[1.5cm][r]{\raisebox{-0.33ex}{\includegraphics[width=0.09\columnwidth]{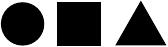}}}\hspace{0.19cm}}

\newcommand{\WWWCircleSquareDiamond}{\makebox[1.5cm][r]{\raisebox{-0.63ex}{\includegraphics[width=0.09\columnwidth]{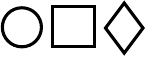}}}\hspace{0.19cm}}

\newcommand{\BWWCircleSquareDiamond}{\makebox[1.5cm][r]{\raisebox{-0.63ex}{\includegraphics[width=0.09\columnwidth]{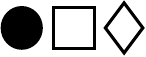}}}\hspace{0.19cm}}

\newcommand{\BBWCircleSquareDiamond}{\makebox[1.5cm][r]{\raisebox{-0.63ex}{\includegraphics[width=0.09\columnwidth]{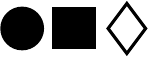}}}\hspace{0.19cm}}
\newcommand{\WBWCircleSquareDiamond}{\makebox[1.5cm][r]{\raisebox{-0.63ex}{\includegraphics[width=0.09\columnwidth]{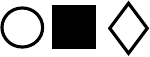}}}\hspace{0.19cm}}

\newcommand{\WWBBCircleSquare}{\makebox[2.5cm][r]{\raisebox{-1ex}{\includegraphics[width=0.16\columnwidth]{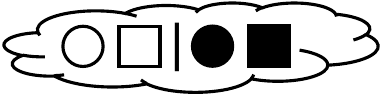}}}\hspace{0.19cm}}

\newcommand{\WBmBWCircleSquare}{\makebox[2.5cm][r]{\raisebox{-1ex}{\includegraphics[width=0.16\columnwidth]{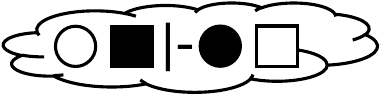}}}\hspace{0.19cm}}

\newcommand{\WBWBmBBCircleSquare}{\makebox[3.5cm][r]{\raisebox{-1.2ex}{\includegraphics[width=0.22\columnwidth]{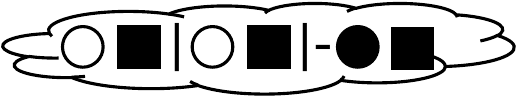}}}\hspace{0.19cm}}

\newcommand{\HiddenVarBellPair}{\makebox[1cm][r]{\raisebox{-0.3ex}{\includegraphics[width=0.06\columnwidth]{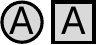}}}\hspace{0.19cm}}

\counterwithin*{equation}{section}

  {\begin{list}{}%
          {\setlength{\leftmargin}{1cm}}%
          \item[]%
  }
  {\end{list}}
  
  {\begin{list}{}%
          {\setlength{\leftmargin}{0cm}}%
          \item[]%
  }
  {\end{list}}

\graphicspath{{./Figures/}}

\title{\huge{Hello Quantum World!}\\ \small{A rigorous, non-mathematical introduction to quantum information science}}

\author{Edwin Barnes and Sophia E. Economou}

\begin{document}
\date{}

\maketitle

\tableofcontents

\chapter*{Preface}

Quantum information science is one of the most exciting and rapidly developing areas of modern science. It promises new ways of computing, communicating, and processing information by harnessing the remarkable properties of quantum mechanics. Yet, despite the growing interest in quantum technologies, learning how they actually work has traditionally required substantial preparation in mathematics and physics. In particular, most introductions to quantum computing assume, at the very least, familiarity with linear algebra, which students may encounter only after several semesters of university-level coursework.

This book grew out of our conviction that it should be possible to introduce the fundamental concepts of quantum information science much earlier, without sacrificing rigor. Our goal is to make quantum mechanics and quantum computing accessible to anyone with a basic high-school mathematics background, while allowing readers to go beyond qualitative descriptions and perform meaningful calculations involving quantum states, gates, circuits, and algorithms. No prior knowledge of quantum mechanics is assumed.

The origins of this book can be traced to outreach activities we began conducting at local high schools in Virginia, where we introduced students to quantum computing through simple exercises and puzzles. These early efforts grew into more extensive outreach programs at Virginia Tech, combining hands-on calculations with the opportunity to explore quantum circuits on cloud-based quantum computers and simulators. In 2020, together with Terry Rudolph, we described this educational approach in our paper \emph{Teaching quantum information science to high-school and early undergraduate students}~\cite{economou2020teachingquantuminformationscience}.

A central inspiration for our approach was Terry Rudolph's book \emph{Q is for Quantum} (Ref.~\cite{Rudolph2017}), which introduced an ingenious pictorial formalism for describing quantum states and operations without relying on linear algebra. In this formalism, classical bits and qubits are represented by simple shapes, quantum superpositions by collections of shapes known as ``mists," and quantum gates by boxes that transform the states passing through them. These pictures are more than visual analogies: they obey precise mathematical rules that allow one to calculate the outcomes of quantum computations. We are deeply grateful to Terry for developing this approach, for his collaboration in our early educational efforts, and for many stimulating discussions that helped shape our thinking.

Building on this foundation, we further developed and refined the pictorial formalism, introducing several modifications intended to make it easier to understand and apply to systems involving multiple qubits. We also expanded the range of topics that could be taught using this framework. In 2021, we launched an annual virtual four-day summer school for high-school students, using this material to introduce participants to quantum superposition, entanglement, quantum circuits, and algorithms through lectures and hands-on exercises. The enthusiasm of the students and their ability to engage with concepts normally reserved for advanced university courses reinforced our belief that the traditional mathematical prerequisites need not be barriers to learning quantum information science.

These experiences eventually led us to develop \emph{Hello Quantum World!}, a semester-long introductory university course at Virginia Tech designed primarily for first-year students. The course welcomes students from a broad range of academic backgrounds, including those interested in pursuing quantum science and engineering as well as those who simply wish to understand the principles behind emerging quantum technologies. We described the course and our teaching philosophy in a 2022 paper entitled \emph{Hello Quantum World! A rigorous but accessible first-year university course in quantum information science} (Ref.~\cite{economou2022helloquantumworldrigorous}). The enthusiastic response from students, together with interest from colleagues at other institutions, motivated us to turn the course materials into the present textbook.

The philosophy underlying this book is that mathematical sophistication and conceptual rigor are not the same thing. Although linear algebra provides the standard mathematical language of quantum mechanics, many of its essential ideas can be understood through a simpler, more intuitive representation. By introducing a small set of clearly defined pictorial rules, we enable readers to work through quantum calculations step by step, developing an understanding of why quantum systems behave as they do. The emphasis throughout is on learning by doing, rather than simply accepting statements about the strange behavior of the quantum world. Exercises, problems, and puzzles play a central role in this process.

We begin with the basic concepts of classical information and logic before introducing quantum superposition, measurement, and entanglement. From there, we explore some of the most striking applications of quantum information science, including quantum cryptography, teleportation, quantum algorithms, and quantum error correction. Throughout these chapters, the pictorial formalism allows us to develop the underlying principles without assuming any mathematics beyond the high-school level.

Our intention is not to replace the conventional mathematical treatment of quantum mechanics, but rather to provide an intuitive and rigorous foundation for it. Indeed, one of the most important goals of this book is to help readers appreciate that the pictorial rules they have learned are not an alternative theory of quantum mechanics, but a different representation of the same underlying mathematical structure. In the final chapter, we make this connection explicit, showing how our representations of quantum states naturally become vectors and how the operations performed by quantum gates become matrix transformations. In this way, readers are introduced to the essential elements of linear algebra and the standard mathematical notation of quantum mechanics through concepts they have already learned to understand and manipulate.

This book is intended for a broad audience: high-school students curious about quantum science, undergraduate students encountering the subject for the first time, and interested readers who want to understand quantum computing at a deeper level than is typically possible from popular science accounts and to challenge themselves by solving the exercises. It can be used as the basis for a high-school or introductory university course, as a resource for outreach activities, or for independent study. The only prerequisites are curiosity, a willingness to work through problems, and familiarity with elementary algebra and arithmetic.

We would like to express our sincere gratitude to the many students who have participated in our high-school outreach activities, summer schools, and \emph{Hello Quantum World!} university courses over the years. Their curiosity, enthusiasm, and willingness to engage with unfamiliar ideas have been a constant source of inspiration. Their thoughtful questions, insightful observations, and sometimes unexpected difficulties have helped us identify which explanations work, which concepts require greater care, and how the material can be made clearer and more accessible. Many aspects of this book have been shaped by these interactions, and we are grateful to all of these students for helping us become better teachers. We would like to give special thanks to Fir Takacs for proofreading the book and providing very helpful feedback.

Above all, we hope this book conveys that quantum mechanics, despite its reputation for being mysterious and inaccessible, can be understood in a precise and intuitive way without years of mathematical preparation. We hope that readers will emerge not only with an appreciation for the possibilities of quantum technologies, but also with the confidence that they can understand, calculate, and explore the remarkable principles that make these technologies possible.\\

\noindent Edwin Barnes and Sophia E. Economou \\
\noindent Blacksburg, Virginia \\
\noindent November 2026

\chapter{Classical logic and information processing}\label{ch:classical}
\setcounter{ProblemNumber}{0}
\setcounter{ExerciseNumber}{0}

The 20th century saw the beginning of what is often called the \emph{information age}, driven by the development of computers, the internet, and, more broadly, technologies based on digital logic. This has, of course, dramatically altered many aspects of our daily lives, with computers now an essential part of the global economy and communication infrastructure. Because digital logic is also a central ingredient in quantum information technologies, we begin with a short introduction to some of the fundamental concepts behind logic and \emph{classical} (i.e., not quantum) information processing that will help motivate things we will introduce in the  context of quantum information processing and that will be useful throughout the book.

\section{Decimal versus binary}

In our everyday lives we use the decimal system. In fact, we are so used to it that we rarely question it or think about what it represents. What do we mean by the decimal system? Consider a number, let’s say 239. What we all understand by this number is that it is made up of 239 units: For example, if we are talking about money, and specifically \$239 in US dollars, you can think of 239 single-dollar bills. However, you can also think about breaking it up in a somewhat different way: nine single-dollar bills, three ten-dollar bills, and two hundred-dollar bills. More abstractly, the number 239 can be decomposed as: 9 ones, 3 tens, and 2 hundreds. Notice that each of these blocks into which we break up the number are combinations of ones and powers of 10. If you do not know what a power of a number is, do not worry, we will define it now:

\[
10\times10 = 100,
\]
\[
10\times10\times10 = 1000,
\]
\[
10\times10\times10\times10 = 10000.
\]

The left hand sides of the equations above are getting more and more tedious to write down. It is much easier to define the following notation: 
\[
10^2 \equiv 10 \times 10,
\]
or more generally,
\[
10^n = \underbrace{10 \times 10 \times 10\times\ldots\times10}_{\hbox{$n$ times}}.
\]
Here, $n$ is called an \emph{exponent}. This is just a shorthand that tells you how many times (given by $n$) to multiply the number with itself. Notice that $n$ tells you how many zeros come after the ‘1’, e.g., $10^3 =1000$, which has three zeros.

~

Because we need the number 1 and this has zero zeros, we introduce the convention
\[
10^0 = 1.
\]
In fact, for \textit{any} number $x$ other than zero we define 
\[
x^0 = 1.
\]

~

While the decimal system is by far the most common way of organizing numbers in our daily lives, computers run algorithms by performing arithmetic using a different system called the \emph{binary system}. We'll spend some time discussing the binary system below, but you can think of it as an alternative to the decimal system, where 10 is replaced by 2. 

~

You may wonder why computers use the binary system, since the standard way we are taught in school is to add, subtract, and multiply using the decimal system. The reason that computers use the binary system is that the information is stored in \textit{two distinct states or configurations of a physical system}. It just so happens that it is much easier to build small digital information storage devices that have two possible configurations rather than ten (or any other number). This is quite interesting to think about: Once all the abstractions are stripped away, the way we have designed our computers is intricately connected to the physical objects we use to store information inside them. So, even though we can use our computers without thinking about the binary system or what is physically happening inside these machines, all the intermediate layers of a computer are designed based on how information is stored and manipulated in this physical layer.

~

What kind of physical objects do we use to store information? For our present-day computers we use transistors, capacitors, or other electronic circuit elements, but we will not worry about the particular technologies in any detail in this book. The important point is that we could in principle use anything that has two distinct physical states: a switch that is on or off; a coin that is heads or tails; a door that is locked or unlocked; a mailbox flag that is raised or lowered---so long as these properties are changeable through external controls. 

~

Now that the motivation for using the binary encoding is hopefully clear, let’s look at this type of arithmetic a bit more carefully. Now, our ‘units’ are 2 and all the powers of 2:
\[
2^0=1,\quad 2^1=2,\quad 2^2 = 4,\quad 2^3 =8,\quad \ldots,
\]
and these are used to construct any arbitrary number, using the same convention as in the decimal system in which the smallest unit is the one that appears on the right (so, opposite of the way they are listed in the equation above). For example, if we want to convert the number 9 from decimal to binary we first notice that $9 = 8+1$, which means one $2^3$, zero $2^2$, zero $2^1$, and one $2^0$. So the number nine is 
\[
9 = \underline{1} \times 2^3 + \underline{0} \times 2^2 + \underline{0} \times 2^1 + \underline{1} \times 2^0, 
\]
such that
\[
\hbox{Nine} = 1001.
\]
Let’s do a few more examples to feel comfortable with this. Let’s move to the number $14 = 8 + 4 + 2$, such that in binary we have
\[
\hbox{Fourteen} = 1110.
\]
The number 16 is already a power of 2, since $2^4$ = 16, so in binary it looks like
\[
\hbox{Sixteen} = 10000.
\]
The number 18 is $16+2$, so
\[
\hbox{Eighteen} = 10010.
\]

Notice that while in the decimal system, each digit ranges from 0 to 9, in the binary system they instead range from 0 to 1, i.e., there are only two values each digit can take. This is why we call it a binary digit or a \textit{bit} for short. 
With $N$ bits, we can represent $2^N$ unique values (there are 2 choices for each of the $N$ digits). For example, if $N = 3$, then we can represent $2^3 = 8$ different numbers, namely 000, 001, 010, 011, 100, 101, 110, and 111, which is 0 through 7.

~

Having defined a bit, we can go ahead and do all the arithmetic we know how to do using the decimal system, but now using the binary system. The procedure we need to follow is the same as what we do in the decimal system. For example, when we add two numbers we use the carry rule, which says that as we add the numbers digit by digit, if at some point the sum of two digits exceeds the maximum allowed digit value (in decimal, this is 9, in binary it is 1), then we add (or ``carry over") a 1 to the next digit on the left and write down the remainder in the current digit of the result. For example, when we add 9 and 14 in the decimal system, we start by adding the right-most digits, which are 9 and 4. Since this yields 13, which is larger than the maximum allowed digit value of 9, we write down $13-10=3$ in the right-most digit of the result, and we add an extra 1 to the sum of the left digits, so that this becomes $0+1+1=2$. The final result is then 23. Let's look at the same example in binary. Start by writing down the two numbers in binary:
\[
\hbox{Nine} = 1001,
\]
and
\[
\hbox{Fourteen} = 1110.
\]
Addition looks like the way we are used to: 
\[
\begin{array}{r@{\quad}l}
  & 1001 \\
+ & 1110 \\
\hline
& \!\!\!10111
\end{array}\quad,
\]
where we used the fact that adding two ones in a column leads to a zero and a one carried over to the column on the left. We can indeed check that 10111 is equal to 23: $10111\to1\times2^4+0\times2^3+1\times2^2+1\times2^1+1\times2^0=16+4+2+1=23$.

~

\exercise Express the number 33 in binary.

~

\exercise\label{exercise:14_plus_15_in_binary} Express the numbers 14 and 15 in binary and then add them together using binary addition. Confirm that your result is the binary representation of the number 29.

\section{Classical gates and logic}

An interesting aspect of binary arithmetic is that it can be mapped onto logical clauses (true/false statements). Let’s leave aside the question of why we may want to do this for now and explore what this means: Since we only have two values (0 or 1) for each digit, we can map one of these values (say 1) to \textit{true} and the other value (0) to \textit{false}. Then, arithmetic on the bits can be thought of as logical operations such as AND, OR, etc., that are used in classical information processing. Such operations are also known as \emph{gates}. Each clause itself takes a value, 1 or 0, according to whether it is true or false respectively. For example, the clause ``A AND B" evaluates to \emph{true} if both A and B are true. This means that we can write down a \textit{truth table} of the AND gate as follows: 
\begin{table}[h]
    \centering
    \begin{tabular}{c|c|c}
        Bit A & Bit B & A AND B  \\
        \hline
        0 & 0 & 0 \\
        0 & 1 & 0 \\
        1 & 0 & 0 \\
        1 & 1 & 1
    \end{tabular}
    \label{tab:my_label}
\end{table}

~

The logical OR gate evaluates to true if at least one of the two statements A or B is true, such that the truth table is 
\begin{table}[h]
    \centering
    \begin{tabular}{c|c|c}
        Bit A & Bit B & A OR B  \\
        \hline
        0 & 0 & 0 \\
        0 & 1 & 1 \\
        1 & 0 & 1 \\
        1 & 1 & 1
    \end{tabular}
    \label{tab:my_label}
\end{table}

~

Another interesting operation is the exclusive OR (known as XOR), which says that for the statement to evaluate to true, \textit{only one} of the bits should be true. The truth table for XOR is 
\begin{table}[h]
    \centering
    \begin{tabular}{c|c|c}
        Bit A & Bit B & A XOR B  \\
        \hline
        0 & 0 & 0 \\
        0 & 1 & 1 \\
        1 & 0 & 1 \\
        1 & 1 & 0
    \end{tabular}
    \label{tab:my_label}
\end{table}

These operations can also be viewed as \textit{functions} that take bits as input and produce output bits. If you have seen functions before in your math courses, you likely encountered something like $f(x) = x^2$, where $x$ is a variable that can take continuous values. Continuous means that $x$ can take values that change by infinitesimally small steps. For example, one value could be 1.43921 and another 1.439211, as well as infinitely many numbers in between. In classical logic, we instead deal with variables that have a finite number of possible values $x$ that we can input into a function. Moreover the function does not generally have a \textit{closed form}, i.e., a general expression for $f(x)$ in terms of $x$, such as $f(x)=x+2.55$. Instead, we can have functions for which we simply specify the value of $f(x)$ for each $x$. We can then make a table listing all possible inputs $x$ and the corresponding outputs $f(x)$. The AND, OR, and XOR gates discussed above can be viewed as functions that take two bits as inputs and output a single bit. Since there are four possible combinations of values for two bits (00, 01, 10, or 11), in the case of functions that take two-bit inputs, there are four values of the function we need to write down to fully specify it. That is, we need to know the four different outputs $f(0,0)$, $f(0,1)$, $f(1,0)$, $f(1,1)$. The tables we wrote above can thus be viewed as \emph{definitions} of the functions AND, OR, and XOR, since they list $f(x)$ for every possible two-bit input $x$. 

~

It is helpful to pause for a moment and acknowledge this distinction between continuous functions and discrete functions/logic gates to make some of the material that is to come easier to absorb. We will show later on that AND and XOR can be used to add numbers together, which is of course a basic task that classical computers perform. Before we start getting into how this and other applications of classical logic work, though, we first want to introduce a pictorial way of describing bits and logic gates that will make it easier to describe and analyze computations.

~





We'll represent individual bits by different shapes, such as circles and squares. We'll indicate whether each bit takes the value 1 or 0 (true or false, respectively) by coloring the corresponding shape either black (for 1) or white (for 0). For example, we can draw a circle to represent a bit. If we color the circle white, then this means its value is 0, while if we color it black, its value is 1:
\[
\WCircle = 0, \qquad \BCircle = 1.
\]

~

We'll represent logic gates by boxes. The idea is that we can `drop’ the shapes through the boxes and potentially modify their color according to the operation of the box, which will be labeled. For example, consider the NOT gate, which takes one bit as input and returns one bit as the output, with the value flipped:
\begin{center}
    \includegraphics[width=0.3\columnwidth]{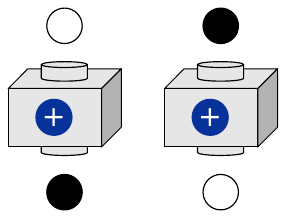}
\end{center}
If the input is 0, then the NOT gate flips this to 1, while if the input is 1, the NOT gate flips this to 0. This is a fundamental operation in computing, as it changes the value of whatever bit is fed into it.

~

\begin{figure}
    \centering
    \includegraphics[width=0.8\linewidth]{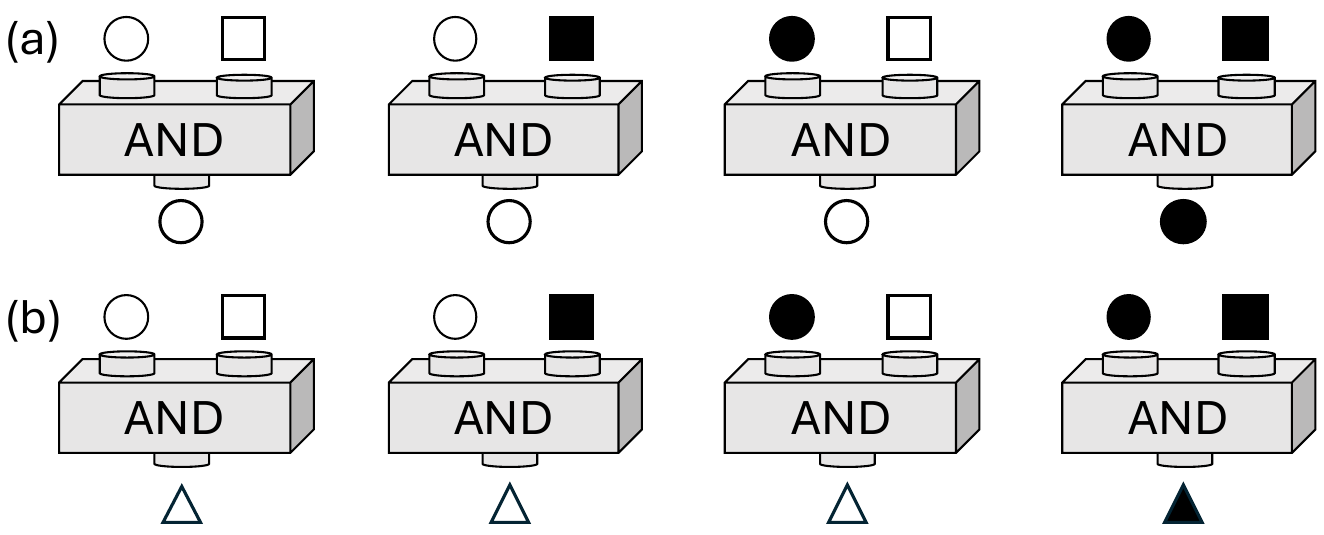}
    \caption{Truth table (or input/output rules) for the AND gate. Two versions of the AND gate are shown. In (a), two physical bits (circle and square) are used, while in (b) three different physical bits are used (circle, square, triangle).}
    \label{fig:and_gate}
\end{figure}

\begin{figure}
    \centering
    \includegraphics[width=0.8\linewidth]{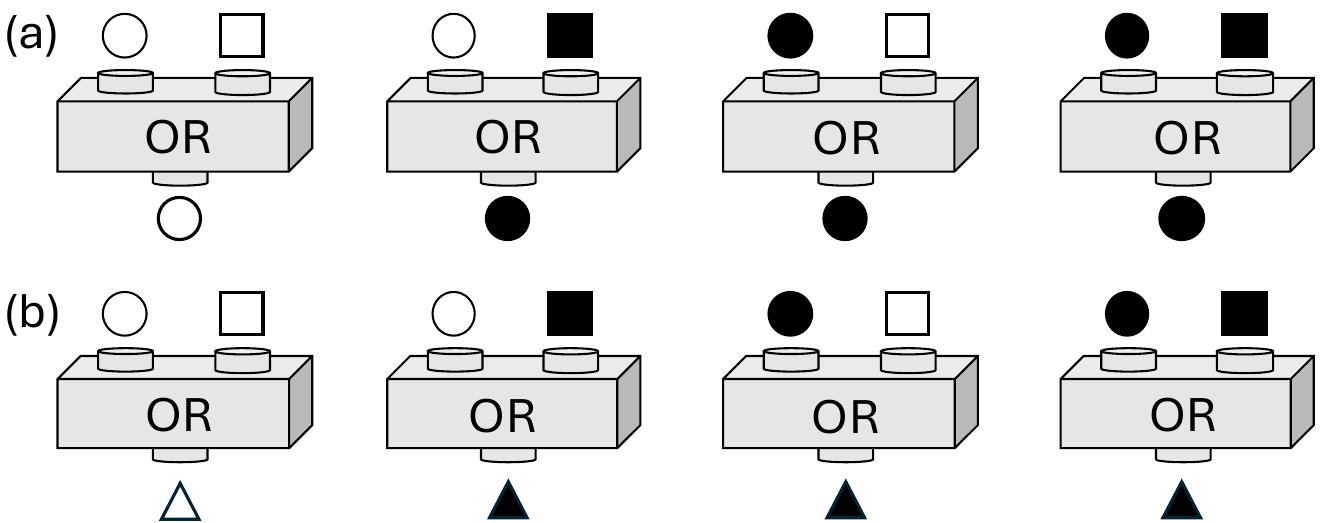}
    \caption{Truth table (or input/output rules) for the OR gate. Two versions of the OR gate are shown. In (a), two physical bits (circle and square) are used, while in (b) three different physical bits are used (circle, square, triangle).}
    \label{fig:or_gate}
\end{figure}

We'll next draw boxes that represent logic gates that take in two bits as input, such as AND, OR, and XOR. We'll use different shapes for the two bits. Using different shapes will help us keep in mind that these bits are two distinct physical objects. For example, if our two bits were represented by two different coins, these could be of the same kind (e.g., both quarters) or different (e.g., a quarter and a dime). Because here we want to stress the point that these are two different physical objects, we will use a circle to represent one of the bits and a square to represent the other. Then, we can fully describe each two-bit gate (i.e., a gate that takes two bits as input) by pictorially showing its truth table for all four possible input combinations, as shown in Figs.~\ref{fig:and_gate} and \ref{fig:or_gate}.

~

Notice that Figs.~\ref{fig:and_gate} and \ref{fig:or_gate} show two alternate versions of the AND and OR gates: The output bit is shown to either be one of the input bits or a third, new bit. While the truth table of the gate does not care about this detail, the \textit{physical implementation} of the two circuits is different (one implementation uses a total of two physical bits, while the other uses three). In the first version (panel a), for which the output bit is a circle, this would mean that the original value of the bit is overwritten in some cases (for example, when the input is black-white). In the second version (panel b), for which the output is a third, triangle bit, neither input bit is ever overwritten. Which version you want to use depends on how many physical bits you have at your disposal, and whether it's important to retain their original values.

~

\begin{figure}
    \centering
    \includegraphics[width=0.2\linewidth]{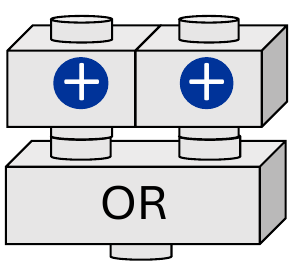}
    \caption{Multiple gates stacked together are called logical circuits. Here is an example of a two-bit circuit that first applies NOT to each input bit and then applies OR to the results.}
    \label{fig:not_not_or_circuit}
\end{figure}

\begin{figure}
    \centering
    \includegraphics[width=0.2\linewidth]{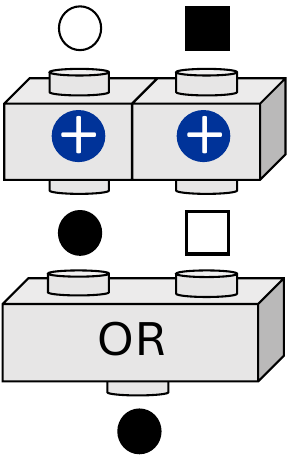}
    \caption{We find the output of a circuit by finding the output layer-by-layer, starting from the top.}
    \label{fig:not_not_or_solution}
\end{figure}

Next, we'll combine these elements to make logical \textit{circuits}. Pictorially, we do this by stacking boxes. For example, consider the set of boxes in Fig.~\ref{fig:not_not_or_circuit}. Here, the gates that are on the top are performed first, followed by the set below, etc. 
We can figure out the output after all the gates are performed by applying them sequentially. For the particular example of Fig.~\ref{fig:not_not_or_circuit}, we can see that the first set of gates transforms the bits as shown in Fig.~\ref{fig:not_not_or_solution}, while after applying both sets of gates we obtain the output shown at the bottom of the figure. Here, we used the first version of the OR gate.

~

\exercise Find the outputs of the following two circuits for the inputs shown. Here you may use a new shape for the output bit. What is important is the color of this output bit, as there is only one correct answer for this.
\begin{center}
\includegraphics[width=0.2\columnwidth]{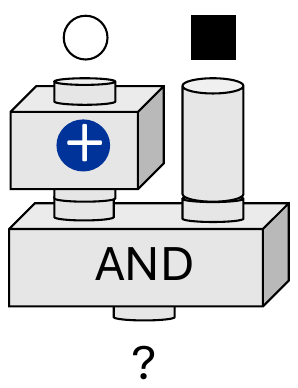}
\hspace{2cm}
\includegraphics[width=0.29\columnwidth]{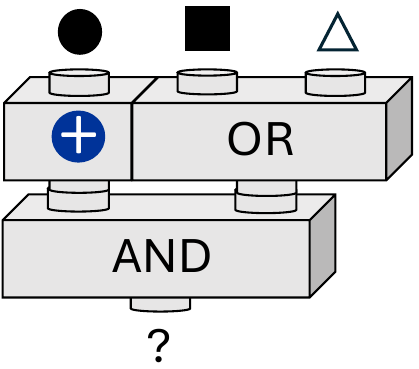}
\end{center}

~

\begin{figure}
    \centering
    \includegraphics[width=0.3\linewidth]{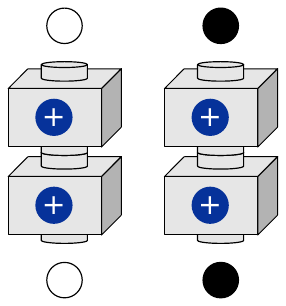}
    \caption{The NOT gate is its own inverse. Applying two NOT gates in a row recovers the input bit value.}
    \label{fig:TwoNOTs}
\end{figure}

If we examine the boxes (gates) above more carefully, we notice the following: For some of them, we can recover the input if we perform an additional gate, \textit{even if we do not know what the input was}. To clarify what this means, let’s look at the example of the NOT gate: If we apply the NOT gate twice we restore the bit to its input color, as shown in Fig.~\ref{fig:TwoNOTs}. This happens irrespective of the input color.

~

Now let’s examine some of the other gates. As pointed out above, the two-bit gates we have defined so far take two bits as input and output only one. As a result, these gates are irreversible: The same output color may result from two or more different inputs, which means there is no way to figure out what the input was by only looking at the output. As an example, the AND gate outputs a white bit \WCircle (value 0) for three of the inputs (Fig.~\ref{fig:and_gate}(a)). You may have noticed that because the output is only one bit, while the input is two bits, there is no way for this gate to be reversible. There are four possible inputs but only two possible outputs, so there is no way to uniquely connect each output to a specific input. Thus, we see that having the same number of bits in the output as in the input is a necessary condition for reversibility. However, it is not a sufficient condition. To see this, consider a gate that takes one bit and outputs one bit, with the output always \WCircle (value 0) no matter what the input is. Clearly, such a gate is irreversible. 

~

Unlike classical computers, which mostly use irreversible gates, quantum computers always use reversible gates for reasons that have to do with how quantum mechanics works. We won't worry about the physical origins of this here, but instead just take this as a rule. Fortunately, any classical circuit that utilizes irreversible gates can always be rewritten to only make use of reversible gates. Indeed, we could reformulate all of classical computation using fully reversible circuits if we wanted to. This means that any classical circuit can also be viewed as a quantum circuit, provided we first perform this rewriting. With this in mind, let's look at some reversible two-bit gates that could be used in classical computing. We'll see in later chapters that these gates are important for quantum computing. 

~

\begin{figure}
    \centering
    \includegraphics[width=0.8\linewidth]{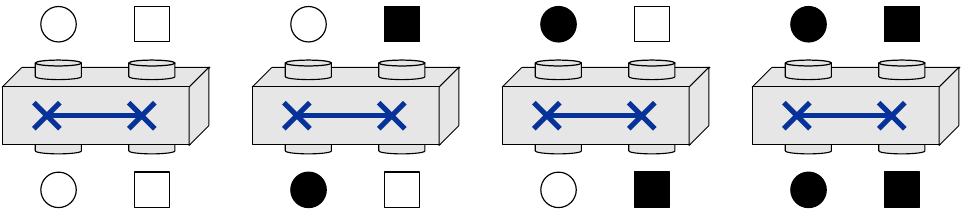}
    \caption{Input/output rules of the SWAP gate.}
    \label{fig:swap_gate}
\end{figure}

The first gate we will introduce is called the SWAP gate and it does what it sounds like: it swaps the colors of the two input bits. This means that the \WWCircleSquare and \BBCircleSquare inputs will not change, but \WBCircleSquare will change to \BWCircleSquare and vice versa. The truth table is shown pictorially in Fig.~\ref{fig:swap_gate}. Notice here something important: The shapes do not change—the circle continues along the left path and the square along the right path, and only their colors swap. To hammer this point a bit more, consider the following analogy: We have two coins, let’s say a quarter and a dime. A SWAP operation on their values means that if they are both heads or both tails nothing changes. If one is heads and the other tails, we flip them both to swap their values. The key thing to notice here is that the dime remains a dime and the quarter is still a quarter: it is only the value (heads or tails) that may change.

~

\begin{figure}
    \centering
    \includegraphics[width=0.8\linewidth]{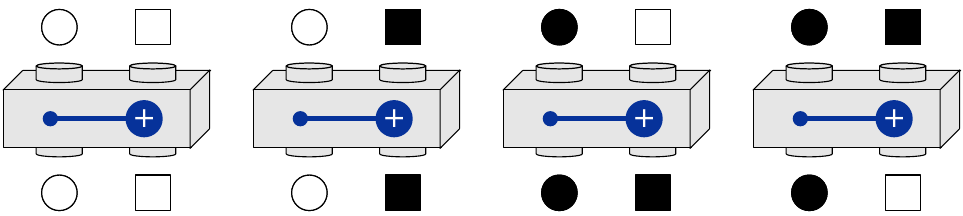}
    \caption{Input/output rules of the CNOT gate.}
    \label{fig:cnot_gate}
\end{figure}

\begin{figure}
    \centering
    \includegraphics[width=0.25\linewidth]{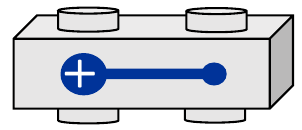}
    \caption{The alternate CNOT gate which has the control on the right and the target on the left.}
    \label{fig:othercnot}
\end{figure}

Another reversible two-bit gate we will make heavy use of throughout this book is the controlled-NOT (or CNOT) gate. This is a two-bit gate whose input bits are referred to as the \textit{control bit} and the \textit{target bit}. The control bit goes into the port labeled with a dot, while the port for the target input bit is labeled by the same target symbol we use for the NOT gate (see Fig.~\ref{fig:cnot_gate}). A line connects the two symbols, which is meant to indicate that the NOT gate is applied to the target bit \emph{depending on the color of the control bit}. Specifically, the rule is that if the control bit is black (1), then the NOT gate is applied to the target bit; otherwise, the NOT gate is \emph{not} applied. This is demonstrated pictorially in the truth table in Fig.~\ref{fig:cnot_gate}. Notice that the color of the control bit (which is the circle in Fig.~\ref{fig:cnot_gate}) is always left unchanged by the CNOT gate, while the color of the target bit (the square) only changes if the input control bit is black.
Notice that there are two inequivalent CNOT gates, depending on which bit is assigned as the control. The one which has the square bit as the control is shown in Fig.~\ref{fig:othercnot}. 

~

\exercise Write down the full truth table of the alternate CNOT gate shown in Fig.~\ref{fig:othercnot}.

~

\exercise Show that the CNOT gate is reversible. What is its inverse? That is, what gate or combination of gates need to be inserted beneath the CNOT box such that the final output bits always have the same color pattern as the input bits, no matter what colors are chosen for the input bits?

~

\begin{figure}[h]
    \includegraphics[width=1\columnwidth]{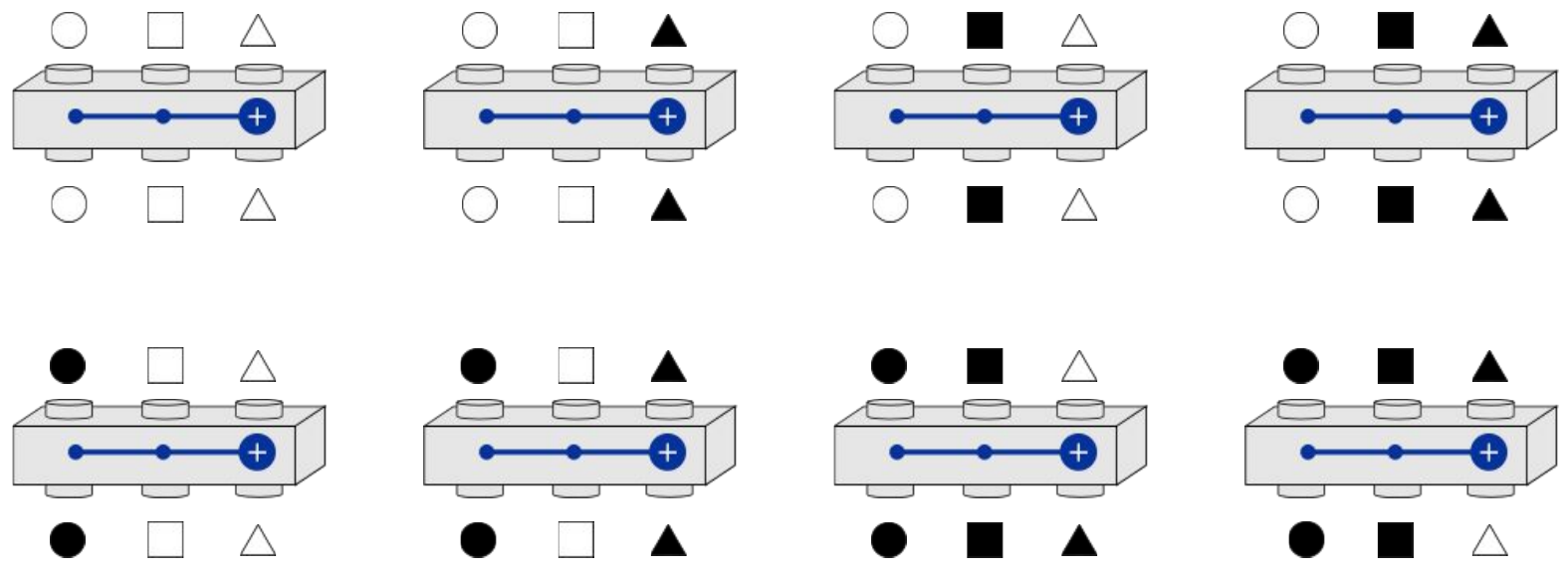}
    \caption{Input/output rules of the control-control-NOT gate, which is also called the Toffoli gate.}
    \label{fig:ccnot}
\end{figure}

In addition to two-bit gates, we could define three-bit, four-bit, etc., gates. For example, we can define a control-control-NOT (CCNOT) gate, for which, as the name implies, there are two control bits and one target bit. In that case, the color of the third (target) bit changes only if both control bits in the input are black. The truth table for this gate is shown in  Fig.~\ref{fig:ccnot}. This gate is also called the \emph{Toffoli gate}.

~

\exercise Find the output of the following circuit.
\begin{center}
\includegraphics[width=0.3\columnwidth]{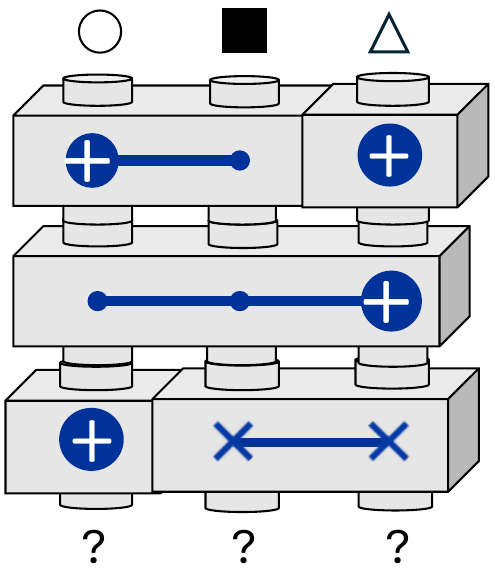}
\end{center}

~

At this point, you may wonder: why do we bother with shapes and boxes? After all, it is not difficult to keep track of 0’s and 1’s or true/false clauses and find outcomes of circuits that way. Indeed, this is true, but things get much more complicated when we transition to quantum bits. We have introduced the pictorial approach in the context of bits so that we build up machinery and intuition for tackling circuits with quantum bits. But we will not only do that. In later chapters, we will investigate quantum algorithms, explore the concept of entanglement, see how it can be used for quantum teleportation, and even see what kinds of errors uniquely affect quantum bits and how we can combat them with quantum error correction, all of which will make heavy use of this pictorial description!

\section{What is an algorithm?}

One of the main benefits of digital logic is that it can help us solve problems in an automated way. Systematic strategies or sets of calculational steps for solving problems are called \emph{algorithms}. Logical circuits are a nice way to express algorithms based on digital logic. For example, suppose we want to program a computer to add two numbers together. We can do this by constructing a circuit that takes as input the two numbers we want to add in binary form and that outputs a binary string corresponding to the sum of the numbers. Here's an example of a circuit that adds two single-digit binary numbers:
\begin{center}
\includegraphics[width=0.5\columnwidth]{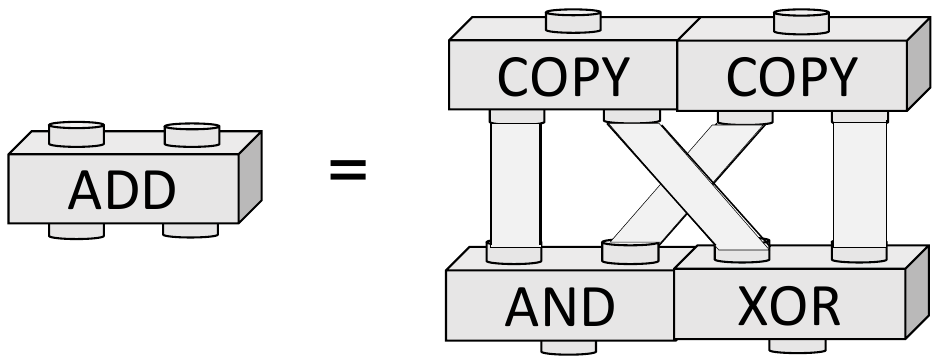}
\end{center}
The output is a two-digit binary number that should equal the sum of the two input bits.
Here, the COPY box takes one bit as input and outputs two bits that both have the same color as the input:
\begin{center}
\includegraphics[width=0.4\columnwidth]{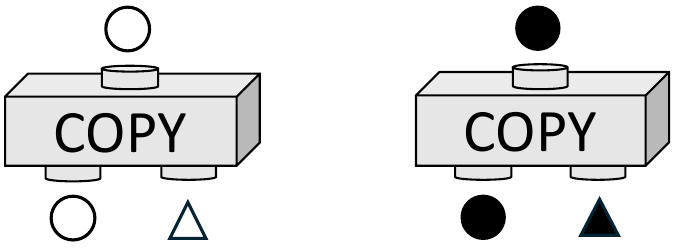}
\end{center}
The key point is that once we build the ADD circuit, we can drop in any one-bit numbers we want, and it will automatically add them, without any further effort on our part. This can save us a tremendous amount of time when we want to add thousands or millions of numbers together.

~

\exercise What should the input/output rules for the ADD box be? That is, find the outputs for each of the four inputs: \WWCircleSquare\!\!, \WBCircleSquare\!\!, \BWCircleSquare\!\!, \BBCircleSquare\!\!. 

~

\exercise Verify that the circuit shown on the right above indeed reproduces the same input/output rules as the ADD box. Note that the square bit should be input into the second COPY box, and you'll need to introduce a new bit (perhaps a diamond?) to write down the output of that box. This is because we have four distinct bits after the two COPY boxes (and before the AND and XOR boxes), and so you'll need four distinct shapes to describe them.

~

If we want to add larger numbers together, then we would need to construct a different circuit that takes in more bits and produces more output bits, but we can still construct such circuits using COPY, AND, and XOR. We can also construct circuits that implement other algorithms, such as subtraction, multiplication, division, etc. We won't say more about classical algorithms in this book, but we will explore examples of \emph{quantum} algorithms later on in Chapters~\ref{ch:moneyortiger} and \ref{ch:findthegold}. These too are based on circuits comprised of logic gates that take inputs and produce desired outputs. However, in this case the algorithms will be based on \emph{quantum} logic using quantum bits and quantum gates, as we explain beginning with the next chapter.

\section{Problems}

\problem Practice with binary by taking a few 3-digit numbers (in decimal) and expressing them in binary. Then take a few 1-digit and 2-digit numbers (in decimal), rewrite them in binary and add them up in pairs (this is similar to Exercise~\ref{exercise:14_plus_15_in_binary}). 

~

\problem Find the truth table for the gate composed of three CNOTs (where the middle one has a different target/control from the first and third ones) as shown in the figure. Which gate is this equivalent to?
\begin{center}
\includegraphics[width=0.2\columnwidth]{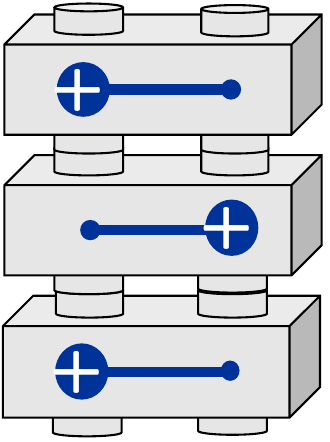}
\end{center}

~

\problem How could you use the control-control-NOT gate to make a CNOT gate?

\chapter{Quantum superposition and qubits}\label{ch:superposition}
\setcounter{ProblemNumber}{0}
\setcounter{ExerciseNumber}{0}

In the previous chapter, we discussed the basic ingredients of computers, namely bits of information and logic gates that act on them. These ingredients not only make up the ordinary computers we use every day, but also underlie all of the modern electronics used in smart phones, appliances, automobiles, medical devices, etc. We'll henceforth refer to these ingredients as \emph{classical} bits and \emph{classical} logic gates to distinguish them from analogous concepts that we'll soon encounter in the context of \emph{quantum} information processing. In this chapter, we'll introduce the notions of \emph{quantum} bits, or \emph{qubits}, and \emph{quantum} logic gates. These are the key building blocks of quantum computers and other technologies that exploit the principles of quantum mechanics to perform tasks that are not otherwise possible, as we'll explore throughout the remainder of this book. We'll see that quantum science can dramatically change the way we think about information and how it can be processed. Before we launch into a description of qubits and quantum logic gates, it helps to first pay a brief visit to the origins of quantum mechanics, in particular the \emph{double-slit experiment}, to get a sense of where quantum science itself comes from.

\section{Double-slit experiment}

Classical physics is founded on a few basic principles, including the idea that all matter in the universe is comprised of particles, and everything is deterministic. This last point means that if all the positions and velocities of the particles are completely known at some point in time, then it is in principle possible to calculate their precise values at any later time using the laws of classical physics. In other words, we could in principle precisely predict everything that will take place in the future if we had complete data about the present and could perform all the necessary calculations fast enough.

In the late 19th and early 20th centuries, technology developed to a point where it started to become possible to do experiments that probed the microscopic world of individual atoms and even elementary particles like electrons. These experiments began to reveal fundamental flaws in classical physics and, ultimately, demonstrated its inability to explain the microscopic world. Moreover, these experiments made an astonishing discovery: particles like electrons, atoms, or even whole molecules can behave like \emph{waves} rather than ``tiny little marbles", which is what most of us probably imagine when we think about particles. It is now well established that all matter in fact behaves like waves. Perhaps even more surprisingly, these experiments showed that the waves in question bring with them a fundamental uncertainty about what we will find when we try to measure the position of a particle. That is, they show that \emph{the universe is not deterministic}. One of these experiments, the \emph{double-slit experiment}~\cite{Feynman1965}, demonstrates these facts especially clearly, and so we will discuss it in detail below. Quantum mechanics is a self-consistent mathematical framework that explains this experiment and thousands more that have been carried out over the past 100+ years. 

\begin{figure}
    \centering
    \includegraphics[width=0.8\columnwidth]{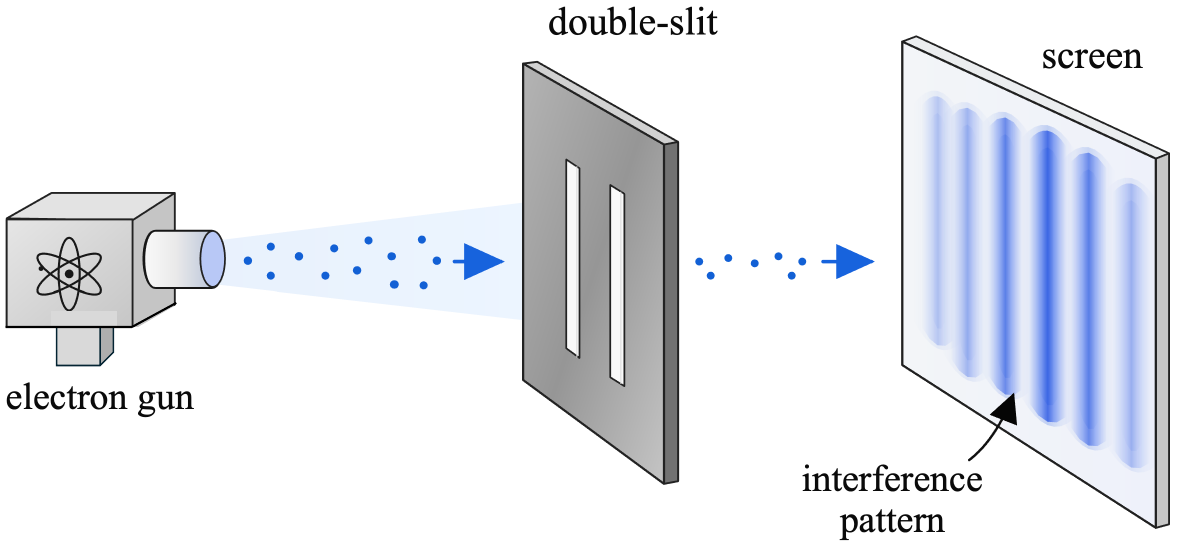}
    \caption{The double-slit experiment.}
    \label{fig:double_slit}
\end{figure}

\begin{figure}
    \centering
    \includegraphics[width=0.8\linewidth]{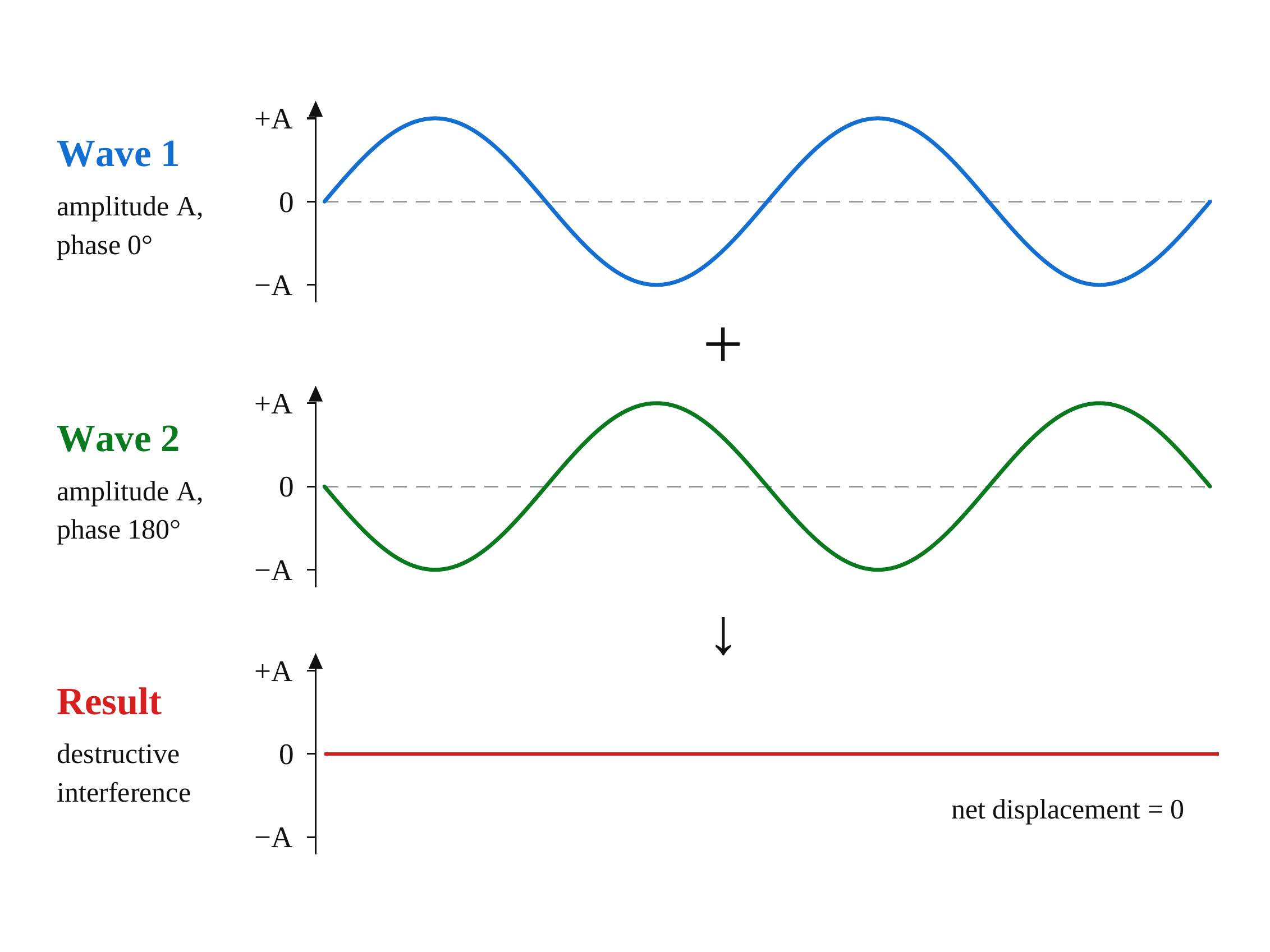}
    \caption{Destructive interference. When two or more waves (quantum or otherwise) that are \emph{out of phase} meet, they can undergo destructive interference: The peaks of one line up with the troughs of the other such that the combined wave vanishes. This is precisely what gives rise to the dark patches in between fringes in the double-slit experiment. The minus signs in mists play a similar role to the phase of a wave and thus enable destructive interference in quantum states.}
    \label{fig:destructive_interference}
\end{figure}

Here, we focus on the version of the double-slit experiment that involves electrons. A beam of electrons passes through two small slits in a wall and impinges on a screen on the far side (see Fig.~\ref{fig:double_slit}). The screen is filled with little sensors that detect where each electron lands. Before you start the experiment, you might expect that all the electrons will be detected along two vertical bars, one bar for each slit, the idea being that all the electrons that pass through the left slit land on the part of the screen that's behind that slit, and similarly for the right slit. The rest of the screen is in the ``shadow" of the wall with the slits. However, this is \emph{not} what happens. In the actual experiment, the detection events combine to form \emph{multiple} bars called ``fringes" (the blue bars in the figure), where each fringe corresponds to a place where many electrons are detected. Very few electrons are detected between fringes. This pattern is precisely what one would expect of waves (such as water waves), where you can imagine that two separate waves emanate from the two slits and interfere on their way to the screen. The fringes correspond to wave peaks adding together constructively, while the space between fringes is where a peak of one wave combines with a trough of the other, such that the net amplitude is zero. This \emph{destructive interference} is illustrated in Fig.~\ref{fig:destructive_interference}.

\begin{figure}
    \centering
    \includegraphics[width=0.7\columnwidth]{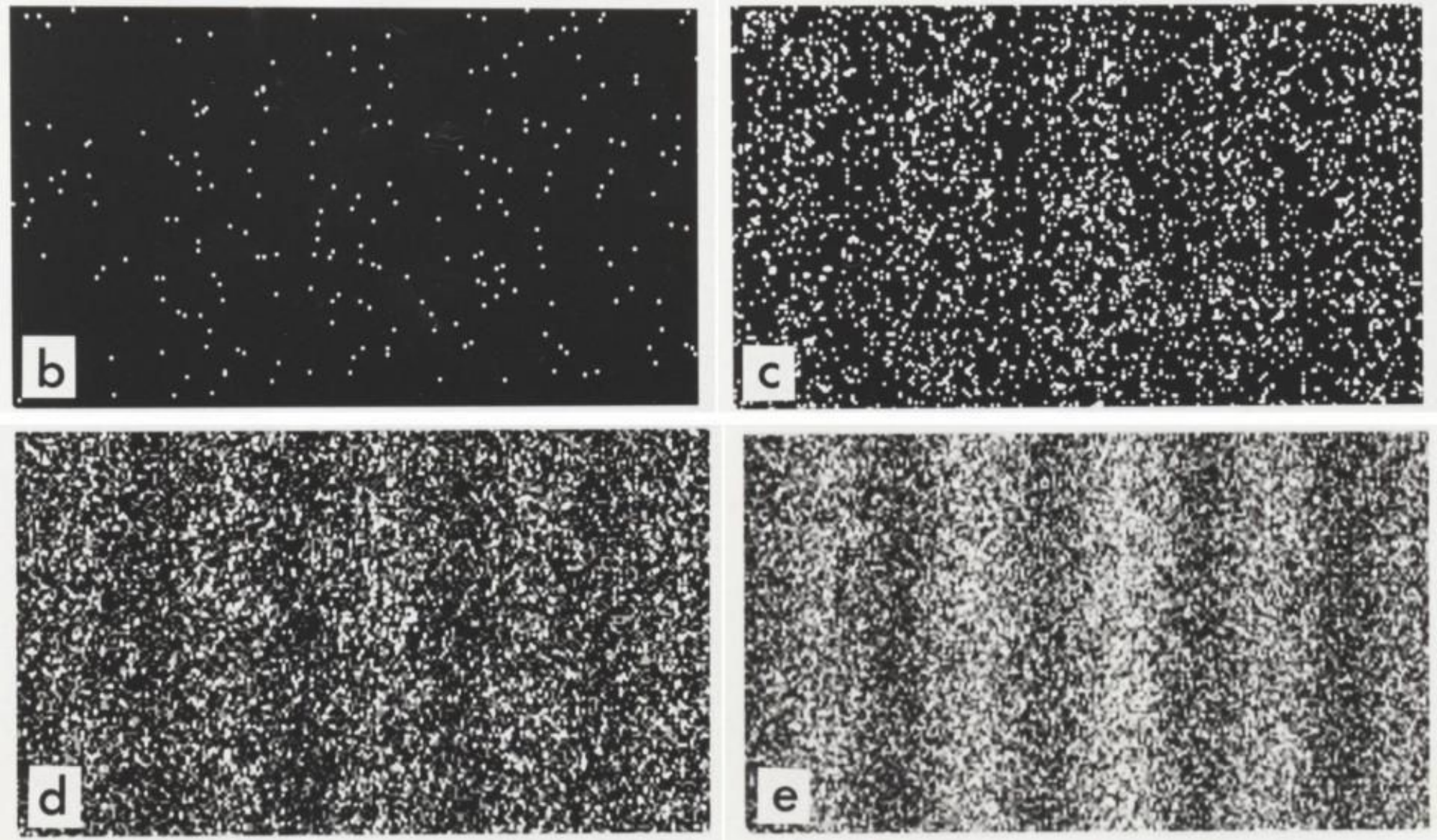}
    \caption{Experimental data from a double-slit experiment conducted with electrons, where the electrons are sent into the apparatus one at a time. Each point marks where an electron landed on the screen. The four panels show all the data collected at four different points in time, ranging from shortly after the experiment starts (b) to very late times (e).}
    \label{fig:double_slit_data}
\end{figure}

~

What are these waves physically? This becomes clearer if we slow down the rate at which electrons pass through the double slits to the point where only one electron passes through at a time. Each electron that goes through is detected at a particular point on the screen, and so in this sense electrons do behave like tiny marbles when they are measured. (Measurements somehow destroy the wave-like nature of the electrons, as we'll discuss further in the next chapter.) After a short while when only a few electrons have gone through, the detection events are scattered across the screen in what appears to be a random pattern (see Fig.~\ref{fig:double_slit_data}(b)). However, if we continue to send electrons through one at a time over a very long period of time, it gradually becomes clear that the detection events are not so random after all, and eventually an interference pattern emerges (see Figs.~\ref{fig:double_slit_data}(c-e)). This observation leads to the conclusion that the wave associated with each electron is a {\it probability wave}. The magnitude of the wave is related to the probability that an electron will be measured at some point in space. Each electron appears to land on a random spot on the screen, but all the electrons together collectively tell us that some spots are more probable than others. This is a bit like flipping a coin: Each coin has a 50\% probability of landing on heads or tails, but in order to see that the probability is 50\%, we would have to do a large number of coin tosses and show that roughly half produce heads and half tails. (This is discussed in more detail in the next chapter.) This is a shocking result: Not only do particles behave like waves---these waves mean that the particles generally \emph{are not in a well defined location in space} until we measure them. When a particle has a nonzero probability to be measured in multiple different locations, we say that it is in a quantum \emph{superposition}. We do not know what we'll find before we do the measurement---all we know are probabilities of obtaining one measurement outcome versus another. Although it won't matter for this book, it's also worth mentioning that other properties, such as momentum, also behave quantum mechanically in the sense that particles also generally do not have a well defined momentum until it is measured.

Although it has been a long time since the first double-slit experiment, many conceptual problems related to superposition and precisely what happens when we measure a quantum particle persist to this day. In the early days of quantum mechanics, these conceptual issues were pointed out in ``thought experiments" like the famous Schr\"odinger's cat paradox. Although no one has a deep understanding of where quantum superposition comes from, we have a precise mathematical formulation of quantum mechanics that allows us to make predictions about quantum phenomena and build technologies based on the principles of quantum mechanics. In fact, many present-day technologies such as lasers, computer chips, GPS tracking systems, and medical devices like MRI machines, rely on our understanding of quantum mechanics to function. This makes quantum mechanics one of the most heavily tested and confirmed theories in all of science. Quantum \emph{information} technologies are about taking this even further and building new technologies in which the basic unit of information, the bit, is itself quantum mechanical. This is of course the subject of this book.

In the rest of this chapter, we will focus on the idea of quantum superposition and develop a systematic way to describe this pictorially that will help us start to understand how we can connect this bizarre quantum mechanical behavior to ideas related to information processing and computation. We will postpone exploring the details of how quantum measurements work until Chapter~\ref{ch:measurement}. 

\section{Qubit superposition states as mists}

\begin{figure}
    \centering
    \includegraphics[width=0.3\columnwidth]{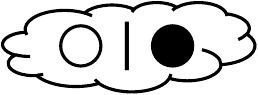}
    \caption{We use a mist or cloud to represent a quantum superposition. Mists are comprised of a series of configurations separated by vertical bars. In this example, there are two configurations, \WCircle and \BCircle\!\!.}
    \label{fig:introducing_mists}
\end{figure}

We will use a mist or cloud to represent quantum superposition. A simple example is shown in Fig.~\ref{fig:introducing_mists}. A mist contains a series of \emph{configurations} separated by vertical bars. The whole mist describes the \emph{state} of a quantum object (such as an electron), while each configuration corresponds to possible measurement outcomes. The mist in Fig.~\ref{fig:introducing_mists} has two configurations, \WCircle and \BCircle\!\!. Let's go back to the double-slit experiment and imagine that we divide the detection screen down the middle into two equal halves. We can think of \WCircle as representing the left half of the screen and \BCircle as representing the right half. Before an electron is detected, we can describe its state using the mist in Fig.~\ref{fig:introducing_mists} since we don't know whether it's going to hit the right side of the screen or the left. The electron is in a \emph{superposition} of these two possibilities.

~

There is another, more abstract way to think about the mist in Fig.~\ref{fig:introducing_mists}. Thinking back to the previous chapter, we can forget about electrons and the double-slit experiment, and instead interpret \WCircle as a logical 0 and \BCircle as a logical 1 as before. The superposition \WBCircle then describes a possible state of a quantum bit, or \emph{qubit}. This state is neither 0 nor 1, but something involving both possibilities. Such states cannot arise in classical logic since they describe quantum objects. In short, qubits are quantum objects that can be in superpositions of \WCircle and \BCircle\!\!. 

~

At this point, it may be worth clarifying the terminology a little. In the previous chapter, we used different shapes to describe different classical bits, and we used different colors to denote the values of these bits. Here, we still use different shapes to distinguish different qubits. However, now we use the word \emph{state} to describe the ``value" of a qubit. \emph{State} is the word used by professional quantum researchers to describe a quantum object like an electron. A state contains a complete description of what can happen when the object is measured. In the double-slit experiment, a state like \WBCircle means that the electron has a chance of being measured on either side of the screen, while an electron in state \WCircle can only ever be found on one side of the screen. The possible states of a qubit include not just the classical \emph{non-superposition states} \WCircle and \hbox{\BCircle\!\!,} but also \WBCircle and infinitely many more possible superpositions, as we will see later on. A \emph{mist} is the pictorial representation of a state. Notice that in the case of a classical bit, the words \emph{state}, \emph{value}, \emph{configuration}, and \emph{color} all coincide, because classical bits are never in superpositions. Also notice that qubits can be used as classical bits (if we agree to always keep them in non-superposition states), but the reverse is not true, of course.

~

One way we can build physical qubits in the laboratory is to use the position of electrons or other particles, as suggested by the double-slit experiment. However, this is by no means the only way to do it. Researchers also make qubits using internal properties of elementary particles, atoms, cold electronic circuits, and other methods. Regardless of what quantum objects we use, any time there are only two possible distinct non-superposition states for the object like \WCircle and \BCircle\!\!, we can interpret it as a qubit. In the remainder of the book, we will not worry about how qubits are made; we instead focus on how they can be used to formulate a new type of information processing that we call \emph{quantum information processing}.

~

We can also have mists that describe the state of two or more qubits. Here is a two-qubit example: 
\begin{center}
\includegraphics[width=0.4\columnwidth]{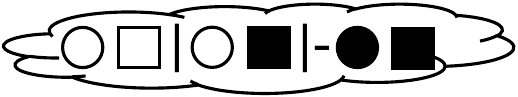}
\end{center}
Because there are two qubits, there are two distinct shapes in this mist, the circle and the square. We will often refer to qubits by their shape, i.e., here we have the circle qubit and the square qubit. Each configuration is comprised of one circle and one square since each configuration describes a possible measurement outcome for both qubits. The only things that can change from one configuration to the next are the colors of the shapes and whether or not there is a minus sign in front of a configuration (as we have in front of the \BBCircleSquare configuration in the above example). As in the previous chapter and in the single-qubit example in Fig.~\ref{fig:introducing_mists}, a white shape represents a logical 0, while a black shape represents a logical 1. For example, the configuration \WBCircleSquare represents two bits with values 01.

~

Minus signs like the one in the last configuration in the mist above are both subtle and very important. They enable \emph{destructive interference} between quantum waves, which refers to the situation in which the peak of one wave annihilates with the trough from another (see Fig.~\ref{fig:destructive_interference}). This cancellation of peaks and troughs is precisely what gives rise to the dark patches in between fringes in the double-slit experiment. Loosely speaking, we can think of the minus signs in mists as a way to keep track of which parts of the quantum wave are troughs, while configurations without minus signs are related to peaks. If a mist contains two configurations that are identical, except that one has a minus sign while the other doesn't, then these two configurations cancel out. This and several other rules for manipulating mists are summarized in the next section below.

\section{Rules for manipulating mists}\label{sec:mist_rules}

Instead of using fancy math, we will instead rely on a simple set of rules that will allow us to understand and work out essentially all the key aspects of quantum information processing covered in this book. We begin by summarizing the basic properties and rules for manipulating (superposition) states of qubits. 

\begin{enumerate}
\item A mist (equivalently, state) contains a series of configurations separated by vertical bars, where each configuration is a collection of white and black shapes (one for each qubit), possibly with a minus sign in front. Each configuration in a superposition must contain the same number of shapes because this number is equal to the number of qubits. For example, here is a two-qubit superposition state:

\begin{center}
    \includegraphics[width=0.4\columnwidth]{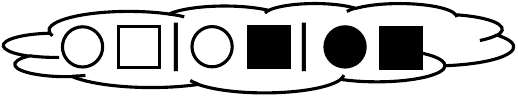}
\end{center}

\item The order of the different configurations within a superposition does not matter. 

\begin{center}
    \includegraphics[width=0.9\columnwidth]{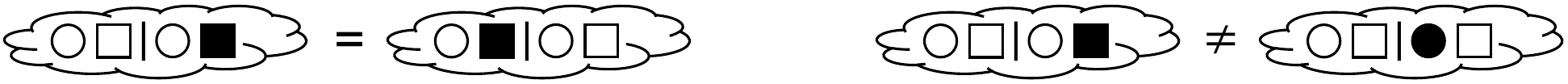}
    \label{fig:Rule2}
\end{center}

\item If two configurations contain exactly the same sequence of shapes but with opposite signs in front of them, then these configurations cancel and can be removed from the superposition. 

\begin{center}
    \includegraphics[width=0.35\columnwidth]{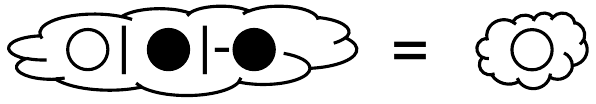}
\end{center}

\item If a superposition contains several identical configurations (including same sign), then redundant configurations can be deleted so long as the ratios of distinct configurations remain the same (note that the whole entry should be the same, not just a subset of the qubits). 

\begin{center}
    \includegraphics[width=0.5\columnwidth]{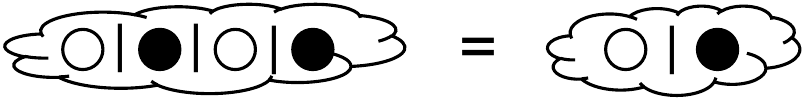}
\end{center}
\item If there is only one configuration in the mist, then this is a non-superposition state. The mist can be dropped in this case.  

\begin{center}
    \includegraphics[width=.175\columnwidth]{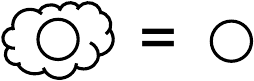}
\end{center}

\item Superpositions of superpositions are superpositions. When represented pictorially, mists within mists can be eliminated (the outermost mist needs to be kept of course). 

\begin{center}
    \includegraphics[width=0.7\columnwidth]{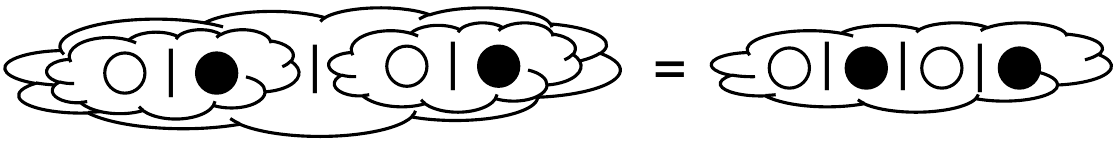}
\end{center}
\item If a certain shape has the same color \emph{in every configuration}, then it can be \emph{factored} out (i.e., brought outside) of the superposition. 
(This is analogous to the following mathematical equation $ax+ay = a(x+y)$.) 

\begin{center}
    \includegraphics[width=.5\columnwidth]{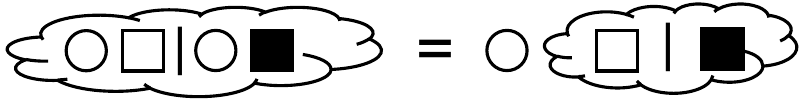}
\end{center}
\item Two or more superpositions can be combined into a single superposition in a manner that is identical to the FOIL (`firsts, outers, inners, lasts') mnemonic in algebra, e.g., $(a+b)(c+d)=ac+ad+bc+bd$.

\begin{center}
    \includegraphics[width=0.7\columnwidth]{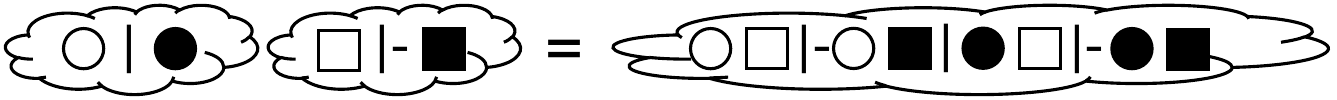}
\end{center}

\item We can factor minus signs in and out of mists:
\begin{center}
    \includegraphics[width=0.5\columnwidth]{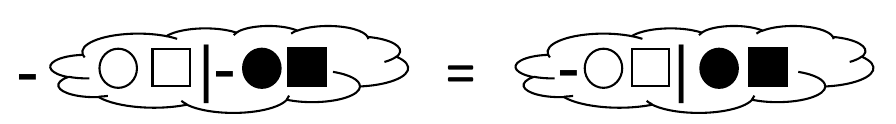}
\end{center}
This is similar to the algebraic relation $-(a-b)=-a+b$. As in algebra, we must take care to keep track of the minus signs and distribute them properly as needed.

\item Overall minus signs don't matter:
\begin{center}
\includegraphics[width=0.8\columnwidth]{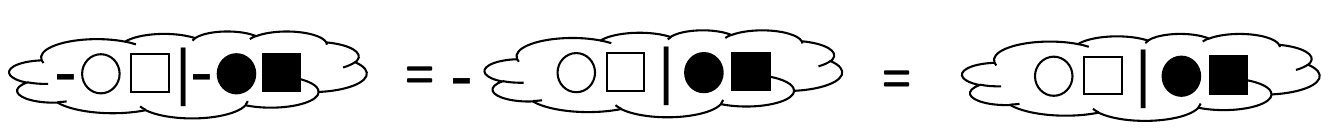}
\end{center}

  
\end{enumerate}

\begin{figure}[h]
    \centering
    \includegraphics[width=\columnwidth]{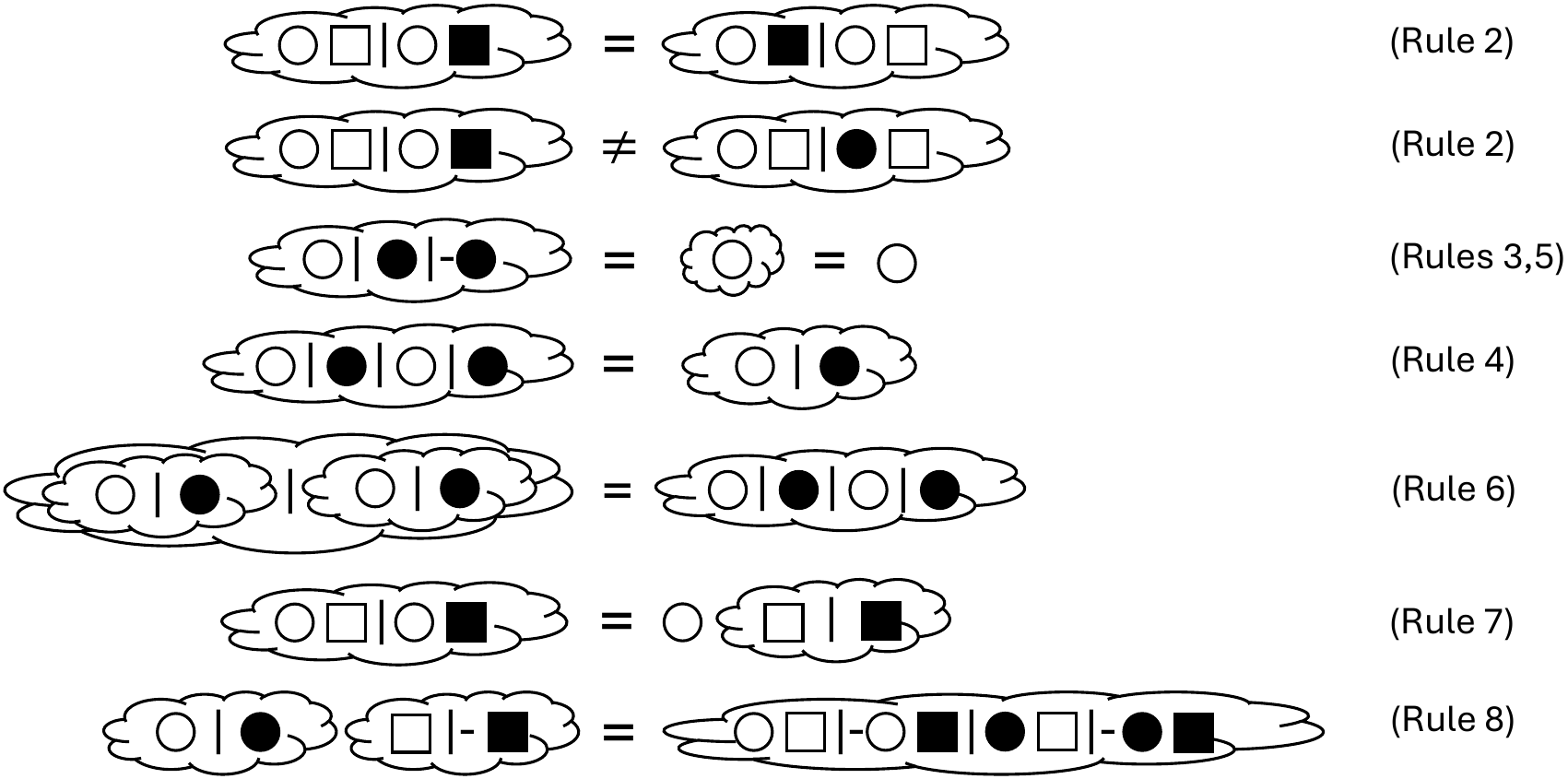}
    \caption{Examples demonstrating the rules for manipulating mists.}
    \label{fig:cloudRules}
\end{figure}

Most of these rules are summarized in Fig.~\ref{fig:cloudRules} for quick reference.

~

\newpage

\exercise Simplify the following mists as much as possible using the rules for manipulating mists.

\noindent (a)
\begin{center}
\includegraphics[width=0.2\columnwidth]{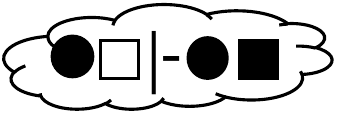}
\end{center}

\noindent (b)
\begin{center}
\includegraphics[width=0.25\columnwidth]{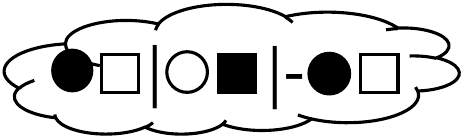}
\end{center}

\noindent (c)
\begin{center}
    \includegraphics[width=0.55\columnwidth]{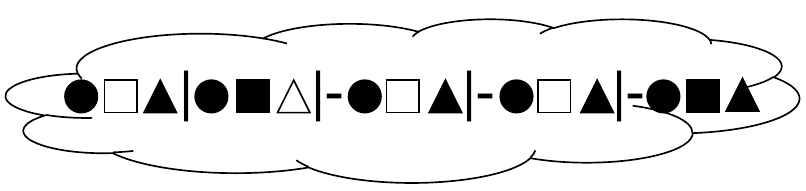}
\end{center}

\noindent (d)
\begin{center}
    \includegraphics[width=0.5\columnwidth]{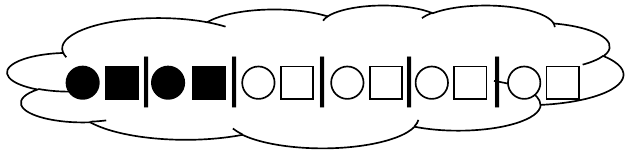}
\end{center}

\noindent (e)
\begin{center}
    \includegraphics[width=0.3\columnwidth]{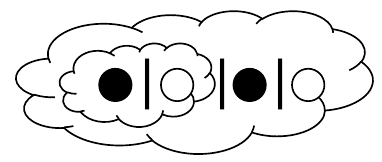}
\end{center}

~

\exercise Combine the following superposition (and non-superposition) states into a single, three-qubit superposition state. (Your answer should be represented using a single mist.) 
\begin{center}
\includegraphics[width=0.35\columnwidth]{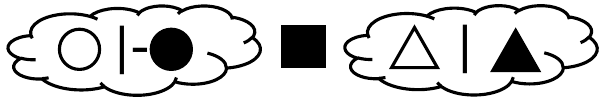}
\end{center}

 ~

\exercise Factor the following mists as much as possible (i.e., separate out the qubits into separate mists to the extent possible): 

\noindent (a)
\begin{center}
    \includegraphics[width=0.6\columnwidth]{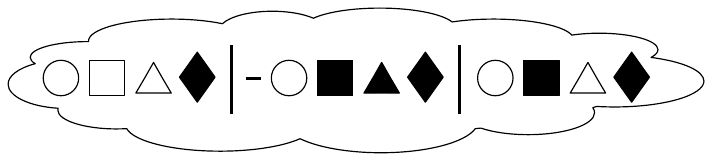}
\end{center}

\noindent (b)
\begin{center}
    \includegraphics[width=0.45\columnwidth]{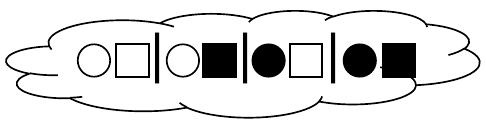}
\end{center}

\noindent (c)
\begin{center}
    \includegraphics[width=0.45\columnwidth]{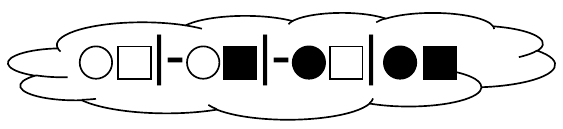}
\end{center}

\section{Hadamard gate}\label{sec:Hadamard}

The gates discussed in the previous chapter such as NOT, CNOT, and SWAP can be used for both classical and quantum information processing. However, a quantum computer can also make use of a special gate called \emph{Hadamard} that is not possible on a classical computer.
We label the Hadamard gate with an ``H''. This gate does something that is not possible with a classical machine: {\it It can create superpositions:} 
\begin{center}
    \includegraphics[width=0.35\columnwidth]{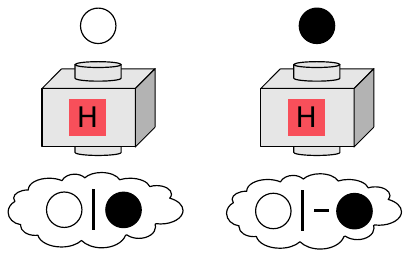}
\end{center}
These are the basic input/output rules that define the Hadamard gate.
Notice that there is a minus sign in front of \BCircle in the output when the input is \hbox{\BCircle\!\!.} This sign means that the superposition \WmBCircle is \emph{different} from the superposition \WBCircle we get when \WCircle is inserted into the Hadamard gate. Because the Hadamard gate creates superpositions, it is fundamentally quantum mechanical. By combining it with other gates like CNOT and SWAP, we can create a wide variety of superpositions involving multiple qubits, as we will explore in various contexts throughout the book. For this reason, the Hadamard gate is one of the main workhorses in quantum information processing. In the next section, we will see what happens when we input mists into gates like the Hadamard. In the next chapter, we will investigate what happens when we measure the output of the Hadamard gate and how we can tell that superpositions are really there.

\section{Inputting mists into gates}\label{sec:inputting_mists_into_gates}

\begin{figure}
    \centering
    \includegraphics[width=0.6\columnwidth]{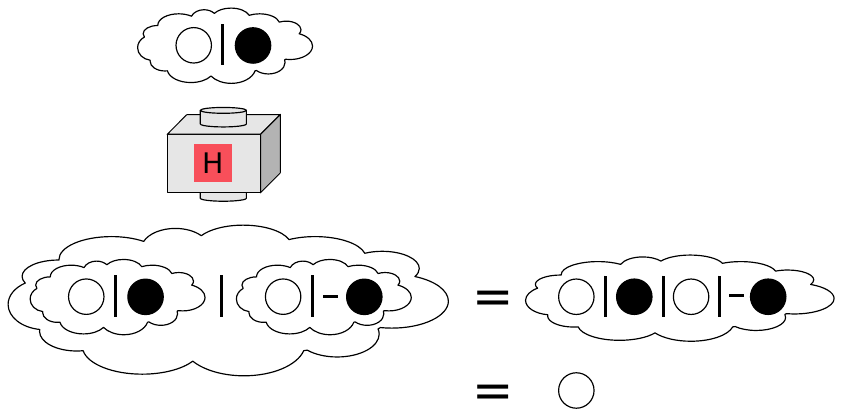}\hspace{1cm}
    \includegraphics[width=0.25\columnwidth]{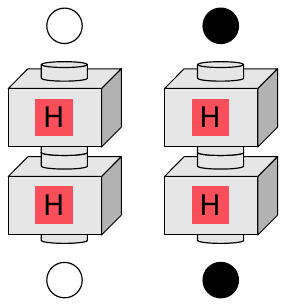}
    \caption{(Left) Inputting a superposition into a Hadamard gate. (Right) Stacking two Hadamards.}
    \label{fig:Hadamardgate4}
\end{figure}

Now that we have presented the rules for manipulating mists and indicated how we can create them with Hadamard gates, the next step is to explain what happens when we input mists into gates. The basic rule for this can be summarized succinctly: Each configuration in the input is replaced by the output that results from inserting that configuration into the gate(s). In other words, we consider each input configuration one-by-one, compute the output for each of these configurations separately, and then collect all the outputs together into a single output mist. An example is shown in Fig.~\ref{fig:Hadamardgate4} (left side), where we want to input \WBCircle into a Hadamard gate. We take the first configuration, \hbox{\WCircle\!\!,} and input this into the Hadamard to obtain \hbox{\WBCircle\!\!.} We then take the next configuration in the input, \hbox{\BCircle\!\!,} and input this into the Hadamard gate to obtain \hbox{\WmBCircle\!\!.} The total output is a single large mist containing \WBCircle and \WmBCircle as configurations. However we are not done, because we can simplify this result using our rules for manipulating mists from Chapter~\ref{sec:mist_rules}. Applying Rule 6, we can erase the inner mists and rewrite the output as a superposition with four configurations: two copies of \WCircle and two copies of \hbox{\BCircle\!\!,} one of which has a minus sign. Applying Rules 3 and 4, the \BCircle and --\;\BCircle configurations cancel, and the two copies of \WCircle are replaced by a single \hbox{\WCircle\!\!.} Applying Rule 5 then allows us to erase the mist and write this as a non-superposition state. 
We see that in addition to producing superpositions from non-superposition states, the Hadamard gate can also do the opposite: It can turn superpositions into non-superpositions (as illustrated in the left side of Fig.~\ref{fig:Hadamardgate4}). 
This also means that if we stack two Hadamard gates and input either \WCircle or \hbox{\BCircle\!\!,} we find that the output has the same color as the input (right side of Fig.~\ref{fig:Hadamardgate4}). This in turn shows that the Hadamard gate is its own inverse, since if two stacked Hadamards preserve the color of the input, then any superposition will also be preserved (the output will equal the input).

\begin{figure}
    \centering
    \includegraphics[width=0.3\columnwidth]{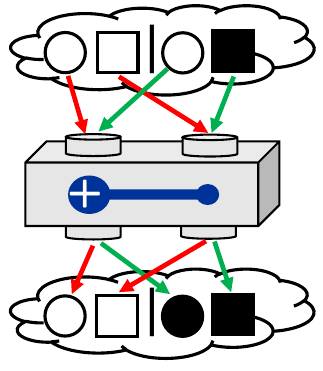}
    \caption{Inputting a two-qubit superposition state into a CNOT gate. We separately insert each input configuration into the gate and write down the result in the output mist. The left (circle) qubit always goes into the left input port, while the right (square) qubit goes into the right port. Inserting \WWCircleSquare yields \hbox{\WWCircleSquare\!\!} (red arrows) while inserting \WBCircleSquare yields \hbox{\BBCircleSquare\!\!} (green arrows). Here, we have two input configurations, and thus there are two configurations in the output. Notice that in this example, we cannot simplify the output state any further using our mist rules.}   
    \label{fig:entanglement}
\end{figure}

~

This procedure for inputting mists into gates or circuits remains the same regardless of how many qubits we have. For example, if a two-qubit superposition state is input into a two-qubit gate, the output can be obtained by separately inserting each configuration of the input, finding the output for each, and then collecting all the outputs into one mist, just as we saw in the one-qubit example above. An example involving the CNOT gate is shown in Fig.~\ref{fig:entanglement}. The only additional thing to be careful of in the case of multiple qubits is which shape goes into which input port. Each port should be used by only one shape. For example, if you decide to input a circle qubit into the left-most port, then no other shapes should ever be inserted into the left-most port. For the two-qubit example in Fig.~\ref{fig:entanglement}, the circle qubit is inserted into the left port, the square qubit into the right port. This generalizes straightforwardly to superpositions with larger numbers of qubits.

~

\exercise Consider inputting the state \WmBCircle into a Hadamard gate. What is the output state?

\section{Problems}

~

\problem\label{problem:circuits_with_Hadamards1} Let's practice working with circuits that contain the Hadamard gate.

\noindent (a) Find the final (superposition) state of each of the circuits and inputs below. Note that in the second circuit, the gray tubes/cylinders do not change the states of the qubits input into them.

\begin{center}
\includegraphics[height=0.25\columnwidth]{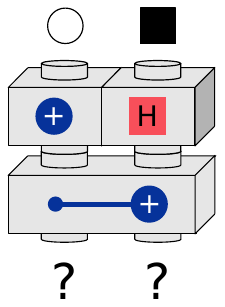}\hspace{5cm}
    \includegraphics[height=.25\columnwidth]{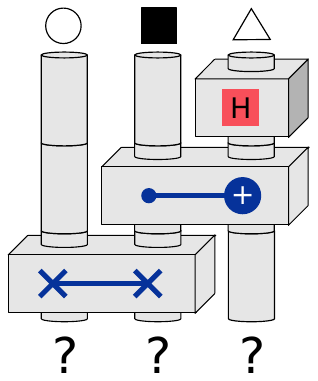}
\end{center}

\noindent (b) Can either output state be factored?

~

\problem\label{problem:circuits_with_Hadamards2} Repeat Problem~\ref{problem:circuits_with_Hadamards1}, but this time switch the order of the gates in the circuits. That is, for the circuit on the left, place the CNOT above the NOT and H gates. For the circuit on the right, place the SWAP gate at the top, the Hadamard in the middle, and the CNOT gate at the bottom of the circuit. How do the resulting output states differ from those you found in the previous problem?

~ 

\problem Repeat Problem~\ref{problem:circuits_with_Hadamards1}, but this time try different input states. For the circuit on the left, try these two input states:

\begin{center}
\includegraphics[width=0.2\columnwidth]{figures/WBmBB.pdf} \qquad \includegraphics[width=0.25\columnwidth]{figures/BWWBmBW.pdf}
\end{center} 

\noindent For the circuit on the right, try these two input states:

\begin{center}
    \includegraphics[width=0.55\columnwidth]{figures/mist_exercise_1a_new.pdf}
\end{center}

\begin{center}
\includegraphics[width=0.35\columnwidth]{figures/mist_exercise_1.pdf}
\end{center}

\noindent For each circuit and input state, find the corresponding output state. Determine whether each output state can be factored or not.
\chapter{Measuring quantum states}\label{ch:measurement}
\setcounter{ProblemNumber}{0}
\setcounter{ExerciseNumber}{0}

\section{Measurement-induced ``collapse" of states}

The double-slit experiment discussed in the previous chapter led not only to the discovery of quantum superposition, but also revealed what happens when we measure a quantum object that is in a superposition state: \emph{Measurements ``collapse" quantum superpositions}. Not only that, but they do so in a random, \emph{probabilistic} way. We know this because 
each particle that passes through the two slits hits the screen at a random but \emph{specific} location. Only when we pass many particles through the apparatus and collect all the data about where particles are more or less likely to hit the screen do we see an interference pattern emerge. Our interpretation is that each particle is in a superposition of locations---a wave of probabilities---up until it hits the screen, at which point its location is precisely measured, and the superposition is destroyed. The wave of probabilities describing the particle collapses to a single point on the screen. Which point? Nature decides this randomly each time. All randomness in quantum mechanics in fact stems from the randomness of measurement outcomes and measurement-induced collapse of quantum superpositions. In this chapter, we will walk you through the quantum mechanics of measurement. We won't explain \emph{why} measurements destroy superpositions---nobody knows the answer to that (nor why superpositions even exist in the first place!). But what we will do is show how you can predict what outcomes of a measurement are possible, how you can calculate the probabilities for each outcome to occur, and how you can determine the final post-measurement state of the qubit(s).

~

We'll describe a measurement of a qubit using the ``measurement box", which we draw like this:
\begin{center}
\includegraphics[width=0.13\columnwidth]{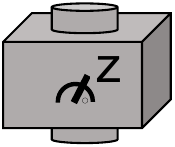}
\end{center}
This is \emph{not} a quantum logic gate like NOT or Hadamard. It does, however, take in a quantum state, perform an operation on it (measurement), and produce an output state. It is not a gate, because the output it produces is random in general, which is something that is never true of a logic gate. For example, suppose we have a qubit in the state \hbox{\WBCircle\!\!.} Inputting this into the measurement box randomly yields \emph{either} \WCircle \emph{or} \hbox{\BCircle\!\!:}
\begin{center}
\includegraphics[width=0.3\columnwidth]{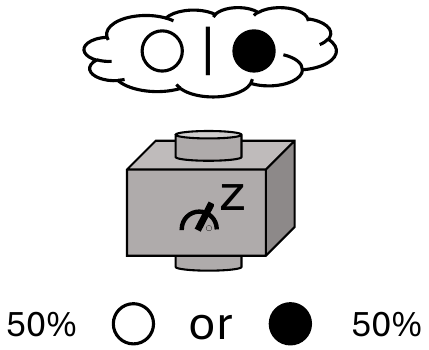}
\end{center}
The measurement box takes an input superposition state and randomly outputs one of the two non-superposition states, \WCircle or \hbox{\BCircle\!\!.} The probability for each of these outcomes is 50\% in this case---they depend on the state. Later on in this chapter, we will see how to compute these probabilities systematically for any input state. The only time the measurement box does not collapse a state is when the input is a non-superposition state. In this case, the output is the same as the input since now there is no superposition to collapse:
\begin{center}
\includegraphics[width=0.4\columnwidth]{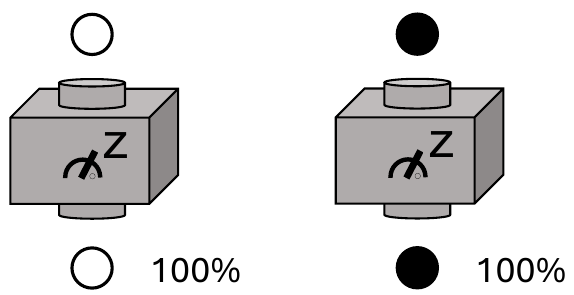}
\end{center}

A measurement actually outputs two things: the \emph{post-measurement state} and the measurement \emph{outcome}. The outcome is always a classical bit (or bits if we are measuring multiple qubits), whereas the post-measurement state is the state of the qubit(s) after the measurement---it could be a non-superposition state like in the above example, or it can be a superposition state as we'll see below. In the case where we are measuring a single-qubit state like above, these two things, namely the outcome and the post-measurement state, look the same---we use symbols like \WCircle and \BCircle for both. We should keep in mind though that the outcome is a classical bit of information, while the post-measurement state is (of course) a state. This distinction is even more important when we consider states of more than one qubit. In this case, the outcome and post-measurement state can be very different if we measure only some of the qubits (see below), and they can be different for fancier types of measurements we'll discuss later on in Chapter~\ref{ch:orthogonality}. 

~

\begin{figure}
\centering
\includegraphics[width=0.5\columnwidth]{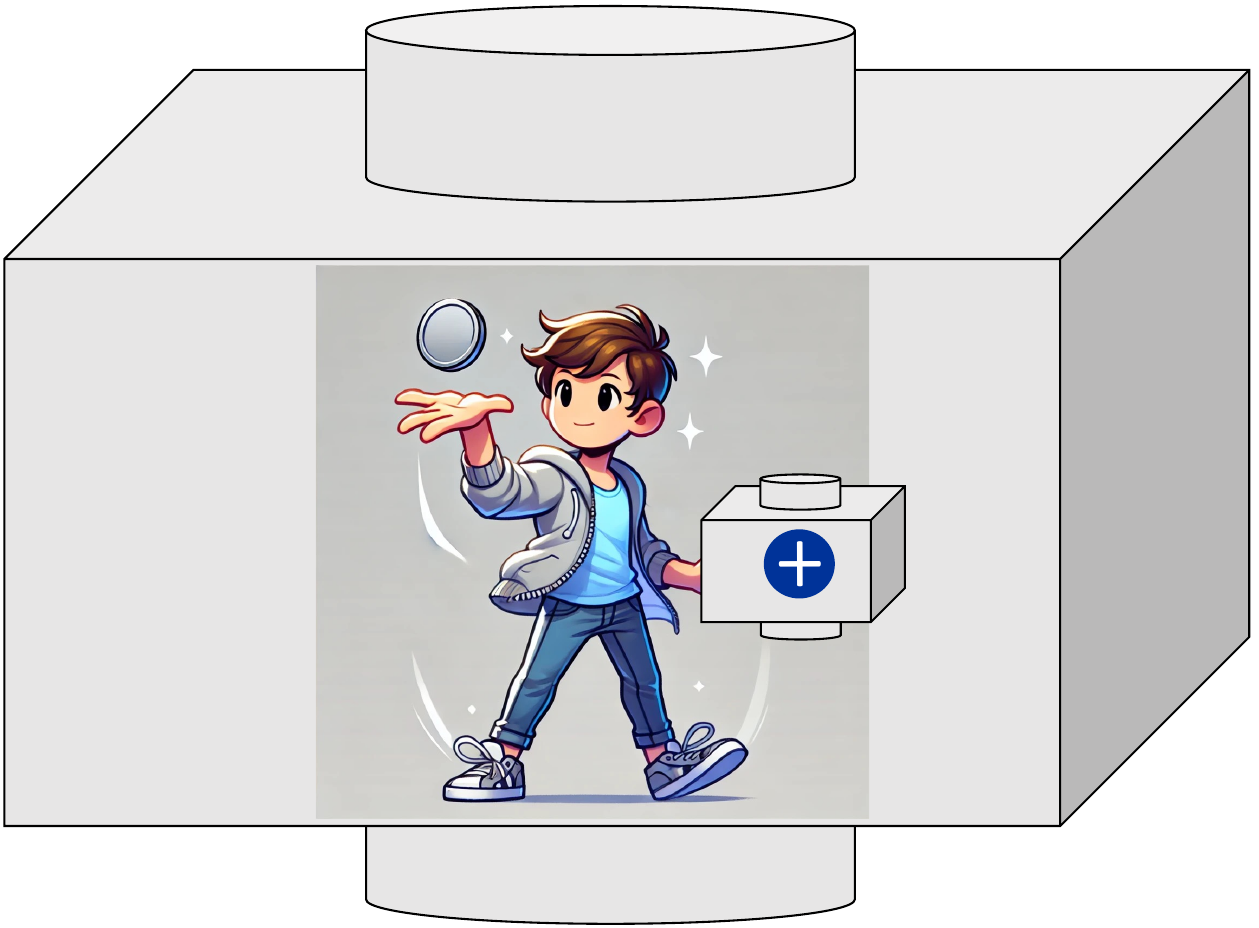}
\caption{\label{fig:coin_flipper} Instead of using quantum superpositions to explain the Hadamard gate, perhaps instead there is something equivalent to a little person inside the box who randomly decides to apply a NOT gate depending on the outcome of a coin toss.}
\end{figure}

Let's return to the Hadamard gate that we introduced in the previous chapter and consider what happens if we repeatedly input qubits in non-superposition states and measure the outputs.
Because measurements destroy superpositions, the results look random:
\begin{center}    \includegraphics[width=0.375\columnwidth]{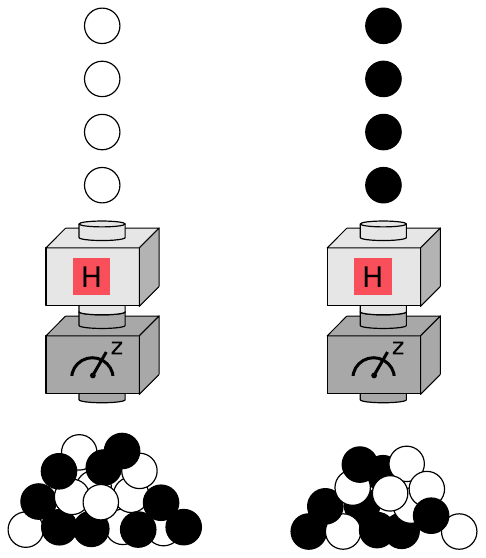}
    \label{fig:Hadamardgate}
\end{center}
\noindent Although the {\it measurement outcomes} look random, the output state before the measurement is {\it not} random. It is a particular superposition state, either \WBCircle or \hbox{\WmBCircle\!\!,} as we know from the input/output rules that define the Hadamard gate. If all we know about the physical world is obtained from measurements, then how do we know that the output of the Hadamard really is one of these superpositions? Maybe there isn't actually a superposition, and instead what's going on is equivalent to there being some little person inside the Hadamard box that flips a coin to randomly decide whether to change the color of the input qubit or not (see Fig.~\ref{fig:coin_flipper}).
Although this theory agrees with the observation that we randomly obtain \WCircle and \BCircle with 50\% probability each, it does \emph{not} explain what happens when we stack two Hadamards top-to-bottom. In the previous chapter, we showed that when we input \WCircle into two Hadamards, we obtain \hbox{\WCircle\!\!,} and when we input \BCircle we obtain \hbox{\BCircle\!\!} (see Fig.~\ref{fig:Hadamardgate4}). This is not consistent with there being a little person flipping coins inside the Hadamard box, since in that case the output of two Hadamards would still be random. The little-coin-flipper theory is thus disproven.

~

\exercise Show that if there were a little person inside the Hadamard box flipping coins and applying a NOT gate based on the outcomes as in Fig.~\ref{fig:coin_flipper}, then when white qubits are input into two Hadamard gates, the output would be random.

~

Let's now see an example of measuring a state of more than one qubit. Consider the two-qubit state
\begin{center}
\includegraphics[width=0.4\columnwidth]{figures/WW-WB-mBB_circle_square.pdf}
\end{center}
and suppose we measure both qubits.
In this case, there are three possible outcomes because there are three distinct configurations. The probability of each outcome is the same because each configuration appears once in the state:
\begin{center}
\includegraphics[width=0.4\columnwidth]{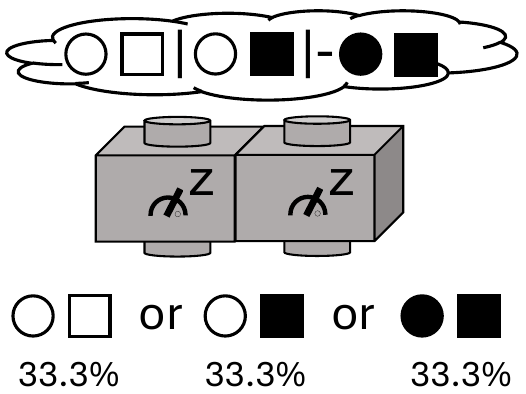}
\end{center}
Here again, because we are measuring all the qubits, the outcomes and the post-measurement states are identical.
The fact that there is a minus sign on the last configuration does not affect the probability, as we'll also explain a bit later when we discuss how to calculate probabilities systematically. We discarded the minus sign in the post-measurement state \hbox{\BBCircleSquare\!\!,} because there it would just be an overall minus sign, and we can always get rid of overall signs as we know from our mist rules (Chapter~\ref{sec:mist_rules}).

~

When we have states of more than one qubit, we can also choose to measure only some of the qubits. We call this a \emph{partial} measurement. For example, consider again the same two-qubit state from above, but now suppose we measure only the square qubit. Here are the possible outcomes, probabilities, and post-measurement states:
\begin{center}
\includegraphics[width=\columnwidth]{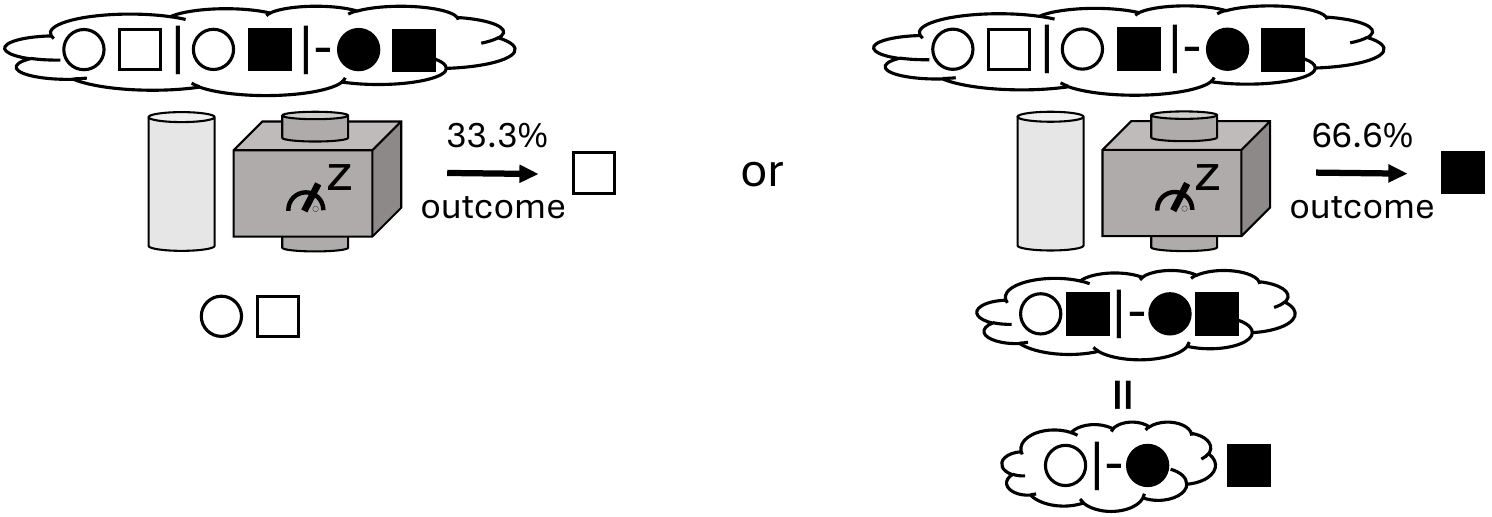}
\end{center}
We use a tube to indicate that nothing happens to the circle qubit---it is not measured. This is called an ``identity" gate. This time the outcomes are quite distinct from the post-measurement states. Here, since we are measuring only the square qubit, we have only two possible outcomes: \WSquare and \hbox{\BSquare\!\!.} We included these classical outcome bits to the right of the measurement box to make this clear. The post-measurement state depends on which outcome we see. If we measure \hbox{\WSquare\!\!,} then the post-measurement state is \hbox{\WWCircleSquare\!\!,} while if we measure \hbox{\BSquare\!\!,} the post-measurement state is a superposition state. Notice that we were able to factor out the \BSquare from this superposition to obtain \hbox{\WmBCircle\BSquare\!\!.} It is always the case that the qubit(s) we measure can be factored out of the final post-measurement state---there is now no uncertainty about what we would see were we to measure the same qubit(s) again. However, we see that \emph{unmeasured} qubits (here the circle) \emph{can} still be in a superposition after the measurement. Whether or not this happens for more general input states depends on the input state, which qubits are measured, and the measurement outcome.
\begin{figure}
    \centering
\includegraphics[width=\columnwidth]{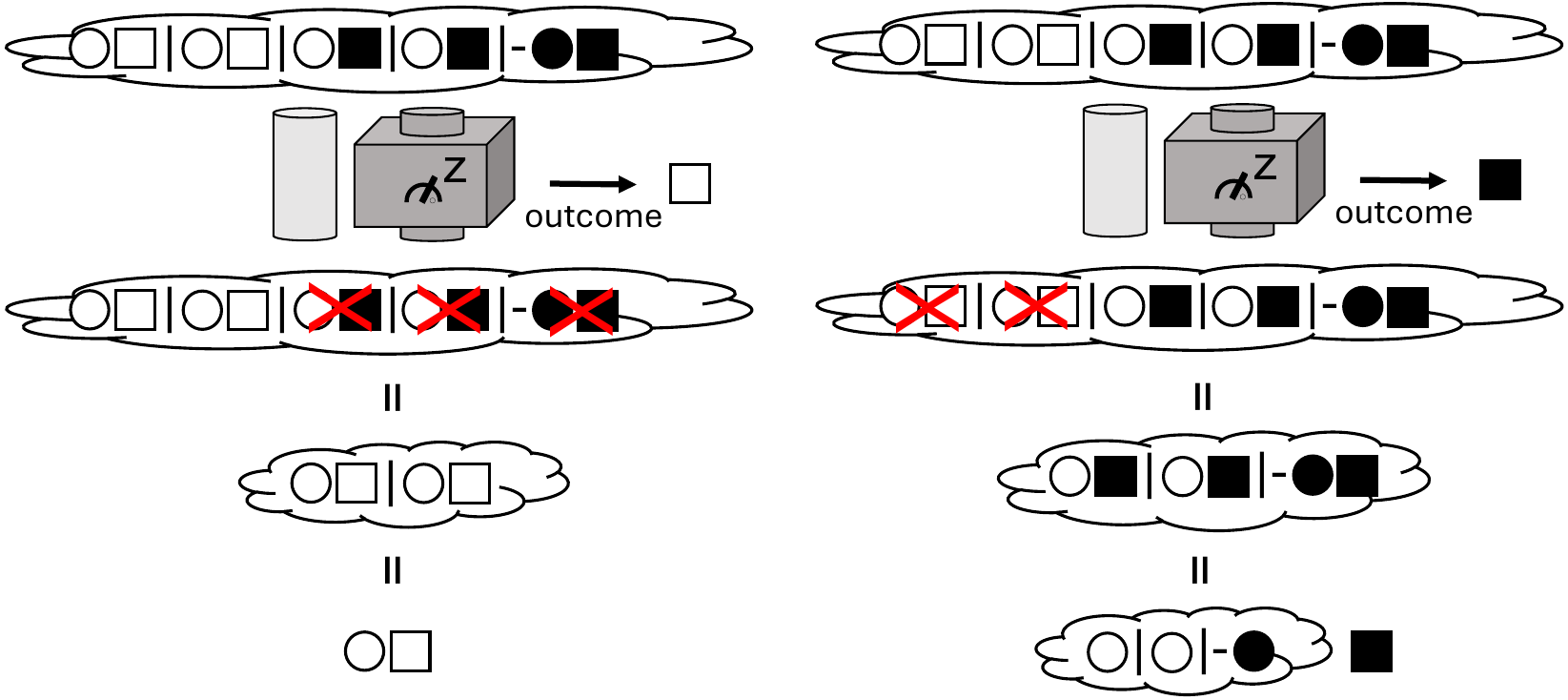}
    \caption{We can compute the post-measurement state of any measurement by starting from the input state and erasing all the configurations that are inconsistent with the measurement outcome. In this example, we start with a two-qubit superposition state and measure only one qubit (the square). On the left side of the figure, we show what the post-measurement state is when the measurement outcome is \hbox{\WSquare\!\!,} while on the right side, we show it for outcome \hbox{\BSquare\!\!.} As we see in this example, partial measurements, in which we measure only some of the qubits, can leave unmeasured qubits in superpositions depending on the input state, which qubits are measured, and the outcome.}
    \label{fig:partial_measurement}
\end{figure}

~

How do we figure out what the post-measurement state looks like? The general rule is that we start from the input state and delete each configuration that is inconsistent with the measurement outcome. In the above example, if the outcome is \hbox{\WSquare\!\!,} then only the first configuration in the input state is consistent with this (it's the only one with a \hbox{\WSquare\!\!),} and so the post-measurement state is \WWCircleSquare for this outcome. However, when the measurement outcome is \hbox{\BSquare\!\!,} there are now two configurations in the input state that contain \hbox{\BSquare\!\!,} and so these two configurations form the post-measurement (superposition) state in this case. In Fig.~\ref{fig:partial_measurement}, we work out another partial measurement example step by step.

~

\exercise Consider the two-qubit state in Fig.~\ref{fig:partial_measurement}, but now suppose that the circle qubit is measured. Find the post-measurement state for each possible measurement outcome. Confirm that the circle qubit can be factored out of the post-measurement state in each case.

~

\section{Probability}

The concepts of randomness and probability play a central role in quantum mechanics and quantum information science. However, they are also very important outside of quantum, for example in areas like statistics, other branches of science, economics, public health, etc. It is worth taking some time to talk about probability in general before focusing on how it works in the quantum context.

\subsection{When all possible results are equally likely}

Probability is all about understanding the likelihood of random events happening. Classic examples that may come to mind are flipping a coin or rolling dice. A fair, unbiased coin, for example, has an equal probability to land on heads or tails. We say the probability for each is 1/2, or equivalently, 50\%. More generally, given a number of equally likely possible results, we can define the probability of obtaining a result that satisfies some property or condition in terms of a ratio:
\begin{equation}\label{eq:def_of_prob}
P(\mathrm{condition})=\frac{\hbox{number of results that satisfy the condition}}{\hbox{total number of equally likely potential results}}\;.
\end{equation}
In the case of a single coin toss, the words ``result" and ``condition" basically mean the same thing. There are only two possible results: ``heads" or ``tails", and these aren't really enough to think about imposing conditions. For an unbiased coin, we have $P(\mathrm{heads})=1/2=P(\mathrm{tails})$. Now suppose we roll a die instead. Here, there are six possible results, and so the probability of getting any one of the six sides is $P=1/6$. We could ask a different question though: What is the probability that we obtain an even number from the die roll? We still have six possible results, but now our condition (that we obtain an even number) can be satisfied by several of them. In fact there are three results that satisfy this condition: 2, 4, and 6, and so the probability is $P(\mathrm{even})=3/6=1/2$. Similarly, we have $P(\mathrm{odd})=3/6=1/2$.

~

\exercise Suppose you roll two dice. What is the total number of possible results? What is the probability that you obtain 8 when you add the values of the two dice?

~

\exercise Suppose you flip an unbiased coin three times. What is the probability that you obtain one heads and two tails, regardless of the order?

~

Let's take a closer look at Eq.~\eqref{eq:def_of_prob}. What is the smallest value that $P$ can be? Well, the denominator is always a positive number since it is just counting how many different results we can obtain, and there is always at least one. What about the numerator? It is also counting possible results, so it can't be negative. It could be zero though if the chosen condition is not satisfied by any of the possible results. This would happen, for instance, if in rolling a single die we want to know the probability to get 7. Therefore, we conclude that $0\le P$. What about the largest possible value of $P$? This occurs when the numerator is as large as possible for a given total number of possible results (which is the denominator). This happens when the chosen condition is satisfied by all possible results, in which case the numerator is equal to the denominator, or in other words, $P=1$. In our die rolling example, this would happen if we choose our condition to be that the result has to be an integer. Clearly $P(\mathrm{integer})=1$ in this case. Overall, we see that probabilities must always satisfy $0\le P\le 1$ in general. If you ever calculate a probability that does not lie between zero and one, you've made a mistake, because that doesn't make sense.

~

Another way to think about Eq.~\eqref{eq:def_of_prob} is to first notice that the probability $P(\hbox{any one result})$ of any one of the equally likely results is just one divided by the total number of possible results. We can then rewrite Eq.~\eqref{eq:def_of_prob} like this:
\begin{equation}\label{eq:def_of_prob2}
\begin{aligned}
    P(\mathrm{condition})=& P(\hbox{any one result})\\&\times(\hbox{the number of possible results that satisfy the condition}).
\end{aligned}
\end{equation}
For a single coin, $P(\hbox{any one result})=1/2$, while for a single die, $P(\hbox{any one result})=1/6$. For two dice, $P(\hbox{any one result})=1/36$, since there are $6\times6=36$ different results we can get (assuming we keep track of which die has which value). If we want to know the probability to roll 5 (i.e., the two dice add up to 5), we need to count how many of the 36 possible results give 5. These results are 1 and 4, 2 and 3, 3 and 2, 4 and 1. We have a total of 4 possible results that give 5, and so the probability is $P(5)=\frac{1}{36} \times 4=\frac{1}{9}$.

~

Again suppose you roll two dice. How many different results can you get, assuming you don't distinguish the dice (for example, rolling 2 and 5 is the same as rolling 5 and 2)? If you count up all the possibilities, you should find 21 distinct outcomes. However, these are not all equally likely: There is only one way to get two 6's, and so the probability is 1/36, but there are two ways to get one 1 and one 4, so the probability for this outcome is $2\times1/36=1/18$. Similarly, the probability to get one 2 and one 3 is $1/18$, and we again find that the probability to obtain a total value of 5 across the two dice is $P(5)=1/18+1/18=1/9$. We can also calculate the probabilities that the two dice roll to the same number or not. There are six outcomes in which the two dice roll to the same number, so the probability for this to happen is $P(\mathrm{same})=6\times1/36=1/6$. On the other hand, there are 15 outcomes in which the two dice roll to different numbers (again not keeping track of which die has which value), and so the net probability to end up with two different numbers is $P(\mathrm{different})=15\times1/18=5/6$. We see that the total probability to get either the same values or different values on the two dice is $P(\mathrm{same})+P(\mathrm{different})=1/6+5/6=1$, as it should, since any roll of the dice must lead to one of these two conditions. You should always add up all the probabilities you found for all possible outcomes and confirm you get 1 as a consistency check. If you don't get 1, then you made a mistake somewhere.

~

\exercise Suppose you roll two unbiased dice. What is the probability that both numbers are odd? What is the probability that both numbers are even? What is the probability that one number is even and the other odd? Confirm that the sum of these three probabilities is 1.

~

\exercise\label{exercise:most_likely_two_dice_outcome} Suppose you roll two unbiased dice. What is the most likely total value you can get for the sum of the two numbers? What is the probability of getting this value?

~

\subsection{When not all possible results are equally likely}

We can also consider the case in which the different possible results are not all equally likely to occur. This would happen, for instance, with a biased coin or die. A biased coin can be more likely to land on heads than tails, so that $P(\mathrm{heads})>1/2$ and $P(\mathrm{tails})<1/2$, or a biased die might be more likely to land with `3' facing up, in which case $P(3)>1/6$. In this case, we need to modify Eq.~\eqref{eq:def_of_prob2} to account for the fact that the possible results now have different probabilities:
\begin{equation}\label{eq:def_of_prob3}
    P(\mathrm{condition})=P(\hbox{result 1})+P(\hbox{result 2})+P(\hbox{result 3})+\ldots
\end{equation}
Here, the sum on the right-hand side is only over the possible results that satisfy the chosen condition. If somebody tells us what $P(\hbox{result 1})$, $P(\hbox{result 2})$, ... are for all possible results, then we can experiment with imposing various conditions, and we can use the above formula to calculate $P(\mathrm{condition})$ in each case.

~

Note that we don't have to have intrinsically biased objects in order for different results to have different probabilities. For example, if we define our possible ``results" to be the possible total values that can emerge from rolling two dice, then the possible results include any integer ranging from 2 to 12. However, there is only one way to get 2 (both dice show 1), so the probability to get 2 is 1/36, whereas we saw above that the probability to get 5 is $P(5)=1/9$, which is four times more likely! Moreover, you should have found in Exercise~\ref{exercise:most_likely_two_dice_outcome} that other results have even higher probability. Thus, the probabilities for these possible two-dice results are not equal, and we see that we can construct a ``biased" object (the total value of two dice) from unbiased objects (the individual dice).

~

If a biased coin has a 60\% chance to land on heads and a 40\% chance to land on tails, then we have $P(\mathrm{heads})=3/5$ and $P(\mathrm{tails})=2/5$.
Because there are only two possible results, as in the case of a single unbiased coin, here again ``condition" and ``result" mean the same thing. 

~

Let's now consider an example where ``result" and ``condition" can be different, as in a biased die. Suppose that a die has a 40\% chance to land with `3' facing up, while the probability for each of the other numbers (1,2,4,5,6) is 12\%. This means that $P(3)=2/5=10/25$, while $P(1)=P(2)=P(4)=P(5)=P(6)=3/25$. The probability to get an even number is now
\begin{equation}
    P(\mathrm{even})=P(2)+P(4)+P(6)=\frac{3}{25}+\frac{3}{25}+\frac{3}{25}=\frac{9}{25}\;,
\end{equation}
while the probability to get an odd number is
\begin{equation}
    P(\mathrm{odd})=P(1)+P(3)+P(5)=\frac{3}{25}+\frac{10}{25}+\frac{3}{25}=\frac{16}{25}\;.
\end{equation}
We see that $P(\mathrm{even})+P(\mathrm{odd})=1$ as it must, since each possible result is either even or odd. 

~

Suppose now we have two biased coins, and both have a 60\% chance to land on heads. What is the probability that one coin will land on heads and the other tails if we flip both? Answering this question requires us to first determine what $P(\mathrm{result})$ is for each possible result. Here, there are four potential results: heads-heads, heads-tails, tails-heads, tails-tails. What is $P(\hbox{heads-heads})$ for example? Well, because the heads-heads result is really a combination of two results, one for each coin, we need to multiply the probabilities for the individual coins together to get the probability for the two-coin result heads-heads: $P(\hbox{heads-heads})=P(\mathrm{heads})\times P(\mathrm{heads})=\frac{3}{5}\times\frac{3}{5}=\frac{9}{25}$. Notice that this is consistent with what we saw previously in the case of two unbiased dice, where we said that the probability of each of the 36 possible results is $\frac{1}{36}$. This is precisely the product of the probabilities for each individual die: $\frac{1}{6}\times\frac{1}{6}=\frac{1}{36}$. The only difference is that in the case of biased coins or dice, the two probabilities in the product can be different. This happens for $P(\hbox{heads-tails})$ for instance, where we have $P(\hbox{heads-tails})=P(\mathrm{heads})\times P(\mathrm{tails})=\frac{3}{5}\times\frac{2}{5}=\frac{6}{25}$. Coming back to the original question, the probability to obtain one heads and one tails from the two-coin flip is
\begin{equation}
    P(\hbox{one heads and one tails})=P(\hbox{heads-tails})+P(\hbox{tails-heads})=\frac{6}{25}+\frac{6}{25}=\frac{12}{25}\;.\nonumber
\end{equation}
We can also check that the sum of all four probabilities for the four possible two-coin results equals 1 as it should:
\begin{equation}
\begin{aligned}
    P(\hbox{heads-heads})+P(\hbox{heads-tails})&+P(\hbox{tails-heads})+P(\hbox{tails-tails})\\&=\frac{9}{25}+\frac{6}{25}+\frac{6}{25}+\frac{4}{25}\\&=\frac{25}{25}=1\;.\nonumber
\end{aligned}
\end{equation}

~

\exercise Suppose you roll two biased dice, where each die has the probabilities $P(1)=P(2)=P(3)=P(4)=1/5$ and $P(5)=P(6)=1/10$. What is the probability of rolling a total value less than 7?

~

\exercise Suppose you flip three biased coins, each with probabilities $P(\mathrm{heads})=7/10$ and $P(\mathrm{tails})=3/10$. What is the probability of getting two tails and one heads, regardless of the order?

~

\subsection{Odds versus probabilities}

Another way that people talk about probabilities aside from fractions or percentages is in terms of \emph{odds}. For example, someone might say that there is a 2 to 1 chance that Team A will beat Team B, meaning that Team A is twice as likely to win. We can also write \emph{odds} using a colon: The odds are 2:1 that Team A will win. In this example, 2:1 is equivalent to saying that Team A has probability 2/3 of winning, while Team B has probability 1/3 of winning. When we write odds, we're essentially just writing the probabilities such that they all have the same denominator, and then we throw away the denominator. Another example is a single unbiased die. The odds to roll a 5 are 1:5, because the probability to get 5 is 1/6, while the probability to get something other than 5 is $1-\frac{1}{6}=5/6$. If we discard the denominators (6), then we arrive at the odds 1:5. Conversely, if the probabilities are given in terms of odds, we can always go back to fractions by dividing each number by the sum of all the numbers. In the case of the sports example above, where the odds were 2:1, the sum of the numbers is 3, and so we divide 2 by 3 and 1 by 3 to get the probabilities 2/3 and 1/3. For the die, where we have 1:5, we divide each number by 1+5=6 to get 1/6 and 5/6. We can straightforwardly generalize this to more than two possible results. For example if four teams, A, B, C, D, are competing in the playoffs, then we can express the odds that each team has to win as, for example, 2:2:1:1. Here, we understand that Team A and Team B are equally likely to win and twice as likely as either Team C or Team D. To convert these odds to proper probabilities, we divide each number by $2+2+1+1=6$ to get $P(\mathrm{A})=1/3$, $P(\mathrm{B})=1/3$, $P(\mathrm{C})=1/6$, $P(\mathrm{D})=1/6$.

~

\exercise Suppose that Team A is 4 times more likely to win a tournament than Team B, and that Team B is three times more likely to win than Team C. What is the probability that Team C will win?

~

\section{Calculating probabilities of possible outcomes when measuring quantum states}

We are now ready to apply the tools of probability to quantum measurements. Consider the following superposition state:
\begin{center}
    \includegraphics[width=0.25\columnwidth]{figures/W-B-B_circle.pdf}
\end{center}
Clearly, if we measure this state, the outcome \BCircle is more likely than \hbox{\WCircle\!\!.} But how much more likely? Contrary to what you might guess based on the way the state looks, it is \emph{not} twice as likely. One of the basic (and mysterious) rules of quantum mechanics is that we must \emph{square} the number of occurrences of each configuration to figure out the odds of measuring an outcome. For a single-qubit state like the above, we define $n_w$ to be the number of occurrences of \hbox{\WCircle\!\!,} and similarly $n_b$ is the number of occurrences of \hbox{\BCircle\!\!.} The odds of measuring white versus black are then $n_w^2:n_b^2$. Notice that we \emph{square} each number. For the above example, the odds are then $1^2:2^2$ = 1:4. Converting this to probabilities, we see that we have a probability of 4/5 (or 80\%) to measure \hbox{\BCircle\!\!,} and only a 1/5 (or 20\%) chance of measuring \hbox{\WCircle\!\!.} We see that measuring a single-qubit state is like flipping a coin. For states like the above, where we have an unequal number of \WCircle and \hbox{\BCircle\!\!,} the measurement is like flipping a biased coin, whereas for balanced states like \hbox{\WBCircle\!\!,} it's like flipping an unbiased coin, since in this case the probabilities of the two outcomes are equal.

~

\exercise Consider this single-qubit state:
\begin{center}
\includegraphics[width=0.4\columnwidth]{figures/W-B-B-B-B_circle.pdf}
\end{center}
What is the probability to measure the outcome \hbox{\WCircle\!\!?} What is the probability to measure \hbox{\BCircle\!\!?} Confirm that the two probabilities add up to one.

~

Notice that because we square the numbers of occurrences to figure out the odds or probabilities of obtaining one outcome versus another from a measurement, minus signs do not affect the probabilities. For example, the probabilities of measuring \WCircle or \BCircle are the same for these two states:
\begin{center}
\includegraphics[width=0.25\columnwidth]{figures/W-B-B_circle.pdf}\hspace{1cm}\includegraphics[width=0.28\columnwidth]{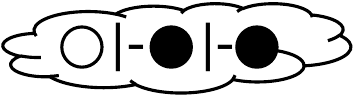}
\end{center}
since the odds are the same: $1^2:2^2$ = 1:4 and $1^2:(-2)^2$ = 1:4. Even though the probabilities for measurement outcomes are the same, these are still \emph{different states}. We've already seen in the previous chapter that the minus sign in states like \WmBCircle lead to very different results compared to \WBCircle when we apply gates like the Hadamard. It is generally the case that in order to see the consequences of minus signs, we need to apply gates before we do measurements. If we apply certain gates first, then we can obtain different probabilities from a subsequent measurement.

~

\exercise Consider the states
\begin{center}
\includegraphics[width=0.25\columnwidth]{figures/W-B-B_circle.pdf}\hspace{1cm}\includegraphics[width=0.28\columnwidth]{figures/W-mB-mB_circle.pdf}
\end{center}
(i) Pass the state on the left through a Hadamard gate and find the resulting output state. Compute the probabilities to obtain \WCircle and \BCircle if you measure this output state. (ii) Now pass the state on the right through a Hadamard gate, and again compute the probabilities to obtain \WCircle and \BCircle if you measure the output state. Are the probabilities you found in (ii) the same as what you found in (i)?

~

\noindent{\bf\emph{Measuring states of more than one qubit}}

~

The same principles hold when we measure states of more than one qubit. For example, if we start with this state
\begin{center}
\includegraphics[width=0.5\columnwidth]{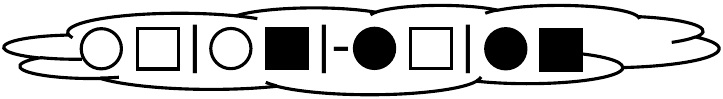}
\end{center}
and measure both qubits, the probabilities for each of the four possible outcomes are all 1/4 (equivalently 25\%), since each configuration occurs once. On the other hand, if we start with this state
\begin{center}
\includegraphics[width=0.8\columnwidth]{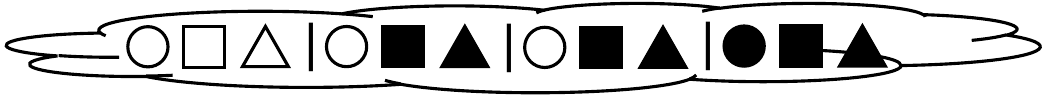}
\end{center}
we now have configurations with more than one occurrence. Let's be very systematic and make a table to keep track of which configurations we have, how many occurrences of each, the square of each number of occurrences, and the probability:
\begin{center}
\includegraphics[width=0.8\columnwidth]{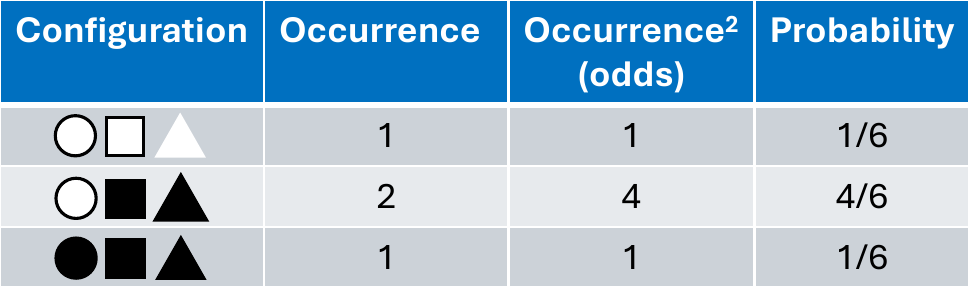}
\end{center}
If we measure all three qubits, then the probability to obtain \WWWCircleSquareTriangle is 1/6, the probability to measure \WBBCircleSquareTriangle is 4/6=2/3, and the probability to measure \BBBCircleSquareTriangle is 1/6. But now what if we instead measure only the square qubit? Since we are now measuring only one qubit, there are only two possible outcomes: \WSquare or \hbox{\BSquare\!\!.} To compute the probability for one of these outcomes, we must add all the probabilities of the three-qubit configurations that are consistent with this outcome. The only three-qubit configuration that is consistent with the outcome \WSquare is \WWWCircleSquareTriangle\!\!, and so the probability to measure \WSquare is \hbox{$P$(\WSquare\!\!)} = \hbox{$P$(\WWWCircleSquareTriangle\!\!)} = 1/6. On the other hand, there are two configurations that are consistent with \hbox{\BSquare\!\!,} and so we must add their respective probabilities to obtain the probability of measuring \hbox{\BSquare\!\!:}

\begin{center}
$P$(\BSquare\!\!) = $P$(\WBBCircleSquareTriangle\!\!)+$P$(\BBBCircleSquareTriangle\!\!) = 4/6+1/6 = 5/6\;.
\end{center}
This is just like what we saw in the previous section where we expressed $P(\mathrm{condition})$ as a sum of probabilities of the different possible results that satisfy the condition, as in Eq.~\eqref{eq:def_of_prob3}. Here, the single-qubit outcome \BSquare is the ``condition", while the ``results" are the configurations that are consistent with this condition, namely \WBBCircleSquareTriangle and \hbox{\BBBCircleSquareTriangle\!\!.}

~

\exercise Consider the same three-qubit state shown above. (i) Suppose we measure only the circle qubit. Compute the probabilities \hbox{$P$(\WCircle\!\!)} and \hbox{$P$(\BCircle\!\!)} for obtaining each of the two possible outcomes. (ii) Suppose we measure the square and the triangle qubits, but not the circle. Compute the probabilities for the four possible measurement outcomes: \hbox{$P$(\WWSquareTriangle\!\!),} \hbox{$P$(\WBSquareTriangle\!\!),} \hbox{$P$(\BWSquareTriangle\!\!),} \hbox{$P$(\BBSquareTriangle\!\!).}

~

Earlier in this section, we commented that single-qubit measurements are somewhat analogous to flipping coins, since we have only two possible outcomes. However, when we have more than one qubit, this analogy doesn't work anymore. The way probability works for two qubits is very different from two coins. For two independent coins, we can always express the probability of a result like heads-heads as a product of probabilities for each coin by itself: $P$(heads-heads) = $P$(heads) $\times$ $P$(heads). This is not generally true for qubits. Consider a two-qubit state like this:
\begin{center}
\includegraphics[width=0.3\columnwidth]{figures/WW-BB_circle_square.pdf}
\end{center}
The probability to measure the circle qubit and obtain outcome \WCircle is 1/2. The probability to measure the square qubit and obtain \WSquare is also 1/2. However, the probability to measure both qubits and obtain \WWCircleSquare is not the product of single-qubit probabilities: \hbox{$P$(\WWCircleSquare\!\!)} $\ne$  \hbox{$P$(\WCircle\!\!)$\times P$(\WSquare\!\!).} Instead, we have \hbox{$P$(\WWCircleSquare\!\!)=1/2,} while \hbox{$P$(\WCircle\!\!)$\times P$(\WSquare\!\!)} = $\frac{1}{2}\times\frac{1}{2} = \frac{1}{4}$. While the state \WWBBCircleSquare is nothing like two coins, there do exist some two-qubit states that behave analogously to two independent coins, for example this state:
\begin{center}
\includegraphics[width=\columnwidth]{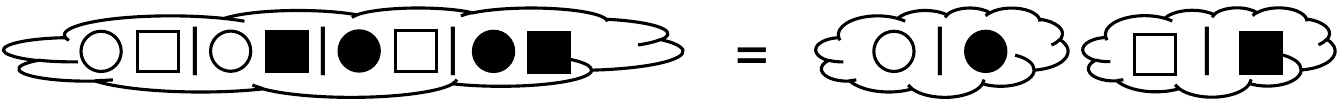}
\end{center}
This state does satisfy \hbox{$P$(\WWCircleSquare\!\!)} =  \hbox{$P$(\WCircle\!\!)$\times P$(\WSquare\!\!)} = 1/4 as would two coins, and so the analogy to coins applies here. This analogy works any time the state is \emph{separable}. Quantum states that are not separable, like \hbox{\WWBBCircleSquare\!\!,} play a special role in quantum information science. They are called \emph{entangled} states, and they will be the subject of the next chapter.

Before discussing entanglement, it's worth noting that the inability to separate multi-outcome probabilities into products of probabilities for the individual outcomes is by no means unique to quantum mechanics. It is important to note that classical objects can also exhibit \emph{correlations}, which is the word we use when probabilities cannot be factorized in the manner we saw above for two independent coins. For example, imagine that you have two pairs of socks, one red pair and one blue pair. You randomly select one of these pairs without looking and give one sock to Alice and the other to Bob. Each person has a 1/2 probability of receiving a red sock and a 1/2 probability of receiving a blue sock. However, the probability that both Alice and Bob receive red socks is 1/2, not 1/4, because the two socks always have the same color. Thus, even though the color of each sock appears random to Alice and Bob, their colors are perfectly \emph{correlated}. This shows that correlations are not unique to quantum entanglement. The important difference is that the socks have definite colors even before Alice and Bob look at them. As we will see at the end of the next chapter when we discuss Bell's inequalities, quantum entanglement can produce correlations that cannot be explained by assuming that the quantum objects possess definite, preexisting individual properties analogous to ``red" and ``blue".
\chapter{Quantum entanglement}
\label{ch:entanglement}
\setcounter{ProblemNumber}{0}
\setcounter{ExerciseNumber}{0}

In previous chapters, we saw that quantum mechanics involves phenomena, such as quantum superposition and measurement-induced state collapse, that have no counterpart in classical physics and that seem unusual from our perspective as macroscopic beings. In this chapter, we will explore a third fundamental feature of quantum mechanics called \emph{entanglement}, which refers to an inability to describe the state of two or more quantum objects independently of each other. When the objects are in an \emph{entangled state}, gates or measurements on one object (e.g., a qubit) can change which outcomes are possible or alter the associated probabilities when the other objects are subsequently measured. In later chapters, we will see that these three phenomena, quantum superposition, measurement-induced state collapse, and entanglement, enable a host of interesting applications that are not possible in information processing with classical bits.

\section{Separable versus entangled states}

In Chapter~\ref{ch:superposition}, we saw that some multi-qubit states can be factorized while others cannot. For example, here is a three-qubit state that can be factorized:
\begin{center}
\includegraphics[width=0.9\columnwidth]{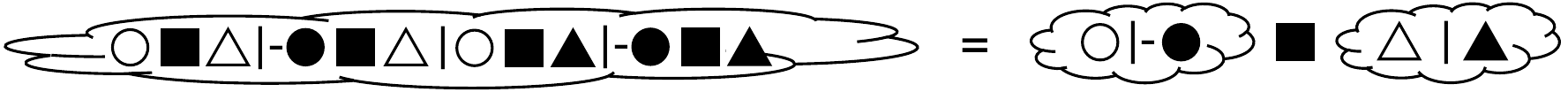}
\end{center}
When we can factorize a state of two or more qubits, we say that the state is \emph{separable} (or \emph{factorizable}). In this case, it makes sense to talk about the individual states of the qubits. In this example, the square is in a non-superposition state, while the circle and triangle qubits are in balanced superposition states. Contrast this example with the following four-qubit state:
\begin{center}
\includegraphics[width=0.9\columnwidth]{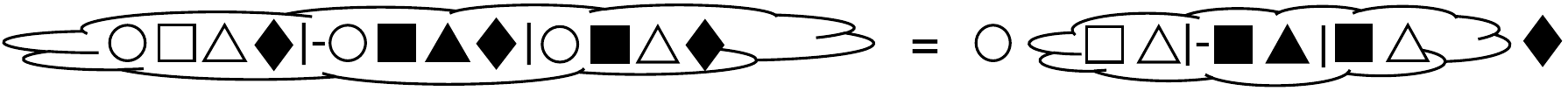}
\end{center}
We see that while we can factor out the circle and diamond qubits, we can't separate the square and triangle qubits from each other. In this case, we say that the square and triangle qubits are \emph{entangled}. We would also say that the four-qubit state as a whole is entangled. Any time some qubits can't be factored out, we say that the state is entangled, even if some of the qubits can be factored out. 

~

Suppose you have two qubits in the following separable state:
\begin{center}
\includegraphics[width=0.65\columnwidth]{figures/WW-WB-BW-BB_circle_square.pdf}
\end{center}
If someone asks you what the state of the circle qubit is, it makes sense to say that it is \hbox{\WBCircle\!\!.} On the other hand, suppose your two qubits are in this state:
\begin{center}
\includegraphics[width=0.35\columnwidth]{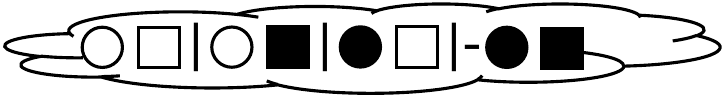}
\end{center}
This state is not separable (try to factorize it!). If someone asks you what the state of the circle qubit is now, you should say that it isn't \emph{well defined} since you can only talk about the combined state of the circle and square qubits, but not about states of the individual qubits.

~

\exercise The last two examples above show that minus signs can make a big difference in terms of whether a state is entangled or not. Which of these states are entangled and which are separable?
\begin{center}
\includegraphics[width=0.35\columnwidth]{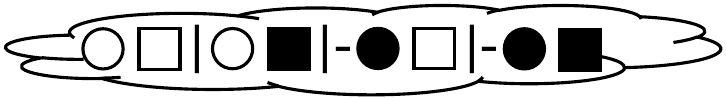}\\
\includegraphics[width=0.35\columnwidth]{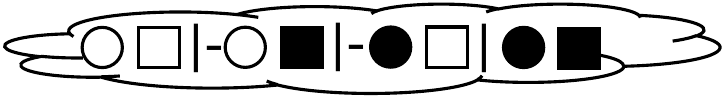}\\
\includegraphics[width=0.35\columnwidth]{figures/WW-WB-mBW-BB_circle_square.pdf}
\end{center}

~

\subsection{Measuring entangled states}\label{ch:measuring_entangled_states}

~

We saw in the previous chapter that if we do a partial measurement, that is we measure some (but not all) of the qubits in a multi-qubit superposition state, then the post-measurement state may or may not involve superpositions of some qubits depending on which qubit is measured and on the measurement outcome. The same is true of entanglement. Let's see an example. Consider this three-qubit entangled state:
\begin{center}
\includegraphics[width=0.7\columnwidth]{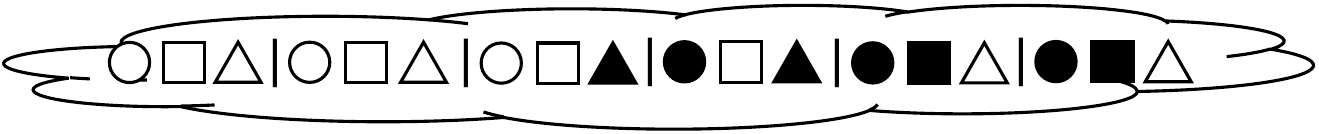}
\end{center}
Suppose we measure the triangle qubit. If we obtain the outcome \hbox{\WTriangle\!\!,} then the post-measurement state is
\begin{center}
\includegraphics[width=0.2\columnwidth]{figures/WW-BB_circle_square.pdf}\hspace{0.2cm}\includegraphics[width=0.03\columnwidth, trim=0 -0.38cm 0 0]{figures/W_triangle.pdf}
\end{center}
The circle and square qubits remain entangled after the measurement. On the other hand, if the measurement outcome is \hbox{\BTriangle\!\!,} then the post-measurement state is
\begin{center}
\includegraphics[width=0.15\columnwidth]{figures/W-B_circle.pdf}\hspace{0.2cm}\includegraphics[width=0.025\columnwidth, trim=0 -0.46cm 0 0]{figures/W_square.pdf}\hspace{0.2cm}\includegraphics[width=0.03\columnwidth, trim=0 -0.46cm 0 0]{figures/B_triangle.pdf}
\end{center}
This time, the post-measurement state is fully separable, and no entanglement is left. We see that whether or not entanglement persists after the measurement can depend on the outcome. 

~

\exercise Calculate the probabilities of obtaining \hbox{\WTriangle\!\!} and \hbox{\BTriangle\!\!.}

~

It can also be the case that no entanglement survives regardless of which qubit we measure and what outcome we obtain. To see an example of this, consider this three-qubit entangled state:
\begin{center}
\includegraphics[width=0.3\columnwidth]{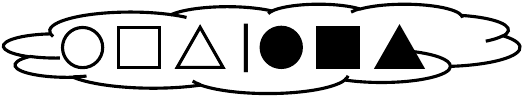}
\end{center}
No matter which or how many qubits we measure, the post-measurement state is either \WWWCircleSquareTriangle or \hbox{\BBBCircleSquareTriangle\!\!,} and so not only is there no entanglement left, the superposition is also completely destroyed.

~

Finally, we note that all measured qubits can always be separated out (i.e., factored out) from the rest in the post-measurement state. We observed this in the previous chapter as well when we discussed partial measurements, and it is a direct consequence of the fact that measurements leave the measured qubits in non-superposition states.

~

\noindent{\bf\emph{Correlations in measurement outcomes from entanglement}}

~

This last example shows another very important aspect of entangled states: \emph{the measurement outcomes are correlated}. If we measure any one of the qubits, say the circle, then the possible outcomes are \WCircle and \hbox{\BCircle\!\!,} each with probability 1/2. However, suppose we first measure the triangle qubit and obtain \hbox{\BTriangle\!\!.} If we then measure the circle qubit, now the only possible outcome is \hbox{\BCircle\!\!,} because the triangle qubit measurement collapsed the state to \hbox{\BBBCircleSquareTriangle\!\!.} The act of measuring the triangle qubit has \emph{changed the possible outcomes} for a later measurement of the circle qubit, \emph{even though we didn't do anything directly to the circle qubit prior to its measurement}. 

~

\begin{figure}
    \centering
\includegraphics[width=\columnwidth]{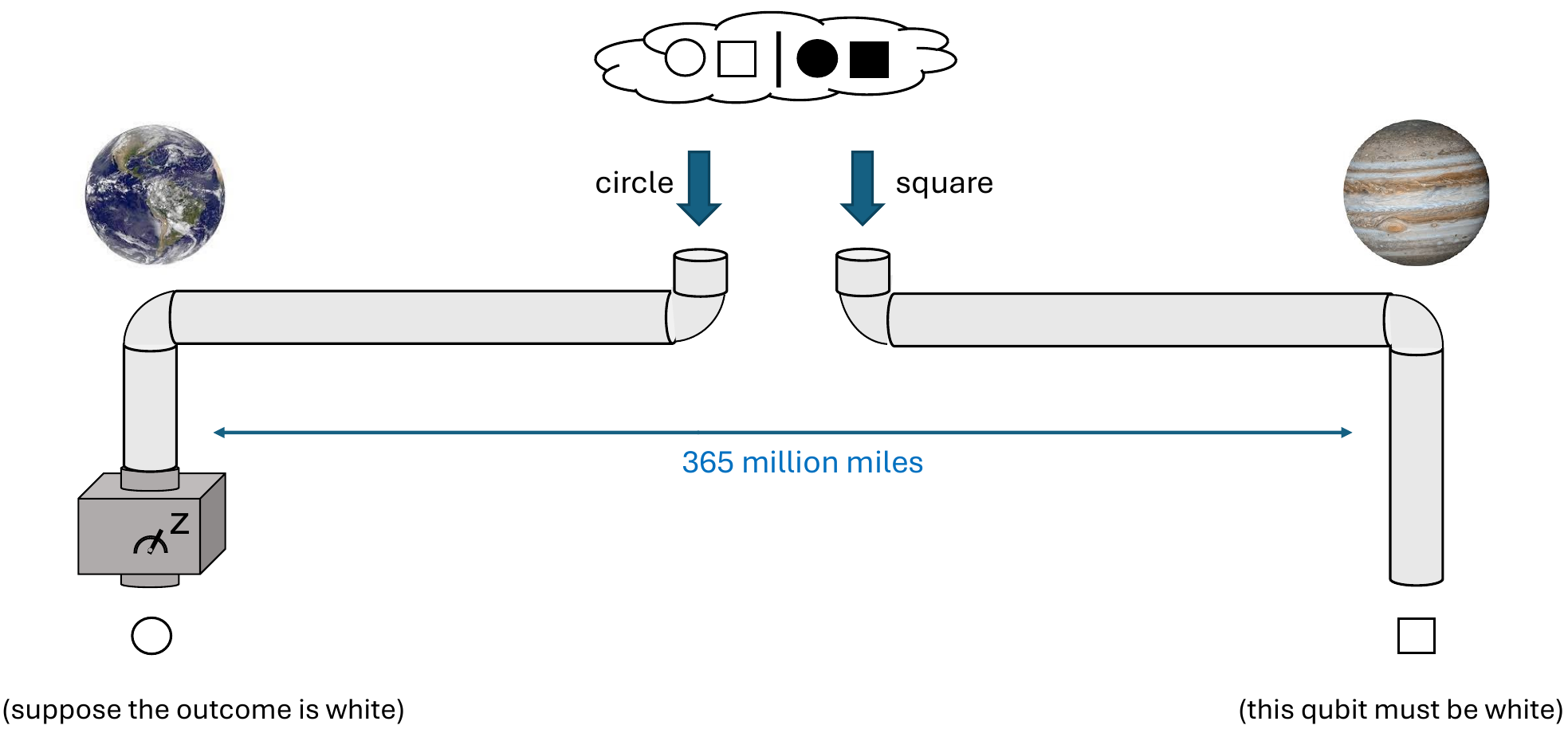}
    \caption{If qubits are in an entangled state, they can be separated by a very large distance and still exhibit correlated measurement outcomes. Consider two qubits prepared in the depicted entangled state, with one qubit (the circle) taken to Earth, while the other (the square) is taken to Jupiter. Measurements of the circle qubit instantaneously determine the color of the square \emph{even though nothing was done to the square qubit 365 million miles away}.}
    \label{fig:long_distance_entanglement}
\end{figure}

This correlation between the measurement outcomes of entangled states is often considered one of the strangest and most defining features of quantum mechanics. To further illustrate how weird this is, consider the following thought experiment. Suppose you and a friend prepare two qubits in the entangled state \hbox{\WWBBCircleSquare\!\!.} You then take the circle qubit to Earth, while your friend takes the square qubit to Jupiter (see Fig.~\ref{fig:long_distance_entanglement}). You both know that if your friend were to measure the square qubit, the probability of obtaining either of the two possible outcomes, \WSquare and \hbox{\BSquare\!\!,} is 50\%. However, your friend \emph{doesn't} measure the square qubit. Instead, you measure the circle qubit on Earth, and suppose you obtain the outcome \hbox{\WCircle\!\!.} Since the state collapses to \hbox{\WWCircleSquare\!\!,} you instantly know that now the probability of your friend obtaining \WSquare is 100\%, while the probability of outcome \BSquare is zero, \emph{even though nothing was done to the square qubit}. Your actions on Earth instantly changed what outcomes can result from a measurement on Jupiter 365 million miles away. 

~

At first glance it might seem like this would allow for messages to be sent instantaneously, which would violate Einstein's theory of relativity, which says that nothing can travel faster than the speed of light. However, upon closer inspection it is actually not possible to send information simply by measuring entangled states. Your friend could wait for you to measure your circle qubit (assuming you both agreed beforehand on a particular time at which this measurement will be done) and then measure the square qubit; after the measurement, your friend will immediately know what outcome you obtained on Earth. However, this outcome was random and beyond your control, so you are not deterministically sending a bit value \emph{of your choice} to your friend. Thus, no information is communicated to Jupiter, and the theory of relativity is never violated by this (or any other) aspect of quantum mechanics.

~

The correlations in the measurement outcomes of a state like \WWBBCircleSquare are immediately evident. If we measure one qubit and obtain ``black", the other qubit must also yield ``black". But what about an entangled state like this:
\begin{center}
\includegraphics[width=0.4\columnwidth]{figures/WW-WB-BW-mBB_circle_square.pdf}
\end{center}
If we measure the circle qubit we can obtain the following post-measurement states:
\begin{center}
    \includegraphics[width=0.025\columnwidth, trim=0 -0.32cm 0 0]{figures/W_circle.pdf}\hspace{0.2cm}\includegraphics[width=0.13\columnwidth]{figures/W-B_square.pdf}
\end{center}
or
\begin{center}
    \includegraphics[width=0.025\columnwidth, trim=0 -0.32cm 0 0]{figures/B_circle.pdf}\hspace{0.2cm}\includegraphics[width=0.13\columnwidth]{figures/W-mB_square.pdf}
\end{center}
Although the original state was entangled, this time we still have a 50\% probability for obtaining \WSquare or \BSquare from a subsequent measurement of the square qubit, unlike what we saw for the state \hbox{\WWBBCircleSquare\!\!.} However, there are still correlations in the measurement outcomes in this example, it just takes more work to see them. Returning to the 4-configuration example above, if we follow the measurement of the circle qubit with a Hadamard gate on the square qubit, then the two final states are now \WWCircleSquare and \hbox{\BBCircleSquare\!\!,} and we once again see perfect correlations between the outcomes for the circle and square qubits. Thus, depending on the particular entangled state we start with, we may need extra gates after the measurement to see the correlations.

\subsection{Creating entanglement}\label{sec:creating_entanglement}

A natural question to ask at this point is how can we create entanglement starting from a separable state? We already know from Chapter~\ref{ch:superposition} that we can create superpositions from non-superposition states using the Hadamard gate. Is there something analogous for entanglement? The answer is yes: the CNOT gate does this. 

~

We already know from the input/output rules of the CNOT gate that it takes non-superposition states to non-superposition states. However, suppose we input a superposition state into CNOT? In particular, if we input the state \WCircle \WBSquare we obtain an entangled state:
\begin{center}
\includegraphics[width=0.2\columnwidth]{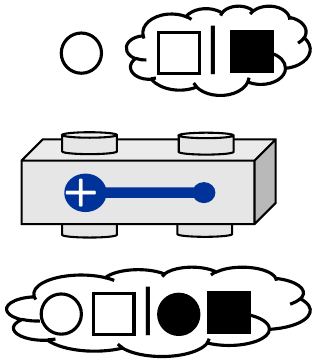}
\end{center}
In general, inputting superposition states into the control port of a controlled multi-qubit gate is a natural way to generate entanglement. However, it is not the case that entanglement will result for any superposition state that is input into the control port. This point is illustrated by the following exercise. 

~

\exercise Find a separable two-qubit state such that the square qubit is in a superposition, and such that when this state is input into a CNOT gate, the output is separable. Here, the square qubit passes through the control port of the CNOT.

~

In the next section, we'll see another two-qubit gate that is capable of generating entanglement.

\section{Z and CZ gates}

In this section, we will introduce two new gates, called Z and CZ, which will be useful for several of the applications that we'll discuss in later chapters.

\subsection{Z gates}

The Z gate is a single-qubit gate that has the following input/output rules:
\begin{center}
\includegraphics[width=0.25\columnwidth]{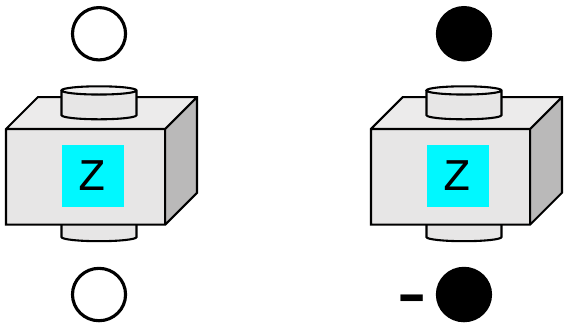}
\end{center}
Although the minus sign in the second output is an overall minus sign, we will keep it because it matters a lot when we input a superposition state into the Z gate:
\begin{center}
\includegraphics[width=0.35\columnwidth]{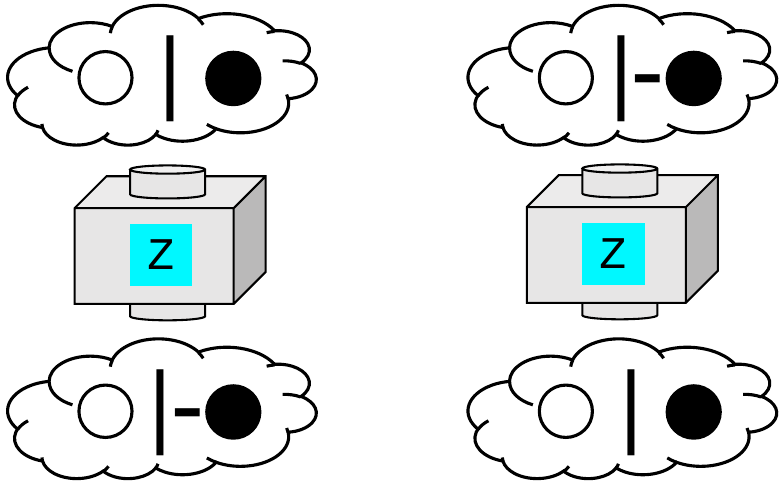}
\end{center}
We see that the Z gate converts one balanced superposition into the other. More generally, it adds minus signs to all the configurations for which the qubit in question is black. For example:
\begin{center}
\includegraphics[width=0.3\columnwidth]{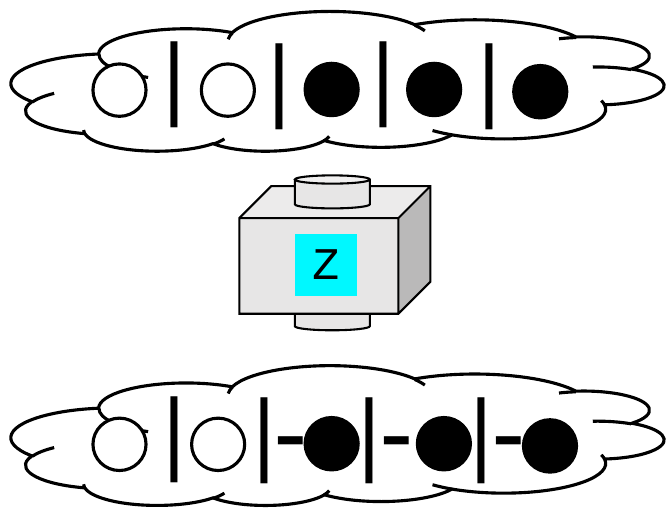}
\end{center}

~

\exercise Find the output state of the following circuit for the input state shown. Recall that the gray tube is an identity gate---it does nothing to the state of the qubit input into it.
\begin{center}
\includegraphics[width=0.25\columnwidth]{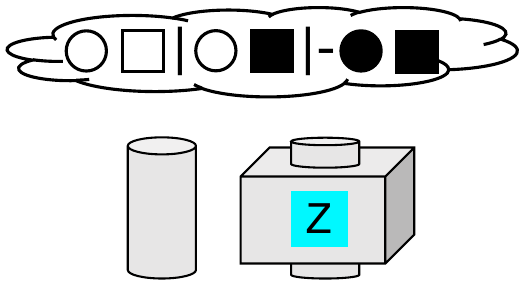}
\end{center}

~

The Z gate can actually be constructed from gates we already know, namely the NOT and Hadamard gates:
\begin{center}
\includegraphics[width=0.23\columnwidth]{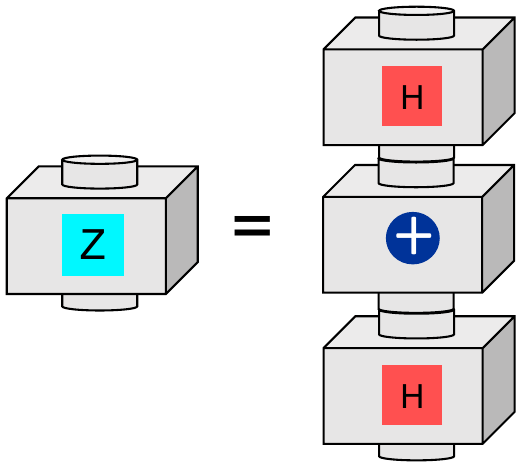}
\end{center}
We can confirm this by checking that the input/output rules work out correctly:
\begin{center}
\includegraphics[width=0.5\columnwidth]{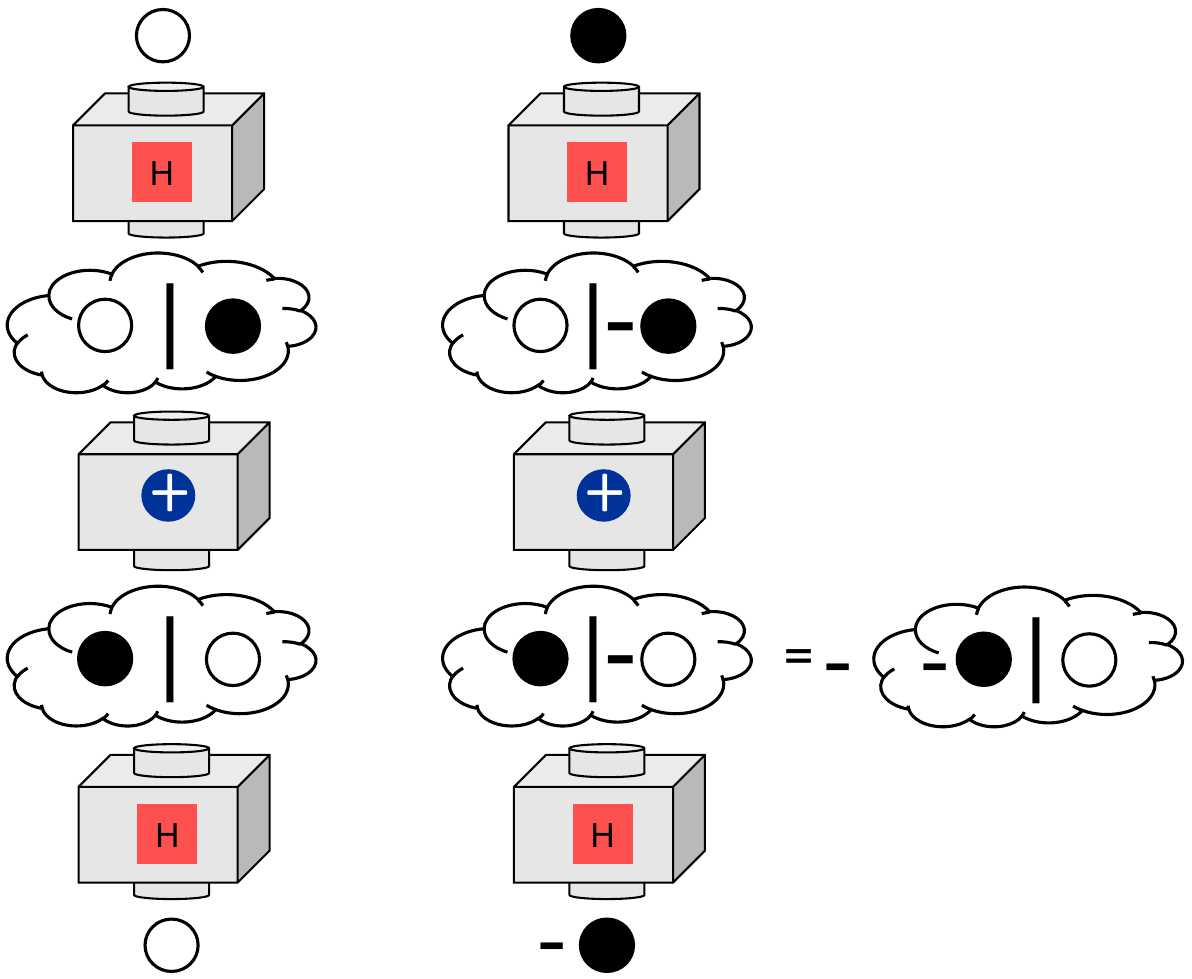}
\end{center}
We see that the H-NOT-H combination of gates does indeed behave exactly like a Z gate, confirming their equivalence.

\subsection{CZ gates}

There is also a two-qubit gate that can add minus signs in mists depending on the state of both qubits. This is the controlled-Z, or more simply, the CZ gate. It has the following input/output rules:
\begin{center}
\includegraphics[width=0.7\columnwidth]{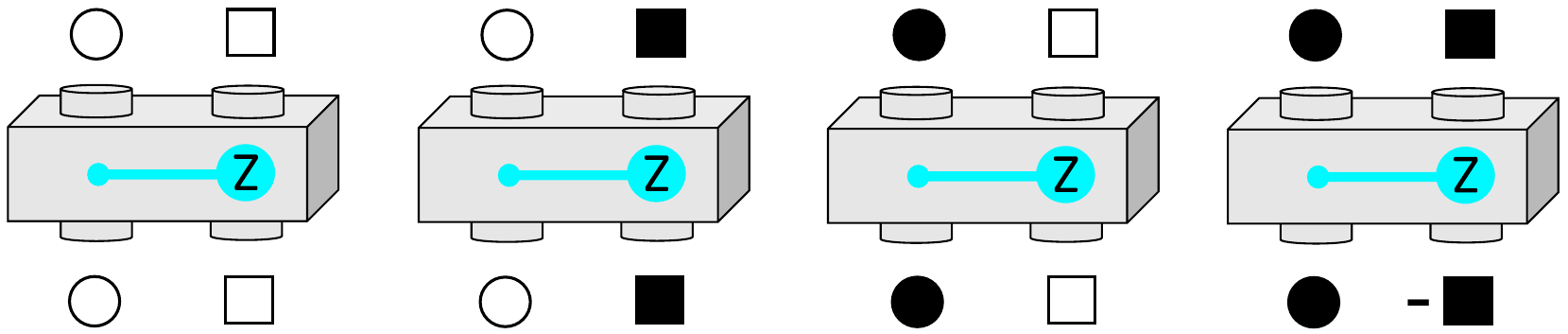}
\end{center}
We see that the CZ gate applies a Z gate on the qubit entering the ``Z" port (here the square) if the control qubit (here the circle) is black. Because a Z gate only puts a minus sign if the input is black, the CZ gate produces a minus sign in the output only if both the circle and square qubits are black. As always, the minus sign is associated with the \emph{configuration} and not any one qubit, so we can (and should) write the two-qubit output in this case as \hbox{$-$\BBCircleSquare\!\!.} Notice that if the roles of the circle and square qubits were switched (so that the square becomes the control and the circle the target), the input/output rules would be exactly the same. It doesn't actually matter which one we call the control. It can also be seen from the input/output rules that the CZ gate is its own inverse.

~

\exercise Confirm that the CZ gate is its own inverse by inputting all four possible two-qubit non-superposition states into two stacked CZ gates and analyzing the resulting output states.

~

Just as we can construct a Z gate out of the NOT gate and two Hadamard gates, we can similarly construct a CZ gate out of a CNOT gate and two Hadamard gates:
\begin{center}
\includegraphics[width=0.35\columnwidth]{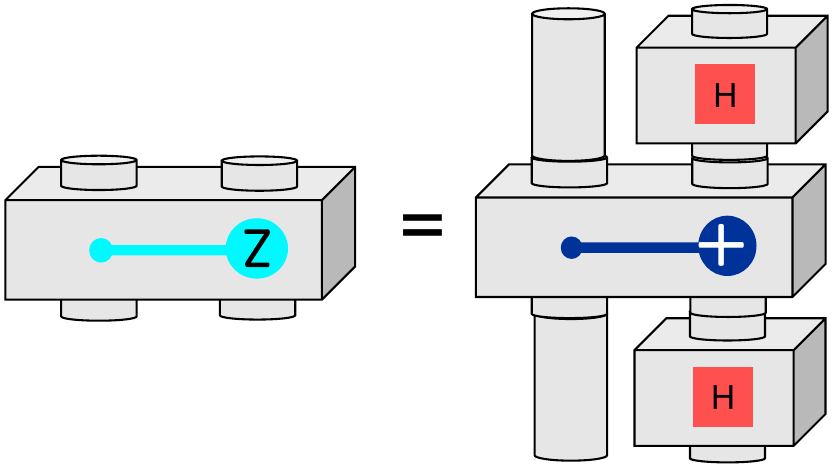}
\end{center}

~

\exercise Work out the input/output rules for the circuit on the right above and confirm that they agree with those of the CZ gate.

~

\exercise Work out the input/output rules of this circuit:
\begin{center}
\includegraphics[width=0.15\columnwidth]{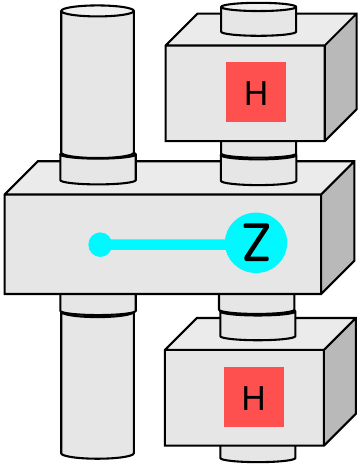}
\end{center}
Do you recognize these input/output rules? What gate do they correspond to?

\section{Bell states}\label{sec:Bell_states}

There are four very special two-qubit states called \emph{Bell states} that will play an important role in various applications we'll discuss in later chapters:
\begin{center}
\includegraphics[width=0.2\columnwidth]{figures/WW-BB_circle_square.pdf}\hspace{1cm}\includegraphics[width=0.2\columnwidth]{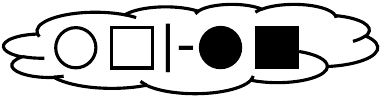}\hspace{1cm}\includegraphics[width=0.2\columnwidth]{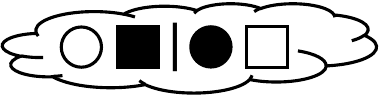}\hspace{1cm}\includegraphics[width=0.2\columnwidth]{figures/WB-mBW_circle_square.pdf}
\end{center}
Here, we'll examine some of their properties.
We've already encountered the first Bell state earlier in this chapter, where we saw that it's entangled. The other three Bell states are also entangled. One way to see this is to notice that if we measure one of the qubits, then we immediately know what the color of the other qubit is. We discussed this property earlier in this chapter when we studied the state \hbox{\WWBBCircleSquare\!\!,} but we can see here that all four Bell states behave this way under partial measurements. Notice, however, that the last two Bell states are \emph{anti-}correlated, meaning that if we measure one qubit and obtain ``black", then the other qubit must be white, and vice-versa. The two qubits always yield opposite measurement outcomes. On the other hand, the first two Bell states are correlated, since for these states both qubits will always have the same outcome when measured.

~

Suppose someone hands you a Bell state, but you don't know which of the four it is. Can you tell which one it is by measuring the qubits? Well, if you measure both qubits and find they have the same color, then you know it must have been either the first or second Bell state. On the other hand, if you measure different colors for the two qubits, then it must have been either the third or fourth Bell state. But how do you distinguish between the first two Bell states or between the last two Bell states? The minus sign difference between these states doesn't affect the outcomes of the measurements. Is there something we can do to distinguish between all four states?

~

One way we can accomplish this task is to try to find a circuit that converts each of the four Bell states into four distinct non-superposition states. Let's call this circuit the \emph{Bell state analyzer} circuit. It should obey the following input/output rules:
\begin{figure}[h]
\includegraphics[width=\columnwidth]{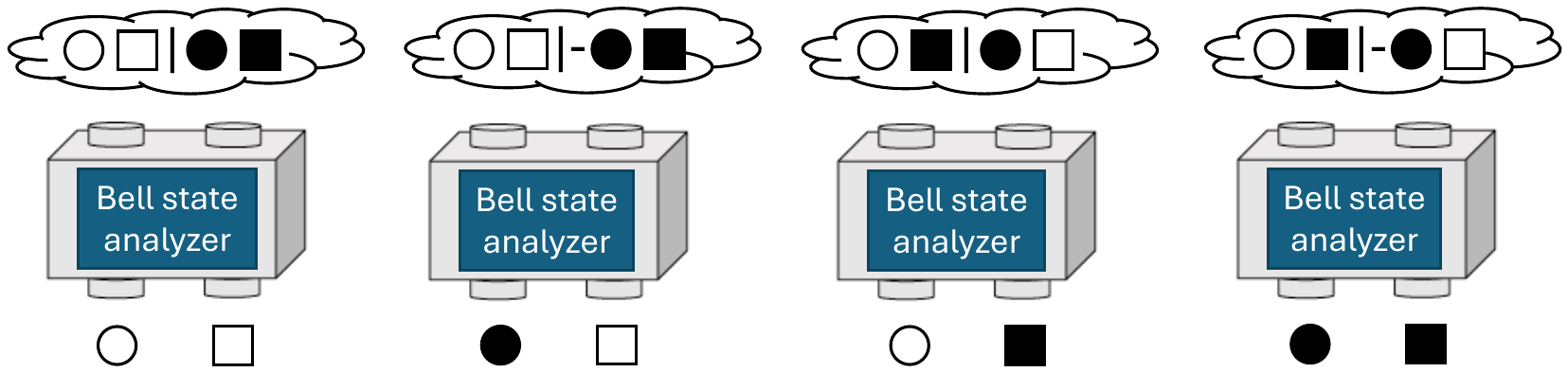}
\caption{Input/output rules of the Bell state analyzer.}\label{fig:Bell_state_analyzer}
\end{figure}

\newpage

\noindent If we can find such a circuit, then if we first pass our unknown Bell state through this circuit and then measure the output qubits, we can tell exactly which Bell state we started with from the measurement outcomes.

~

\exercise\label{exercise:Bell_state_analyzer_circuit} Using only CNOT gates and Hadamard gates, find a circuit for the Bell state analyzer using the input/output rules shown in Fig.~\ref{fig:Bell_state_analyzer}. \emph{Hint}: Think about how we can use ideas from Chapter~\ref{sec:creating_entanglement} on creating entanglement.

~

The inverse of the Bell state analyzer is a circuit that takes non-superposition states as input and outputs the Bell states. We will thus call this the \emph{Bell state generator}:
\begin{figure}[h]
\includegraphics[width=\columnwidth]{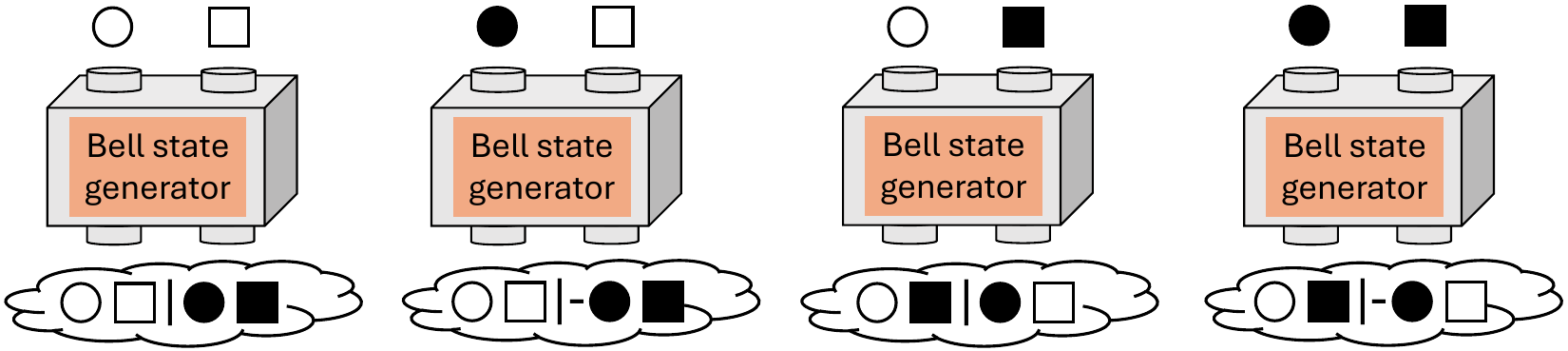}
\caption{Input/output rules of the Bell state generator.}\label{fig:Bell_state_generator}
\end{figure}

\noindent Since the Bell state generator is the inverse of the Bell state analyzer, if we stack one on top of the other, we should obtain the identity gate for both qubits:
\begin{center}
\includegraphics[width=0.4\columnwidth]{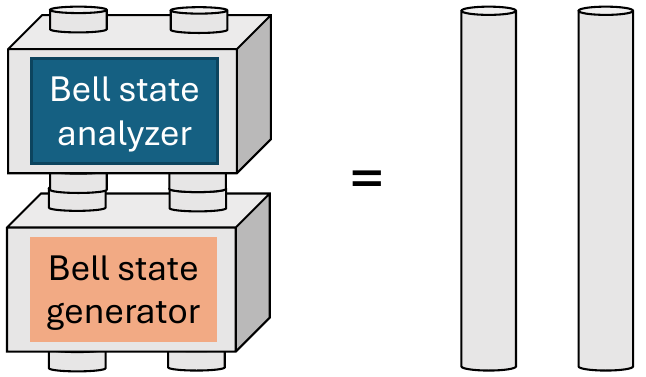}
\end{center}

~

\exercise\label{exercise:Bell_state_generator_circuit} Find an explicit circuit for the Bell state generator that uses only CNOT gates and Hadamard gates using the input/output rules shown in Fig.~\ref{fig:Bell_state_generator}. Ideas discussed in Chapter~\ref{sec:creating_entanglement} on creating entanglement should be especially helpful here, as well as your solution to Exercise~\ref{exercise:Bell_state_analyzer_circuit}.

~

\exercise Find single-qubit gates that convert one Bell state into another. For example, what single-qubit gates have this input and output?
\begin{center}
\includegraphics[width=0.25\columnwidth]{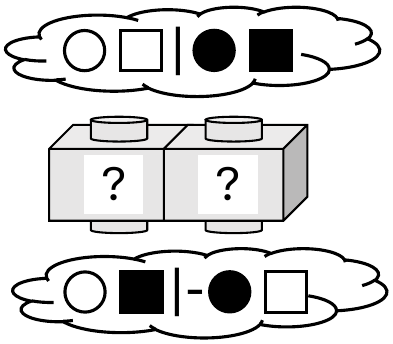}
\end{center}
There are six distinct pairs of Bell states. Find six sets of single-qubit gates that convert one Bell state in each pair to the other as in the above example. Note that some gates might be the identity.

\section{Advanced topic: Bell's inequalities}\label{ch:Bell_inequality}

We saw in Chapter~\ref{ch:measuring_entangled_states} that if two or more qubits are in an entangled state, then each qubit cannot be thought of as being in a well-defined state by itself. Only the joint state is well defined. How do we know if this is really true or not? This question is directly related to the way quantum measurements work. For example, suppose we have two qubits in the Bell state
\begin{center}
\includegraphics[width=0.3\columnwidth]{figures/WW-BB_circle_square.pdf}
\end{center}
Then we know that if we measure the circle qubit, there is a 50\% chance of getting either of the two possible outcomes \WCircle or \hbox{\BCircle\!\!.} However, whatever outcome we obtain, we know immediately with 100\% certainty that a subsequent measurement of the square qubit will result in the same outcome: \WSquare or \hbox{\BSquare\!\!.} If we obtained \WCircle from the first measurement, then we have to get \WSquare from the second measurement. Similarly, if we obtained \BCircle from the first measurement, then without a doubt we'll get \BSquare from the second one. This perfect correlation in the measurement outcomes of the two qubits is a fundamental feature of entanglement.

\subsection{Quantum mechanics versus hidden variable theories}

\begin{figure}
    \centering
\includegraphics[width=\columnwidth]{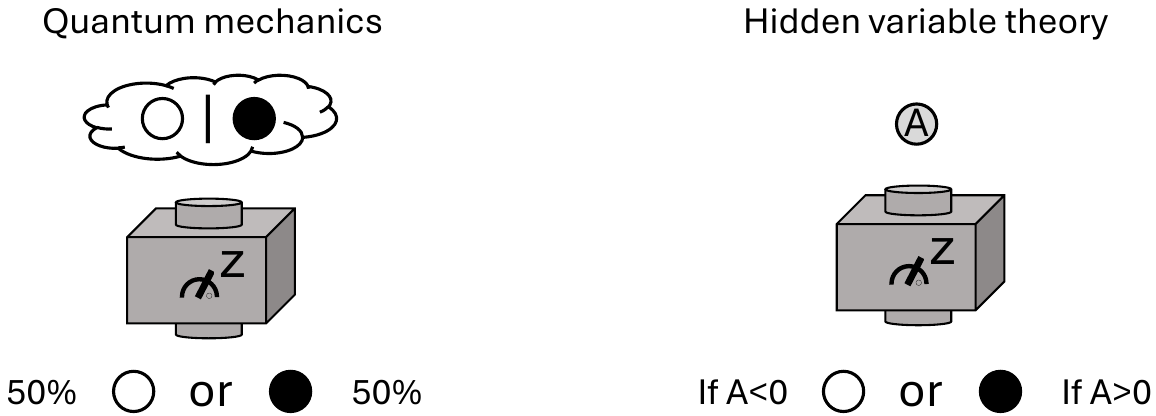}
\caption{Comparison of quantum mechanics with a hidden variable theory. On the left, we show the usual quantum mechanical measurement of a single-qubit superposition state. The outcome is randomly either \WCircle or \hbox{\BCircle\!\!,} with a 50\% probability for each. On the right, we show a different, competing theory of how the same measurement works. In this theory, the qubit has a hidden variable A that is unknown to us. Unlike in quantum mechanics, in this theory, the measurement outcome is determined only by the value of A, and hence is predetermined. For example, it could be that if A$<$0, we measure \hbox{\WCircle\!\!,} while if A$>$0, we measure \hbox{\BCircle\!\!.} A hidden variable theorist would say that if we could somehow figure out what A is, then there would be nothing random about the measurement outcome (we could easily predict it), and hence there would be nothing random about Nature.}\label{fig:quantum_vs_hidden_variables}
\end{figure}

How do we know that entanglement is a real thing? Could it be a figment of our imagination? After all, our understanding of Nature is based on what we see when we do measurements. Do we really need to talk about entanglement to explain what we see when we measure two qubits in certain situations? Perhaps in reality there is some as yet undiscovered property of the physical objects qubits are made of (e.g., electrons) that determines what the state of each qubit {\it really} is with 100\% certainty, independent of what the other qubit is doing. Maybe quantum measurements only {\it appear} to give random outcomes because we haven't yet discovered that this property exists or how it works. Maybe measurement outcomes of ``entangled" qubits are correlated simply because both qubits possess the same unknown property. We refer to such an unknown property as a {\it hidden variable}, and theories that make use of hidden variables instead of quantum principles like entanglement and measurement-induced state collapse are called {\it hidden variable theories}. We can generalize this discussion beyond entanglement and also consider the superposition of a single qubit to originate from a hidden variable theory where an additional hidden parameter encodes whether the state is \emph{really} black or white. The difference between a superposition and hidden variable theory is illustrated in Fig.~\ref{fig:quantum_vs_hidden_variables} in the case of measuring a single qubit. In a hidden variable theory, the measurement outcome is predetermined---there is no randomness of the outcome, and there is no state collapse.

\subsection{Bell inequality violation experiment}

Remarkably, as first deduced by John Bell in 1964, it is possible to \emph{rule out the existence of local hidden variables}. (We'll explain later what \emph{local} means.) As we now show, this can be done by carrying out a somewhat subtle experiment on multiple Bell pairs (pairs of qubits prepared in Bell states like \hbox{\WWBBCircleSquare\!\!).} This experiment is often referred to as a {\it Bell inequality violation experiment}. The basic idea is to show that quantum entanglement can lead to experimental observations that cannot be explained by any local hidden variable theory.

~
\begin{figure}
\includegraphics[width=\columnwidth]{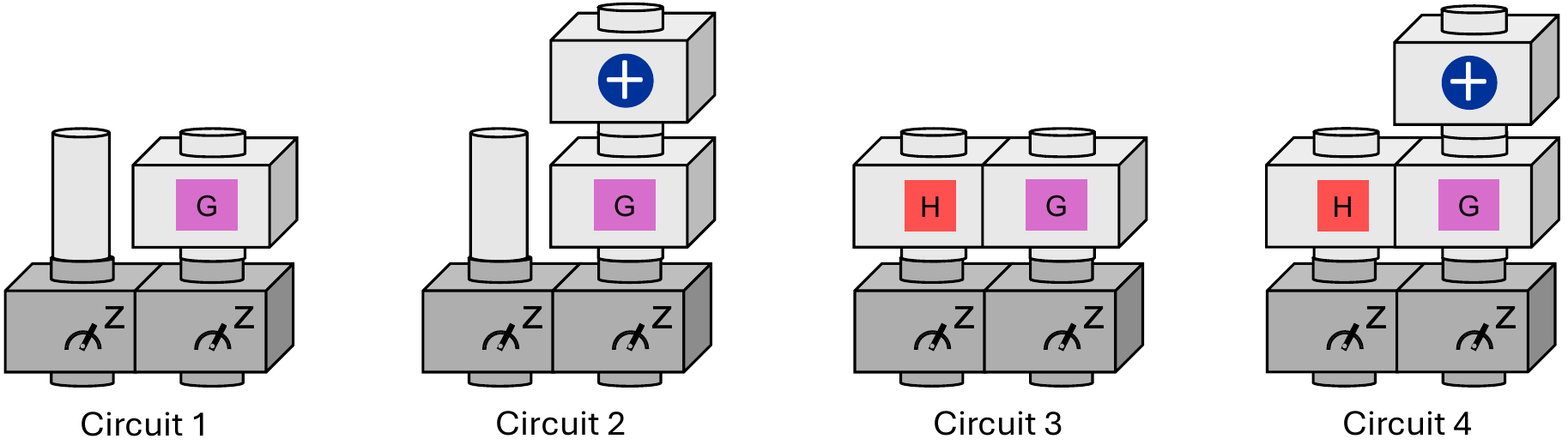}
\caption{\label{fig:Bell_inequality_circuits}The four circuits used to conduct the Bell inequality experiment. A large number of Bell pairs is divided into four equal groups, and each group is input into one of these circuits and subsequently measured. By combining the probabilities of the various possible outcomes of all four circuits in the right way, we can rule out hidden variable theories and confirm the existence of quantum entanglement.}
\end{figure}
We are going to carry out our Bell inequality experiment as follows. We start with a very large number (say a million) of pairs of qubits, where each pair is in the state
\begin{center}
\includegraphics[width=0.3\columnwidth]{figures/WW-BB_circle_square.pdf}
\end{center}
It's not important exactly how many Bell pairs we have---we just need a lot of them so we can do a lot of measurements and accurately estimate the probabilities of possible outcomes.
We will divide these million pairs into 4 groups (so each group has 250,000 Bell pairs). Each group will be input into one of four circuits shown in Fig.~\ref{fig:Bell_inequality_circuits}.
The first group of Bell pairs will be input into Circuit 1, the second into Circuit 2, and so on. We'll measure both qubits of each pair at the end of each circuit. We'll see that if we combine the probabilities for the various possible measurement outcomes of these circuits in the right way, then the result predicted by quantum mechanics will differ from the result we can get from \emph{any} (local) hidden variable theory. In this way, we can see who is right: quantum mechanics or the hidden variable theory.

~

In the circuits in Fig.~\ref{fig:Bell_inequality_circuits}, we have introduced a new type of single-qubit gate that we'll call the G gate. The G gate is defined to have the following input/output rules:
\begin{center}
\includegraphics[width=0.4\columnwidth]{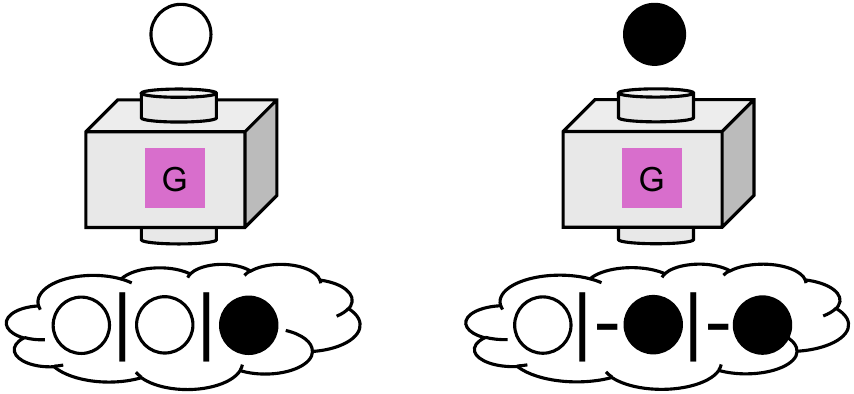}
\end{center}
We see that the G gate is a little like the Hadamard in that it takes in non-superposition states and produces superpositions, except that it produces imbalanced superposition states instead of balanced ones. 

~

\exercise Confirm that G is its own inverse by stacking two G gates together and showing that no matter what state you input, the output is the same.

~

~

\noindent{\bf\emph{What are we looking for in the measurement data?}}

~

We are ready to start measuring our million Bell pairs. Each measurement we perform will result in one of four possible outcomes: \hbox{\WWCircleSquare\!\!,} \hbox{\WBCircleSquare\!\!,} \hbox{\BWCircleSquare\!\!,} \hbox{\BBCircleSquare\!\!.} We are interested in the probabilities for each of these outcomes. We have a total of 16 different probabilities to consider: \hbox{$P_1$(\WWCircleSquare\!\!),} \hbox{$P_1$(\WBCircleSquare\!\!),} \hbox{$P_1$(\BWCircleSquare\!\!),} \hbox{$P_1$(\BBCircleSquare\!\!),} \hbox{$P_2$(\WWCircleSquare\!\!),} \hbox{$P_2$(\WBCircleSquare\!\!),} \hbox{$P_2$(\BWCircleSquare\!\!),} \hbox{$P_2$(\BBCircleSquare\!\!),} \hbox{$P_3$(\WWCircleSquare\!\!),} \hbox{$P_3$(\WBCircleSquare\!\!),} \hbox{$P_3$(\BWCircleSquare\!\!),} \hbox{$P_3$(\BBCircleSquare\!\!),} \hbox{$P_4$(\WWCircleSquare\!\!),} \hbox{$P_4$(\WBCircleSquare\!\!),} \hbox{$P_4$(\BWCircleSquare\!\!),}
\hbox{$P_4$(\BBCircleSquare\!\!),} where, e.g., \hbox{$P_1$(\WBCircleSquare\!\!)} is the probability to obtain outcome \WBCircleSquare from Circuit 1. The goal of a Bell inequality experiment is to measure the following special combination of these probabilities:
\begin{equation}\label{eq:SfromParities}
\begin{split}
    \hbox{S} &= P_1(\WWCircleSquare\!\!)+P_1(\BBCircleSquare\!\!)-P_1(\WBCircleSquare\!\!)-P_1(\BWCircleSquare\!\!)\\
    &-P_2(\WWCircleSquare\!\!)-P_2(\BBCircleSquare\!\!)+P_2(\WBCircleSquare\!\!)+P_2(\BWCircleSquare\!\!)\\
&+P_3(\WWCircleSquare\!\!)+P_3(\BBCircleSquare\!\!)-P_3(\WBCircleSquare\!\!)-P_3(\BWCircleSquare\!\!)\\
&+P_4(\WWCircleSquare\!\!)+P_4(\BBCircleSquare\!\!)-P_4(\WBCircleSquare\!\!)-P_4(\BWCircleSquare\!\!)
\end{split}\;.
\end{equation}
Strangely enough, we will see that quantum mechanics and hidden variable theories disagree about what S can be. This means that if we measure S in the laboratory, we can rule out either hidden variable theories or quantum mechanics (or both) as a correct description of Nature. (\emph{Spoiler alert}: Quantum mechanics is correct.)

\subsection{Prediction from hidden variable theories}

To see what hidden variable theories say about S, we need to first talk about what a Bell pair looks like in these theories. Remember that in hidden variable theories, there is no such thing as superposition, entanglement, or measurement-induced state collapse. Instead, we assume that each Bell pair is in a definite state characterized by some unknown variable A that determines which of the four possible measurement outcomes we'll get. We could draw the state of a Bell pair like this:
\begin{center}
\includegraphics[width=0.1\columnwidth]{figures/hidden_variable_Bell_pair.pdf}
\end{center}
In this theory, the circle and square qubits are each in their own independent state (no entanglement!) characterized by the same value of the unknown variable A. The fact that both qubits have the same A is what is supposed to explain why measurement outcomes for the two qubits of a Bell pair are correlated. For example, if we measure both qubits, then if A $<$ 0, we obtain \hbox{\WWCircleSquare\!\!,} while if A $>$ 0, we obtain \hbox{\BBCircleSquare\!\!,} just like quantum mechanics would predict for the measurement outcomes of a state like \hbox{\WWBBCircleSquare\!\!,} only now these outcomes are not random but instead dictated by A. Here, it is important to emphasize that we are focusing on \emph{local} hidden variable theories, which means that we are assuming we can assign variables like A to each qubit individually. One could also imagine non-local theories in which A is not carried by each qubit, but instead A is somehow shared across two or more qubits. The analysis in this section does not pertain to these more exotic hidden variable theories. In what follows, when we say ``hidden variable theories", we implicitly mean theories that are local.

~

A key thing about hidden variable theories is that the measurements on the circle and square qubits are independent of each other since there is no entanglement in these theories. This means, for example, that whenever we input a Bell pair \HiddenVarBellPair into a circuit comprised of single-qubit gates, \emph{we always get the same outcome}. The outcome for the circle qubit will be \WCircle or \BCircle depending on which of the four circuits we use and on the value of A, but the assumption is that it's always the same no matter how many times we repeat the same measurement starting from the same initial state. The same is of course true of the square qubit as well. This is fundamentally different from what happens in quantum mechanics where measurement outcomes are probabilistic, and it's ultimately what enables the Bell inequality experiment to tease out contradictory predictions from these two theories. 

~

To figure out what hidden variable theories predict for S, we need to first make some observations about the values of A contained in each group of Bell pairs. There should be Bell pairs with various values of A in each group, as otherwise every Bell pair within a group will produce the same measurement outcome, which is clearly not consistent with what we already know about measuring Bell pairs---we should see more than one outcome. We will assume that the values of A are distributed equally among the four groups. For example, if there are 50 Bell pairs in Group 1 that have A=3.7, then Group 2 also has 50 Bell pairs with A=3.7, as do Groups 3 and 4. Thus, the four groups are identical in terms of which A values they contain and how many Bell pairs possess each A value. So long as we have enough Bell pairs in each group, this is reasonable since we are assigning Bell pairs to groups randomly. We have no choice but to make these assignments randomly, since we don't know any of the A values---they are hidden to us after all. 

~

\begin{figure}
    \centering
    \includegraphics[width=0.8\columnwidth]{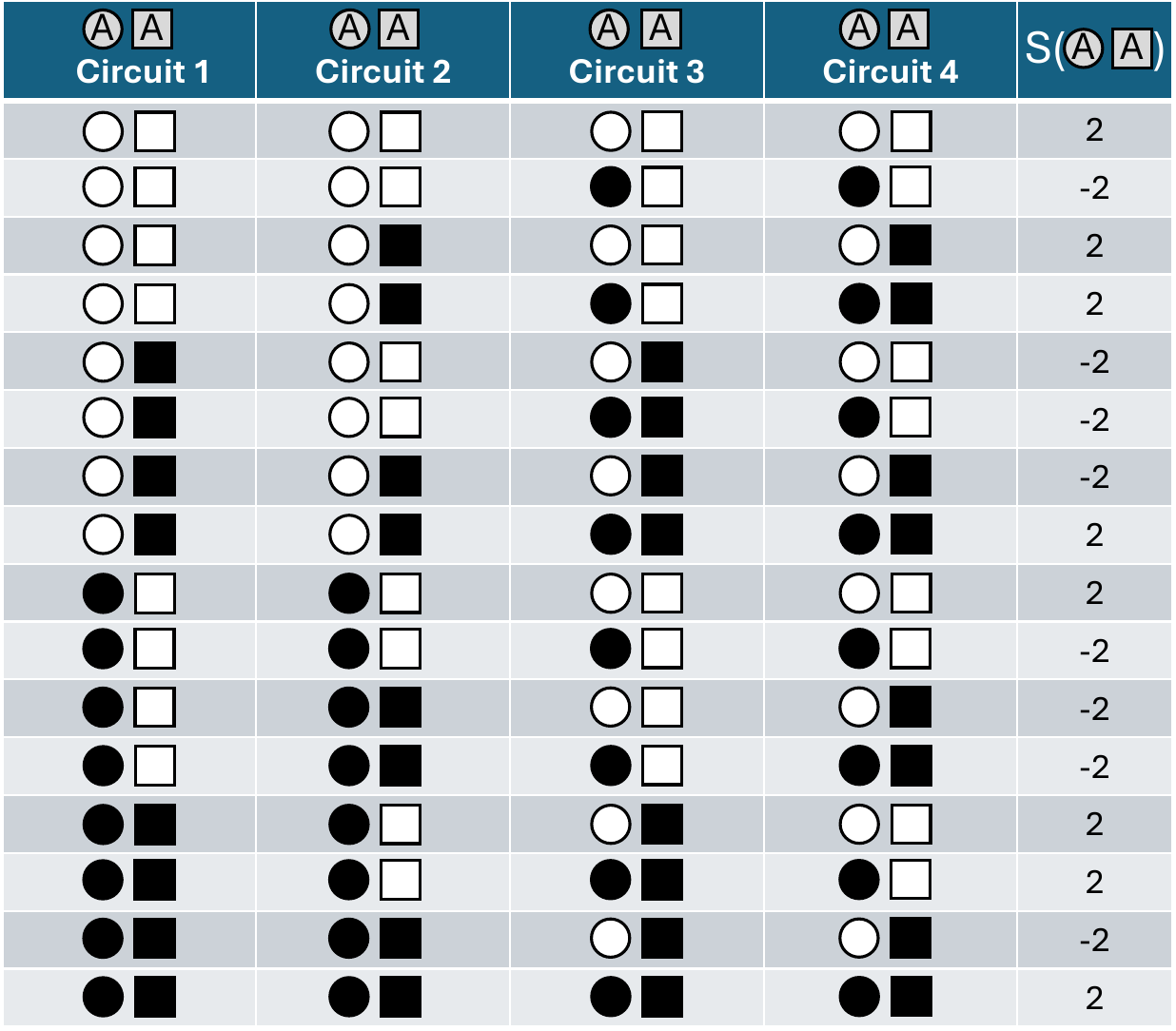}
    \caption{All the possible measurement outcomes when a two-qubit hidden variable state \HiddenVarBellPair is input into the four different circuits shown in Fig.~\ref{fig:Bell_inequality_circuits}. Each row shows one of the 16 possible sets of outcomes we can get. A particular hidden variable theory will realize one of these sets (i.e., one row of this table). Here, we are considering all possible hidden variable theories at the same time. Notice that the outcomes for the circle qubit are the same in the first two columns and in the last two columns, while the outcomes for the square qubit are the same in the first and third columns and in the second and fourth columns. This is a direct consequence of how measurements of hidden-variable states work---the same circuit/measurement on the same state always produces the same outcome. The final column shows the corresponding result for S---the quantity measured in the Bell inequality experiment given in Eq.~\eqref{eq:SfromParities}.}
    \label{fig:hidden_variable_table}
\end{figure}

Let's consider what we can get when we measure \HiddenVarBellPair after applying each of the four circuits shown in Fig.~\ref{fig:Bell_inequality_circuits}.  Since we don't know what A is or how it affects each measurement, the best we can do is to list all possible outcomes from these circuits. However, notice that the outcome for the circle qubit must be the same for Circuits 1 and 2, because in both circuits the circle qubit is simply measured. There is nothing probabilistic about hidden variable theories, so we must get the same output if the input state and circuit are the same. Similarly, the outcome for the circle qubit must be the same for Circuits 3 and 4. The same logic also dictates that the outcomes for the square qubit are the same for Circuits 1 and 3, and they are again the same for Circuits 2 and 4. All together, there are 16 different possible scenarios for the outcomes we get when we input \HiddenVarBellPair into the four circuits, and they are all shown in Fig.~\ref{fig:hidden_variable_table}. Any particular hidden variable theory will realize one of these scenarios (the measurement outcomes will be given by one of the rows in the table in Fig.~\ref{fig:hidden_variable_table}). Here, by listing all possible scenarios, we are simultaneously considering all possible hidden variable theories.

~

To find each value for \hbox{S(\HiddenVarBellPair\!\!)} in Fig.~\ref{fig:hidden_variable_table}, we use the fact that the probability for each outcome is either 1 or 0 since there is nothing probabilistic about hidden variable theories. For example, in the third row of Fig.~\ref{fig:hidden_variable_table}, the outcome for Circuit 1 is \hbox{\WWCircleSquare\!\!,} which means that \hbox{$P_1$(\WWCircleSquare)} $=1$ while \hbox{$P_1$(\WBCircleSquare)} = \hbox{$P_1$(\BWCircleSquare)} = \hbox{$P_1$(\BBCircleSquare)} = 0. Similarly, \hbox{$P_2$(\WBCircleSquare)} = 1 while \hbox{$P_2$(\WWCircleSquare)} = \hbox{$P_2$(\BWCircleSquare)} = \hbox{$P_2$(\BBCircleSquare)} = 0, and so on. Using Eq.~\eqref{eq:SfromParities}, this yields the result \hbox{S(\HiddenVarBellPair\!\!)} $=1+1+1-1=2$ shown in the third row of Fig.~\ref{fig:hidden_variable_table}.

~

To find the final result for S averaged over all Bell pairs, we need to average \hbox{S(\HiddenVarBellPair\!\!)} over all possible values of A.
The important thing to notice about the results for \hbox{S(\HiddenVarBellPair\!\!)} shown in Fig.~\ref{fig:hidden_variable_table} is that they are all 2 or $-$2. This means that if we average S(\HiddenVarBellPair\!\!) over all values of A contained in our million Bell pairs, then the result has to be between $-2$ and 2: 
\[
-2\le\frac{-2\times(\hbox{\# of Bell pairs with S $=-2$})+2\times(\hbox{\# of Bell pairs with S $=2$)}}{\hbox{total \# of Bell pairs}}\le2.
\]
One way to understand this inequality is to think about special cases: If all the Bell pairs have S $=-2$, then the average over all Bell pairs would be $-2$. Similarly, if they all have S $=2$, then the average would be 2. Also, if half the Bell pairs have S $=-2$ and half have S $=2$, then the average value of S would be 0. Unequal numbers of S $=-2$ and S $=2$ Bell pairs would yield an average between $-2$ and 2.
Thus, we have a concrete prediction that holds for all local hidden variable theories:
\begin{equation}\label{eq:prediction_from_hidden_variable_theories}
    -2\le \mathrm{S} \le 2 \qquad \qquad \hbox{(hidden variable theories)}
\end{equation}
This inequality is called a \emph{Bell inequality}.

\subsection{Prediction from quantum mechanics}

Now let's see what quantum mechanics predicts for the Bell inequality violation experiment. We therefore return to thinking about each Bell pair in terms of a mist like this: \hbox{\WWBBCircleSquare\!\!.}
Since each Bell pair has two qubits, there are only four possible measurement outcomes we can get when we measure both qubits: \hbox{\WWCircleSquare\!\!,} \hbox{\WBCircleSquare\!\!,} \hbox{\BWCircleSquare\!\!,} \hbox{\BBCircleSquare\!\!.} These are the only possible outcomes for each of the four groups of Bell pairs. What does change from group to group are the \emph{probabilities} of these outcomes. We can calculate these by applying the methods introduced in Chapter~\ref{ch:measurement}. We can then compute the value of S that quantum mechanics predicts using Eq.~\eqref{eq:SfromParities}. Let's work this out step by step in the following exercises.

~

\exercise\label{exercise:circuit1_probabilities} Suppose we input the state 
\WWBBCircleSquare into Circuit 1 from Fig.~\ref{fig:Bell_inequality_circuits}. Calculate the 4 different probabilities \hbox{$P_1$(\WWCircleSquare\!\!),} \hbox{$P_1$(\WBCircleSquare\!\!),} \hbox{$P_1$(\BWCircleSquare\!\!),} \hbox{$P_1$(\BBCircleSquare\!\!)} for the 4 different possible measurement outcomes.

~

\exercise Suppose we input the state 
\WWBBCircleSquare into Circuit 2 from Fig.~\ref{fig:Bell_inequality_circuits}. Calculate the 4 different probabilities \hbox{$P_2$(\WWCircleSquare\!\!),} \hbox{$P_2$(\WBCircleSquare\!\!),} \hbox{$P_2$(\BWCircleSquare\!\!),} \hbox{$P_2$(\BBCircleSquare\!\!)} for the 4 different possible measurement outcomes.

~

\exercise Suppose we input the state 
\WWBBCircleSquare into Circuit 3 from Fig.~\ref{fig:Bell_inequality_circuits}. Calculate the 4 different probabilities \hbox{$P_3$(\WWCircleSquare\!\!),} \hbox{$P_3$(\WBCircleSquare\!\!),} \hbox{$P_3$(\BWCircleSquare\!\!),} \hbox{$P_3$(\BBCircleSquare\!\!)} for the 4 different possible measurement outcomes.

~

\exercise\label{exercise:circuit4_probabilities} Suppose we input the state 
\WWBBCircleSquare into Circuit 4 from Fig.~\ref{fig:Bell_inequality_circuits}. Calculate the 4 different probabilities  \hbox{$P_4$(\WWCircleSquare\!\!),} \hbox{$P_4$(\WBCircleSquare\!\!),} \hbox{$P_4$(\BWCircleSquare\!\!),} \hbox{$P_4$(\BBCircleSquare\!\!)} for the 4 different possible measurement outcomes.

~

\exercise Using your results from Exercises~\ref{exercise:circuit1_probabilities} through \ref{exercise:circuit4_probabilities}, together with Eq.~\eqref{eq:SfromParities}, calculate S. How does your result compare to the prediction from hidden variable theories, Eq.~\eqref{eq:prediction_from_hidden_variable_theories}? Does it satisfy the inequality, or is Bell's inequality violated? 

~

You should have found in the last problem that quantum mechanics predicts S = 14/5 = 2.8. This violates Bell's inequality, Eq.~\eqref{eq:prediction_from_hidden_variable_theories}, and so no hidden variable theory can perfectly mimic quantum mechanics. If we perform Bell's inequality violation experiment in the laboratory, we can rule out either hidden variable theories or quantum mechanics (or both) as a correct description of Nature. This experiment has in fact been carried out several times, and the findings are always consistent with quantum mechanics, not hidden variable theories. Three of the people who first carried out these experiments, Alain Aspect, John F. Clauser and Anton Zeilinger, received the Nobel Prize in Physics in 2022.

~

\begin{figure}
    \centering
    \includegraphics[width=\linewidth]{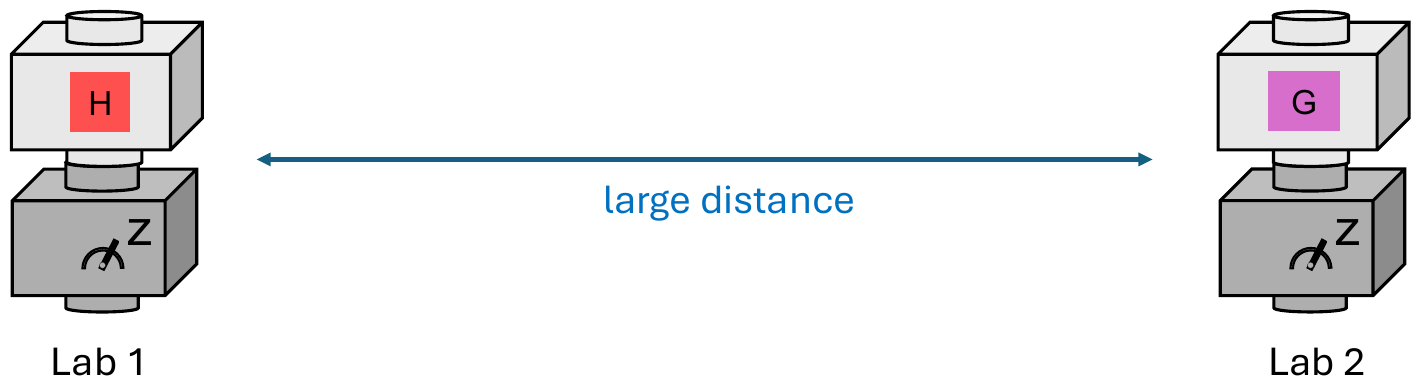}
    \caption{In actual Bell inequality experiments, the two qubits must be separated by a large distance and then measured to avoid potential loopholes.}
    \label{fig:long_distance_Bell_test}
\end{figure}
Note that there are many subtleties with the topic of hidden variable theories and their violations. There are many assumptions and possible objections to these assumptions. One possible objection is that the qubits somehow communicate via a physical interaction beyond what we account for with our gates. For example, in Fig.~\ref{fig:Bell_inequality_circuits} there might be a ``hidden two qubit gate" when the experiment is performed in the same laboratory. To close such ``loopholes" experimentalists have to take great care to avoid these possibilities. In this particular example, they would need to make the measurements on each qubit in two separate laboratories that are far from each other, far enough that signals (light) cannot travel to convey information or mediate interactions. Therefore we can imagine the setup of Fig.~\ref{fig:Bell_inequality_circuits} looking more like Fig.~\ref{fig:long_distance_Bell_test}, where the gates and measurements take place in geographically separated locations. Similar considerations arise in the context of quantum teleportation, as we will discuss in Chapter~\ref{ch:teleportation}.

\chapter{Measurement bases, orthogonality, and the no-cloning theorem}\label{ch:orthogonality}
\setcounter{ProblemNumber}{0}
\setcounter{ExerciseNumber}{0}

In the coming chapters, we will see that fundamentally quantum phenomena like superposition, measurement-induced state collapse, and entanglement are at the core of novel technologies like quantum cryptography and quantum computing. In order to understand how these applications work, we must first explore a few more foundational concepts in quantum mechanics. These include the concepts of measurements in different \emph{bases}, \emph{orthogonal} states, and a famous result called the \emph{no-cloning theorem}. We will see that the notion of orthogonal states plays a central role in quantum algorithms that we'll discuss in Chapters~\ref{ch:moneyortiger} and \ref{ch:findthegold}, while the concept of measurement bases and the no-cloning theorem will be important in Chapter~\ref{ch:qkd}, where we discuss quantum key distribution. In Chapter~\ref{ch:teleportation}, we will see how entanglement can be used to teleport unknown quantum states across large distances. We'll also see how measuring in different bases can shed light on the nature of entanglement itself.

\section{Measuring in different bases}

Suppose somebody hands you a qubit in state \PsiMist and tells you that \PsiMist is a classical, non-superposition state, but doesn't tell you which one. So the options are 
\begin{center}
\includegraphics[width=0.5\columnwidth]{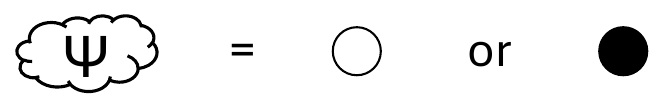}
\end{center}
How could you figure out which state it is? You could simply perform a measurement (i.e., input the qubit in the measurement box) and look at the outcome:
\begin{center}
\includegraphics[width=0.16\columnwidth]{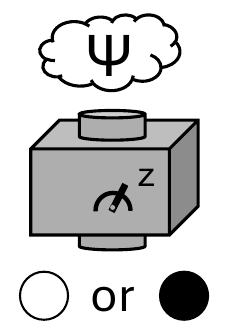}
\end{center}
Since the qubit is in a non-superposition state to begin with, the only two possibilities are white and black, and you know immediately from the measurement outcome what the state is. There is no state collapse here---the state is unaffected by the measurement.

\subsection{Z and X basis measurements}

Now instead suppose that you are told that \PsiMist is one of the two balanced superposition states:
\begin{center}
\includegraphics[width=0.7\columnwidth]{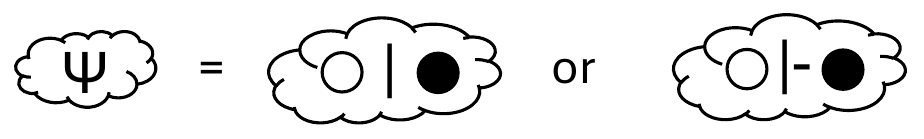}
\end{center}
How could you figure out which of the two states the qubit is in? Clearly, you don't want to simply measure the qubit, because that will collapse its state randomly to \WCircle or \hbox{\BCircle\!\!,} and you will not only have failed to learn what the original state was, you will have also ruined any possibility of ever finding out. A better tactic would be to first input the state into a Hadamard gate and then measure. As we saw back in Chapter~\ref{ch:superposition}, the Hadamard gate takes the states \WBCircle and \WmBCircle and turns them into the non-superposition states \WCircle and \hbox{\BCircle\!\!.} Therefore, if we first apply a Hadamard gate and then perform the measurement, we will get the state \WCircle or \BCircle depending on which superposition we started with:
\begin{center}
\includegraphics[width=0.5\columnwidth]{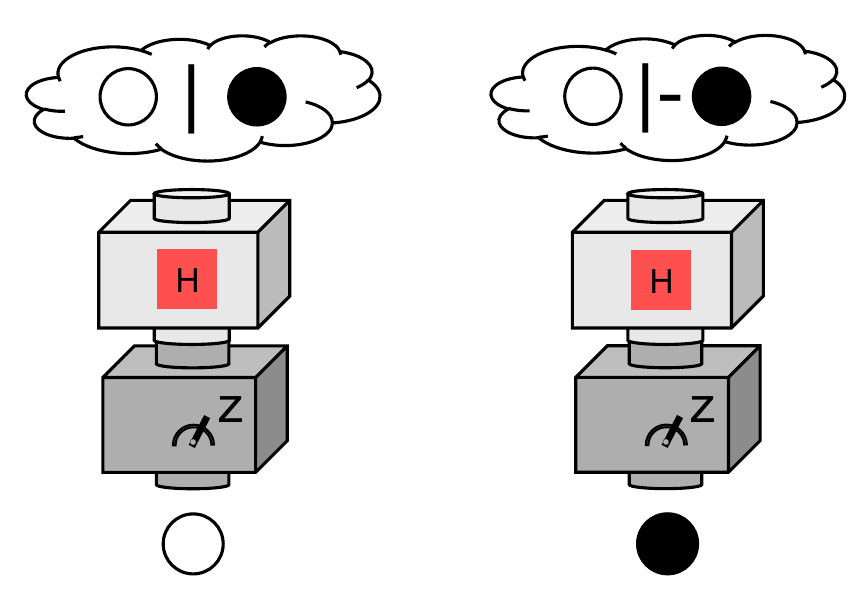}
\end{center}
In this way, the Hadamard gate allows us to learn which superposition we were given. However, notice that we still end up changing the state using this approach. Is there a way to learn which state we were given \emph{without} changing it? The answer is yes, because we can just apply a second Hadamard after the measurement to restore the qubit back to its original state (recall that the Hadamard is its own inverse):
\begin{center}
\includegraphics[width=0.5\columnwidth]{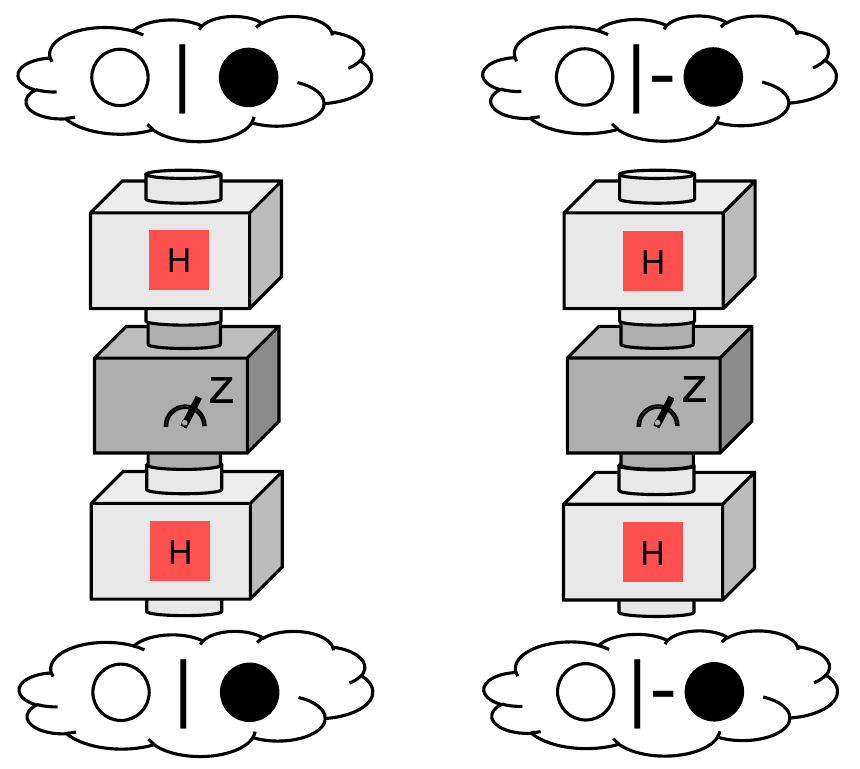}
\end{center}
Now we both learn the state and avoid changing it. Note that the measurement outcome is still a definite \WCircle or \BCircle\!\!, even though the final state is now a superposition.

~

\begin{figure}
    \centering
    \includegraphics[width=0.5\columnwidth]{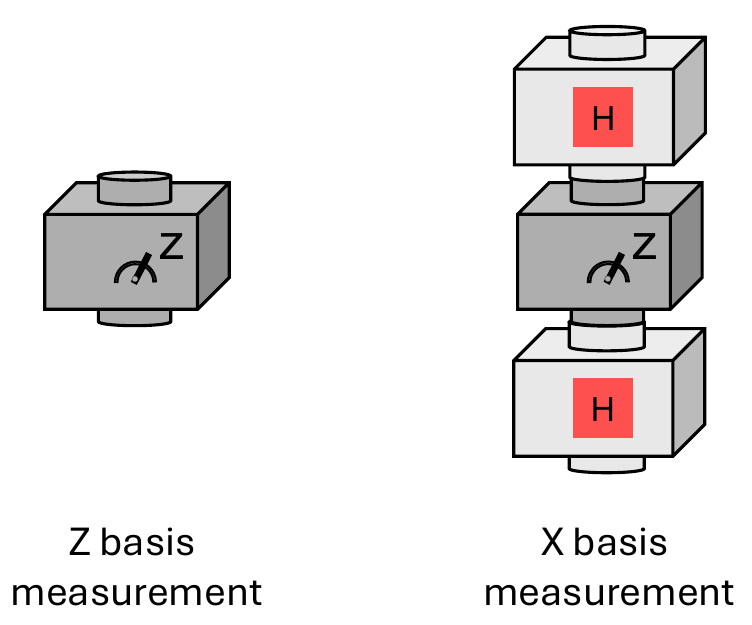}
    \caption{An ordinary measurement without any extra gates is called a Z basis measurement, while adding a Hadamard before and after the measurement is called an X basis measurement. While a Z basis measurement always outputs \WCircle or \BCircle (assuming a circle qubit is input), an X basis measurement always outputs \WBCircle or \hbox{\WmBCircle\!\!.}}
    \label{fig:ZandXmeasurements}
\end{figure}

This technique of adding a gate and its inverse before and after the measurement is called \emph{changing the measurement basis}. In the particular case where the gate we are adding is the Hadamard, we call this a measurement in the X basis. And when we want to clarify that we are doing an ordinary measurement without any extra gates, we say that we are measuring in the Z basis. Notice that while a Z basis measurement always outputs \WCircle or \BCircle (assuming we input a circle qubit), an X basis measurement always outputs either \WBCircle or \hbox{\WmBCircle\!\!.} This is because the measurement in the middle outputs \WCircle or \hbox{\BCircle\!\!,} but then the second Hadamard converts this to \WBCircle or \hbox{\WmBCircle\!\!.} This is summarized in Fig.~\ref{fig:ZandXmeasurements}.

\subsection{Comparing different states to each other}

The above examples where we know that a given state can only be one of two possibilities, and we need to perform a Z or X basis measurement to figure out which one, are rather contrived. We assumed we somehow already knew a lot of information about the unknown state. What do Z or X measurements tell us about states more generally, particularly when we don't know anything about them?

~

To answer this question, let's think more about the Z basis measurement first. Suppose we measure an imbalanced superposition state, for example:
\begin{center}
\includegraphics[width=0.35\columnwidth]{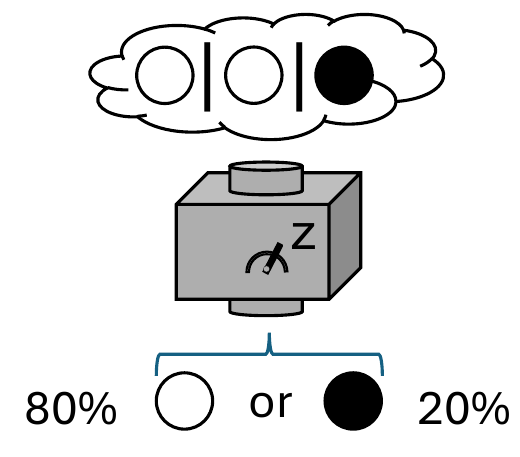}
\end{center}
This time we collapse the state, and we know that there is an 80\% chance we'll measure \WCircle and a 20\% chance we'll measure \BCircle for this state. In addition to telling us what to expect when we do a measurement, we can also think about these probabilities as telling us something about the relationship between the input state and the two possible output states. There is a sense in which \WWBCircle is ``closer" to the state \WCircle than to \hbox{\BCircle\!\!.} We could even say that \WWBCircle consists of 80\% \WCircle and 20\% \hbox{\BCircle\!\!.} Clearly, the more copies of one color versus the other a state has, the closer the state will be to the corresponding non-superposition state. For example, consider this state:
\begin{center}
\includegraphics[width=0.4\columnwidth]{figures/W-B-B-B-B_circle.pdf}
\end{center}
for which the probability of measuring \BCircle is approximately 94\% (check this!), and so there is a sense in which this state is very close to the state \hbox{\BCircle\!\!.} On the other hand, an equal-superposition state like \WBCircle could be described as being ``halfway" between \WCircle and \hbox{\BCircle\!\!.}

~

This way of viewing measurements as telling us something about how different states relate to each other extends to other measurement bases as well. Let's again consider the state \hbox{\WWBCircle\!\!,} but now perform an X basis measurement on it:
\begin{center}
\includegraphics[width=0.6\columnwidth]{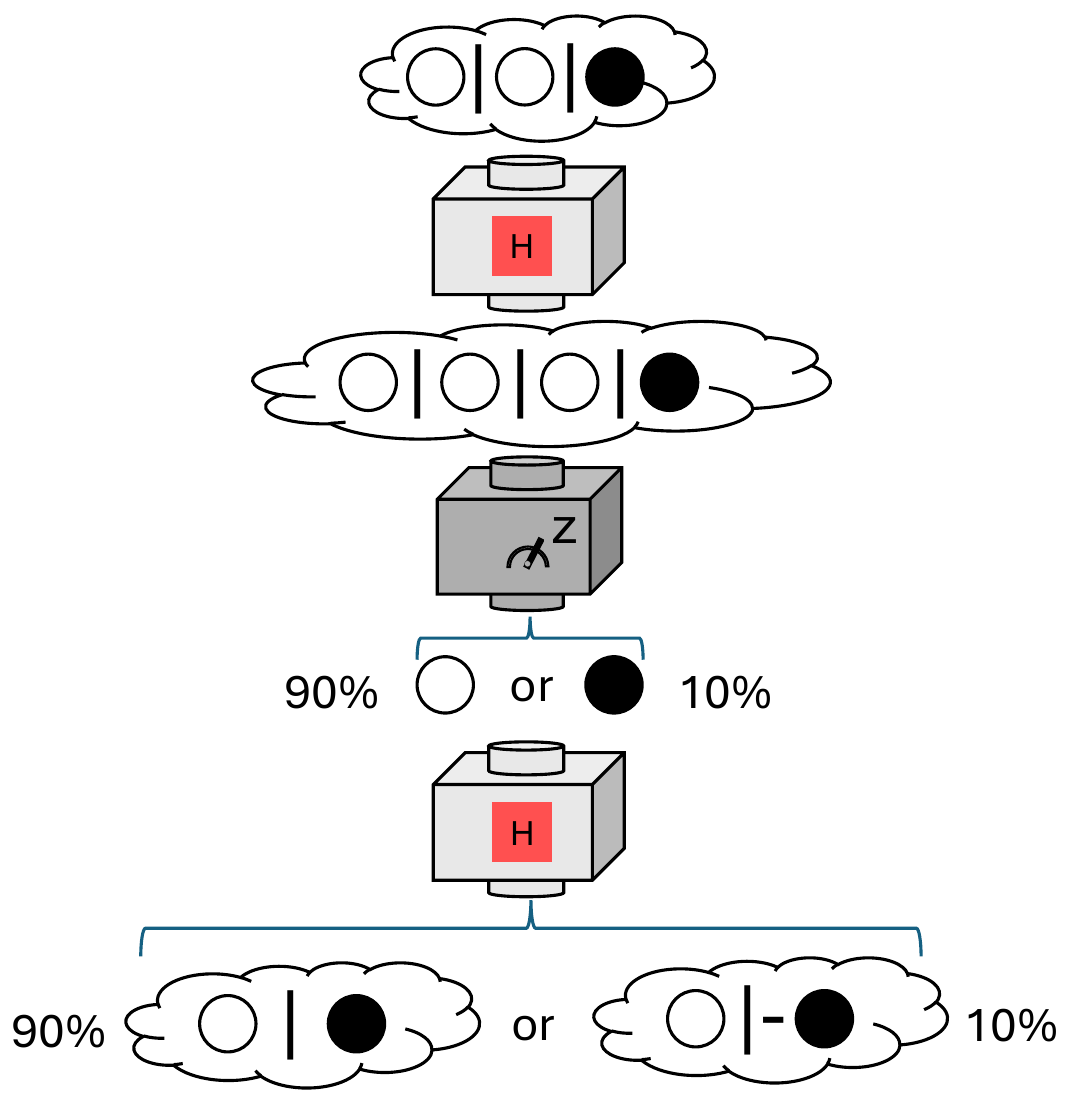}
\end{center}
Since X basis measurements always output either \WBCircle or \hbox{\WmBCircle\!\!,} we can think of the probabilities of the two outcomes as telling us how much of each is contained within the input state we are measuring. For this example, we see that we can view the state \WWBCircle as consisting of 90\%  \WBCircle and 10\%  \hbox{\WmBCircle\!\!.} In this sense, \WWBCircle is very similar to \WBCircle but very different from \hbox{\WmBCircle\!\!.} So whereas previously we saw that Z basis measurements tell us something about the relationship between the input state and the non-superposition states \WCircle and \hbox{\BCircle\!\!,} here we see that the X basis measurement tells us about the relationship between the input state and the two balanced superposition states \WBCircle and \hbox{\WmBCircle\!\!.} Measurements in bases other than Z or X would similarly tell us about how close the input state is to the states associated with that basis.

~

\exercise
Which of the following states is closest to \hbox{\WBCircle\!\!?} Which state is closest to \hbox{\WmBCircle\!\!?}
\begin{center}
\includegraphics[width=0.4\columnwidth]{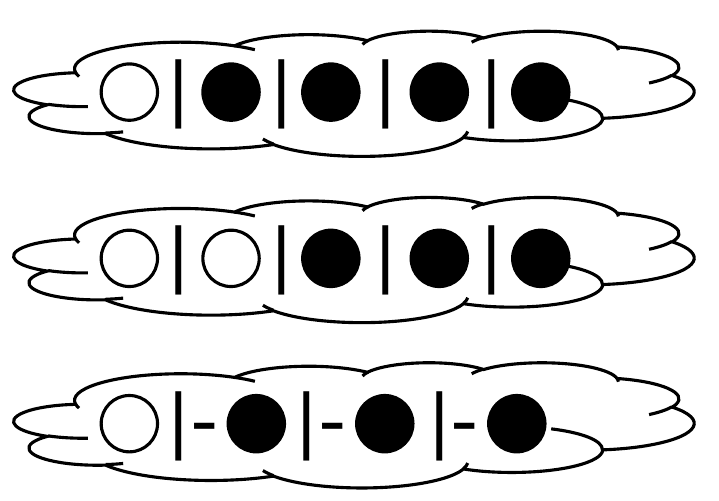}
\end{center}

~

\section{Orthogonal states are distinguishable}

\begin{figure}
    \centering
    \includegraphics[width=0.2\linewidth]{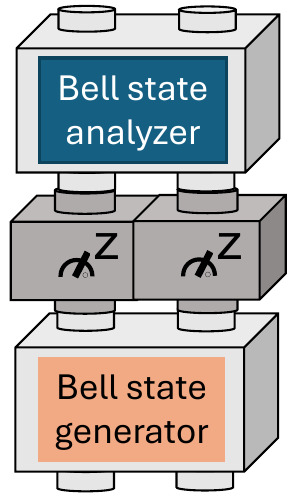}
    \caption{The circuit for a Bell state measurement. If one of the four Bell states is input into the circuit, then the measurements will yield \hbox{\WWCircleSquare\!\!,} \hbox{\WBCircleSquare\!\!,} \hbox{\BWCircleSquare\!\!,} or \hbox{\BBCircleSquare\!\!,} depending on which Bell state it is. The Bell state generator is included to restore the original Bell state. Thus, the circuit distinguishes between the four Bell states without disturbing them.}
    \label{fig:Bell_state_measurement}
\end{figure}

In the previous section, we saw that if we are given a qubit in state \PsiMist and know that \PsiMist has to be either \WCircle or \hbox{\BCircle\!\!,} then we can perform a Z basis measurement to find out which state the qubit is in without changing the state. Similarly, we saw that if \PsiMist is restricted to being either \WBCircle or \hbox{\WmBCircle\!\!,} then we can find out which one by doing an X basis measurement. This idea of distinguishing states is something that we also encountered in Chapter~\ref{ch:entanglement} in the context of Bell states. There, we saw that we could build a circuit called the Bell state analyzer that allows us to distinguish all four Bell states. If we want to know which Bell state we have, we can feed the state into this circuit and then measure the two output qubits (see Fig.~\ref{fig:Bell_state_analyzer}). From the output colors, we can immediately tell with 100\% certainty which Bell state we input. When we discussed this back in Chapter~\ref{ch:entanglement}, we didn't worry about keeping the original state intact. We could easily do this by including a Bell state generator circuit (the inverse of the Bell state analyzer) after the measurement (see Fig.~\ref{fig:Bell_state_generator}). With this addition, the resulting circuit is called a \emph{Bell basis measurement} or more simply, a \emph{Bell measurement}. The full circuit is depicted in Fig.~\ref{fig:Bell_state_measurement}.

~

Given these examples, a natural question to ask is how do we know when there exists a circuit that allows us to perfectly distinguish between quantum states? The answer to this question is related to what we discussed at the end of the previous section above, namely this idea of how close two states are to each other. We will see that two states can be perfectly distinguished only if they are \emph{as different from each other as possible}, or in other words, when the two states are \emph{orthogonal}. More precisely, \PsiOneMist is orthogonal to \PsiTwoMist if there exists a measurement basis such that if we input \hbox{\PsiOneMist\!\!,} there is a 0\% probability it outputs \hbox{\PsiTwoMist\!\!.}

\subsection{Examples of orthogonal states}

Let's look at some states that are orthogonal to non-superposition states. We can find these by considering Z basis measurements.
The two single-qubit non-superposition states, \WCircle and \hbox{\BCircle\!\!,} are as different from each other as possible, in the sense that if a Z-measurement has outcome \WCircle with 100\% probability, then the probability of outcome \BCircle is zero, and vice-versa. We can therefore say that these two states are orthogonal:
\begin{center}
\includegraphics[width=0.5\columnwidth]{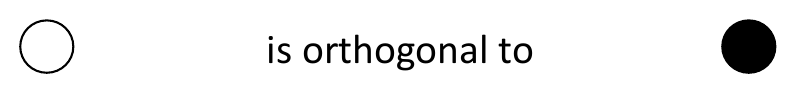}
\end{center}
In fact, any two distinct non-superposition states are orthogonal. For example,
\begin{center}
\includegraphics[width=0.55\columnwidth]{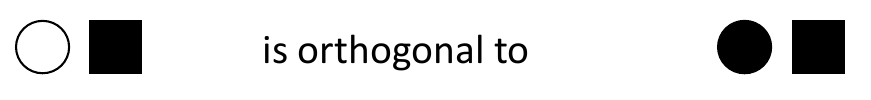}
\end{center}
We can also see that for a single qubit, no superposition state can be orthogonal to a non-superposition state, since a Z basis measurement on any superposition will by definition yield either ``white" or ``black" with some nonzero probability. If we have more than one qubit, though, then we can easily have superposition states that are orthogonal to non-superposition states. An example is this state:
\begin{center}
\includegraphics[width=0.5\columnwidth]{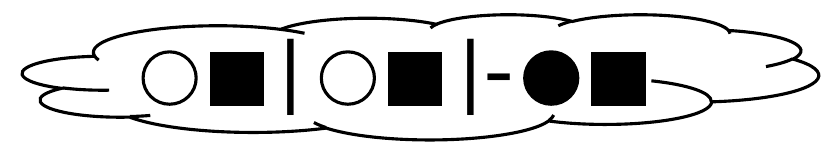}
\end{center}
If we measure both qubits in the Z basis, we see that the probabilities of getting \WWCircleSquare or \BWCircleSquare are both zero, so both of these non-superposition states are orthogonal to the above superposition.

~

Two superposition states can also be orthogonal. For example, we saw above that an X basis measurement on \WBCircle produces an output that is 100\% \WBCircle and 0\% the other balanced superposition state \hbox{\WmBCircle\!\!.}
Thus, these two states are as different as possible, i.e., orthogonal. \WBCircle is in fact the only state that is orthogonal to \hbox{\WmBCircle\!\!,} and vice-versa. This is because the Hadamard gate inside the X basis measurement will only take balanced superposition states to non-superposition states. If we input an imbalanced superposition into the Hadamard, it will output another superposition state, and thus the X basis measurement will yield both ``white" and ``black" outcomes with nonzero probabilities for each.

\subsection{Checking if two states are orthogonal}

How do we check whether more complicated states are orthogonal to each other? So far, we know how to compare an arbitrary single-qubit state \PsiMist to non-superposition states like \WCircle or \BCircle (using Z basis measurements) or to the equal-superposition states \WBCircle and \WmBCircle (using X basis measurements). But what if we want to compare two arbitrary states with each other? For example, what if we want to know whether these two states are orthogonal?
\begin{center}
\includegraphics[width=0.7\columnwidth]{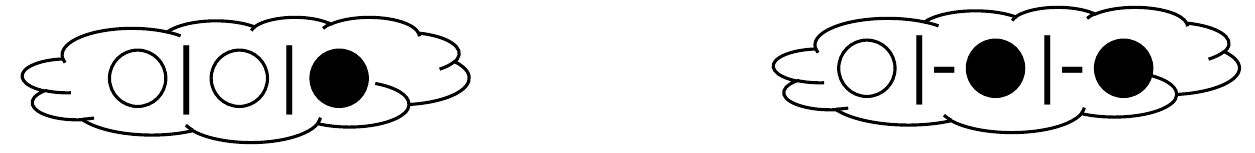}
\end{center}

To answer this, we could try to construct a measurement in a new basis associated with one of these two states, say the one on the left. This would require finding a circuit that converts this state into a non-superposition state (as well as the inverse of this circuit). However, it's not easy to see how to find such a circuit. (If you worked through Chapter~\ref{ch:Bell_inequality}, then you might see how to find the right circuit in this case, but circuits for more general states require gates we haven't introduced yet.) Fortunately, there exists a mathematical shortcut to figure out if two states are orthogonal that does not require us to think about measurements in weird bases. Let's see how this works.

~

To check whether two given states are orthogonal, do the following. For each state, count how many times each configuration appears in it, including zeros for any configuration that is absent. If some configurations have a minus sign, include this sign in front of the respective configuration count. For example, suppose we have the two-qubit state
\begin{center}
\includegraphics[width=0.5\columnwidth]{figures/two_qubit_orthogonality_example.pdf}
\end{center}
Then we would write down $0,2,0,-1$, because there are zero \WWCircleSquare configurations, two \WBCircleSquare configurations, zero \BWCircleSquare configurations, and one \BBCircleSquare configuration (which has a minus sign). We need to write down a number for each possible configuration (i.e., non-superposition state) for that number of qubits. For one-qubit states we need to list two numbers, for two-qubit states we need four numbers, for three-qubit states we need eight numbers, etc. We write down this list of numbers for both states. We then multiply the numbers from each list that correspond to the same configuration; we do this for all the configurations and then add up the results. If the final sum is zero, then the two states are orthogonal. If the sum is nonzero, they are not orthogonal, and it is impossible to find a circuit that distinguishes the two states. 

~

For example, suppose we want to check if the above two-qubit state is orthogonal to this other state:
\begin{center}
\includegraphics[width=0.43\columnwidth]{figures/WW-WB-mBB_circle_square.pdf}
\end{center}
The configuration count for this state is $1,1,0,-1$. Following the above recipe, we multiply pairs of numbers from each list and add up the results:
\[
0\times 1+2\times 1+0\times0+(-1)\times(-1)=3\;.
\]
Therefore, we see that these two states are \emph{not} orthogonal to each other and therefore cannot be distinguished.

~

To stay organized during such calculations, it can be helpful to use a table, analogously to what we do for probability calculations. Here's an example for the two two-qubit states we analyzed above:
\begin{center}
    \includegraphics[width=0.6\columnwidth]{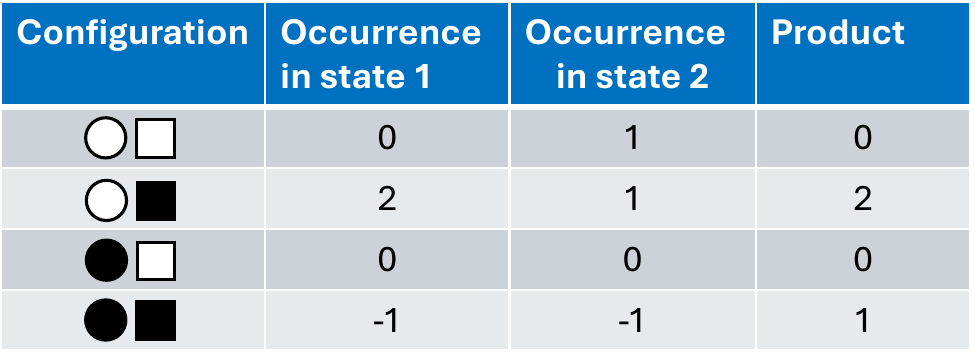}
\end{center}
Summing the entries in the last column yields 3, just as we found above, which again indicates that these two states are not orthogonal.

~

\exercise Consider this two-qubit state:
\begin{center}
\includegraphics[width=0.42\columnwidth]{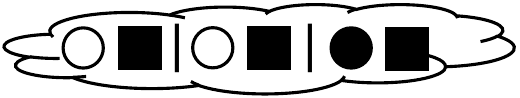}
\end{center}
Determine whether it is orthogonal to each of the two two-qubit states above.

~
\newpage
\exercise Are these two states orthogonal?
\begin{center}
\includegraphics[width=0.27\columnwidth]{figures/W-W-B_circle.pdf}\hspace{1cm}\includegraphics[width=0.3\columnwidth]{figures/W-mB-mB_circle.pdf}
\end{center}

\begin{figure}
    \centering
    \includegraphics[width=0.6\columnwidth]{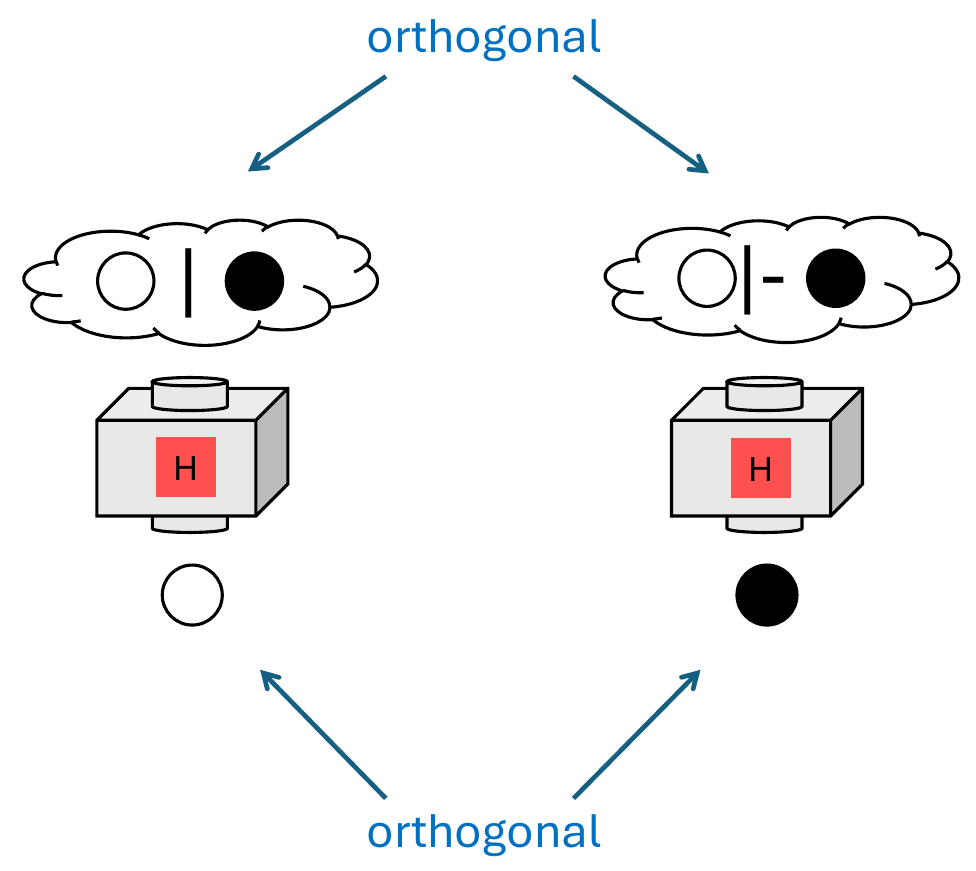}
    \caption{The orthogonality of two states is always preserved by a quantum circuit. Here, we illustrate this with the simple example of a circuit consisting of only a Hadamard gate. If two input states are orthogonal, then so are the output states.}
    \label{fig:Hadamard_preserves_orthogonality}
\end{figure}

\subsection{Connection between orthogonality and distinguishability}

Let's come back to the statement we made at the beginning of this section, where we said that orthogonal states are always distinguishable (and conversely distinguishable states are always orthogonal). 
The reason for this is because quantum circuits always preserve the orthogonality of states. This idea is illustrated for the simple case of a circuit consisting of only the Hadamard box in Fig.~\ref{fig:Hadamard_preserves_orthogonality}. Thus, if two states
are orthogonal, and we find a circuit that converts one of them to a non-superposition state, the same circuit must convert the other into something orthogonal to this non-superposition state. A measurement can then perfectly distinguish between these two states. Conversely, two states \PsiOneMist and \PsiTwoMist can only be distinguished if we can find a basis to measure them in such that all the possible outcomes from \PsiOneMist are distinct from all the possible outcomes from \hbox{\PsiTwoMist\!\!.} The only way this can happen is if the states just before the measurement (e.g., after the first Hadamard in the case of an X basis measurement) are orthogonal, which implies that \PsiOneMist and \PsiTwoMist are also orthogonal (since circuits preserve orthogonality).  

~

\exercise Determine whether the states can be distinguished in each case. If yes, find a circuit that can be used to distinguish them.

\noindent Case (i)
\begin{center}
\includegraphics[width=0.23\columnwidth]{figures/WW-BB_circle_square.pdf}\hspace{0.2cm}
\includegraphics[width=0.23\columnwidth]{figures/WW-mBB_circle_square.pdf}\hspace{0.2cm}
\includegraphics[width=0.23\columnwidth]{figures/WB-BW_circle_square.pdf}\hspace{0.2cm}
\includegraphics[width=0.23\columnwidth]{figures/WB-mBW_circle_square.pdf}
\end{center}
\noindent Case (ii)
\begin{center}
\includegraphics[width=0.4\columnwidth]{figures/WWW-BBB_circle_square_triangle.pdf}\hspace{0.5cm}
\includegraphics[width=0.4\columnwidth]{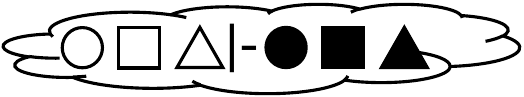}
\end{center}
\noindent Case (iii)
\begin{center}
\includegraphics[width=0.2\columnwidth]{figures/W-mB_circle.pdf}\hspace{1cm}
\includegraphics[width=0.25\columnwidth]{figures/W-B-B_circle.pdf}
\end{center}

~

\exercise Consider the G gate defined in Chapter~\ref{ch:Bell_inequality}. Confirm that the two superposition states output by the G gate when non-superposition states are the input are orthogonal.

\subsection{Basis of states}

If we have sufficiently many mutually orthogonal states, we say they form a set of \emph{basis states}, or more simply a \emph{basis}. The simplest example of a basis are the non-superposition states. For a single qubit, there are of course two such states, \WCircle and \hbox{\BCircle\!\!,} while for two qubits we have the four states \hbox{\WWCircleSquare\!\!,} \hbox{\WBCircleSquare\!\!,} \hbox{\BWCircleSquare\!\!,} \hbox{\BBCircleSquare\!\!.} The key point is that we can fully describe an arbitrary state in terms of its relation to each of the basis states. This is clearly the case for the non-superposition basis, since we express all superposition states in terms of a collection of configurations, each of which is just a non-superposition state. We can also form bases from superposition states that are all mutually orthogonal; the number of states we need to form such a basis is the same as for non-superposition states: for one qubit we need two states, for two qubits we need four states, for three qubits we need eight states, etc. An example of a basis of superposition states for a single qubit are the balanced superposition states \WBCircle and \hbox{\WmBCircle\!\!,}
while an example for two qubits are the Bell states:
\begin{center}
\includegraphics[width=0.23\columnwidth]{figures/WW-BB_circle_square.pdf}\hspace{0.2cm}
\includegraphics[width=0.23\columnwidth]{figures/WW-mBB_circle_square.pdf}\hspace{0.2cm}
\includegraphics[width=0.23\columnwidth]{figures/WB-BW_circle_square.pdf}\hspace{0.2cm}
\includegraphics[width=0.23\columnwidth]{figures/WB-mBW_circle_square.pdf}
\end{center}
In the single-qubit basis example above, we can use an X basis measurement to characterize an arbitrary single-qubit state in terms of these basis states. Similarly, we can describe an arbitrary two-qubit state by using a Bell basis measurement to characterize how close it is to each of the four Bell states.

~

\exercise
Are the following pairs of states orthogonal? If yes, find (a) a circuit to distinguish them
and (b) additional orthogonal states to form a complete basis for the given number of qubits.\\
\noindent Case (i)
\begin{center}
\includegraphics[width=0.45\columnwidth]{figures/WW-WB-BW-mBB_circle_square.pdf}\hspace{0.7cm}
\includegraphics[width=0.45\columnwidth]{figures/WW-WB-mBW-BB_circle_square.pdf}
\end{center}
\noindent Case (ii)
\begin{center}
\includegraphics[width=0.45\columnwidth]{figures/WW-WB-mBW-mBB_circle_square.pdf}\hspace{0.7cm}
\includegraphics[width=0.45\columnwidth]{figures/WW-mWB-mBW-BB_circle_square.pdf}
\end{center}

\section{No-cloning theorem}

\begin{figure}
\centering
\includegraphics[width=0.25\columnwidth]{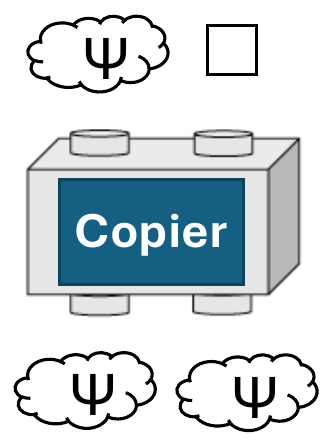}\caption{The definition of the quantum copy machine. This gate copies an unknown state \hbox{\PsiMist\!\!.}}\label{fig:quantum_copier}
\end{figure}

An important fact about quantum mechanics is that \emph{it is not possible to copy unknown quantum states}. If someone hands you a qubit in an unknown state \PsiMist and you want to copy that state onto your own qubit, there's no way for you to do that. To see that this is impossible, let's think about what a quantum copy machine might look like. It should be a quantum gate that takes in a qubit in an arbitrary state \PsiMist and outputs two qubits that are both in state \hbox{\PsiMist\!\!.} Like a regular copy machine that takes as input both the document you want to copy and a blank piece of paper onto which the copy will be printed, our quantum copy machine should take two input qubits: one with the state \PsiMist that we want to copy, and the other serving as a ``blank" qubit onto which a copy of \PsiMist can be written. The ``Copier" gate would then look like what is shown in Fig.~\ref{fig:quantum_copier}. Here, our ``blank" qubit (the square) is prepared in \hbox{\WSquare\!\!.} This choice of state is arbitrary---any other choice would also lead to the same conclusions we are about to reach.

~

If \PsiMist is a non-superposition state, then we immediately find the following two input/output rules for the Copier box:
\begin{center}
\includegraphics[width=0.8\columnwidth]{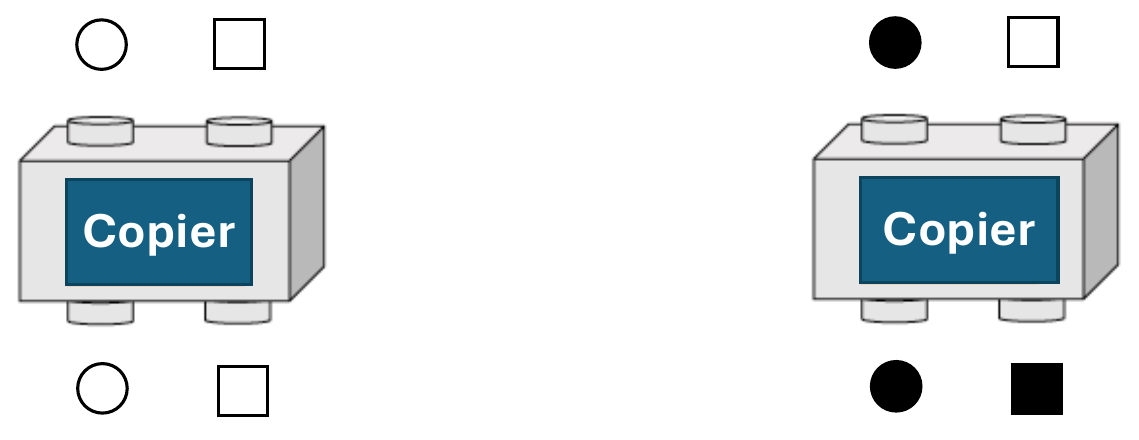}
\end{center}
We can also try copying the state \hbox{\WBCircle\!\!,} in which case Fig.~\ref{fig:quantum_copier} tells us we should have
\begin{center}
\includegraphics[width=0.4\columnwidth]{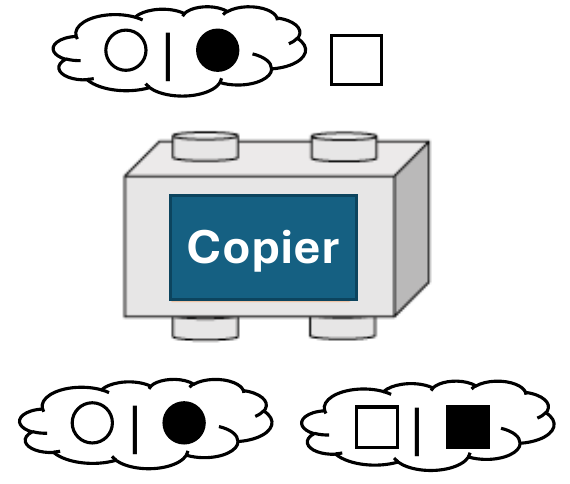}
\end{center}
However, something is wrong here. If we use our rules for passing superpositions through gates together with the input/output rules for non-superposition states we wrote above, we would instead obtain this result:
\begin{center}
\includegraphics[width=0.4\columnwidth]{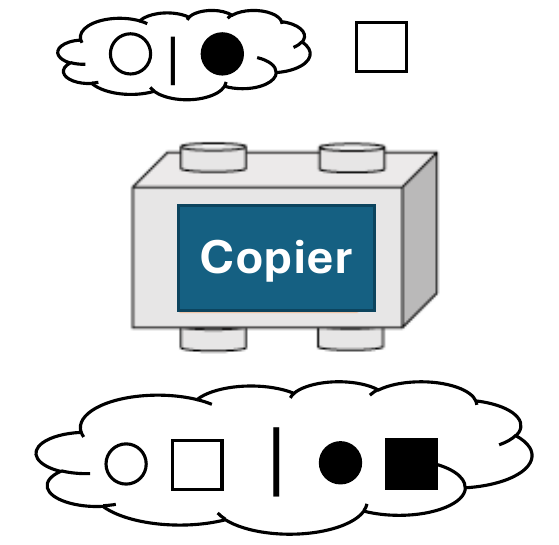}
\end{center}
We end up getting two different outputs for the same input, which doesn't make any sense. What we are seeing is that the quantum copy machine we defined in Fig.~\ref{fig:quantum_copier} violates the rules of quantum mechanics. Therefore, this gate cannot exist, and it isn't possible to copy unknown quantum states. This is called the \emph{no-cloning theorem}. It is not only a very interesting feature of quantum mechanics, it is also a foundation for devising new methods of communication that are fundamentally immune to eavesdroppers and hackers, as we discuss in the next chapter.
\chapter{Quantum key distribution}
\label{ch:qkd}
\setcounter{ProblemNumber}{0}
\setcounter{ExerciseNumber}{0}

In this chapter, we will see how quantum mechanics can enable two people in remote locations to construct a secret key (i.e., a string of 0's and 1's) that only they know. Thanks to measurement-induced state collapse and the no-cloning theorem, they can check if someone is trying to intercept the key as they create it by sending a series of qubits prepared in different quantum states. Once they successfully create their secret key and are reasonably certain nobody else also knows it, they can use it to encrypt secret messages and then safely send them to each other over the internet.

\section{Background: Cryptography and key distribution}

The basic idea in cryptography is to encode a message in such a way that the resulting ``ciphertext" (i.e., encoded message) looks like random gibberish. This is usually done using an encryption \emph{key}, which is a recipe for converting ordinary, readable text into ciphertext or vice-versa. Similarly, we can (and do!) use keys to encode data like credit card numbers when we make online purchases to prevent bad actors from stealing them. Only holders of the key should be able to decode the message or data.

~

An example of a very simple encryption scheme for encoding text messages would be to just shift every letter of the alphabet by one step. In other words, we would use the following key: A$\to$B, B$\to$C, ..., Z$\to$A. Suppose we use this key to create the ciphertext RVBOUVN. Can you tell what the original message was? Without the key this might seem challenging, but using the (reverse) key, we can easily decode the message: R$\to$Q, V$\to$U, B$\to$A, O$\to$N, U$\to$T, V$\to$U, N$\to$M. Of course, this is not a very good key. Somebody could probably guess it without too much difficulty. More generally, keys that simply map each letter to some other letter in the alphabet don't work well because in every language, some letters get used more frequently than others, and so one could write a simple computer program to count how many times each letter appears in your message to figure out what each letter actually stands for (at least if the message is long enough).

~

So then how do we construct good encryption keys? Well first of all, if the key is generated randomly, then it's unlikely somebody could guess it. This is even more unlikely if we make the key as long as the message or data we want to encrypt. This would mean that each \emph{instance} of each character is mapped to something else, e.g., not every instance of `A' in the encrypted message maps to the same letter. This essentially removes any patterns from the encrypted message, making analyses like the frequency of letter occurrences useless. 

~

We can also think about data in the form of a bit string, i.e., a string of 0's and 1's. For example, suppose you want to secretly send the number 77 to your friend. In binary, this is represented by the 7-bit number 1001101. A simple but secure way to encode this is to generate a random binary key of seven digits, say 1010111, and then add this to your message in bit-wise fashion: 
\begin{equation}
\underbrace{1001101}_{\mathrm{message}}\;+\;\underbrace{1010111}_{\mathrm{random\; key}}\;\;=\underbrace{0011010}_{\mathrm{encoded\; message}}\;.\label{eq:encoding_string}
\end{equation}
Because the key is random, so is the encoded data. Only people who know the key can decrypt this message, which they can do by adding the key to the encrypted message: 
\begin{equation}
\underbrace{0011010}_{\mathrm{encoded\; message}}+\;\;\underbrace{1010111}_{\mathrm{random\; key}}\;\;=\underbrace{1001101}_{\mathrm{decoded\; message}}\to\;\;77\;.\label{eq:decoding_string}
\end{equation}
Finally, if we use a brand new random key for each message we want to send (i.e., use a ``one-time pad"), then an eavesdropper has no hope of ever cracking the code. In fact, there exist mathematical proofs of this statement.

~

It's important to note that in the analysis of the previous paragraph, we are not performing a proper addition of two numbers expressed in binary, because we are not carrying or regrouping digits. In proper binary addition, the equation $1+1=2$ becomes $01+01=10$, where a 1 is carried over from the right to the left digit, as we saw in Chapter~\ref{ch:classical}. This is not the sort of addition we are doing here. Instead, we are using bit-wise addition, in which we ignore all carries so that, e.g., $01+01=00$. Bit-wise binary addition is much easier to perform than ordinary binary addition, since we can directly add the corresponding digits, keeping in mind the rule $1+1\to0$. Although it isn't proper addition, it's very useful for encryption tasks that use a fixed number of binary digits. For example, one useful property is that if we bit-wise add any binary string with itself, the result is always the all-zeros string. This is why the same random key both encodes and decodes information, as we saw in Eqs.~\ref{eq:encoding_string} and \ref{eq:decoding_string}.

~

This one-time pad encryption scheme sounds great, but how do we create these keys, and how do we get them into the hands of the people who should have them while making sure bad actors don't get ahold of them as well? This is the goal of quantum key distribution.

\section{Quantum key distribution: BB84 protocol}

There exist many different methods for using quantum mechanics to safely distribute random keys between people who want to exchange secret messages. Here, we will focus on the first such method that was invented, which is called BB84. It's named after the two individuals who came up with it, Charles Bennett and Gilles Brassard, in 1984. Like most quantum key distribution protocols, it produces keys that are random strings of 0's and 1's.

\begin{figure}
    \centering
    \includegraphics[width=\columnwidth]{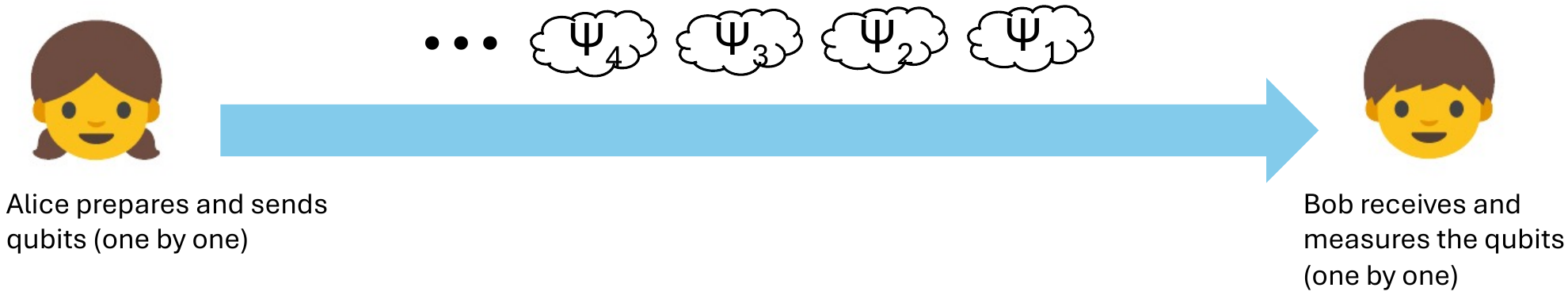}
    \caption{The BB84 protocol by which Alice and Bob establish a secret key. Alice sends qubits to Bob, who then measures them. Alice randomly prepares each qubit in one of four possible states (see Fig.~\ref{fig:Alices_states_BB84}). Bob randomly measures each qubit in the X or Z basis.}
    \label{fig:BB84_cartoon}
\end{figure}

~

Suppose there are two people, Alice and Bob, who want to share a secret key. They are far away from each other, perhaps on different continents. Suppose further that they have the ability to send qubits to each other, and they can also communicate with each other over the internet. In BB84, Alice sends Bob a series of qubits, and Bob measures these qubits in different bases (see Fig.~\ref{fig:BB84_cartoon}).

\begin{figure}
    \centering
    \includegraphics[width=0.7\columnwidth]{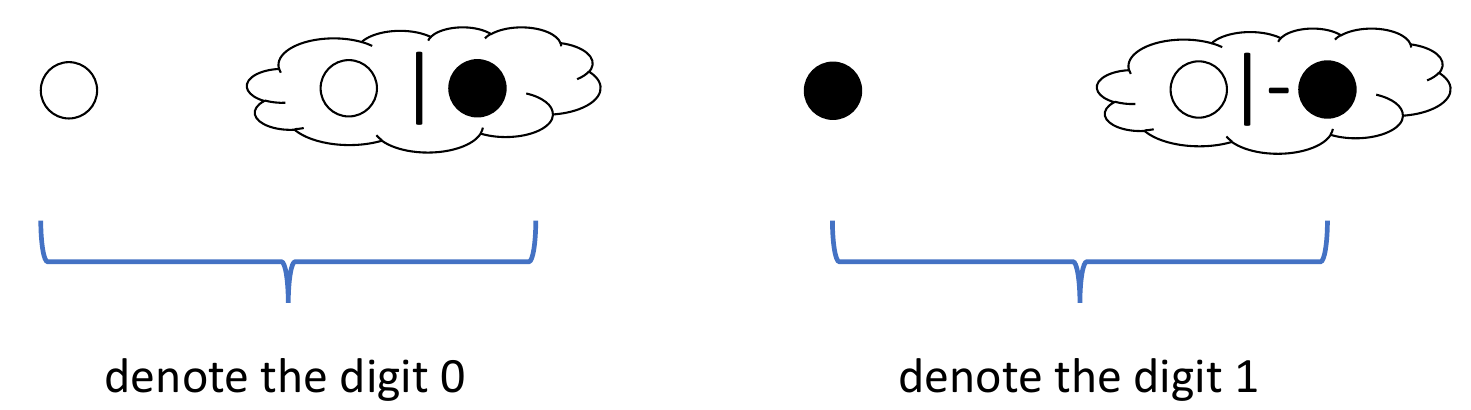}
    \caption{The four possible states that Alice prepares her qubits in before sending them to Bob in the BB84 protocol. For each qubit she sends to Bob, Alice writes down a `0' or a `1'. If Alice sends either of the first two states, then she records this as a `0', while if she sends either of the last two states, she writes down `1'. In this way, she constructs a bit string that represents all the qubits she has sent. This bit string is random, because Alice randomly chooses one of the four states for each qubit she sends.}
    \label{fig:Alices_states_BB84}
\end{figure}

~

\noindent{\bf\emph{Alice sends qubits and writes down a bit string}}

~

Each qubit that Alice sends is prepared in one of the four possible states depicted in Fig.~\ref{fig:Alices_states_BB84}. The state of each qubit is randomly chosen from these four options. Alice writes down a bit string based on the states of the qubits she sends, as illustrated in the figure. In particular, if she sends \WCircle or \hbox{\WBCircle\!\!,} she writes down a `0', whereas if she sends \BCircle or \hbox{\WmBCircle\!\!,} she writes down a `1'. Thus, if Alice sends 100 qubits, she will write down a bit string containing 100 randomly chosen 0's and 1's.

~

As an example, suppose Alice sends three qubits to Bob, such that the first qubit is prepared in \hbox{\WmBCircle\!\!,} the second qubit in \hbox{\BSquare\!\!,} and the third qubit in \hbox{\WTriangle\!\!.} What 3-bit binary string does Alice write down in this case? For the first qubit, she writes down `1', which is the right-most digit of the bit string. For the second qubit, she writes down `1', which is the middle digit of the bit string. For the third qubit, she writes down `0', which is the left-most digit of the string. Thus, the final 3-bit binary string in this example is 011.

~

\exercise\label{exercise:Alices_bit_string} If Alice sends the following states to Bob:
\begin{center}
\includegraphics[width=\columnwidth]{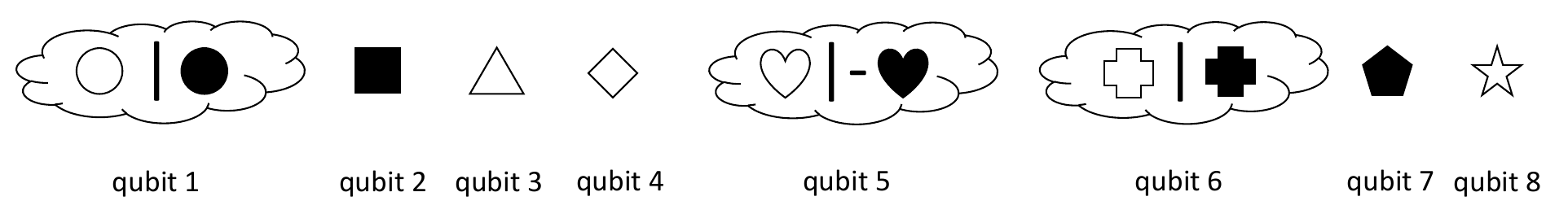}
\end{center}
what is the bit string she writes down?

~

\noindent{\bf\emph{Bob measures qubits and writes down his own bit string}}

~

\begin{figure}
    \centering
    \includegraphics[width=0.5\columnwidth]{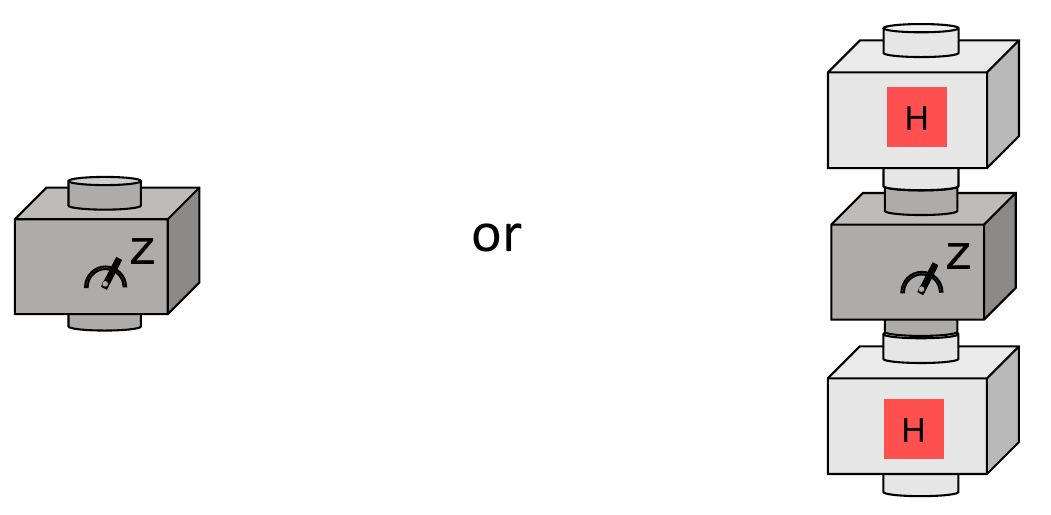}
    \caption{The two bases that Bob randomly chooses between for each of his measurements. He either does a Z measurement (left) or an X measurement (right). Regardless of which basis he picks, Bob writes down a `0' if he measures ``white", and he writes down `1' if he measures ``black".}
    \label{fig:Bobs_measurement_options}
\end{figure}
For each of the qubits that Bob receives, he measures them in one of two possible bases: the Z basis or the X basis (see Fig.~\ref{fig:Bobs_measurement_options}).
He randomly chooses which basis to use for each qubit. Bob also records a bit string that depends on the measurement outcomes he obtains: Every time he measures ``white" he writes down a `0', and every time he measures ``black" he writes down a `1'.

~

Let's return to the 3-qubit example from above, in which Alice sends \hbox{\WmBCircle\!\!,} \hbox{\BSquare\!\!,} and \hbox{\WTriangle\!\!} in this order. Suppose that Bob decides to measure the first qubit in the X basis, the second qubit in the X basis, and the third qubit in the Z basis. For the first qubit, Bob is starting with state \hbox{\WmBCircle\!\!} and measuring in the X basis, so the outcome is \BCircle with 100\% probability. He writes down `1' for the right-most digit of his bit string. For the second qubit, Bob starts with the state \hbox{\BSquare\!\!} and measures in the X basis. This time he can get either \WSquare or \BSquare as possible outcomes, with 50\% probability each. He'll write down either `0' or `1' for the middle digit of his bit string depending on which of these two outcomes he happens to measure. For the third qubit, Bob starts with the state \hbox{\WTriangle\!\!} and measures in the Z basis. This time the outcome is \WTriangle with 100\% probability, and so he writes down `0' for the left-most digit of his bit string. Thus, Bob will write down either 001 or 011, depending on which of the two possible outcomes Bob obtains for the second qubit. Notice that for qubits for which Bob guesses the ``correct" basis (qubits 1 and 3 in this example), there is no uncertainty about what digit he will write down, while if he guesses the ``wrong" basis (qubit 2 in this example), he'll write down one of two possible digits. Here, ``correct" basis means that Bob chooses the Z basis whenever Alice sends \WCircle or \hbox{\BCircle\!\!,} or the X basis when she sends \WBCircle or \hbox{\WmBCircle\!\!.} In these cases, Bob's measurements do not cause state collapse, and there is no uncertainty about the measurement outcome. Of course, Bob is choosing between Z and X basis measurements randomly, so on average, he chooses the ``correct" basis only half the time. Importantly, notice that every time Bob chooses the ``correct" basis for measuring a qubit, the digit he writes down is the same as what Alice writes down for that qubit. On the other hand, when Bob chooses the ``wrong" basis, he has a 50\% chance of writing down a digit that disagrees with what Alice writes down for that qubit. This pattern is critical to how BB84 works, as we elaborate on further below.

~

\exercise\label{exercise:Bobs_outcomes} Suppose Bob makes the following measurements on the qubit states shown in Exercise~\ref{exercise:Alices_bit_string} above:
\begin{center}
\includegraphics[width=\columnwidth]{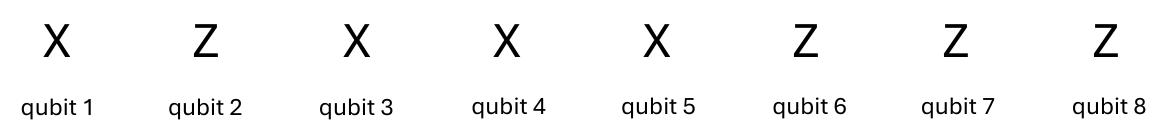}
\end{center}
For each measurement, what outcomes can Bob get and with what probabilities? Write down a bit string corresponding to these outcomes. For each outcome that occurs with 100\% probability, write down either `0' or `1' exactly as Bob would. For each measurement that has more than one possible outcome, write down a `?' in the bit string.

~

\exercise\label{exercise:compare_bit_strings} Compare the bit strings you wrote down in response to Exercises~\ref{exercise:Alices_bit_string} and \ref{exercise:Bobs_outcomes} above. For which qubits do the bit values agree with 100\% probability? Why do the bit values agree for these qubits?

~

\noindent{\bf\emph{Alice and Bob publicly communicate and form their secret key}}

~

\begin{figure}
    \centering
    \includegraphics[width=\columnwidth]{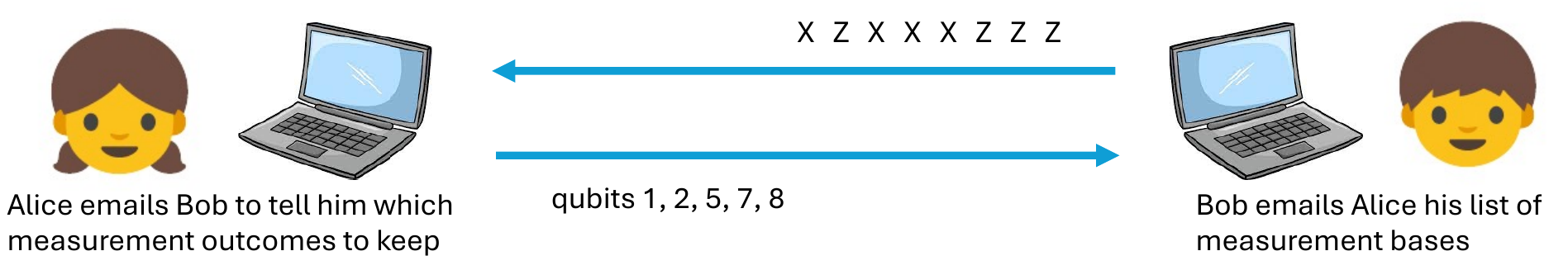}
    \caption{After Bob has done all his measurements, he emails Alice a complete list of the bases he used. Alice then responds by emailing him a list of qubits for which their bits definitely agree. These bit values form their shared secret key.}
    \label{fig:BB84_classical_info}
\end{figure}

In Exercise~\ref{exercise:compare_bit_strings}, you should have found that the bit values agree for qubits $1,2,5,7,8$. The reason for this is because Bob just happened to choose the ``correct" measurement basis in these cases, in the sense that there is only one possible measurement outcome for the state that Alice sent. As we discussed above in our 3-qubit example, this happens whenever Alice sends \WCircle or \BCircle and Bob measures in the Z basis, or when Alice sends \WBCircle or \WmBCircle and Bob measures in the X basis. This allows Alice and Bob to create a secret key: Bob can email Alice the list of bases he chose, and Alice will immediately know for which qubits their bit values agree. She can then respond to Bob's email and tell him to keep only the values from those qubits. This is illustrated in Fig.~\ref{fig:BB84_classical_info}. Crucially, neither Alice nor Bob include any of their bit values in their email exchange---only Bob's measurement bases and Alice's reply about which qubits to keep are in the emails. This is important because emails are hackable, so no information about the bit values they decide to keep should be included in an email. The bits they keep form their secret shared key, so they should never share them with anybody else or transmit them over the internet. If someone else sneaks a peak at their emails, they won't be able to get the secret key. Knowing which bases Bob used and which qubits were measured in the ``correct" bases is not enough to figure out the key, because an eavesdropper wouldn't know which states Alice sent, and hence which bit values she and Bob wrote down.

~

Since for each qubit that Alice sends there is one ``correct" and one ``wrong" measurement basis that Bob can choose between, he guesses correctly about half the time, and so Alice's and Bob's bit strings are guaranteed to agree in approximately half the digits. This means that if they want to make a key containing $N$ digits, Alice should send at least $2\times N$ qubits. In Exercise~\ref{exercise:compare_bit_strings}, eight qubits are sent, while five end up getting used for the secret key, which is roughly half. Of course, by the laws of randomness and probability, the number of ``good" qubits for which Bob guesses the ``correct" basis will generally not be exactly half the total number of qubits Alice sends, so it's probably a good idea for Alice to send more than $2\times N$ qubits to improve their chances of successfully constructing an $N$-digit secret key. Next, we'll see that Alice should in fact send many more qubits than this---by including many extra qubits, Alice and Bob can work together to detect whether someone is intercepting and tampering with their qubits, and whether it is safe to use the secret key they generate.

~

\noindent{\bf\emph{The evil eavesdropper Eve}}

~

\begin{figure}
    \centering
    \includegraphics[width=\columnwidth]{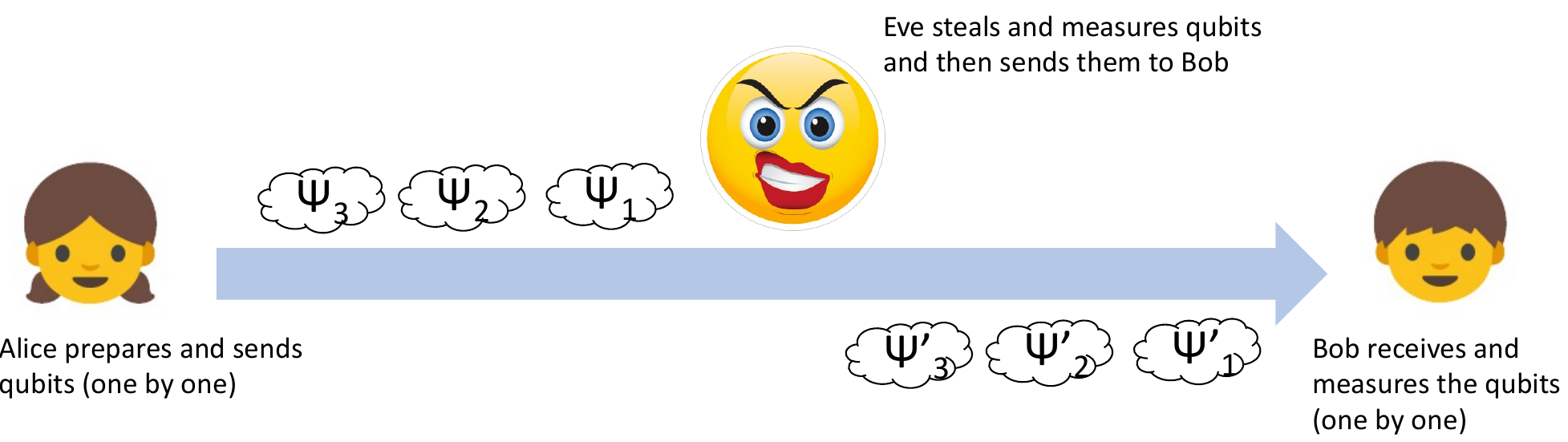}
    \caption{The BB84 protocol with an eavesdropper Eve. Alice and Bob try to establish a secret key. Alice sends qubits to Bob, who then measures them. Eve intercepts and measures the qubits in the hopes of stealing the secret key. However, her measurements alter the states of some qubits, allowing Alice and Bob to detect Eve's presence.}
    \label{fig:BB84_with_eavesdropper}
\end{figure}

Now suppose there's an eavesdropper Eve who wants to intercept the qubits that Alice sends to Bob (see Fig.~\ref{fig:BB84_with_eavesdropper}). Eve has somehow figured out the route that the courier takes to deliver the qubits to Bob, and so when the delivery truck makes an intermediate stop, she can sneak onboard and measure Alice's qubits before the truck continues on its journey to Bob's house. She doesn't want to steal the qubits, of course, because then Alice and Bob wouldn't be able to use them to make their key. Eve just wants to learn as much as she can about their states, so that if she later also gets a glimpse of the emails that Alice and Bob exchange, maybe she too can figure out the secret key that they make. This would allow her to steal any information they try to encode using the key.

~

Eve is forgetting her quantum mechanics though: If she measures the qubits before they get to Bob, then she will alter the states of some qubits because of measurement-induced state collapse. This wouldn't be an issue if she could somehow guess what measurements Bob will make later on when he receives the qubits, since if she and Bob do exactly the same measurements, they will see the same outcomes. But this is virtually impossible since Bob will choose his measurement bases randomly \emph{after} Eve has completed her measurements. If Alice sends a large number of qubits, then Eve would have to be extremely lucky to guess the right measurement basis each time. And because Eve will sometimes guess wrong, she will mess up some of the states in a way that Alice and Bob can detect (see below). Eve could instead consider copying the qubits and waiting to measure the copies after Bob does his measurements and emails Alice his list of bases, but this is of course impossible due to the no-cloning theorem.

~

\noindent{\bf\emph{How Alice and Bob deal with Eve}}

~

So how do Alice and Bob detect that Eve is intercepting and measuring their qubits? First of all, they decide that Alice will send way more qubits than they should need for the $N$-bit secret key they want to create. Let's say Alice sends $10\times N$ qubits. They use the same protocol as before for all these qubits: Alice randomly chooses one of the four states for each qubit, and Bob measures each qubit randomly using the Z or X basis. Afterwards, Bob emails Alice all the bases he chose. However, this time Alice responds with an email that includes not only which qubits are the ``good" ones, but also the bit values she wrote down for all but $N$ of these ``good" qubits. Since there are about $5\times N$ ``good" qubits in total, Alice includes about $4\times N$ bit values in her email. Bob then carefully compares these against the digits he wrote down for these $\sim4\times N$ ``good" qubits. If he spots any discrepancies, then he knows Eve must be interfering, since every time Eve guesses the ``wrong" basis for these ``good" qubits, there's a 50\% chance that Alice and Bob's bit values will disagree. To see this, suppose Alice sends a qubit in state \hbox{\WBCircle\!\!,} and Bob chooses to measure it in the X basis. If Eve also measures in the X basis, then all three will write down `0'. However, if Eve measures in the Z basis, then she will randomly collapse the state into either \WCircle or \hbox{\BCircle\!\!.} Either way, when Bob subsequently measures this qubit in the X basis, he will randomly get either \WCircle or \BCircle for his outcome, each with 50\% probability. There is thus a 50\% chance he will write down `1', in disagreement with Alice's `0' bit value. If this happens, then Bob will realize that Eve is tampering with their qubits, and he'll tell Alice to abort the entire effort to create the secret key. 

~

Alice and Bob have to start over after they detect Eve, because even though Eve isn't able to steal their key, she has succeeded in messing it up to the point where Alice and Bob can't be sure they both have the same secret key. Any messages they try to encode and decode with their keys will likely have errors in them. On the other hand, if Alice and Bob don't detect any tampering from Eve, then they can discard the $\sim4\times N$ bit values they shared over email (since they assume these are now public knowledge), and they can form a secret key from the remaining $N$ ``good" bits that are still secret.

~

How many extra qubits do Alice and Bob need to send and measure in order to detect Eve with high probability? There's a 50\% chance that Eve will guess the wrong measurement basis for a given qubit. Assuming she does guess wrong, there is then a 50\% chance that Bob will get an outcome that disagrees with Alice's bit value. Therefore, there is an overall probability of $1/2\times1/2=1/4$, or 25\%, that Alice and Bob will find disagreement in the two bit values they wrote down for one of the ``good" qubits. Conversely, there is a $3/4$ probability for the two bit values to agree. If they compare $4\times N$ bit values, then the probability that they all agree is $(3/4)^{4\times N}$. To get a sense of what this means, suppose that $N=100$, in which case the probability is $(3/4)^{400}\approx10^{-50}$, which is an incredibly small number. There is essentially no chance that Eve's tampering will go unnoticed. Alice and Bob's chances of detecting Eve increase even further if they compare a larger number of ``good" bit values.

~

\exercise Let's work through a concrete example of how Eve's tampering can be detected by returning to our example from Exercises~\ref{exercise:Alices_bit_string} through \ref{exercise:compare_bit_strings} above and now supposing that Eve intercepts and measures the qubits in the bases shown in the table below:
\begin{center}
\includegraphics[width=\columnwidth]{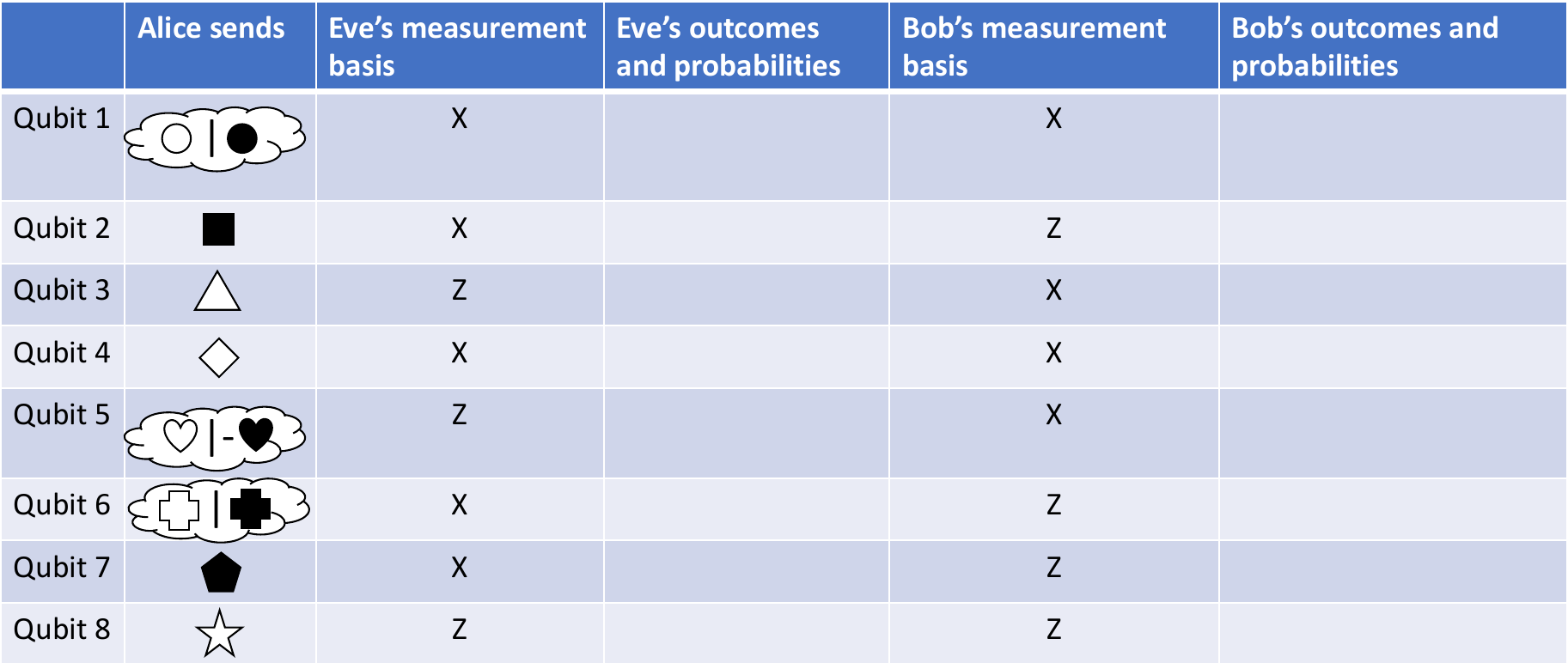}
\end{center}
Fill in the empty columns of the table. That is, write down the possible measurement outcomes that Eve obtains and the subsequent measurement outcomes that Bob now obtains, and give the probabilities in each case. Don't forget to include the second Hadamard gate in each X measurement (see Fig.~\ref{fig:Bobs_measurement_options}) since this is crucial for getting the right answer for Bob's measurement outcomes. When do Alice's and Bob's bit values agree with 100\% probability? Compare this to what you found in the absence of Eve in Exercise~\ref{exercise:compare_bit_strings}. Can Alice and Bob detect Eve's presence in this example?

\section{Quantum key distribution: BBM92 protocol}

The BB84 protocol discussed in the previous section was the first method proposed for using quantum mechanics to distribute random encryption keys in a secure fashion. Since then, several other protocols have been proposed, some of which make use of entangled states. The first quantum key distribution protocol of this type was introduced by Artur Ekert in 1991 and is thus called E91. In this section, we will explore a closely related entanglement-based protocol called BBM92 (named after Bennett, Brassard, and Mermin) which also shares many similarities to BB84.

~

\begin{figure}
    \centering
    \includegraphics[width=0.9\columnwidth]{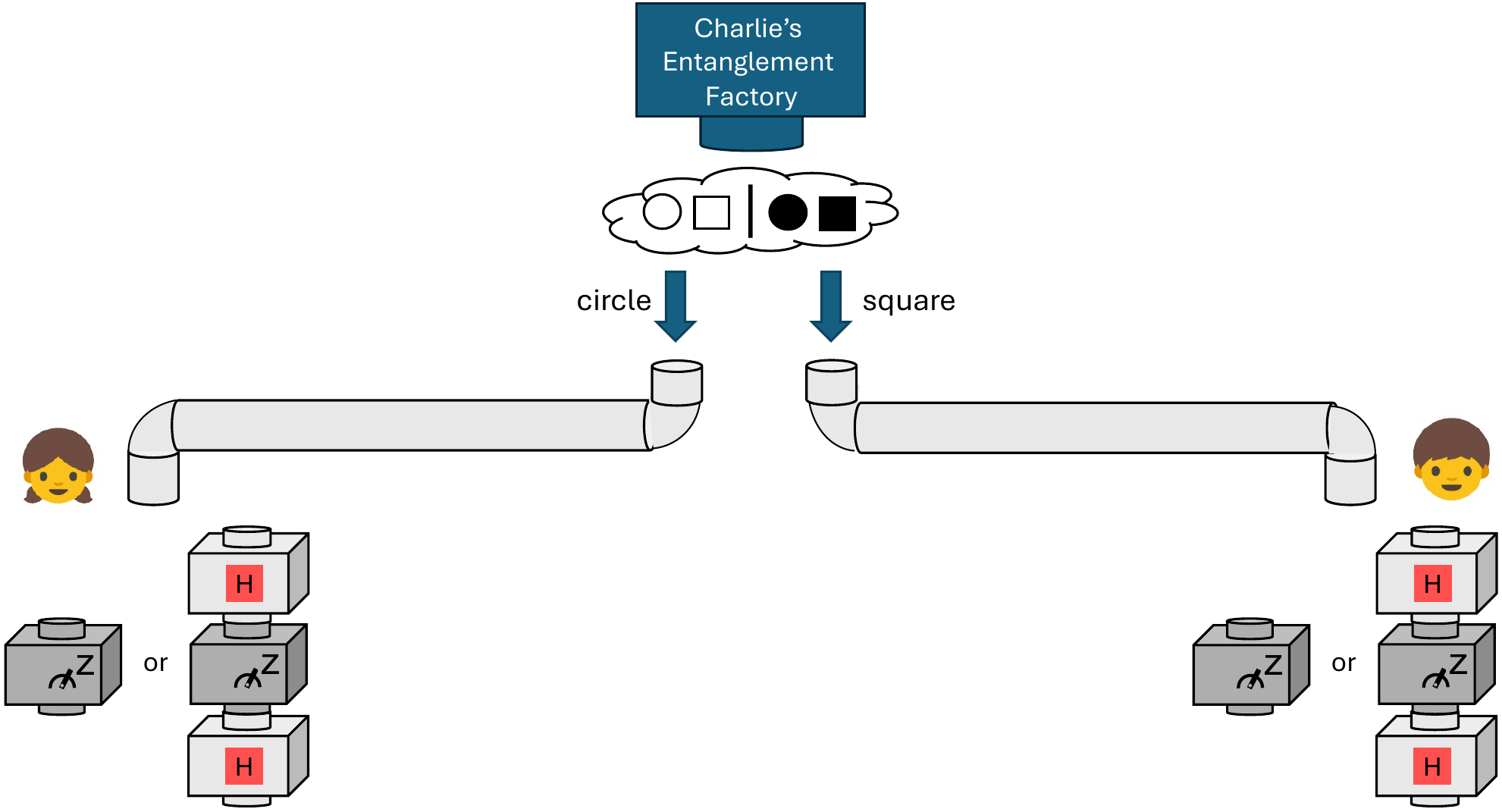}
    \caption{BBM92 quantum key distribution protocol. Charlie generates a large number of Bell states, distributing the circle qubit from each one to Alice, and the square qubit to Bob. Alice and Bob measure all the qubits they receive, randomly choosing between the Z or X basis for each qubit. After they are done measuring, they exchange emails, telling each other which bases they used. They form a secret key using the measurement outcomes they obtained in the cases where they used the same basis.}
    \label{fig:BBM92protocol}
\end{figure}

Instead of Alice sending Bob qubits like in BB84, in the BBM92 protocol, there is a third person, Charlie, who distributes qubits to both Alice and Bob. In particular, Charlie is the owner of the Entanglement Factory, which can quickly produce millions of two-qubit states like this: \hbox{\WWBBCircleSquare\!\!.}
For every such state that Charlie produces, he sends the circle qubit to Alice and the square qubit to Bob. Alice and Bob will measure their qubits randomly choosing either the Z or X basis for each qubit (see Fig.~\ref{fig:BBM92protocol}). After they finish measuring all the qubits they receive, Alice and Bob exchange emails to tell each other which basis they used for each qubit. For those qubits for which they used the same basis, they keep the outcomes and use them to form their secret key, since they find the same outcomes for all these cases. They discard the outcomes from the remaining qubits, for which they chose different measurement bases. 

~

\exercise\label{exercise:BBM92a} Starting from the state \hbox{\WWBBCircleSquare\!\!,} determine the possible outcomes and associated probabilities when both qubits are measured in the Z basis. Repeat this analysis, but now for the case in which both qubits are measured in the X basis. What do you notice about the outcomes for the circle and square qubits in all cases?

~

\exercise Starting from the state \hbox{\WWBBCircleSquare\!\!,} determine the possible outcomes and associated probabilities when the circle qubit is measured in the Z basis and the square qubit is measured in the X basis. Repeat this analysis, but now for the case in which the circle qubit is measured in the X basis and the square qubit in the Z basis. How has the relation between the outcomes for the circle and square qubits changed compared to what you found in Exercise~\ref{exercise:BBM92a}?

~

Now suppose there is an eavesdropper Eve. How might Eve try to steal the secret key? One thing she might try is to intercept both of the qubits that Charlie sends out. She could throw Charlie's qubits in the trash and instead send her own qubits to Alice and Bob. Can she choose the states of these qubits in such a way as to pre-determine what key Alice and Bob will construct? The answer is no, because she cannot guess what bases they will use for each of their measurements. No matter what states Eve sends, Alice and Bob will sometimes choose a measurement basis that leads to state collapse, and hence a random outcome that Eve cannot predict. In fact, even if Eve were to gain control of the Entanglement Factory, she would not be able to reliably learn the secret key without risking detection. If she tries to learn the key by changing the states sent to Alice and Bob, she can disturb the correlations between their measurement outcomes. Alice and Bob can look for signs of such interference by comparing some of their measurement results. If they find too many disagreements in cases where their outcomes should agree, they should abandon the key generation attempt. 
This is similar to what is done in the BB84 protocol to detect Eve's presence.
\chapter{Quantum teleportation}\label{ch:teleportation}
\setcounter{ProblemNumber}{0}
\setcounter{ExerciseNumber}{0}

In this chapter, we'll see how quantum entanglement can be put to use to perform a rather unusual feat that has no counterpart in present-day technology: We will see how to teleport a secret quantum \emph{state} between two locations that can be very far apart \emph{without} sending qubits from one location to the other. This phenomenon of quantum teleportation is our first glimpse that entanglement is not just a bizarre feature of quantum mechanics, but also a powerful tool that opens up new ways to understand and manipulate information. 

\section{Quantum teleportation: Background and motivation}

Suppose you want to send your favorite single-qubit state \PsiMist to your friend, who lives on the other side of the planet. You want to do this in such a way that nobody else can find out what \PsiMist is or get a copy of it for themselves. Therefore, you don't want to just prepare the state on a qubit and send it to them, because somebody could intercept it before it gets delivered. You also don't want to call your friend on the phone and tell them what \PsiMist is or what gates to use to make it, because somebody can eavesdrop on the call. As we will see in this chapter, quantum mechanics provides a way to get around these dangers so that you can safely send your favorite state without fear of it being learned or stolen.

~

The key idea is that quantum entanglement allows us to teleport an unknown quantum state across arbitrarily large distances. By ``teleport", we mean that the state is sent without physically sending a qubit prepared in the state and without sending any information about what the state is. Fortunately for you, there is a company called the Quantum State Teleportation Service (QSTS) that provides exactly the sort of service you need. To get the job done, QSTS (the Sender) just needs to share a Bell state with your friend (the Receiver) and also communicate with them using a regular communication method like a phone or email. Let's see how this works in more detail.

\begin{figure}
\includegraphics[width=\columnwidth]{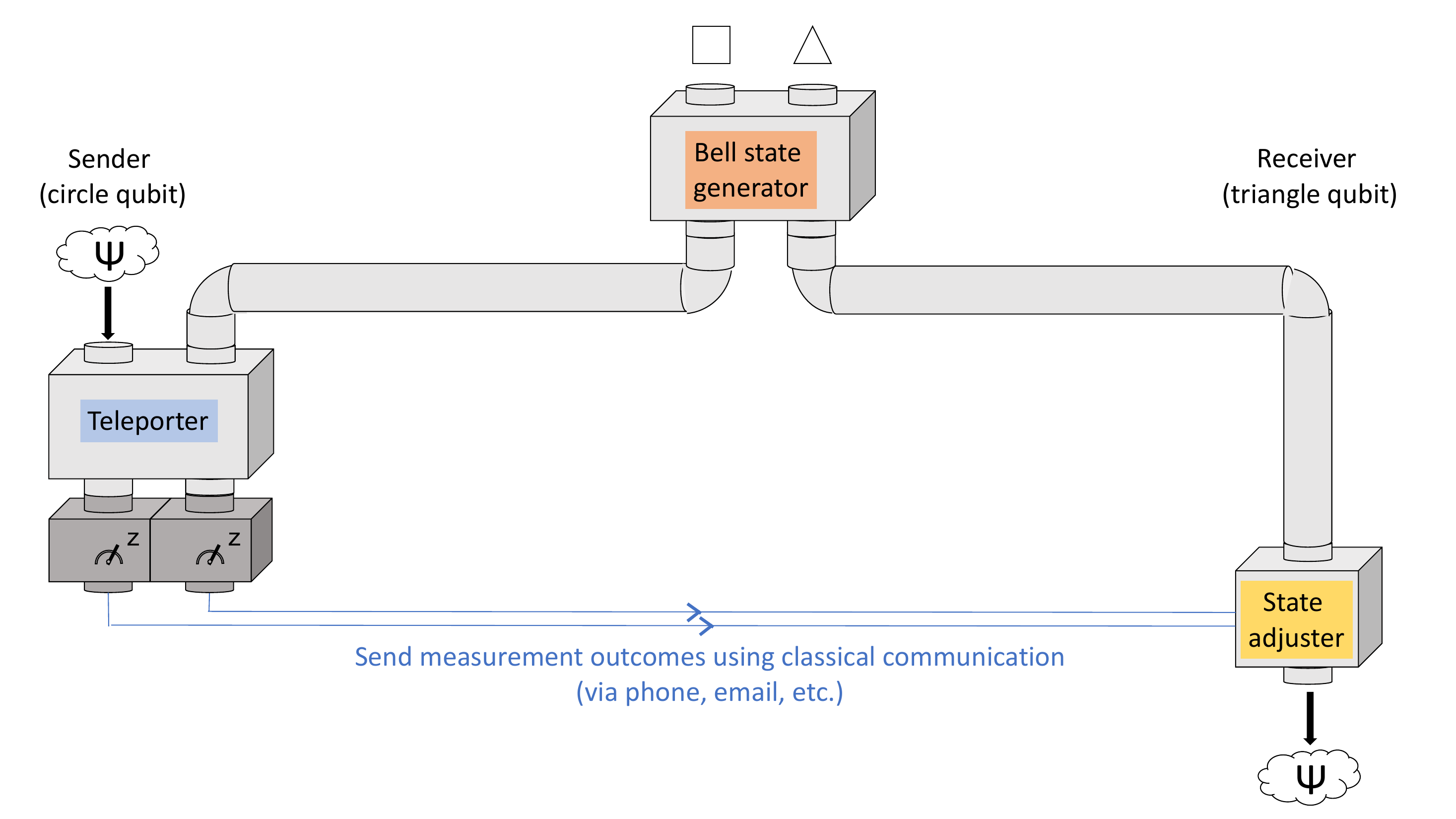}
\caption{Teleportation circuit. An unknown state \PsiMist can be teleported from the Sender (left) to the Receiver (right) using quantum entanglement and ordinary (classical) communication methods.}\label{fig:teleportation}
\end{figure}

\begin{figure}
\includegraphics[width=\columnwidth]{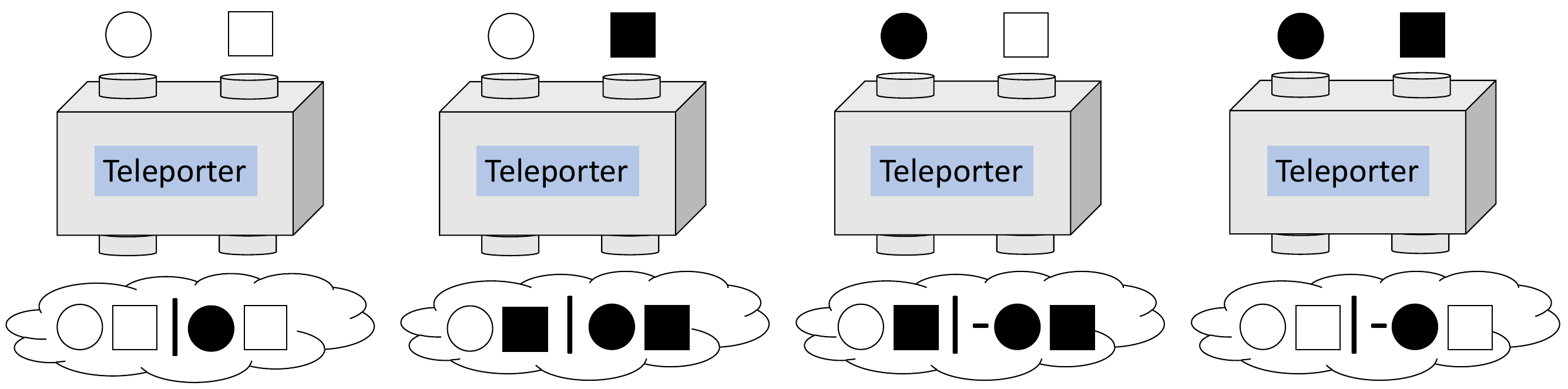}
\caption{The input/output rules of the Teleporter box.}\label{fig:teleporter_box}
\end{figure}

~

The complete teleportation circuit that QSTS uses is depicted in Fig.~\ref{fig:teleportation}. A Bell state generator takes in two qubits (square and triangle) and produces a Bell state. The square qubit from this Bell state is then sent to the Sender (QSTS's local office near your home), while the triangle qubit is sent to the Receiver (your friend). You hand the Sender a (circle) qubit prepared in your favorite state \hbox{\PsiMist\!\!.} The Sender's job is to somehow transmit the state \PsiMist to the Receiver without actually sending qubits or information about \hbox{\PsiMist\!\!.} The Sender does this by inputting your circle qubit and the square qubit into a two-qubit gate called ``Teleporter". Both qubits output by the Teleporter box are measured by the Sender, who then sends the outcomes to the Receiver using a normal (classical) communication method such as a phone or email. The Receiver collects the measurement outcomes and uses them to design a single-qubit gate called ``State adjuster". When the Receiver inputs their triangle qubit into the State adjuster box, somehow it outputs precisely the state \hbox{\PsiMist\!\!.} You have thus succeeded in safely sending your favorite state to your friend!

~

The above procedure is absolutely secure.
Note that the measurement outcomes that are relayed via phone or email are not enough information for an eavesdropper to reconstruct the state \PsiMist\!\!---they would also need the triangle qubit (half the Bell state) to do this, but only the Receiver has that. Also notice that the Sender collapses the state of the circle qubit by measuring it, and so never learns what \PsiMist is nor keeps a copy of it. Thus, your friend receives your favorite state without anybody being able to learn what it is or get a copy of it for themselves---not even the company QSTS. Below, you'll get to work through this protocol step by step to understand exactly how quantum teleportation happens.

\section{Project: Building a quantum teleporter}

Let's work through the quantum teleportation circuit shown in Fig.~\ref{fig:teleportation} piece by piece by completing a series of Tasks. The Teleporter box is at the heart of this circuit. It's defined by the set of input/output rules shown in Fig.~\ref{fig:teleporter_box}.

~

\noindent \textbf{Zeroth Task:} What is the state of all 3 qubits after the Bell state generator and before the Teleporter box? Is this state entangled? If so, which qubits are entangled and which (if any) are not?

~

\noindent \textbf{First Task:} Suppose the state \PsiMist is
\begin{center}
    \includegraphics[width=0.25\columnwidth]{figures/W-B-B_circle.pdf}
\end{center}
\noindent What is the state of all 3 qubits before the Teleporter box? Write this state as a single mist.

~
 
\noindent \textbf{Second Task:} Pass the state you found in the First Task through the Teleporter box (which takes the circle and square qubits as inputs). What is the resulting 3-qubit state?

~

\noindent \textbf{Third task:} What happens when the Sender measures their qubits? For each possible measurement outcome, what state is left on the triangle qubit held by the Receiver? What is the probability of each outcome?

~

\noindent \textbf{Fourth Task:} Suppose the Sender emails the measurement outcomes from the Third Task to the Receiver. For each set of possible measurement outcomes, what operations should the Receiver perform on the triangle qubit to ``adjust" their state and recover the state \hbox{\PsiMist\!\!?} These operations comprise the ``State adjuster" box. The gates making up this box depend on the measurement outcomes.

~

\noindent \textbf{Fifth Task:} Find a combination of CNOTs and single-qubit gates that reproduces the Teleporter box input/output rules. Confirm your result using a Cloud-based Quantum Computer or Simulator (CBQCS). Do you recognize the circuit you found?

~

\noindent \textbf{Sixth Task:} Repeat the Second, Third, and Fourth Tasks (using the same circuits you found above, including for the State adjuster box) for the state:
\begin{center}
\includegraphics[width=0.2\columnwidth]{figures/W-B_circle.pdf}
\end{center}

\noindent \textbf{Seventh Task:} Program the complete teleportation circuit shown in Fig.~\ref{fig:teleportation}, including the explicit circuits comprising the Bell state generator, Teleporter box, and State adjuster box, on the CBQCS. 
Use your circuit to teleport the following four states:
\begin{center}
\includegraphics[width=0.8\columnwidth]{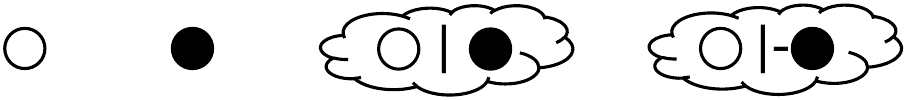}
\end{center}

\noindent Did it work for all the cases? If not, try to modify the State adjuster box so that it works for all four states. The results from your CBQCS circuit might suggest how to update the State adjuster box. There is a unique choice for the State adjuster box that works for any state \hbox{\PsiMist\!\!.}

~

\noindent \textbf{Eighth Task:} Choose \PsiMist to be an imbalanced state (i.e., the probabilities to measure \WCircle or \BCircle are unequal) that is different from the state in the First Task. Using pen and paper or a tablet, confirm that your Teleportation circuit teleports this state onto the Receiver's qubit (the triangle qubit).

\chapter{\emph{Money or Tiger}: A simple quantum algorithm}\label{ch:moneyortiger}
\setcounter{ProblemNumber}{0}
\setcounter{ExerciseNumber}{0}

In Chapter~\ref{ch:classical}, we discussed the concept of algorithms and gave some simple examples of classical algorithms such as the adder that are routinely run on the ordinary computers that we use on a daily basis. On the other hand, we saw in later chapters that quantum mechanics fundamentally changes the way we think about information, and this in turn has led to novel information processing applications such as quantum key distribution and quantum teleportation. In this chapter, we will see that it is also possible to devise algorithms based on quantum mechanics that allow us to solve certain problems faster than is possible on ordinary computers. These algorithms can only be run on quantum computers.

\section{\emph{Money or Tiger} game}

\begin{figure}
    \centering
    \includegraphics[width=0.75\columnwidth]{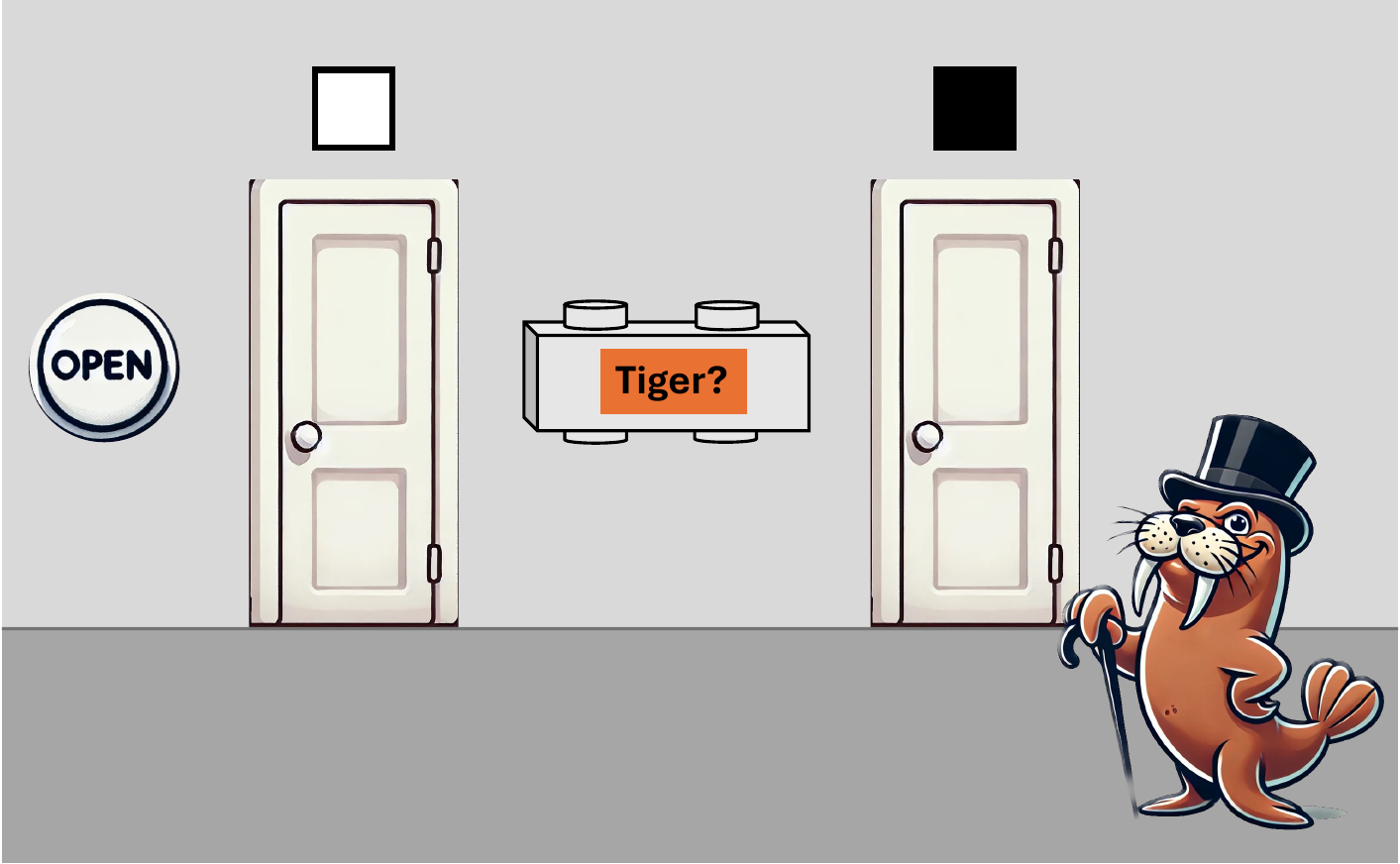}
    \caption{Setup of the \emph{Money or Tiger} game. There is money behind the doors, but there may also be a tiger behind one door. The ``open" button opens both doors at once. It is not possible to open only one door. The two-qubit box on the wall called ``Tiger?" can be used to check whether there is a tiger behind one of the doors. You can only use the Tiger box once.}
    \label{fig:setup}
\end{figure}

A Cheeky Walrus challenges you to play a game that he calls \emph{Money or Tiger} in which you have the chance to win a large bag of money. There are two doors, each marked with a qubit (non-superposition) state, as shown in Fig.~\ref{fig:setup}.
The door on the left is marked \WSquare and the door on the right is marked \hbox{\BSquare\!\!.} There is also a button on the wall that opens \emph{both doors simultaneously} (it is not possible to open only one door). 
The walrus explains that there is a lot of money behind at least one of the doors, but there may or may not also be a tiger behind one of the doors. 
If there is no tiger, then you want to push the button and collect the money. However, if there is a tiger, then you do not want to push the button, and instead you leave without the money, happy enough that you are still alive.

~

Notice that there are three distinct possibilities for what is behind the doors. 
These are shown in Figs.~\ref{fig:money_or_tiger_scenario_1}--\ref{fig:money_or_tiger_scenario_3}  below. \\

\begin{figure}
    \centering
    \includegraphics[width=0.8\columnwidth]{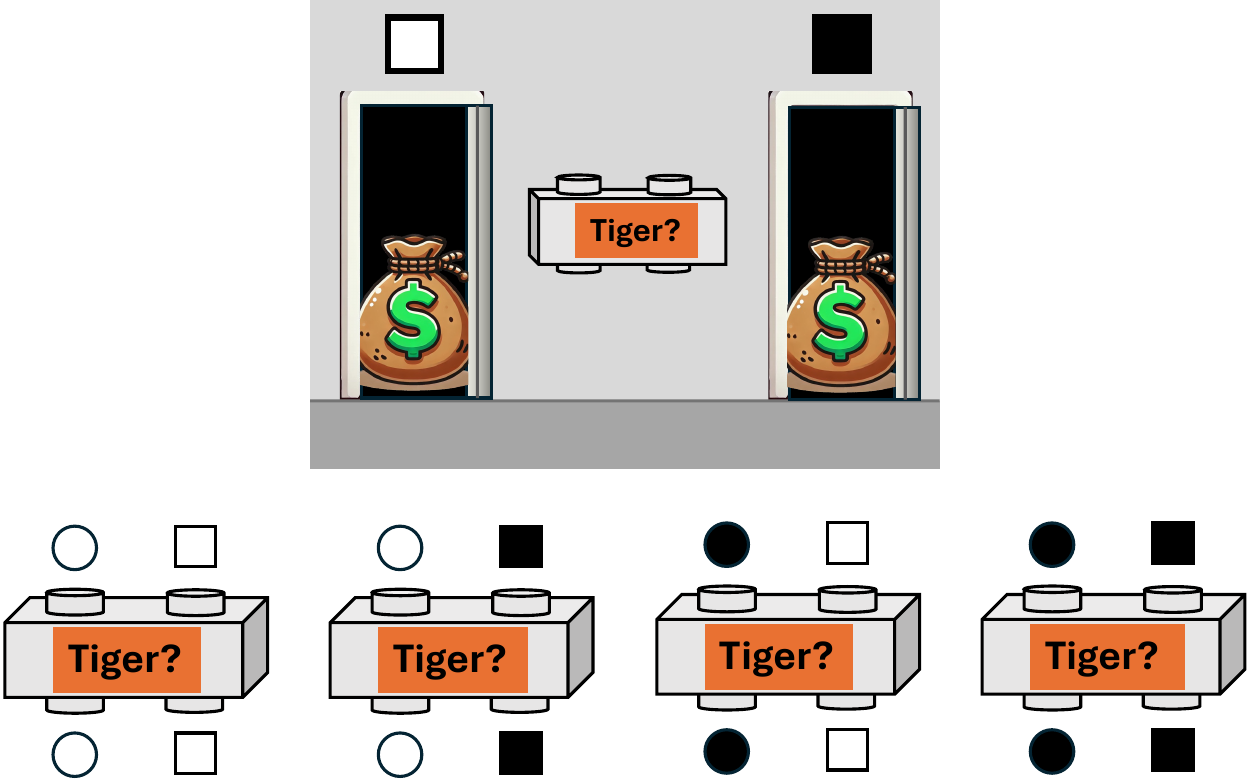}
    \caption{Tiger box input/output rules when there is no tiger behind either door. In this case, the circle qubit never changes color.}\label{fig:money_or_tiger_scenario_1}
\end{figure}

\begin{figure}    
    \centering
    \includegraphics[width=0.8\columnwidth]{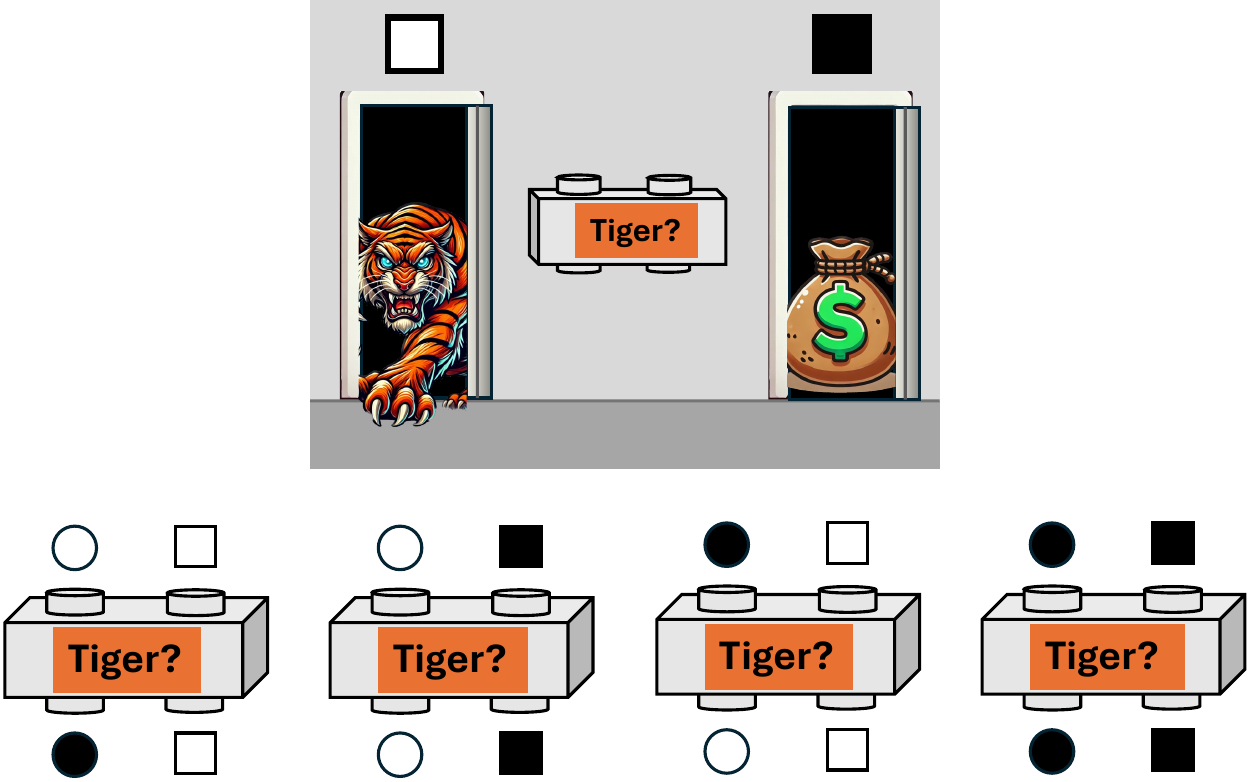}
    \caption{Tiger box input/output rules when there is a tiger behind the \WSquare door. In this case, the circle qubit will change color if the square qubit is white.}\label{fig:money_or_tiger_scenario_2}
\end{figure}

\begin{figure}    
    \centering
    \includegraphics[width=0.8\columnwidth]{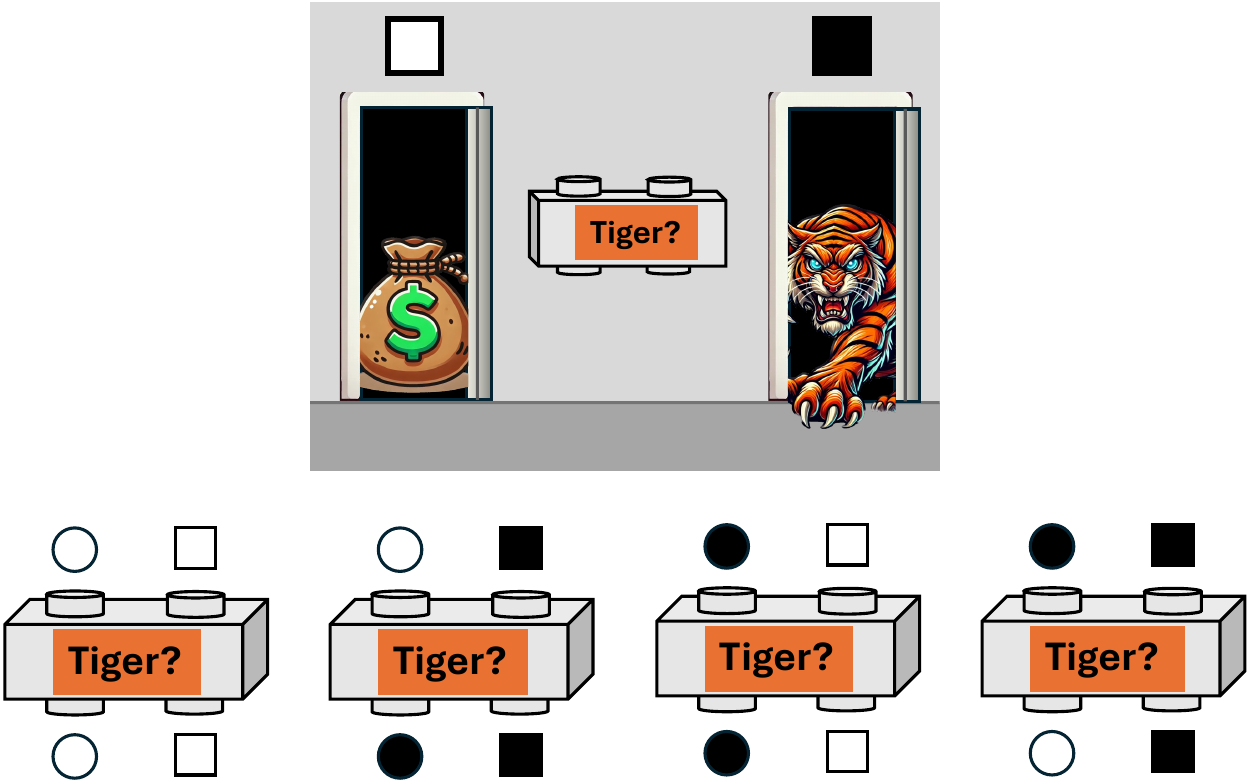}
    \caption{Tiger box input/output rules when there is a tiger behind the \BSquare door. In this case, the circle qubit changes color if the square qubit is black.}\label{fig:money_or_tiger_scenario_3}
    \label{fig:3possibilities}
\end{figure}

\noindent{\bf Tiger box rules:} 
Also on the wall is a box labeled ``Tiger?". This is a two-qubit gate: It takes a two-qubit state as input and outputs a two-qubit state. 
It works as follows. 
In the right input, you insert a square qubit whose color matches the door you want to check.
In the left input, you can input a circle qubit with whichever color you want.  
To check if there is a tiger behind the \WSquare door, you would insert \WWCircleSquare (or \hbox{\BWCircleSquare)} into the Tiger box. 
The outcomes will be as shown in Figs.~\ref{fig:money_or_tiger_scenario_1} or \ref{fig:money_or_tiger_scenario_2} depending on whether there is a tiger behind the \WSquare door. 
Notice that the circle qubit changes color only when there is a tiger. The square qubit never changes color. 

~

Similarly, to check if there is a tiger behind the \BSquare door, you would insert \WBCircleSquare (or \hbox{\BBCircleSquare)} into the Tiger box. 
The outcomes will be as shown in Figs.~\ref{fig:money_or_tiger_scenario_1} or \ref{fig:money_or_tiger_scenario_3} depending on whether there is a tiger behind the \BSquare door. Again, notice that the circle qubit changes color only when there is a tiger behind the \BSquare door. The square qubit never changes color. 

~

\noindent{\bf How to win:} 
The walrus explains that to win the game you must decide whether it is safe to open the doors {\it while only using the Tiger box once}.

~

If we only have access to non-superposition states (classical bits), then as you will find from working through the exercises in the next section, you cannot always be sure about whether there's a tiger behind one of the doors if you only use the Tiger box once. On the other hand, you will see that by inserting certain states of two {\it qubits} into the Tiger box, you can always determine whether or not there is a tiger behind one of the doors with 100\% certainty {\it while only using the Tiger box once}.

\section{Develop a quantum algorithm to solve the puzzle}

The following series of Tasks are designed to help you develop a quantum algorithm to solve the \emph{Money or Tiger} puzzle step by step.

~

\noindent \textbf{Zeroth Task:} If you are only allowed to input non-superposition states (i.e., classical bits) into the Tiger box, what is the maximum number of times you might need to use the Tiger box to be absolutely certain whether or not there are tigers (worst case scenario)? 

~

\noindent{\bf First Task:} How can you create the state below using Hadamard gates? What should the input state be?
\begin{center}
\includegraphics[width=0.4\columnwidth]{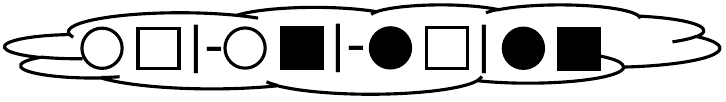}
\end{center}

\noindent{\bf Second Task:} Suppose the above state is input into the Tiger box. For each of the three possibilities shown in Figs.~\ref{fig:money_or_tiger_scenario_1}--\ref{fig:money_or_tiger_scenario_3}, find the output of the Tiger box.

~

\noindent{\bf Third Task:} What happens to each of the three output states from the Second Task when you pass it through a pair of Hadamard gates (one on each qubit)? 

~

\noindent{\bf Final Task:} Based on your results from the three tasks above, how can you use the Tiger box \textit{only once} to determine if there is a tiger? Specifically, what gates should you stack above and below the Tiger box, what two-qubit state should you input into the resulting circuit, and how do you extract the answer from the output of this circuit?

\section{Why the algorithm works}

The algorithm you constructed to solve the \emph{Money or Tiger} puzzle is called \emph{Deutsch's Algorithm} in the quantum computing literature. We can summarize the steps of the algorithm here: (i) Prepare the superposition state given in the First Task. (ii) Pass this state through the Tiger box. (iii) Pass the state output from the Tiger box through two Hadamard gates, one on each qubit. (iv) Measure the final state and deduce from the outcome whether or not a tiger is present.

~

Note that in the event the algorithm tells you that there is a tiger, it does not tell you which door it's behind! It only tells you whether there is a tiger somewhere or not. This highlights the fact that quantum states can be used to obtain specific types of information more efficiently, but they don't necessarily allow you to get all the information you might want more quickly. The way in which quantum mechanics helps is very subtle.

~

Which aspect of quantum mechanics does this algorithm rely on? Superposition? Entanglement? Measurement-induced collapse of quantum superposition? Perhaps two or more of these phenomena working together?

~

To get to the bottom of this, let's first think about whether or not entanglement plays any role here. Is the input state from the First Task entangled or not? What about the three output states you found in the Second Task? Are any of these entangled? You should have found that all of these states are in fact {\it not} entangled. The two-qubit state is separable throughout the entire algorithm no matter which version of the Tiger box we have. Therefore, entanglement is not responsible for the quantum speedup we get from Deutsch's algorithm. However, you may have noticed an interesting subtlety: although entanglement is not created at any point in the algorithm, the Tiger box does make use of a gate that is capable of generating entanglement, namely the CNOT. It's interesting that, although the algorithm doesn't utilize entanglement, it does seem to require a gate that can entangle qubits. 

~

What about measurement-induced state collapse? Does this play a role in Deutsch's algorithm? Notice that for all possible input states, the final state produced by the algorithm is always a non-superposition state. Indeed, the algorithm is designed such that we end up with a non-superposition state in all cases---this is what allows us to get a definite answer about whether a tiger is present with 100\% certainty. Since the final state is always a non-superposition state, there is never a collapse, and all outcomes are definite. Measurement-induced state collapse does not occur in this algorithm.

~

The only remaining option for the underlying quantum mechanism at work here is superposition. But how exactly does creating a superposition state help us solve the puzzle? To understand this, let's take a closer look at what's going on during the algorithm. In particular, consider what the Tiger box does to the input superposition state given in the First Task: 
\begin{center}
\includegraphics[width=0.4\columnwidth]{figures/BB_mist.pdf}
\end{center}
The output from the Tiger box depends on which of the three scenarios from Figs.~\ref{fig:money_or_tiger_scenario_1}--\ref{fig:money_or_tiger_scenario_3} we are considering. The Tiger box is a different gate or circuit in each case. (See the First CBQCS Task below.) If there is no tiger behind either door, then you should have found in the Second Task that the output is the same as the input. The Tiger box does nothing in this case (identity gate). On the other hand, if there is a tiger, then the output is not only different from the input, it is in fact {\it orthogonal} to the input state. Moreover, the output is the same {\it regardless} of which door the tiger is behind. The fact that the output is orthogonal to the input means that we can distinguish these two states, as we saw in Chapter~\ref{ch:orthogonality}. In particular, we are guaranteed that there exists a circuit that converts these two orthogonal superposition states into two distinct non-superposition states, allowing us to determine which superposition we have with 100\% certainty. This is precisely what the two Hadamard gates in the Third Task are doing for us. In short, the superposition state we input into the Tiger box has just the right form that the two versions of the Tiger box corresponding to when a tiger is present both convert this input into the same output state, and this output is orthogonal to the input. In this rather subtle way, superposition together with the distinguishability of orthogonal states helps us solve the puzzle. Most quantum algorithms that have been discovered to date exploit quantum mechanics in similarly subtle ways, and the types of problems that can be sped up by quantum mechanics are far from obvious.

\section{Exercises to try on the Cloud-based Quantum Computer or Simulator}

~

\noindent{\bf First CBQCS Task:} For each of the three scenarios shown in Figs.~\ref{fig:money_or_tiger_scenario_1}--\ref{fig:money_or_tiger_scenario_3}, find a circuit that has the same input-output rules as the Tiger box. You need to find three circuits in total. {\it Hint:} You only need to use NOT and CNOT gates. 

~

\noindent{\bf Second CBQCS Task:} For each scenario, use the CBQCS to verify the strategy you found above in the Final Task. Do you get the right answer 100\% of the time?

~

\noindent{\bf Third CBQCS Task:} What happens to your strategy from the Final Task if some of the \emph{gates} are not implemented perfectly 
on the quantum computer? You could test this by running your circuit on actual quantum hardware instead of a simulator.

~

\noindent{\bf Fourth CBQCS Task:} What happens to your strategy from the Final Task if some of the \emph{input qubits} are not implemented perfectly on the quantum computer?

\chapter{\emph{Find the Gold!} puzzle and Grover's algorithm}\label{ch:findthegold}
\setcounter{ProblemNumber}{0}
\setcounter{ExerciseNumber}{0}

In this chapter, we'll explore a second, somewhat more elaborate puzzle that bears some similarities to but also important differences from the \emph{Money or Tiger} game studied in the previous chapter. We'll frame this new puzzle in terms of a game that we call \emph{Find the Gold!} This time we have four doors instead of just two. The algorithm we'll construct to solve the puzzle is a small version of a famous quantum algorithm called \emph{Grover's search algorithm}.

\section{Setup of the puzzle}

\begin{figure}[h]
    \centering
    \includegraphics[width=1\columnwidth]{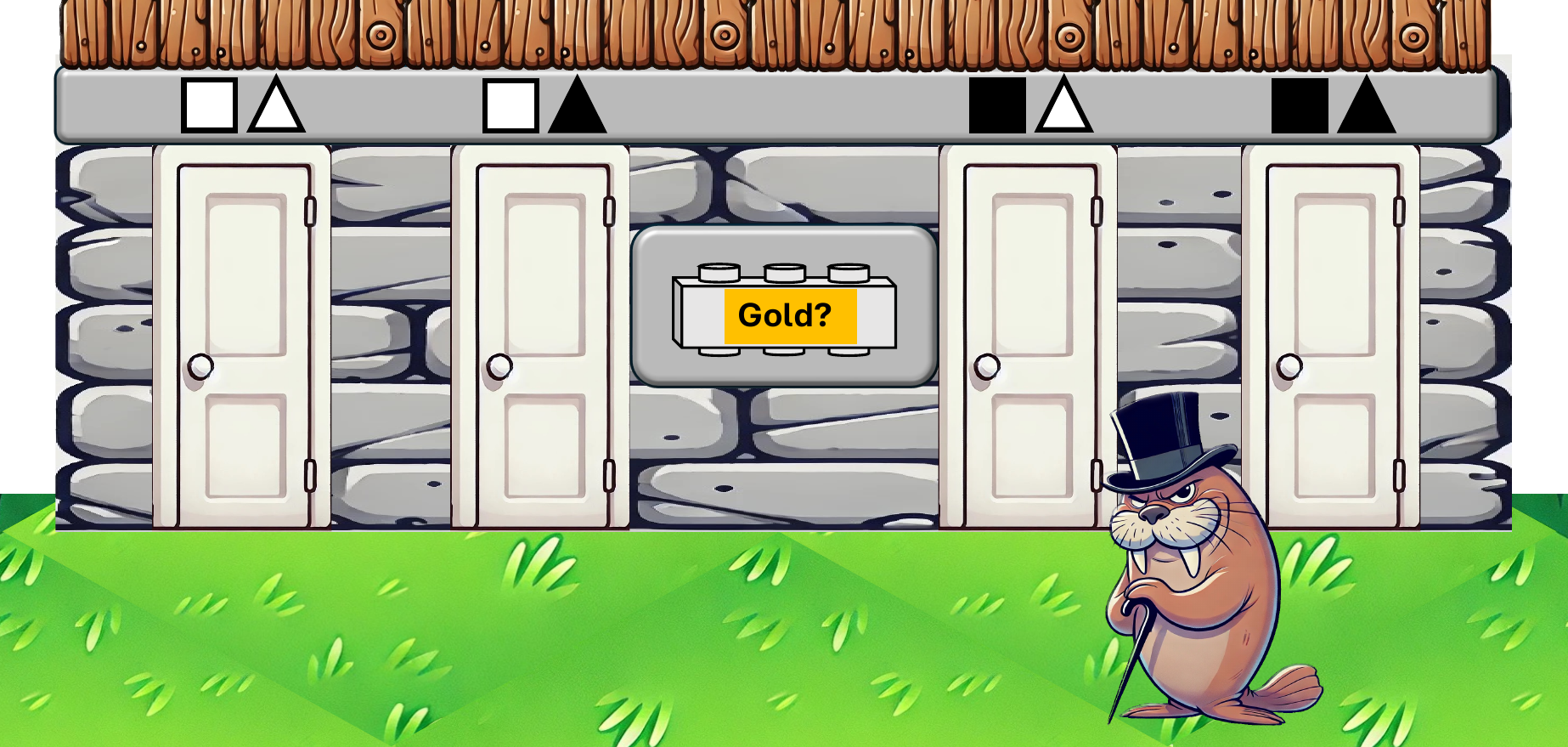}
    \label{fig:find_the_gold_setup}
    \caption{Setup of the \emph{Find the Gold!} puzzle. There are four doors, each labeled by a two-qubit non-superposition state. There is gold behind one door and a dangerous leprechaun behind each of the other three. Each door can be opened separately. On the wall, there is a box called ``Gold?" that takes three qubits as input. It can be used to check whether there is gold behind a door. You can use the Gold box only once.}
\end{figure}

While walking through the woods you encounter a small building with four doors marked \hbox{\WWSquareTriangle\!\!,} \hbox{\WBSquareTriangle\!\!,} \hbox{\BWSquareTriangle\!\!,} \hbox{\BBSquareTriangle\!\!.} Waiting for you outside the building is the same cheeky walrus from the \emph{Money or Tiger} game. See Fig.~\ref{fig:find_the_gold_setup}. The walrus has a new challenge for you, and he is confident that this time he'll stump you. 

~
 
\begin{figure}
    \centering
    \includegraphics[width=0.7\columnwidth]{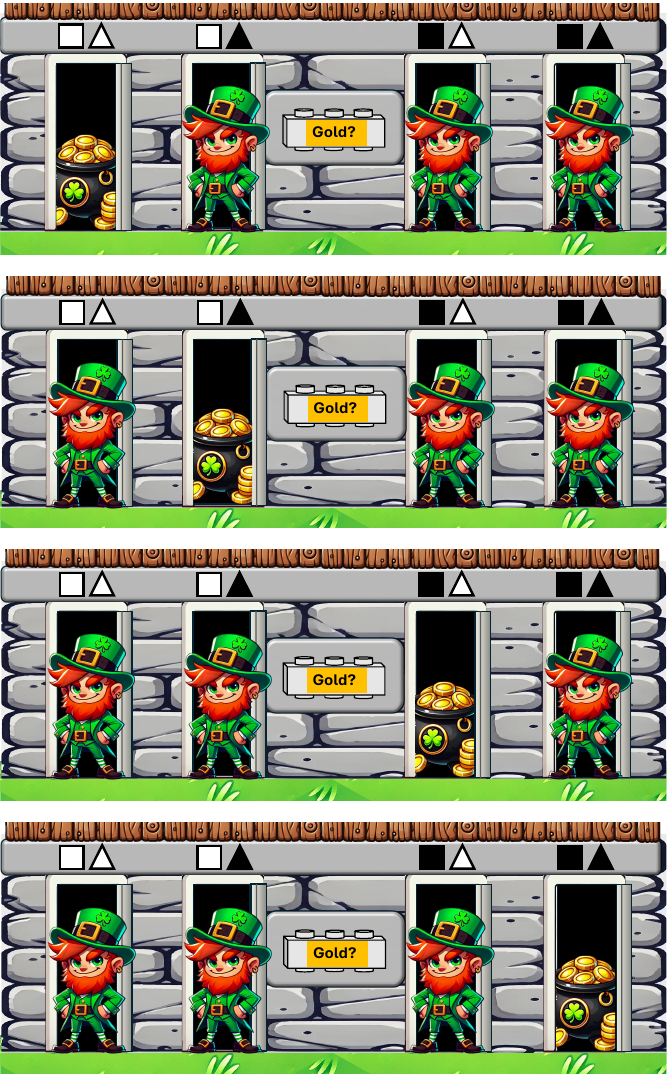}
    \caption{Four possible scenarios of the \emph{Find the Gold!} puzzle. Each scenario is distinguished by where the gold is. There are dangerous leprechauns behind the other three doors.\label{fig:FourPossibleScenariosImage}}
\end{figure}

The walrus explains that \emph{three} of the doors have angry leprechauns behind them, while the fourth has a huge pot of gold. Thus, there are four scenarios depending on which door has the gold, as illustrated in Fig.~\ref{fig:FourPossibleScenariosImage}. There is a box on the wall labeled \emph{Gold?} If used correctly, the Gold box can help tell you which of the four possibilities is the real one so you can safely retrieve the prize. Unlike the \emph{Money or Tiger} game, here you can open each door separately. However, you only want to open a door if you are certain it's the one with the gold---who knows what an angry leprechaun will do!

~

\noindent {\bf Gold box rules:} The Gold box takes three qubits as input. 
You can input a circle qubit into the left-most input port (which like the last game, can be either color). 
The colors of the square and triangle qubits correspond to the door that you would like to query. 

~

For example, if you want to know what is behind the door marked \hbox{\WWSquareTriangle\!\!,} you would enter \WWWCircleSquareTriangle (or \hbox{\BWWCircleSquareTriangle\!\!)} into the Gold box. 
If this is the door containing the gold, the box will change the color of the circle qubit. Otherwise, the input will not be changed at all, and you know there is a leprechaun behind this door.  

~

\begin{figure}[h]
    \centering
    \includegraphics[width=0.95\columnwidth]{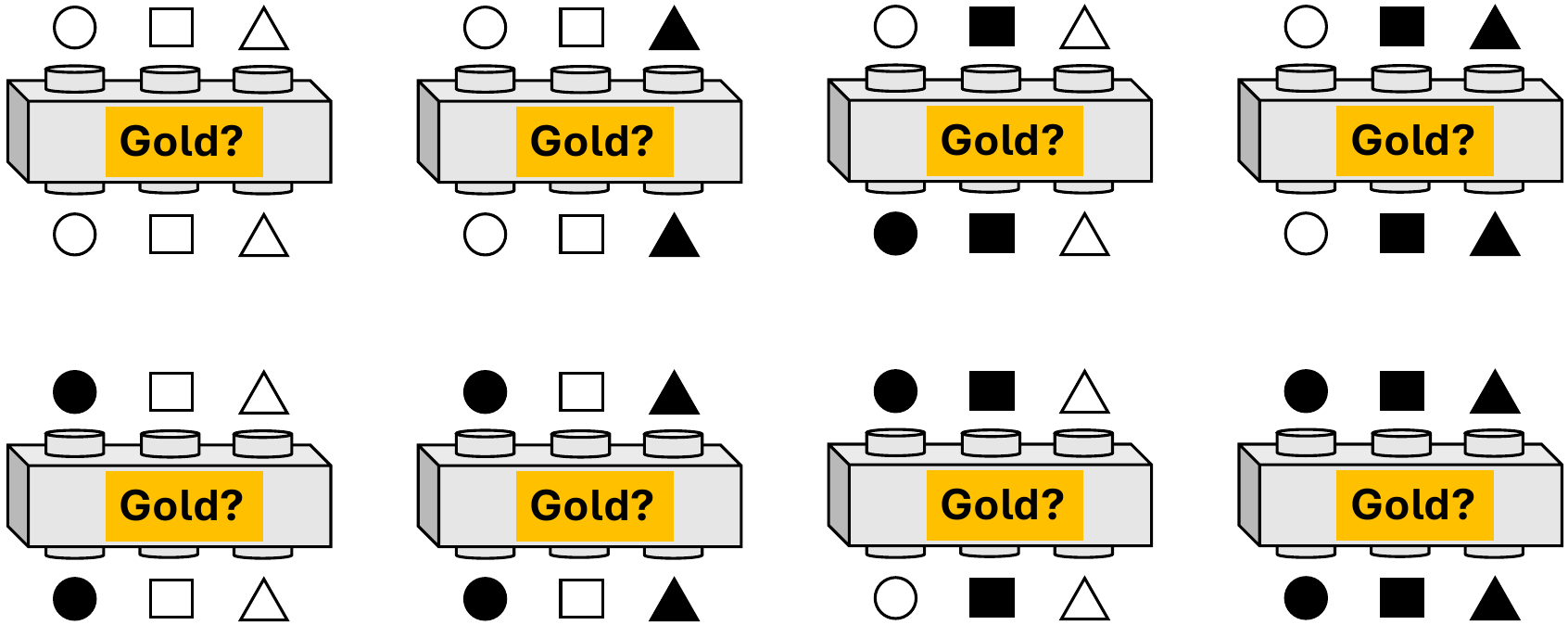}
    \caption{The input/output rules of the Gold box for the scenario in which the door marked \BWSquareTriangle contains the gold.}\label{fig:gold_box_rules}
\end{figure}

Let's consider the scenario in which the gold is behind the door marked \hbox{\BWSquareTriangle\!\!.} When we input \BBWCircleSquareTriangle the Gold box will return \hbox{\WBWCircleSquareTriangle\!\!.}
But, if we enter any other combination of colors for the square and triangle, the Gold box will not change the state of the input qubits. The full set of input/output rules for this scenario are illustrated in Fig.~\ref{fig:gold_box_rules}. Here, we have a total of eight such rules since this is a three-qubit gate. Note that the colors of the square and triangle qubits are left unchanged, and only the circle qubit can change color. If the gold is behind one of the other doors (one of the other three scenarios), then the input/output rules will be different, but you can write them down in a similar fashion.

~

\noindent {\bf How to win:}
The walrus explains that to win the \emph{Find the Gold!} game, you must determine with 100\% certainty which door has the gold using the Gold box {\it only once}. Note that unlike in the \emph{Money or Tiger} game from the previous chapter, in this case, you can guarantee that you go home with the gold.

\section{Project: Construct an algorithm that finds the gold}

Work through the following series of Tasks to develop an algorithm that solves the \emph{Find the Gold!} game.

~

\noindent {\bf Zeroth Task:} If you can only input non-superposition states (i.e., classical bits), what is the maximum number of times you might have to use the Gold box in order to be certain where the gold is (worst case scenario)? 

~

\noindent {\bf First Task:} Find a circuit and a non-superposition input state that creates the following output:
\begin{center}
\includegraphics[width=1\columnwidth]{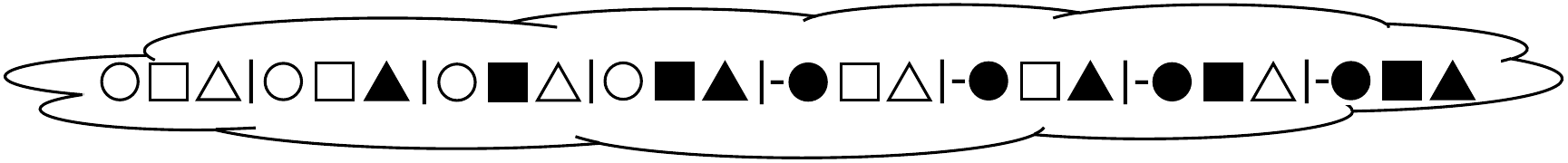}
\end{center}

~

\noindent{\bf Second Task:} For each of the four versions of the Gold box (corresponding to the four scenarios depicted in Fig.~\ref{fig:FourPossibleScenariosImage}) find the output state when the state from the First Task is input into the Gold box.

~

\noindent {\bf Third Task:} For each of the four outputs you found in the previous Task above, factor out the first qubit (the circle). 
Compare the remaining qubits (square and triangle) for each of the four cases. 
What do you notice? 

~

At this point you should have created quantum states in which a minus sign gives a big hint about which door to open. However, recall that we cannot directly measure minus signs. The remaining Tasks will help you figure out how to convert the four different states you found into distinct non-superposition states, so that the minus signs turn into something measurable that yields the solution to the puzzle.

~

\begin{figure}[h]
    \centering
    \includegraphics[width=0.4\columnwidth]{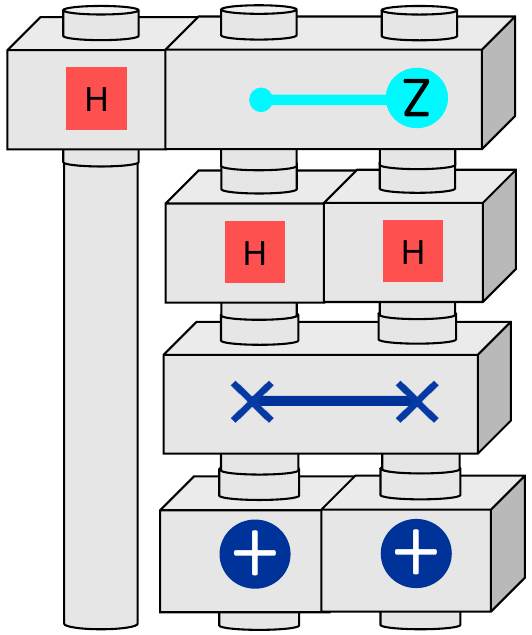}
    \caption{The Extractor Circuit for the \emph{Find the Gold!} game.}\label{fig:ExtractorCircuitImage}
\end{figure} 

\noindent {\bf  Fourth Task:} What happens to each of the output states from the Third Task when you pass it through the Extractor Circuit shown in Fig.~\ref{fig:ExtractorCircuitImage}? {\it Hint:} To simplify the calculation, you may wish to use the fact that the state can be factored.

~

\noindent {\bf Final Task:} Based on your results from the four Tasks above, how can you use the Gold box only once to determine (with certainty) where the gold is? Specifically, what boxes should you stack above and below the Gold box, what color shapes should you input into the resulting circuit, and how do you extract the answer from the output of this circuit?

\section{Why the algorithm works}

The algorithm we just explored is a \emph{search algorithm} known as \emph{Grover's Algorithm}, where the goal is to find a target object (like gold) that is hiding in one of many possible places (behind doors). Here, we considered the case in which there are four doors, and we found that we can construct a quantum circuit that uses the Gold box only once to determine where the gold is. Although we won't explain the details here, it turns out that if we have more than four doors, then we need to use the Gold box more than once to get the answer. However, we can still solve the problem with far fewer Gold box uses compared to what a classical computer would need. In the case where we have $N$ places where the gold can be, a classical computer requires approximately $N$ uses of the Gold box to find the gold, whereas a quantum computer only needs approximately $\sqrt{N}$ uses using Grover's algorithm. If $N$ is a million, then the quantum computer solves the problem with a thousand times fewer uses of the Gold box! And the speedup is even larger when there are even more places to search through. It has in fact been shown that Grover's algorithm achieves the largest possible speedup for this type of problem.

~

Let's return to the case of $N=4$ doors and think more about why the algorithm works. Based on our intuition from the \emph{Money or Tiger} puzzle, we might suspect that quantum superposition is again the main driving force that makes this algorithm work. We can shed light on this by taking a harder look at the four states you found in the Third Task above. First of all, you should have found that these are superposition states, and so indeed superposition is critical here.  Equally importantly, you can show the following:

~

\noindent {\bf Task 3.5:} Show that the four states you obtained in the Third Task above are all \emph{orthogonal} to each other.

~

The fact that the four states are orthogonal means that we can distinguish them. This is also similar to what we noticed in the \emph{Money or Tiger} puzzle. As we saw there, this orthogonality means that we can find a quantum circuit that converts these four superposition states into four distinct non-superposition states, from which we can then learn where the gold is with 100\% success probability. The quantum circuit that does this is precisely the Extractor Circuit.

~

You should have also found that the four orthogonal states are each \emph{entangled}, so that unlike in the \emph{Money or Tiger} puzzle, here entanglement plays a clear and important role. Is entanglement really a necessary ingredient though, or is it just a side effect of how this particular algorithm is constructed? Could we devise another quantum algorithm that works equally well but which does not create entanglement? This would require finding some other state to feed into the Gold box besides the one given in the First Task above. This state would have to contain enough distinct configurations in it to ensure that it will be changed by each version of the Gold box. This is why the state we chose in the First Task has all eight distinct configurations of 3 qubits, and it's why half the configurations have minus signs. If we remove some of the minus signs, then the state would be unaffected by at least one version of the Gold box (you should check this!), and so we would not be able to distinguish one or more of the possible scenarios in Fig.~\ref{fig:FourPossibleScenariosImage}. Try as you might, you won't be able to replace the input state with something else that leads to four orthogonal output states for the four versions of the Gold box. Thus, it seems that entanglement is inevitable here.

\section{Exercises to try on the Cloud-based Quantum Computer or Simulator}

~

\noindent{\bf First CBQCS Task:} Find four circuits that have the same input-output rules as the Gold box in each of the four scenarios in Fig.~\ref{fig:FourPossibleScenariosImage}. (Hint: When the gold is behind the \BBSquareTriangle door, the Gold box can be constructed from a single gate that we have already discussed.) 

~

\noindent{\bf Second CBQCS Task:} For each scenario, use the CBQCS to verify the strategy you found above in the Final task.   

~

\noindent{\bf Third CBQCS Task:} For the previous Task, did you get the right answer 100\% of the time? 

~

\noindent {\bf Fourth CBQCS Task:} Rewrite the Extractor Circuit and the possible circuits in the Gold box you found above in the first CBQCS task without using Z or CZ gates. 
Try to use as few gates as possible.  
Verify your answers on the CBQCS. 
\chapter{Quantum error correction}
\setcounter{ProblemNumber}{0}
\setcounter{ExerciseNumber}{0}

One of the main outstanding challenges in building a large quantum computer is the problem of errors. In previous chapters, we discussed quantum information technologies in the case where everything works perfectly: Every gate does exactly what it's supposed to do, and quantum states remain the same unless we apply gates on them. However, in reality, various things can go wrong inside and in the vicinity of a quantum computer while it is running, and this can cause quantum states and gates to change in unwanted and unpredictable ways. The same issue can arise in classical information processing---cosmic rays can land on computer chips and cause bits to flip their values, or bits can get lost as they travel from one place to another in the internet. In order for classical or quantum information processing to work in the real world, we need to be able to identify and correct errors when they happen without interrupting the task at hand. It has been known how to do this for classical information since the 1940s. Remarkably, as was first shown by Peter Shor in the 1990s, quantum error detection and correction is also possible. This chapter is devoted to showing how this works.

\section{Background and motivation: Error correction for classical bits}

Let’s begin by focusing on classical bits. A possible error a single bit can undergo is to have its value randomly flipped. For example, \WCircle can accidentally become \hbox{\BCircle\!\!,} and vice versa. You can think of this as a random and unwanted application of a NOT gate. 

~

What should we do if we suspect that such an error might be afflicting our bits? The most common approach to dealing with this issue is analogous to what we do when we are on the phone and the reception is not very good, resulting in choppy transmission of our message: We repeat ourselves. Repetition (or redundancy) is what we use to overcome an imperfect transmission channel. We can similarly protect bits against errors by using redundancy. To make this robust we need at least three bits (which we will henceforth call \emph{physical} bits) per bit of information that we want to transmit (which we will call a \emph{logical} bit). This is simply because we need to take the majority vote of the physical bits to determine the value of the logical bit they collectively represent. We therefore have:
\[
\hbox{logical \WCircle}\rightarrow \underbrace{\hbox{\WWWCircleSquareTriangle}}_{\hbox{3 physical bits}}\qquad\qquad\hbox{logical \BCircle}\rightarrow \underbrace{\hbox{\BBBCircleSquareTriangle}}_{\hbox{3 physical bits}}
\]
In this construction, we assume that the probability of an error is very small, which means much smaller than 1. If the probability for one bit-flip error is 1/100, then the probability for two such errors is $1/100^2=1/10000$, which is far smaller. Suppose we see the configuration \hbox{\WWBCircleSquareTriangle\!\!.} What errors might have happened to produce this configuration? It's possible the original configuration was \hbox{\WWWCircleSquareTriangle\!\!,} and that a bit-flip error then occurred on the triangle bit to produce \hbox{\WWBCircleSquareTriangle\!\!.} Alternatively, it's possible the original configuration was \hbox{\BBBCircleSquareTriangle\!\!,} and that two bit-flip errors occurred on both the circle and square bits to produce \hbox{\WWBCircleSquareTriangle\!\!.} However, since the probability of two bit-flip errors is much smaller than that of one error, we assume the original configuration must have been \hbox{\WWWCircleSquareTriangle\!\!,} and that one bit-flip error occurred on the triangle bit. We can then correct the state by applying a NOT gate on this bit:
\begin{center}
    \includegraphics[width=0.2\columnwidth]{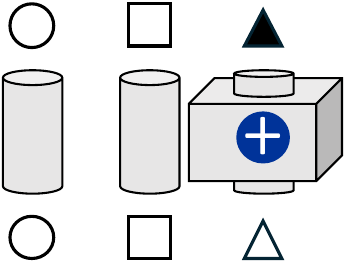}
\end{center}
This restores the correct logical bit value \hbox{\WCircle\!\!,} which is represented by the configuration \WWWCircleSquareTriangle on the physical bits. Here it is interesting to notice the following difference from unencoded information processing: In the latter case, we use all the possible configurations of the bits to encode information. On the other hand, when we use a logical encoding, only a subset of the configurations is used. Specifically, for a logical bit made of 3 physical bits, the available number of states is 8, but to define a logical bit we only use 2 of those 8 states. The remaining 6 states (\hbox{\WWBCircleSquareTriangle\!\!,} \hbox{\WBWCircleSquareTriangle\!\!,} \hbox{\WBBCircleSquareTriangle\!\!,} \hbox{\BWWCircleSquareTriangle\!\!,} \hbox{\BWBCircleSquareTriangle\!\!,} \hbox{\BBWCircleSquareTriangle\!\!}) are all \textit{outside the logical space} and their presence indicates an error.

~

What do we do if the probability for two bit-flip errors to happen simultaneously isn't so small that we can ignore this possibility? In this case, we would need to use more bits in our logical encodings. For example, we can use 5 physical bits instead of 3 for each logical state:
\[
\hbox{logical \WCircle}\rightarrow \quad\underbrace{\hbox{\includegraphics[width=0.18\columnwidth]{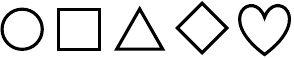}}}_{\hbox{5 physical bits}}\qquad\qquad\hbox{logical \BCircle}\rightarrow \quad\underbrace{\hbox{\includegraphics[width=0.18\columnwidth]{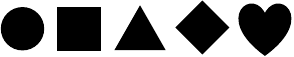}}}_{\hbox{5 physical bits}}
\]
Now if two bit-flip errors happen, we can still use majority voting to determine what the initial configuration must have been and which bits had the errors. Of course, this assumes that the probability for three simultaneous bit-flip errors is small enough that we can assume such events never happen. If we are also worried about these errors, then we'd need 7 physical bits, and so on.

\section{3-qubit bit-flip code}\label{sec:bitflip_code}

The encoding we defined above to protect a single bit from a bit-flip error is known as the \emph{bit-flip code}. It seems natural to try to extend this code to qubits, where now we talk about logical \emph{qubits} and physical \emph{qubits}. In the quantum version of the bit-flip code, each logical qubit is made up of three physical qubits, similarly to the classical case. However, we need to be careful here. Whereas classical bits can be copied, we know from Chapter~\ref{ch:orthogonality} that it is impossible to copy an unknown quantum state because of the no-cloning theorem, so we cannot take a qubit and duplicate its state twice on two other qubits to create the redundancy needed for a quantum bit-flip code. So we see already that quantum error correction must be a lot more subtle than its classical counterpart.

~

Another complication with quantum error correction is that in the quantum case, we also have superpositions and entangled states. Errors like random bit flips affect such states in a more complicated way. In the case of non-superposition states, bit-flip errors always transform the state to an orthogonal state, such that the states with and without the error are distinguishable. However, this is generally not the case for superposition states. To see this, consider the state \hbox{\WWBCircle\!\!.} A bit-flip error on this state changes it to \hbox{\WBBCircle\!\!,} which is not orthogonal to nor distinguishable from \hbox{\WWBCircle\!\!.} We must therefore be careful to choose logical states in such a way that errors transform them into states that are orthogonal to them so that errors can be detected.

~

We also have to worry about measurement-induced state collapse: If we want to perform a majority vote like in the classical bit-flip code, we would need to measure at least some of the qubits to check if and where an error occurred. However, measurements themselves can change quantum states, which is problematic if the whole goal is to detect and correct errors so that we can preserve a given logical state. We could perhaps avoid state-collapse issues by using the right measurement basis, but there are challenges with this as well as we'll see. These considerations made it initially unclear whether quantum error correction is even possible.

~

It was discovered in the mid 1990s that all of these challenges can be overcome. Although we cannot copy unknown quantum states, we can still create logical qubits out of several physical qubits in such a way that there is built-in redundancy. We will see that if the logical states are chosen in the right way, then states with and without bit-flip errors will be orthogonal, allowing for the errors to be detected. Moreover, we will see that by introducing extra qubits and performing measurements on those, we can check whether an error has occurred without collapsing the logical state. First we'll see how we can create logical qubits using three physical qubits, then we'll see how introducing and measuring extra qubits can tell us whether and where bit-flip errors occur on the physical qubits.

\subsection{Creating logical states}

The first step is to prepare a logical qubit state. The basic idea is that we will replace each configuration \WCircle in the original single-qubit state by \hbox{\WWWCircleSquareTriangle\!\!,} and we will replace each configuration \BCircle by \hbox{\BBBCircleSquareTriangle\!\!.} As a concrete example, suppose we have a qubit in the state \hbox{\WWBCircle\!\!.} This becomes
\begin{center}
\includegraphics[width=0.65\columnwidth]{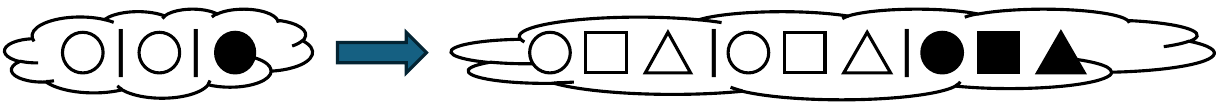}
\end{center}
We see that the single-qubit superposition state \WWBCircle becomes a three-qubit entangled state when it is encoded using the bit-flip code. Notice here that we are \emph{not} copying the initial superposition onto two other qubits, since that would lead to a separable state instead of the above three-qubit entangled state. And of course the no-cloning theorem would not allow us to do such copying if we didn't know the initial superposition state we were trying to encode. Instead, we are constructing a logical state that has redundancy built into each configuration, something which the no-cloning theorem allows even if we don't know the initial state. 

~

The replacement rules \WCircle$\to$\WWWCircleSquareTriangle and \BCircle$\to$\BBBCircleSquareTriangle are straightforward to implement if we know the state we are trying to encode, but what if we don't know the state? What if someone else hands us a qubit in an unknown state and asks us to encode it so that it's protected against bit-flip errors? Can we build a circuit that automatically does the encoding for us? The answer is yes. We can create logical states like the one above by introducing the other two physical qubits (square and triangle) in the state \WWSquareTriangle and then performing two CNOT gates. The circle qubit is the control for both CNOTs, while one CNOT has the square as the target, and the other CNOT has the triangle as the target:
\begin{center}
\includegraphics[width=0.45\columnwidth]{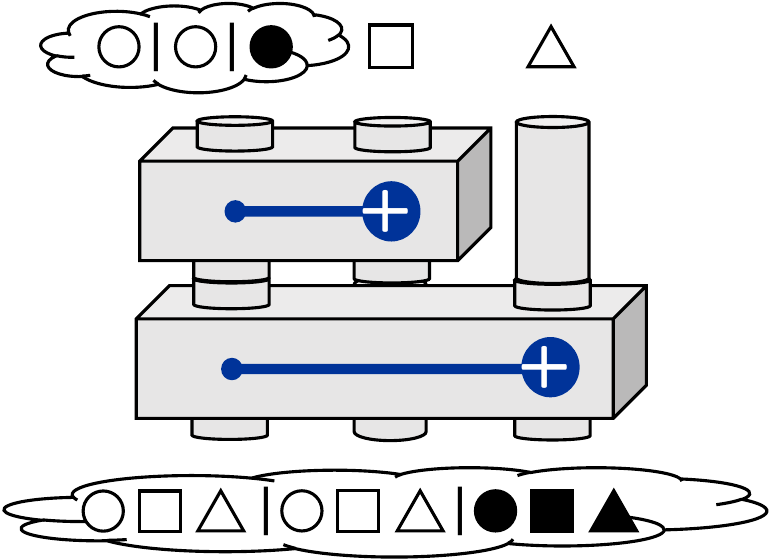}
\end{center} 
Note that we pass the square qubit through a tube that runs behind the second CNOT since the second CNOT does not take the square qubit as input.
The same two-CNOT circuit can be used to encode any single-qubit state \PsiMist into a logical state:
\begin{center}
\includegraphics[width=0.45\columnwidth]{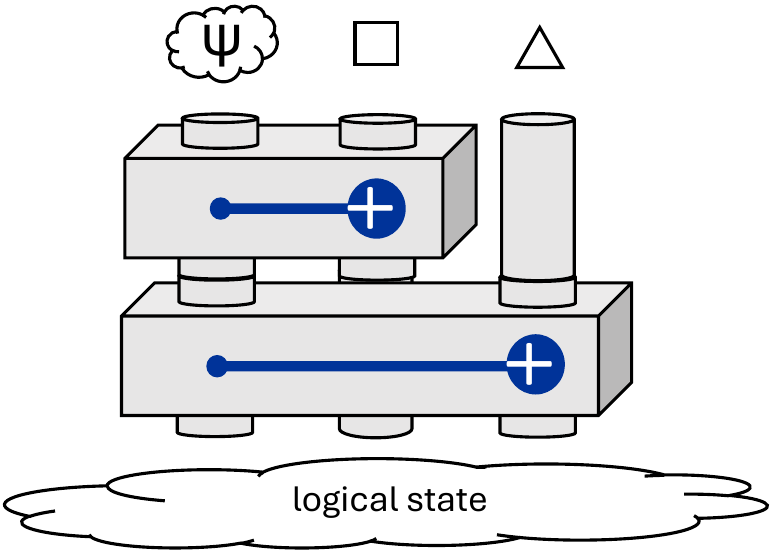}
\end{center} 
The circuit works because the CNOTs effectively copy the color of the circle qubit in each configuration onto the square and triangle qubits.

~

\exercise Find the logical state corresponding to this single-qubit state:
\begin{center}
\includegraphics[width=0.27\columnwidth]{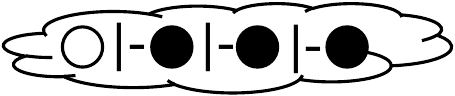}
\end{center}

~

\exercise Consider this three-qubit state:
\begin{center}
\includegraphics[width=0.3\columnwidth]{figures/WWW-mBBB_circle_square_triangle.pdf}
\end{center}
What single-qubit state is encoded in this state?

~

\subsection{Effect of bit-flip errors on logical states}

An important feature of this way of making logical states is that a bit-flip error will transform the state to some other, orthogonal state. To see this, suppose we are trying to preserve the logical state
\begin{center}
\includegraphics[width=0.45\columnwidth]{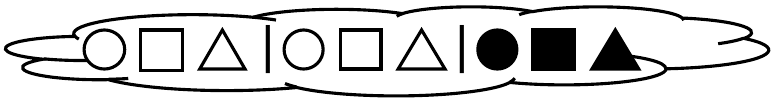}
\end{center}
And now suppose that the third physical qubit (the triangle) undergoes a bit-flip error. This will transform the state into
\begin{center}
\includegraphics[width=0.45\columnwidth]{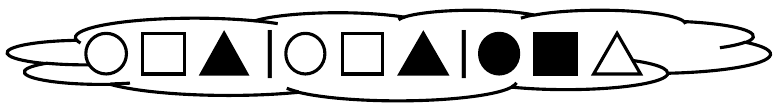}
\end{center}
You should confirm via explicit calculation that the above two states are orthogonal. This is guaranteed to be the case by the fact that the above two states involve different sets of configurations: The first state is a superposition involving \hbox{\WWWCircleSquareTriangle\!\!} and \hbox{\BBBCircleSquareTriangle\!\!,} while the second state involves \hbox{\WWBCircleSquareTriangle\!\!} and \hbox{\BBWCircleSquareTriangle\!\!.} Two states that don't have any configurations in common are necessarily orthogonal and thus distinguishable.

~

Bit-flip errors could also occur on the circle or square qubits. Assuming that at most one qubit undergoes an error, we have four possible scenarios:
\begin{center}
\includegraphics[width=0.7\columnwidth]{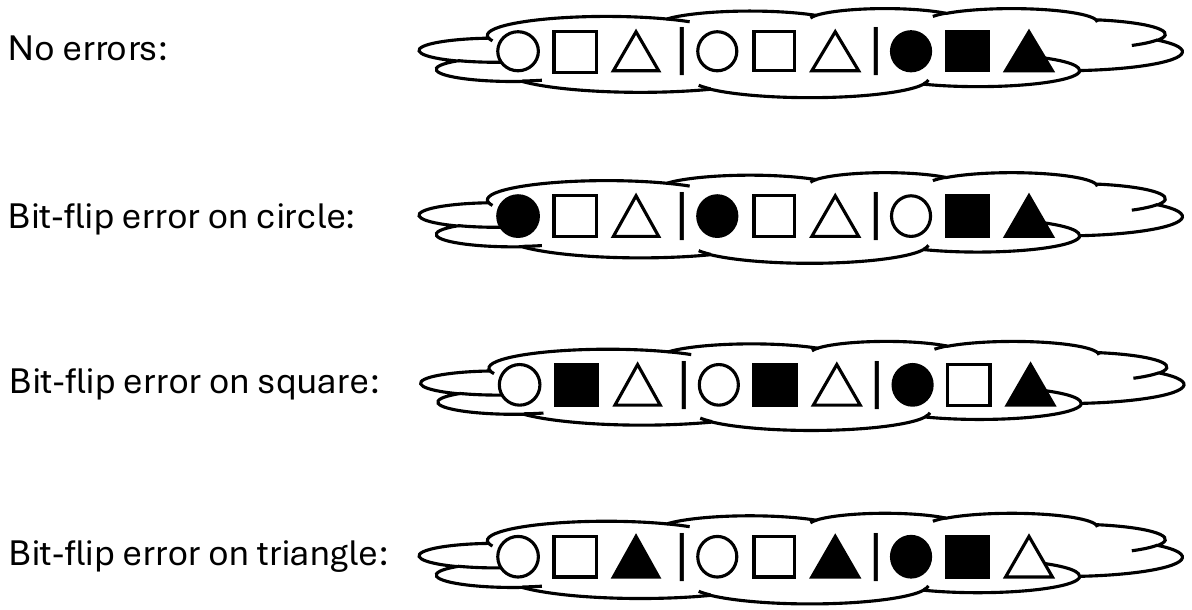}
\end{center}
We see that all the resulting states contain distinct sets of configurations, and thus they are all orthogonal to the original state and to each other. Note that this is the case for \textit{any} encoded state, not just the particular example discussed here. This will be important for determining where the error occurred, as we will now see.

\subsection{Detecting bit-flip errors}

Unlike the case of classical bits, where we can simply measure each physical bit to determine its value and proceed with error correction, in the quantum case we cannot do that. If we measured any of the three qubits, the state would change to the post-measurement state. For example, suppose there was a bit-flip error on the triangle qubit. If we were to measure any of the three qubits (or all of them), then the state would collapse to either  \hbox{\WWBCircleSquareTriangle\!\!} or  \hbox{\BBWCircleSquareTriangle\!\!} depending on the measurement outcome. Although either measurement outcome would reveal that there was a bit-flip error on the triangle qubit, it would be too late to correct it, since now the original quantum superposition state we were trying to preserve would be destroyed. 
If an error did occur, we need to figure out which qubit underwent the bit flip \textit{without learning the state of any of the three qubits individually} so that we don't destroy the original superposition. 

~

One way we could address this challenge would be to use what we know about orthogonal states: We can always find a measurement basis in which the states can be distinguished. As we saw in Chapter~\ref{ch:orthogonality}, this would amount to finding a circuit that transforms each of the four states from the four possible bit-flip scenarios into a distinct non-superposition state. After applying this circuit, we could then measure the square and triangle qubits in the Z basis without collapsing the state to determine if and where a bit flip occurred. After the measurement, we could perform the inverse circuit to restore each state to its original form. While this approach would allow us to learn if and where an error occurred without messing up the original superposition, it has a serious problem: We would have to know what the logically encoded state is in order to construct the appropriate measurement circuit. This is a problem because we want our error correction scheme to work for \emph{any} state, not just one or two specific states. Another issue with this approach is that it temporarily undoes the logical encoding. If an error occurs during this process, there will be no way to detect and fix it!

~

Is it possible to detect and correct bit-flip errors without having to know what the protected state is and without removing the logical encoding?
This seems like a difficult task, but fortunately it’s possible!  

~

How would we go about solving this problem? It helps to notice that if we inspect the two configurations that enter the logical encoding,  \WWWCircleSquareTriangle and  \hbox{\BBBCircleSquareTriangle\!\!,} and contrast them with any configuration outside the logical space, for example \hbox{\WWBCircleSquareTriangle\!\!,} \hbox{\WBWCircleSquareTriangle\!\!,} etc., we see that what is special about the two logical configurations is that all the physical qubits are the same color. \emph{Any} logically encoded state will only include these two same-color configurations. On the other hand, in each of the other six configurations (\hbox{\WWBCircleSquareTriangle\!\!,} \hbox{\WBWCircleSquareTriangle\!\!,} \hbox{\WBBCircleSquareTriangle\!\!,} \hbox{\BWWCircleSquareTriangle\!\!,} \hbox{\BWBCircleSquareTriangle\!\!,} \hbox{\BBWCircleSquareTriangle\!\!}), one of the three qubits has a different color from the other two. This means that if we want to simply know whether there is an error or not, we can ask the following question:

~

\textit{If you compare the circle and square qubits and also the square and triangle qubits, will you find that their colors match or not?}

~

By ``match or not", we mean whether they always yield the same measurement outcomes or not. For an entangled state like 
\begin{center}
\includegraphics[width=0.3\columnwidth]{figures/WWW-BBB_circle_square_triangle.pdf}
\end{center}
we know that the measurement outcomes of all three qubits are the same (they agree): If we measure the circle qubit and obtain \hbox{\WCircle\!\!,} then subsequent measurements of the other two qubits must yield \hbox{\WWSquareTriangle\!\!.} Similarly, if we obtain \hbox{\BCircle\!\!,} then the outcomes for the square and triangle must be \hbox{\BBSquareTriangle\!\!.} On the other hand, if we instead start with a state like
\begin{center}
\includegraphics[width=0.3\columnwidth]{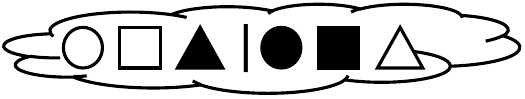}
\end{center}
then measurement outcomes of the circle and square qubits will always agree, while outcomes for the triangle will never agree with those of the other two qubits.

~

If we could somehow check whether the circle and square qubits match and whether the square and triangle qubits match, \emph{without} learning any information about the state (color) of an individual qubit, then we could detect errors \emph{without} having to know what the logically encoded state is and \emph{without} collapsing the superposition or taking the state out of the logical encoding. Notice that we only need to make two agreement checks: circle-square and square-triangle, since this is enough to determine if and where an error occurred. Here's a table summarizing what we learn from the four possible outcomes of these two checks:
\begin{center}
\includegraphics[width=0.5\columnwidth]{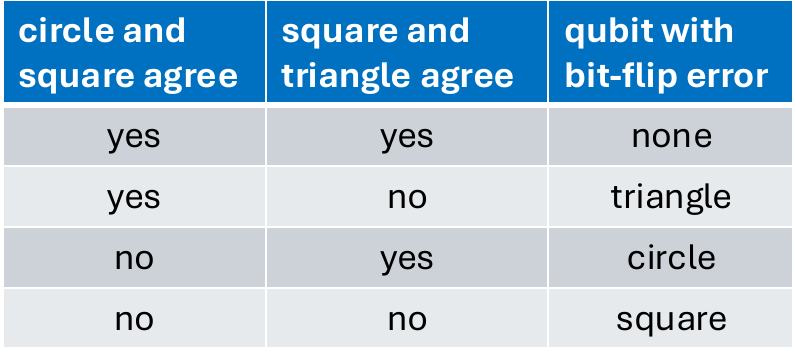}
\end{center}

~
\newpage

\noindent{\bf\emph{Using auxiliary qubits}}

~
 
Now that we came up with this general strategy to solve the problem, it remains to see how we can perform these pair-wise agreement checks on the qubits using measurements. How do we perform a measurement that gives us exactly the information we want and not more, such that we do not collapse the quantum state? The trick is to use extra, auxiliary qubits. We will see that if we entangle these auxiliary qubits with our physical qubits in the right way, then we can learn whether pairs of physical qubits agree or not by measuring only these auxiliary qubits, thus avoiding a collapse of the logical state we are trying to protect.

~

Let's see how this works. First of all we need to figure out how many auxiliary qubits we need. Then we need to determine what gates to apply before we measure them. Above, we saw that there are four possible scenarios: No error, a bit flip on the circle qubit, a bit flip on the square  qubit, and a bit flip on the triangle qubit. And we know that we can figure out which scenario took place by seeing which of the four possible outcomes we get from the two pair-wise agreement checks, as summarized in the table above. We can use two auxiliary qubits to keep track of which agreement-check outcome we get: yes-yes, yes-no, no-yes, or no-no. Let's use diamond and heart shapes for these two qubits. We'll use the diamond qubit to store the outcome of the circle-square agreement check, while the heart qubit will store the outcome of the square-triangle agreement check. The four scenarios are then:
\begin{center}
\includegraphics[width=0.8\columnwidth]{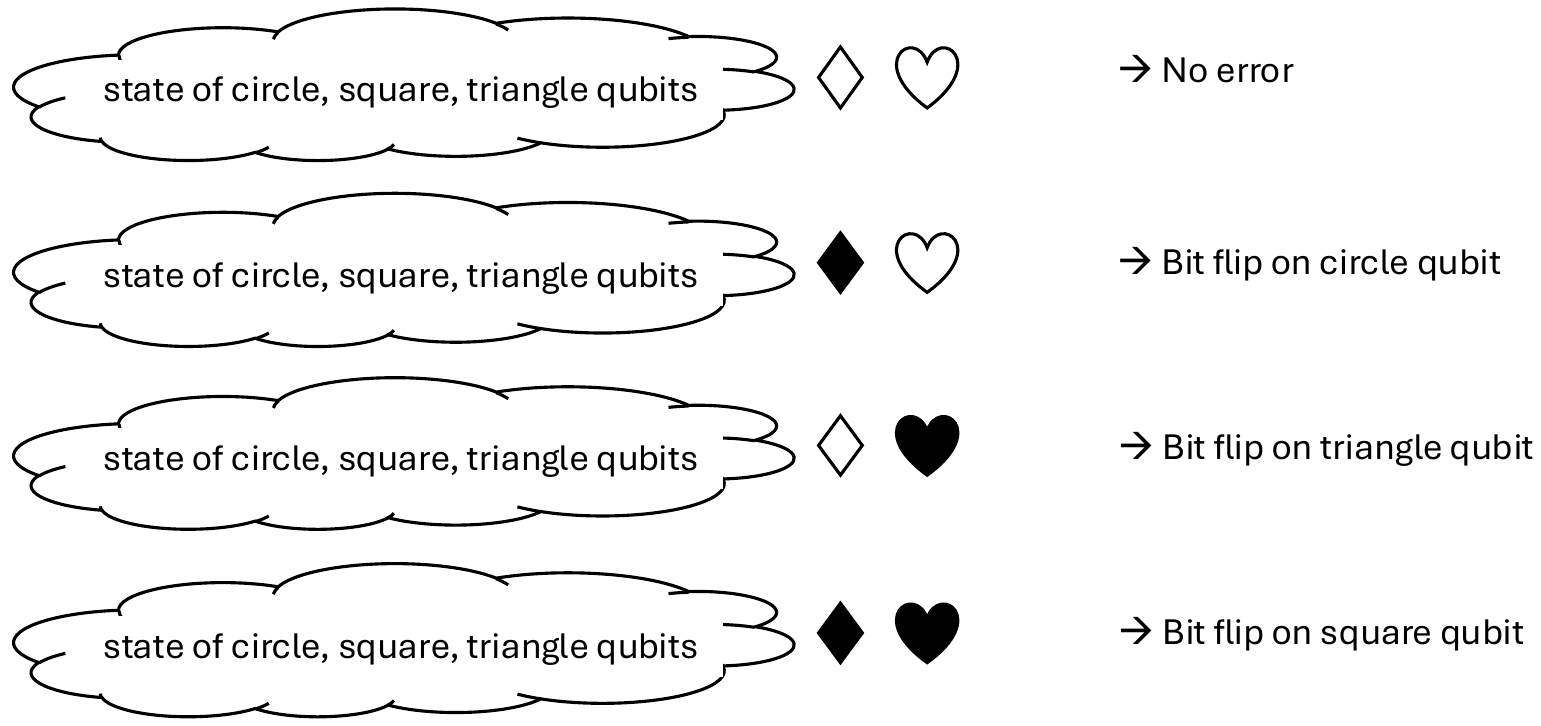}
\end{center}

~

Next, we need to find a circuit that takes as input the three physical qubits of our logical state plus the two auxiliary qubits (prepared in the \WWDiamondHeart state), and produces an output in which the auxiliary qubits have changed color depending on if and where a bit-flip error occurred. Let's call this the Bit-flip Error Detector circuit. It must have the following input/output rules:
\begin{center}
\includegraphics[width=\columnwidth]{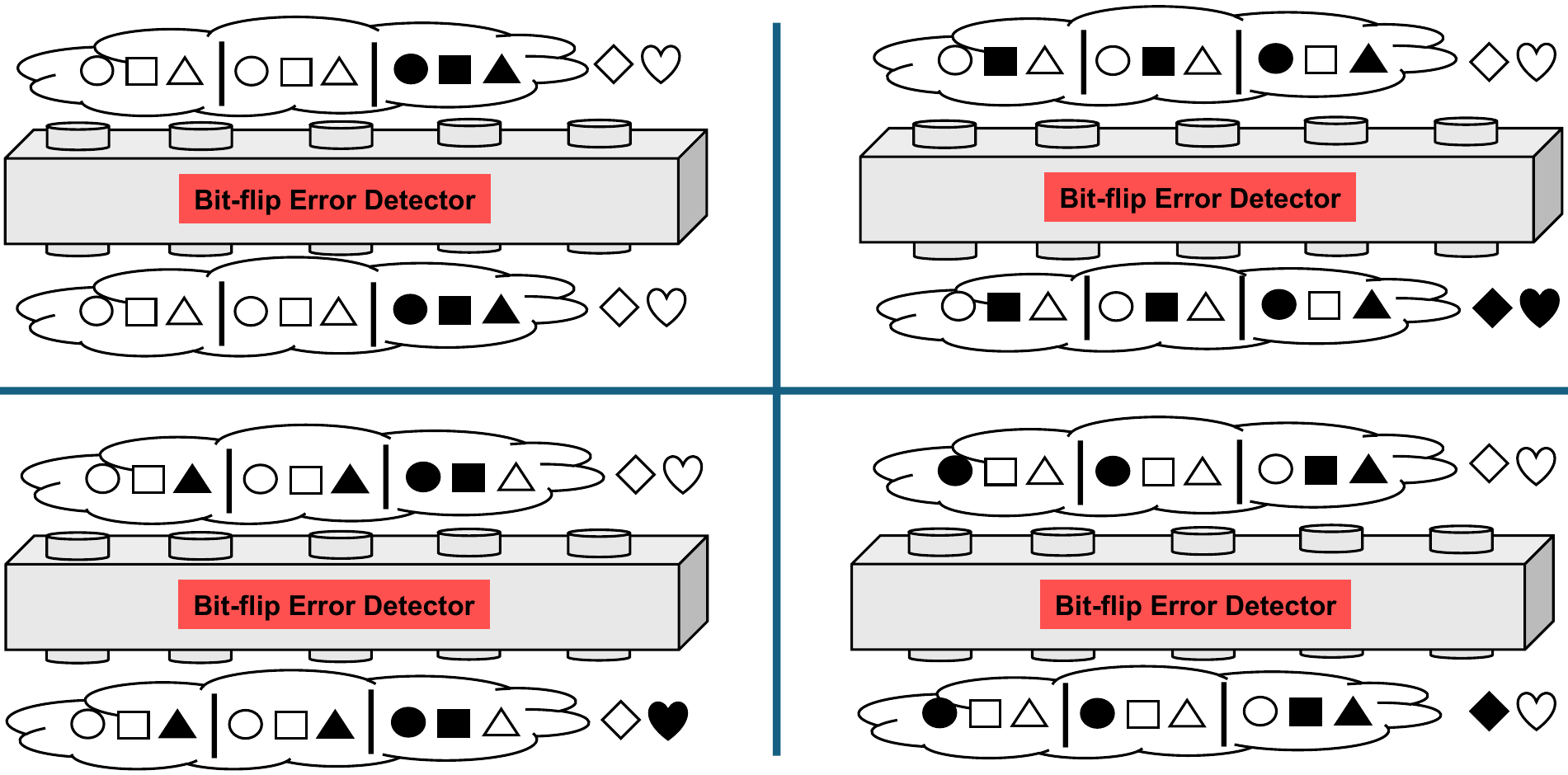}
\end{center}
Here, we are showing the rules for the specific logical state we considered earlier, but the analogous rules must hold for any logical state encoded with the 3-qubit bit-flip code.
Importantly, notice that the Bit-flip Error Detector Circuit only changes the auxiliary qubits, while it leaves the logical state intact. We can then measure the output auxiliary qubits to learn if/where a bit flip occurred, and if needed, apply a NOT gate to the corresponding physical qubit to correct the error.

~

The last thing we need is to figure out what gates to put together to make the Error Detector Circuit. Before we launch into that, this is a good time for you to pause, make sure you understand the contents of the last few pages, and once you do that perhaps try to figure out on your own how to construct the Bit-flip Error Detector Circuit. 

~

\noindent{\bf\emph{Building the Bit-flip Error Detector Circuit}}

~

As a first step toward constructing the Bit-flip Error Detector Circuit, consider two qubits (circle and square) in a non-superposition state and a third, diamond qubit in the state \hbox{\WDiamond\!\!.} If we perform two CNOT gates, one with the circle qubit as the control and the diamond as the target, and the other CNOT with the square qubit as the control and the diamond as the target, we see the following: For the \WWWCircleSquareDiamond and \BBWCircleSquareDiamond states, the diamond (target) qubit either does not change its color at all or its color changes twice. Either way, after the two CNOTs, the diamond qubit will still be in state \hbox{\WDiamond\!\!.} If, however, the initial state is \WBWCircleSquareDiamond or \hbox{\BWWCircleSquareDiamond\!\!,} then one (and only one) of the two CNOTs will be activated, changing the color of the diamond qubit to \hbox{\BDiamond\!\!.} Therefore, the two CNOTs together imprint information onto the diamond qubit about whether the circle and square have the same color or not: If it's \hbox{\WDiamond\!\!,} then the circle and square have the same color, while if it's \hbox{\BDiamond\!\!,} they don't. Crucially, the diamond qubit doesn't have any information about the individual colors of the circle or square. This means that if the circle and square are in a superposition state that includes only same-color configurations, like \hbox{\WWBBCircleSquare\!\!,} or in a superposition with only opposite-color configurations, like \hbox{\WBmBWCircleSquare\!\!,} 
then the state of the circle and square qubits will not be affected by a measurement of the diamond qubit.

~

\exercise Consider the state
\begin{center}
\includegraphics[width=0.3\columnwidth]{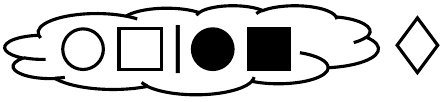}
\end{center}
Apply the two CNOTs described above (one with the circle as the control and the diamond as the target, and the other with the square as the control and the diamond as the target). Consider a subsequent measurement of the diamond qubit. What are the possible outcomes and corresponding post-measurement states? Repeat the same analysis for this state:
\begin{center}
\includegraphics[width=0.3\columnwidth]{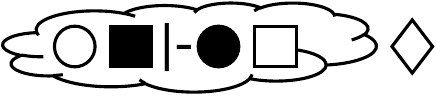}
\end{center}

~

The two-CNOT strategy described above is precisely the idea we will use to build the Bit-flip Error Detector Circuit for the three-qubit bit-flip code. Of course, we now have three physical qubits that make up the logical qubit, and we need two auxiliary qubits to store the information about whether pairs of physical qubits have the same color or not. This means we need to apply two pairs of CNOTs---one to check whether the circle and square are the same color, and the other to check whether the square and triangle are the same color. Here is the full circuit:
\begin{center}
\includegraphics[width=\columnwidth]{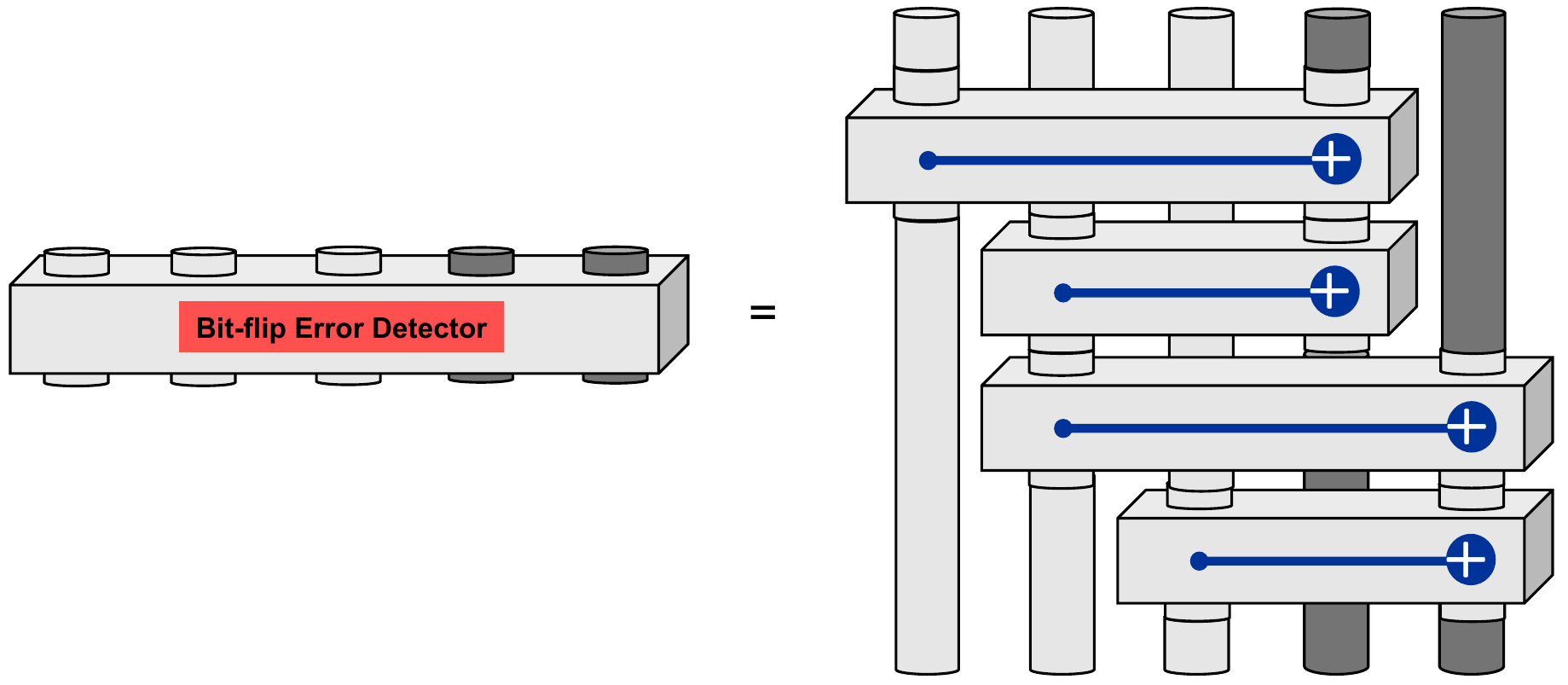}
\end{center}
Here, the dark gray tubes correspond to the two auxiliary qubits, and we again pass some tubes behind CNOTs that do not act on those qubits. In this version of the Bit-flip Error Detector Circuit, we have chosen to check whether the circle and square agree and whether the square and triangle agree. However, if we preferred, we could also choose to check other two-qubit combinations, for example circle-square and circle-triangle. Checking any pair of two-qubit combinations would allow us to determine whether and where a bit flip occurred.

~

\noindent{\bf\emph{Summary of the bit-flip code}}

~

Before we move on to consider other types of errors beyond bit flips, let us recap the general strategy: We use multiple physical qubits (in the code above, 3) to encode one logical qubit (i.e., one quantum bit of information). To do this, we select two configurations, in this case \WWWCircleSquareTriangle and \hbox{\BBBCircleSquareTriangle\!\!,} to represent the two logical states of the qubit. The collection of all possible quantum states that only involve these two configurations is called the \emph{code subspace}. All other remaining states that involve configurations beyond the two we chose are said to be \textit{outside the code subspace}. We build the Error Detector Circuit such that we can find out whether we are in the code subspace or not, but we do not find out specifically which state within the code subspace we have, as this would destroy the information. Moreover, if we are outside the code subspace, we learn which error occurred, and we can then correct it (using a NOT gate in the case of a bit-flip error). This general strategy can be applied to build other types of logical encodings that help protect against other types of errors, as we will see in the following sections.

\section{3-qubit phase-flip code}\label{sec:phaseflip_code}

Unlike states of classical bits, states of qubits can have \emph{phases}, which is the technical word researchers use for the minus signs we can have in superpositions. For example, as we know from earlier chapters, the state \WBCircle is different from (and in fact orthogonal to) the state \hbox{\WmBCircle\!\!.} In addition to bit-flip errors, another type of error that can afflict qubits are so-called \emph{phase-flip} errors, which are equivalent to random applications of Z gates. This is a uniquely quantum error since it only matters for superposition states (minus signs don't matter for non-superposition states). To figure out how we would adapt our error-correcting code to deal with phase-flip errors, we will first assume that this is the \textit{only} error that can happen. In particular, we will assume that bit-flip errors don't happen. Of course, in reality both types of errors can happen at the same time, but it helps to first see how we can deal with phase-flip errors on their own before we tackle this more general situation. We will also assume that the probability for two phase-flip errors to happen at the same time is much smaller than the probability for one such error to happen, similarly to what we assumed for bit-flip errors earlier.

~

Perhaps the simplest way to understand how we can detect and correct phase-flip errors is to think about the analogy to bit-flip errors. We saw above that bit-flip errors can be represented by random NOT gates, and in the bit-flip code we used redundancy in the Z basis to encode our logical qubit onto 3 physical qubits. That is, we used the replacement rules \WCircle$\to$\WWWCircleSquareTriangle and \BCircle$\to$\BBBCircleSquareTriangle to make logical states protected against bit-flip errors. Notice that the NOT gate transforms each Z basis state into the other: \WCircle $\to$ \BCircle and \BCircle $\to$ \hbox{\WCircle\!\!.} In a similar fashion, the Z gate transforms \WBCircle into \WmBCircle and \WmBCircle into \hbox{\WBCircle\!\!.} This observation suggests that we should make logical states using the following replacement rules to protect against phase-flip errors:
\[
\hbox{\WCircle}\to \;\;\hbox{\WBCircle\WBSquare\WBTriangle}
\]
\[
\hbox{\BCircle}\to \;\;\hbox{\WmBCircle\WmBSquare\WmBTriangle}
\]

~

\exercise Find the logical state for this single-qubit state: \WWBCircle

~

With this encoding, we can perform pairwise agreement checks like we did for bit-flip errors in the previous section. However, now we need to check whether pairs of qubits agree in the X basis. For example, we need to check whether the circle and square qubits are either in \WBCircle\WBSquare or in \hbox{\WmBCircle\WmBSquare\!\!.} If they are instead in either the state \WBCircle\WmBSquare or in \hbox{\WmBCircle\WBSquare\!\!,} then the mismatch between these states tells us a phase-flip error occurred, and if we can find a circuit and subsequent measurement that checks for such a mismatch, then we could deduce whether a phase-flip error occurred on either the circle or square qubit. We'll call this circuit the Phase-flip Error Detector Circuit.

~

So our task now is to figure out the Phase-flip Error Detector Circuit that will allow us to make this pairwise comparison of qubits in the X basis. Here, we can exploit the fact that we can switch between the Z and X bases using the Hadamard gate. In some ways, this is similar in spirit to the approach we took when we discussed measurements in different bases in Chapter~\ref{ch:orthogonality}. The circuit that checks for a phase-flip error on a single qubit then involves: a Hadamard gate to take the \WBCircle and \WmBCircle states to \WCircle and \hbox{\BCircle\!\!,} respectively, followed by the circuit that compares the qubit states in the bit-flip code, namely the Bit-flip Error Detector:  
\begin{center}
\includegraphics[width=\columnwidth]{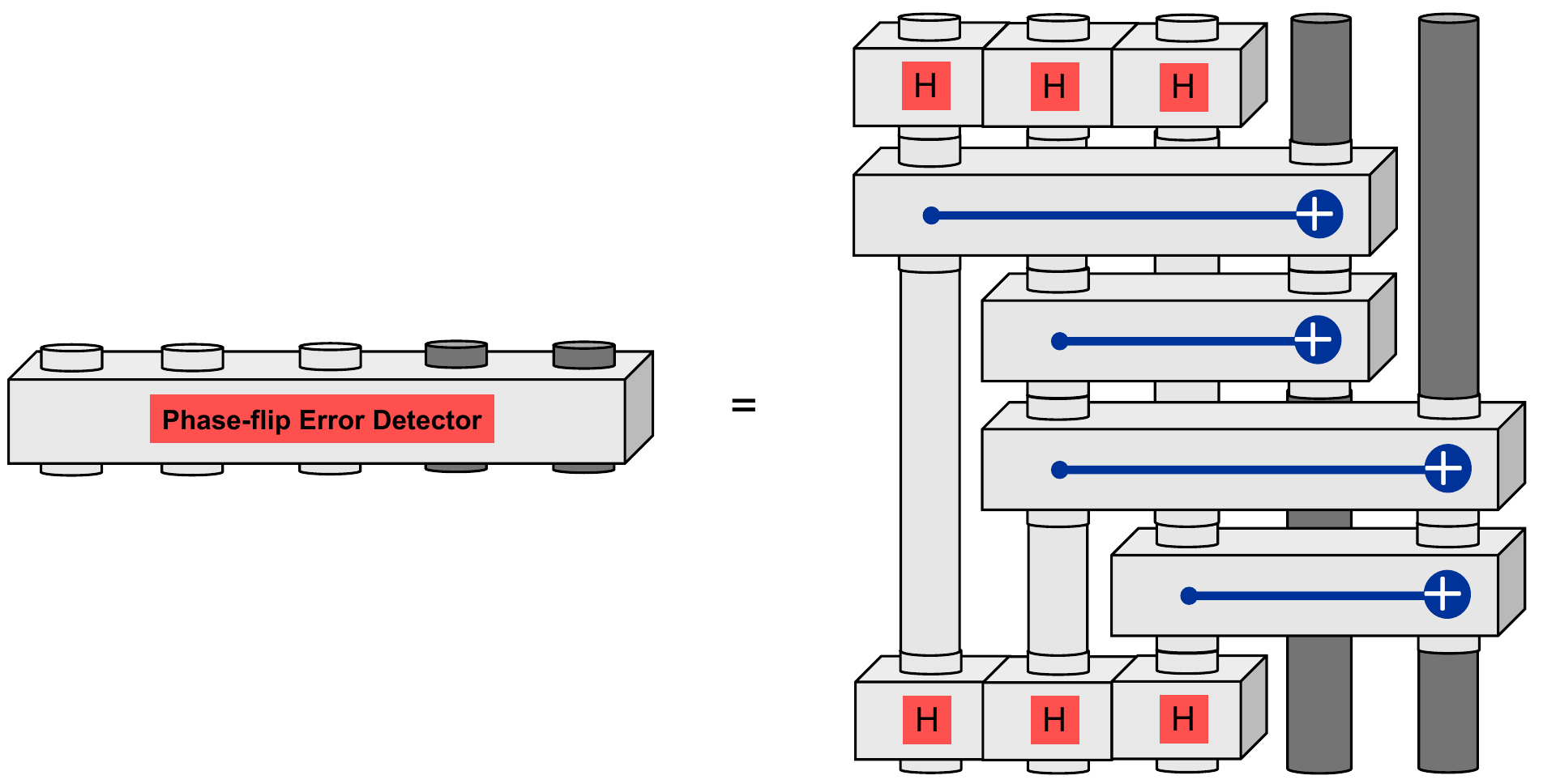}
\end{center}
Just as for the Bit-flip Error Detector, the Phase-flip Error Detector also uses two auxiliary qubits on which it writes the information about whether pairs of physical qubit states agree or not. We again used dark gray tubes for these qubits.

~

\exercise Consider the following two single-qubit states:\\
(i) \WmBCircle \\
(ii) \WBBBBCircle\\
For each of these states, do/answer the following:\\
(a) Write down the logical qubit state using the phase-flip code.\\
(b) How would you create this state starting from one physical qubit in this state and two additional qubits in the state \hbox{\WWSquareTriangle\!\!?}\\
(c) Check that the Phase-flip Error Detector Circuit works.

~

The Phase-flip Error Detector circuit depicted above has a disadvantage in that the Hadamard gates change the logical state temporarily during the circuit (check this!). This means that the information is temporarily unencoded and hence exposed to errors during the implementation of this circuit, allowing it to potentially become corrupted in a way that cannot be corrected. Fortunately, there exist alternative circuits that can reveal the presence of phase-flip errors \emph{without} decoding the logical information during the circuit. Here is one such circuit:
\begin{center}
\includegraphics[width=\columnwidth]{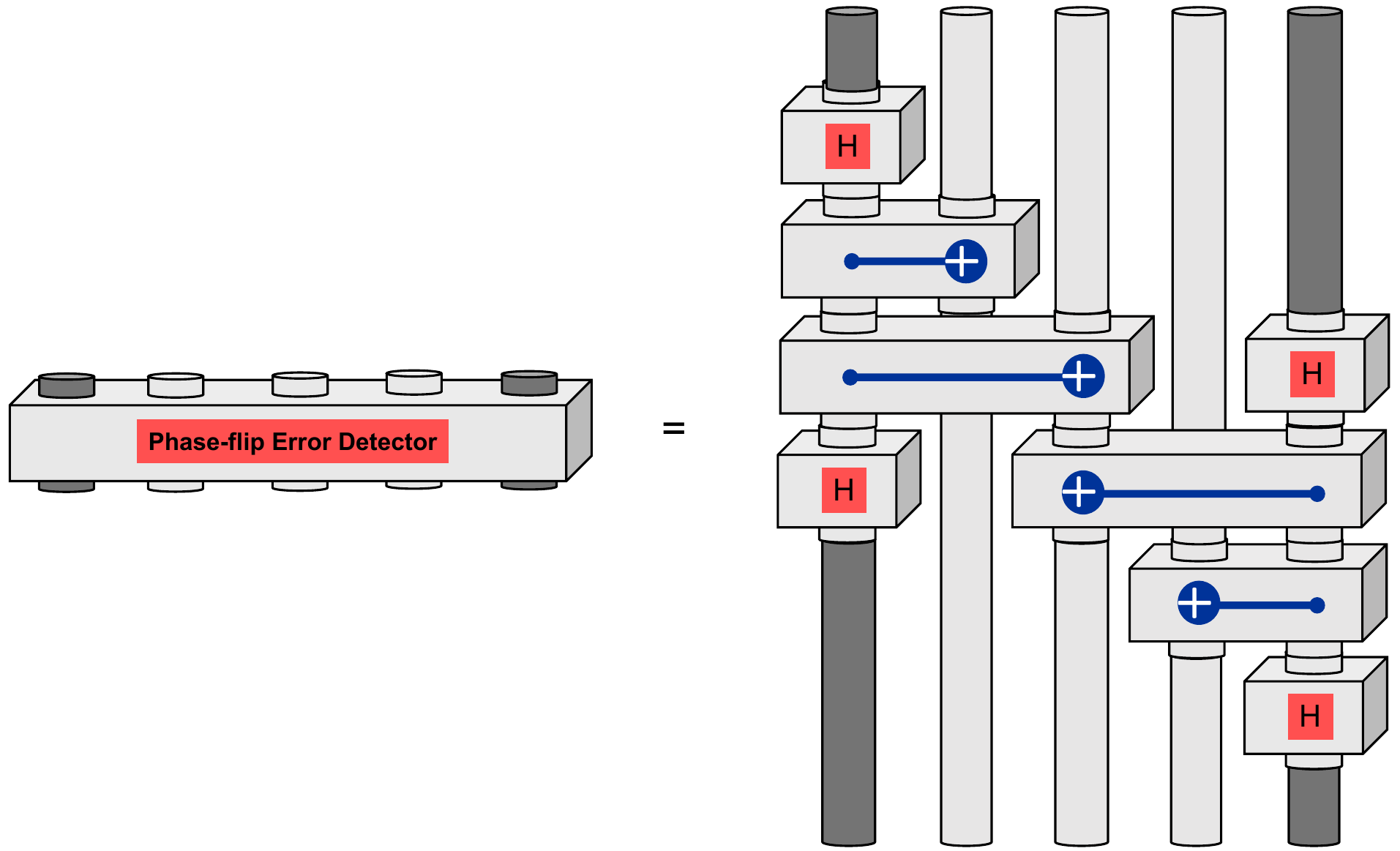}
\end{center}
Here, we chose to move one of the auxiliary qubits to the left side of the circuit to make the circuit a little easier to understand. Notice that now only the NOT portions of CNOT gates act on the physical qubits contained within the logical state, while the Hadamard gates now only act on auxiliary qubits. This is the key reason why this circuit does not decode the logical information.

~

\exercise Check that the alternative version of the Phase-flip Detector Circuit shown above still properly detects phase-flip errors \emph{without} decoding the logical information during the circuit.

~

Now that we have the Phase-flip Error Detector Circuit, the final step is to correct the phase-flip error if it has occurred; this time, the correction gate will be at most a Z gate on one of the qubits. 

~

\exercise For each of the four possible outcomes for the auxiliary qubits, what gate should be applied to which qubit in order to correct the error?

~

Now that we know how to combat bit-flip and phase-flip errors separately, we can consider the combination of the two possibly happening at once. This means that with some probability we can have an X, Z, or both X and Z errors occurring on any one qubit, or no error at all. Our task is to figure out a logical encoding that protects against such errors. This is the topic of the next section.

\section{Shor's 9-qubit code}\label{sec:shor_code}

A conceptually simple way to protect against two kind of errors is to use \textit{concatenation} of codes: First make a circuit that defines logically encoded states that are protected against one type of error; then make a circuit that takes several of these logical qubits and uses them as if they were physical qubits to make a second logical encoding that protects against the second type of error. If the first encoding uses $n$ physical qubits to make one logical qubit, and if the second encoding uses $m$ qubits, then the total number of qubits we need to protect against both types of error will be $n\times m$. If we do this for the bit-flip and the phase-flip codes we saw above, we obtain a logical encoding that uses 9 physical qubits. This is known as the Shor code.

~

Following this procedure we arrive at the following logical Shor encoding: \\

\noindent\includegraphics[width=\columnwidth]{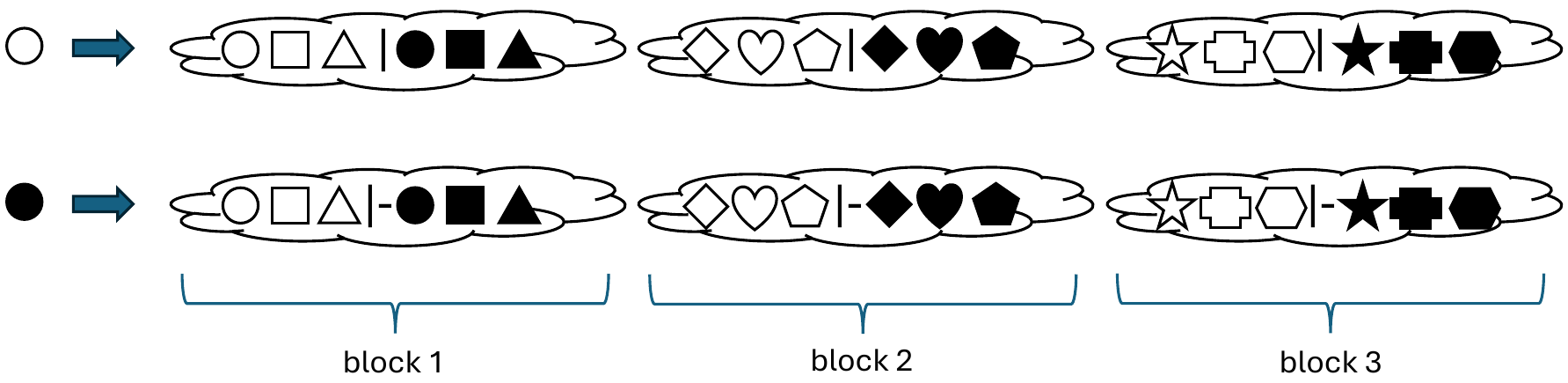}\\

\noindent The first line is the logically encoded 0 state, while the second line is the logically encoded 1 state. Notice that the 9 physical qubits separate into three blocks, with each block containing 3 physical qubits. A bit-flip error on a qubit within each of the blocks is a detectable error. To check for a bit flip, we compare the qubits within each block according to the bit-flip code of Chapter~\ref{sec:bitflip_code}. Now of course we need more auxiliary qubits. Since two such qubits are needed per three-qubit block, we need a total of 6 auxiliary qubits. By checking for agreement between the circle and square qubits and between the square and triangle qubits, we can detect a single bit-flip error in the first block by recording this information onto two auxiliary qubits and then measuring them. Similarly, by checking for agreement between the diamond and heart qubits and between the heart and pentagon qubits, we can detect a single bit-flip error in the second block. And finally, we can check for agreement between the star and cross qubits and between the cross and hexagon qubits in the third block to see if a bit-flip error occurred there. 

~

\exercise Check that this code allows for up to three single-qubit bit flips so long as they occur on different blocks. 

~

Now, let us focus on phase-flip errors. If any one of the three qubits in each block undergoes a Z error, the resulting state will be outside the code space and will have one minus sign in the case of the logical 0 state and two minus signs in the case of the logical 1 state. For example, if the diamond qubit undergoes a Z error, the two logical states become corrupt in the following way:\\

\noindent\includegraphics[width=\columnwidth]{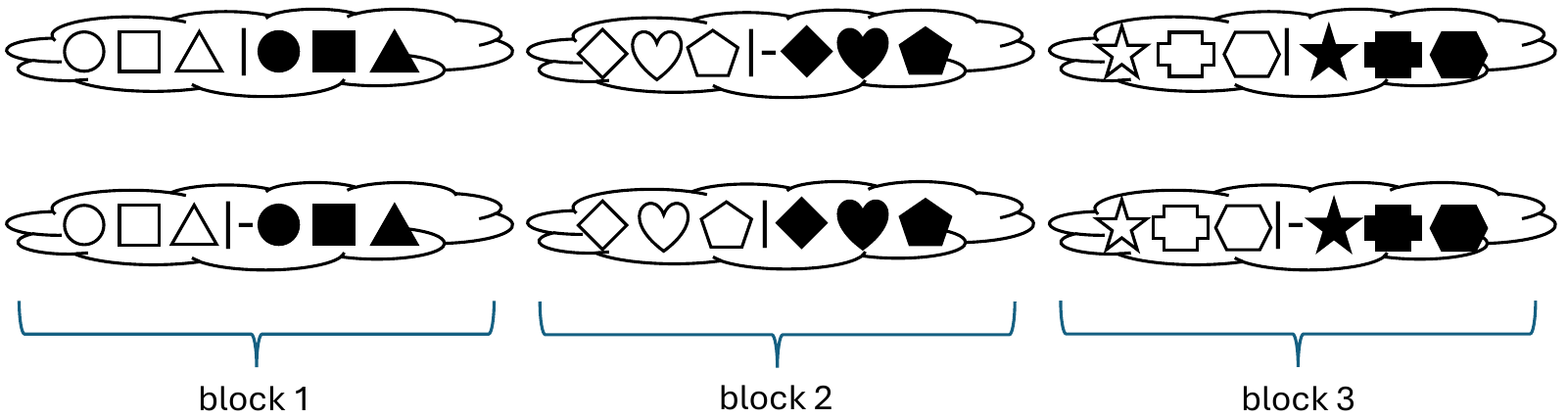}\\

\noindent In fact, notice that a Z error on \textit{any one} of the three qubits in the second block results in the exact same corrupt state! We will return to this point later. 

~

To detect a single phase-flip error in any one block, we need to compare the phases \textit{between blocks} the same way we did for individual physical qubits in the phase-flip code. So, here we need to compare blocks 1 and 2 and blocks 2 and 3. This can be done with the circuit shown below. \\

\begin{center}
\includegraphics[width=\columnwidth]{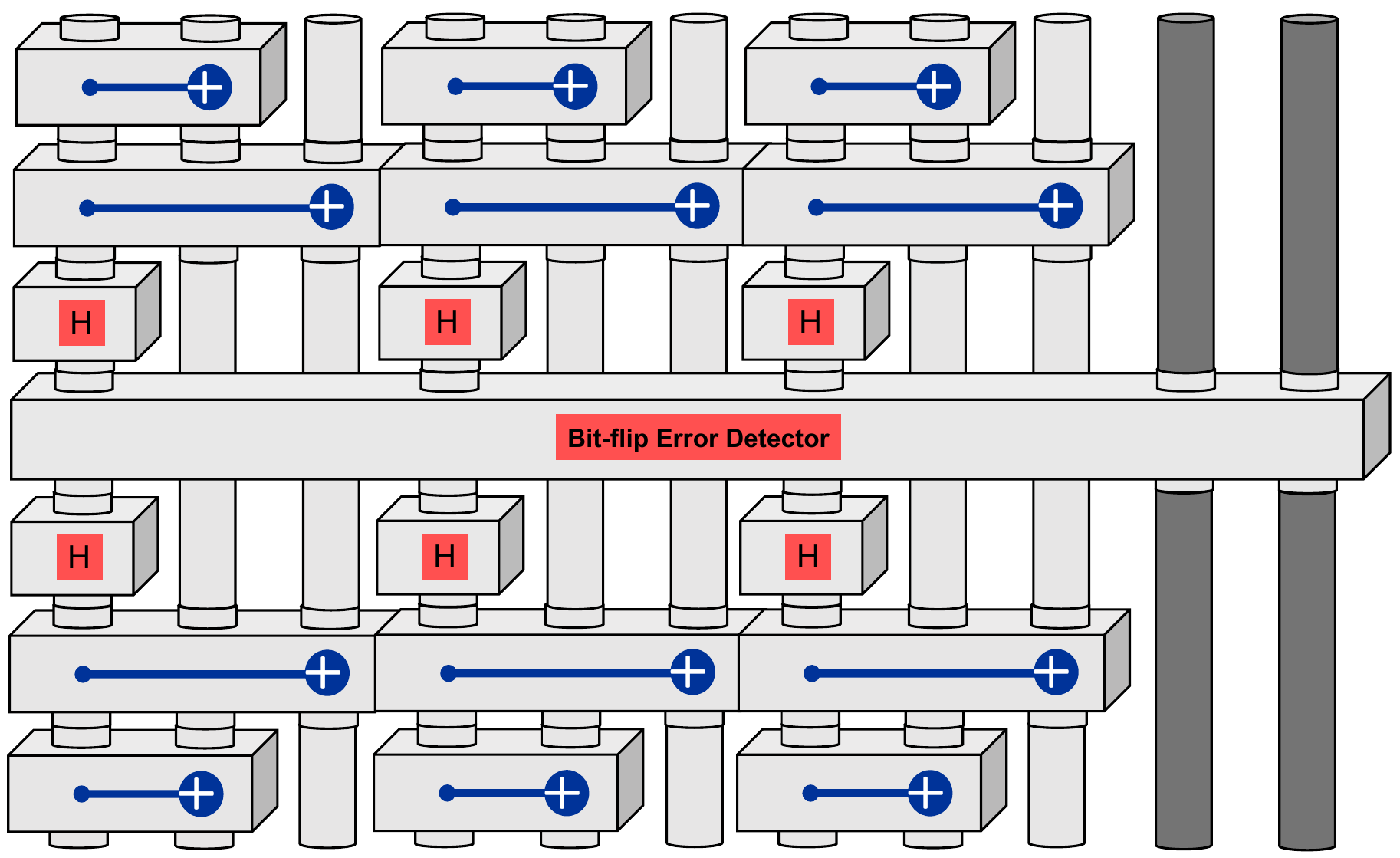}
\end{center}
This circuit uses two auxiliary qubits (the ones that get inserted into the two right-most input ports) to tell us whether and in which block a phase-flip error has occurred.

~

\exercise Check that the first two layers of the circuit above (ignoring the last two input ports) convert the logically encoded 0 and 1 states into non-superposition states of 9 qubits. The inverse of these two layers is a circuit that creates the logically encoded states.

~

\exercise Check that the circuit above indeed detects phase-flip errors on any of the 9 physical qubits involved in the logical encoding. Assuming that the two auxiliary qubits are both white in the input state, how can you deduce where a phase-flip error occurred by looking at the output state of the auxiliary qubits? 

~

\begin{figure}
    \centering
    \includegraphics[width=0.8\linewidth]{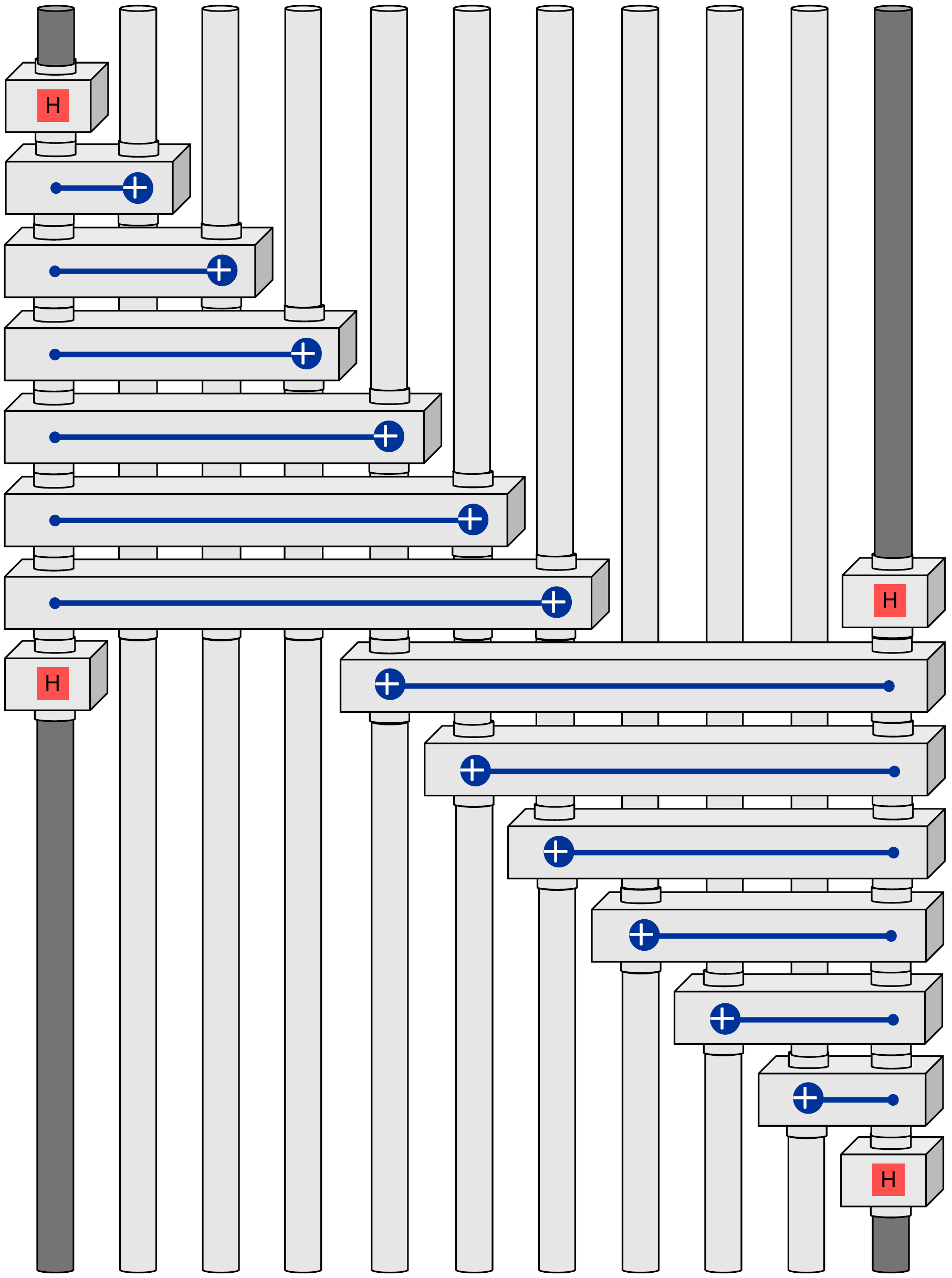}
    \caption{Alternative phase-flip error detector circuit for the 9-qubit Shor code.}
    \label{fig:shor_code_alternative_phaseflip_error_detector_circuit}
\end{figure}

As you saw from the previous two Exercises, the above Phase-flip Error Detector circuit for the Shor code indeed works. However, it suffers from the drawback that the circuit decodes the logical state partway through, similarly to what we saw with the first version of the Phase-flip Error Detector circuit for the Phase-flip code earlier. As we discussed above, this is not a good idea, because temporarily removing the logical encoding can expose the stored information to errors. Fortunately, as for the Phase-flip code, here too there exist other circuits that can also detect phase-flip errors without decoding the logical state. An example is shown in Fig.~\ref{fig:shor_code_alternative_phaseflip_error_detector_circuit}.

~

\exercise Confirm that the circuit shown in Fig.~\ref{fig:shor_code_alternative_phaseflip_error_detector_circuit} can indeed detect phase-flip errors without decoding the logical state.

\chapter{From mists and boxes to linear algebra}
\setcounter{ProblemNumber}{0}
\setcounter{ExerciseNumber}{0}

Throughout the book, we have been using a pictorial approach to quantum information processing based on mists and boxes. This approach has the advantage that it can provide intuition about the key concepts of quantum information without relying on fancy math, which can take time to master and may be intimidating to beginners. However, the pictorial approach has the disadvantage that it becomes tedious to draw mists and circuits when we have more than a handful of qubits, as you may have noticed in the previous chapter. In this chapter, we will show that there is a shortcut to writing states and finding the outputs of circuits that comes from the fact that when we pass quantum states through circuits, we are doing \emph{linear algebra}. If you aren't familiar with linear algebra, don't worry, we'll explain it here, at least the parts of it that are relevant to what we have been doing throughout this book. Our pictorial formalism is equivalent to linear algebra---it's just a rather unconventional way of describing it. This means that you won't learn any new concepts in this chapter, but you will learn a more efficient (and more abstract) way of performing quantum calculations. This more conventional approach is also what researchers use, so it helps to see how it works in case you want to do further reading beyond this book.

\section{From mists to vectors}\label{sec:mists_vectors}

The main objects in linear algebra are \emph{vectors}. These are essentially just collections of numbers written together in a column with parentheses or brackets around them. Here is an example:
\[
\begin{pmatrix} 3 \cr 0 \cr 4 \cr 1 \end{pmatrix}\;.
\]
The different numbers in the vector are called \emph{components}. Here, the first component is 3, the second component is 0, and so on. We can call this a 4-component vector since it contains four components.

~

The first step in seeing how the pictorial formalism relates to linear algebra is to relate mists to vectors. Consider the following two-qubit state:
\begin{center}
    \includegraphics[width=0.35\columnwidth]{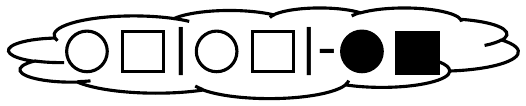}
\end{center}
The configuration \WWCircleSquare appears twice. Instead of drawing it twice in the mist, we could just put a `2' in front of this configuration to remind ourselves that it appears twice:
\begin{center}
    \includegraphics[width=0.32\columnwidth]{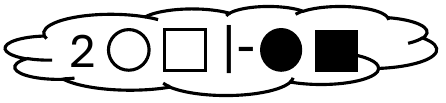}
\end{center}
The `2' here is just the number of occurrences of the configuration \hbox{\WWCircleSquare\!\!.} Similarly, we know that the occurrence of the \BBCircleSquare configuration is -1, and we could also write this explicitly in the mist. For a general two-qubit mist, we could also have the \WBCircleSquare and \BWCircleSquare configurations, but since these don't appear in the present example, we would say that the occurrences for these configurations are 0. However, if we wanted to make all of this more explicit, we could draw the mist like this:
\begin{center}
    \includegraphics[width=0.65\columnwidth]{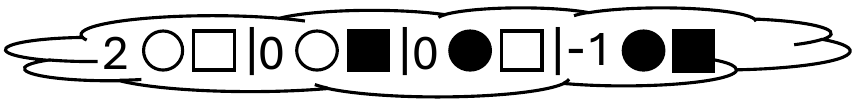}
\end{center}
Here, we are explicitly writing the occurrences of all four possible configurations of two qubits directly in the mist, not just the ones that have a nonzero probability of being the outcome of a measurement.

~

We can construct a table in the usual way to work out the probabilities for each possible outcome when both qubits are measured:
\begin{center}
    \includegraphics[width=0.6\columnwidth]{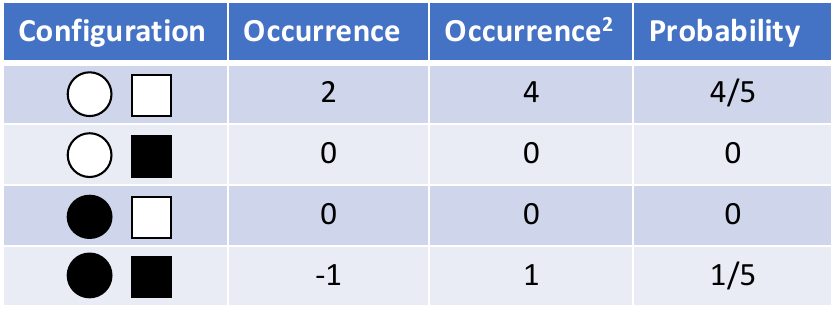}
\end{center}
We see that the probabilities are 4/5 to measure \WWCircleSquare and 1/5 to measure \hbox{\BBCircleSquare\!\!.} To obtain these results, we used that the sum of the occurrence squared is $4+0+0+1=5$. If we divide every number in the mist by $\sqrt{5}$, we can make it easier to extract the probabilities directly from the mist:
\begin{center}
    \includegraphics[width=0.65\columnwidth]{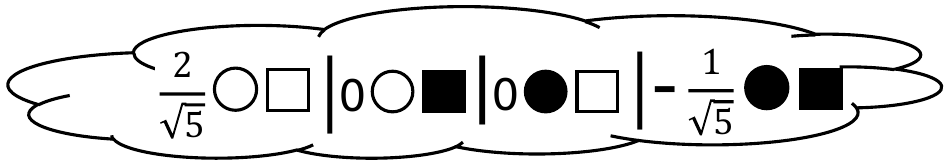}
\end{center}
Now the number in front of \WWCircleSquare is $2/\sqrt{5}$, while the number in front of \BBCircleSquare is $-1/\sqrt{5}$. Notice that the ratios of the occurrences are unchanged. The reason for modifying the numbers in this way is that now if we want to know the probability of measuring, say, \WWCircleSquare\!\!, we just need to square the number in front of it: $(2/\sqrt{5})^2=4/5$. Similarly, we find that the probability of measuring \BBCircleSquare is $(-1/\sqrt{5})^2=1/5$, while the probabilities of measuring \WBCircleSquare or \BWCircleSquare are both zero since $0^2=0$.

~

Now we can see how to save ourselves from having to draw a lot of shapes. Instead of the above mist, we could just write down a vector whose components are the rescaled occurrences:
\[
\begin{pmatrix} 2/\sqrt{5} \cr 0 \cr 0 \cr -1/\sqrt{5}\end{pmatrix}\;.
\]
This vector contains exactly the same information as the mist above, \emph{so long as we keep the order of the configurations the same}. That is, we have to remember that the first component, $2/\sqrt{5}$, corresponds to \hbox{\WWCircleSquare\!\!,} the second component, 0, corresponds to \hbox{\WBCircleSquare\!\!,} the third component, 0, corresponds to \hbox{\BWCircleSquare\!\!,} and the fourth component, $-1/\sqrt{5}$, corresponds to \hbox{\BBCircleSquare\!\!.} So long as we always agree to order the configurations in this way for any vector we write down, then it is clear how to relate 4-component vectors to two-qubit mists. 

~

Researchers who study quantum mechanics like to use the word \emph{amplitude} instead of \emph{component} or \emph{rescaled occurrence} when they use vectors to represent quantum states. For the above example, they would say that the amplitude of \WWCircleSquare is $2/\sqrt{5}$, while the amplitude of \BBCircleSquare is $-1/\sqrt{5}$. The amplitudes of \WBCircleSquare and \BWCircleSquare are both zero in the above example. It is always the case that the probability of obtaining a given configuration as the outcome of a measurement is given by the \emph{square} of the amplitude for that configuration. Thus, if we want to talk about amplitudes, we have to first make sure that the vector is \emph{normalized}, which means that the sum of the squares of the components is 1. This is why we divided all the numbers by $\sqrt{5}$ in the above example, because we then have: $(2/\sqrt{5})^2+0^2+0^2+(-1/\sqrt{5})^2=1$. We can always find a number (like $\sqrt{5}$ in the above example) such that if we divide all the components by that number, the resulting vector is normalized. Normalizing the vector ensures that we can interpret its components as amplitudes and that we can obtain probabilities by squaring these amplitudes. The fact that the sum of the squares of the components is 1 is equivalent to the statement that the sum of the probabilities of all possible outcomes is 1.

~

Above, we focused on the example of two qubits. How does all this work when we have a different number of qubits?
For any number of qubits, let's agree to always order the configurations in the same way that we order binary numbers. When we have just one qubit, there are only two possible configurations: \WCircle and \hbox{\BCircle\!\!,} and so we have 2-component state vectors in this case. We can write them down like this:
\[
\begin{pmatrix}\hbox{amplitude of \WCircle} \cr \hbox{amplitude of \BCircle} \end{pmatrix}\;.
\]
This ordering with \WCircle first and then \BCircle is just like the ordering of binary numbers since \WCircle is 0 and \BCircle is 1.
For two qubits, we already know that we can write down general state vectors like this:
\[
\begin{pmatrix}\hbox{amplitude of \WWCircleSquare} \cr \hbox{amplitude of \WBCircleSquare} \cr  \hbox{amplitude of \BWCircleSquare} \cr \hbox{amplitude of \BBCircleSquare}\end{pmatrix}\;.
\]
This is again like binary numbers, since when we have two binary digits, the ordering from smallest to biggest is 00, 01, 10, 11.
For three qubits, there are eight possible configurations, and so the state vectors look like this:
\[
\begin{pmatrix}\hbox{amplitude of \WWWCircleSquareTriangle} \cr \hbox{amplitude of \WWBCircleSquareTriangle} \cr  \hbox{amplitude of \WBWCircleSquareTriangle} \cr \hbox{amplitude of \WBBCircleSquareTriangle} \cr \hbox{amplitude of \BWWCircleSquareTriangle} \cr \hbox{amplitude of \BWBCircleSquareTriangle} \cr  \hbox{amplitude of \BBWCircleSquareTriangle} \cr \hbox{amplitude of \BBBCircleSquareTriangle}\end{pmatrix}\;.
\]

~

\exercise Is the following 2-qubit state normalized? If not, normalize it. Once you have made sure the state is normalized, find the probability to measure \hbox{\BWCircleSquare\!\!.} What is the probability to measure \hbox{\WBCircleSquare\!\!?}
\[
\begin{pmatrix} 1 \cr 0 \cr 1 \cr 0 \end{pmatrix}
\]

~

\exercise Find the normalized state vectors for the following mists:\\
\noindent (a)
\begin{center}
    \includegraphics[width=0.2\columnwidth]{figures/W-B-B_circle.pdf}
\end{center}

\noindent (b)
\begin{center}
    \includegraphics[width=0.5\columnwidth]{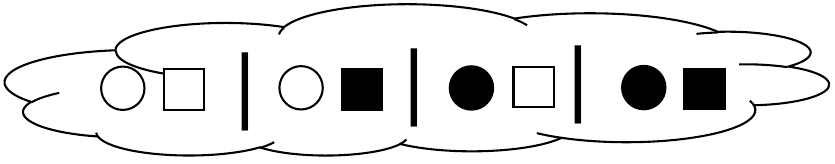}
\end{center}

\noindent (c)
\begin{center}
    \includegraphics[width=0.7\columnwidth]{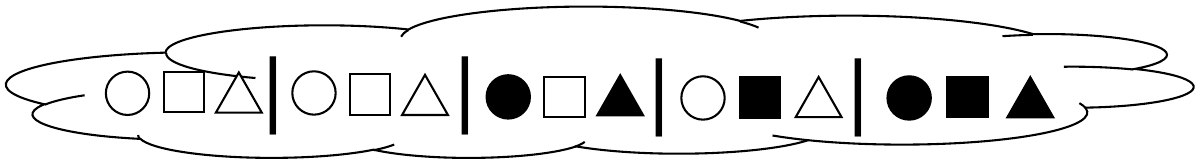}
\end{center}

~

\exercise Write down the state vectors for the four Bell states we introduced in Chapter~\ref{sec:Bell_states}.

~

Another nice feature of thinking about states in terms of vectors is that we can think about quantum superpositions as being sums of vectors. We can add two or more vectors together by adding up their components. Here's an example:
\[
\begin{pmatrix} 4 \cr 5 \cr 1 \cr 0 \end{pmatrix} + \begin{pmatrix} 3 \cr 2 \cr 3 \cr 1 \end{pmatrix} = \begin{pmatrix} 7 \cr 7 \cr 4 \cr 1 \end{pmatrix}\;.
\]
To get the answer, we add the first components together, the second components together, and so on. Now notice that the state vector for each individual configuration is a vector that has one component equal to 1, while all the rest of the components are zero. For example, in the case of two qubits, we have
\[
\hbox{\WWCircleSquare}\rightarrow \begin{pmatrix} 1 \cr 0 \cr 0 \cr 0 \end{pmatrix}\qquad \hbox{\WBCircleSquare}\rightarrow \begin{pmatrix} 0 \cr 1 \cr 0 \cr 0 \end{pmatrix}\qquad \hbox{\BWCircleSquare}\rightarrow \begin{pmatrix} 0 \cr 0 \cr 1 \cr 0 \end{pmatrix}\qquad \hbox{\BBCircleSquare}\rightarrow \begin{pmatrix} 0 \cr 0 \cr 0 \cr 1 \end{pmatrix}\;.
\]
If we have a superposition, for example \hbox{\WWBBCircleSquare\!\!,} then we can write down the vector for each configuration and then sum all the vectors:
\[
\hbox{\WWBBCircleSquare}\rightarrow \begin{pmatrix} 1 \cr 0 \cr 0 \cr 0 \end{pmatrix} + \begin{pmatrix} 0 \cr 0 \cr 0 \cr 1 \end{pmatrix} = \begin{pmatrix} 1 \cr 0 \cr 0 \cr 1 \end{pmatrix} \rightarrow \begin{pmatrix} 1/\sqrt{2} \cr 0 \cr 0 \cr 1/\sqrt{2} \end{pmatrix}\;.
\]
In the last step, we normalized the vector. After we add state vectors together, we must always normalize the result to obtain a proper state vector whose squared components correspond to probabilities.

~

What happens if a configuration occurs more than once in the superposition, or what happens if one of the configurations has a minus sign? We can again write down the state vector for each configuration, but now we should also multiply each vector by the occurrence of the configuration. Here's an example:
\[
    \hbox{\WBWBmBBCircleSquare}\rightarrow 2\begin{pmatrix} 0 \cr 1 \cr 0 \cr 0 \end{pmatrix} - \begin{pmatrix} 0 \cr 0 \cr 0 \cr 1 \end{pmatrix} = \begin{pmatrix} 0 \cr 2 \cr 0 \cr -1 \end{pmatrix} \rightarrow \begin{pmatrix} 0 \cr 2/\sqrt{5} \cr 0 \cr -1/\sqrt{5} \end{pmatrix}\;.
\]
In the last step we again normalized the state. Thus we see that there is a nice connection between superpositions and vector addition. This will be important in the next section, where we discuss how we can represent boxes as \emph{matrices}.

~

We can also understand all the rules for manipulating mists that we saw in Chapter~\ref{sec:mist_rules} from the perspective of vectors. For example, we know that if a mist contains two configurations that are the same up to a minus sign, then these can be eliminated. This rule follows directly from the addition and subtraction of vectors, e.g.,
\[
\hbox{\WBmBCircle}\rightarrow \begin{pmatrix} 1 \cr 0\end{pmatrix} + \begin{pmatrix}
    0 \cr 1
\end{pmatrix}-\begin{pmatrix}
    0 \cr 1
\end{pmatrix}=\begin{pmatrix} 1 \cr 0\end{pmatrix}\rightarrow \hbox{\WCircle}\;.
\]
We can also look at the rule for eliminating copies of configurations (so long as the ratios of occurrences don't change). Consider this state:
\[
\hbox{\WWBBBBCircle}\rightarrow 2\begin{pmatrix}
    1 \cr 0
\end{pmatrix}+4\begin{pmatrix} 0 \cr 1 \end{pmatrix}=\begin{pmatrix}
    2 \cr 4
\end{pmatrix}\rightarrow\begin{pmatrix}
    1/\sqrt{5} \cr 2/\sqrt{5}
\end{pmatrix}\;.
\]
In the last step, we normalized the state. Now consider the state we get after we eliminate one copy of \WCircle and two copies of \hbox{\BCircle\!\!:}
\[
\hbox{\WBBCircle}\rightarrow\begin{pmatrix}1 \cr 2\end{pmatrix}\rightarrow\begin{pmatrix}
    1/\sqrt{5} \cr 2/\sqrt{5}
\end{pmatrix}\;.
\]
We see that after we normalize the state, we end up with the same state vector we obtained for \hspace{2cm}\hbox{\WWBBBBCircle\!\!.} So long as the ratios of occurrences are the same, the normalized state vectors will be the same. This is why we can eliminate extra copies.

~

Finally, let's see how we can check whether two states are orthogonal directly from their state vectors. This makes use of the \emph{inner product} of two vectors, which is defined as the sum of the products of the corresponding components of the vectors. For two 2-component vectors with real components, the inner product is
\[
\begin{pmatrix}
    a \cr b
\end{pmatrix} \cdot \begin{pmatrix} c \cr d \end{pmatrix}=a\times c+b\times d\;,
\]
while for 4-component vectors, it is
\[
\begin{pmatrix}
    a \cr b \cr c \cr d
\end{pmatrix} \cdot \begin{pmatrix} e \cr f 
 \cr g \cr h\end{pmatrix}=a\times e+b\times f+c\times g+d\times h\;.
\]
The same definition holds for any number of components.

~

\exercise Compute the inner products of the following pairs of vectors.\\
(a)
\[
\begin{pmatrix}
    2 \cr 1
\end{pmatrix} \cdot \begin{pmatrix} 1 \cr 3 \end{pmatrix}=\;?
\]
(b)
\[
\begin{pmatrix}
    1 \cr 0 \cr 1 \cr 4
\end{pmatrix} \cdot \begin{pmatrix} -4 \cr 2 
 \cr 1 \cr 2\end{pmatrix}=\;?
 \]

 ~

 We can check whether two states are orthogonal using the following rule: If the inner product of the state vectors is \emph{zero} then they are orthogonal, otherwise they are not orthogonal. Notice that it actually doesn't matter if we normalize the state vectors before checking for orthogonality. Normalizing a vector amounts to multiplying each of its components by the same number, and so the inner product of the vector with any other vector also gets multiplied by the same number. However, if the inner product was already zero, it will still be zero after we multiply by this number, since zero times any other number is still zero. Moreover, if the inner product was \emph{not} zero, then it will still not be zero after we normalize one or both vectors, since we always multiply the components by a \emph{nonzero} number when we normalize a vector. So the inner product will change as a consequence of normalization, but it will never become zero if it wasn't already. Thus, we see that normalization will never change whether or not two vectors are orthogonal.

~

 As a warmup example, let's show that \WCircle is orthogonal to \BCircle using the inner product of their state vectors. Their state vectors are
 \[
 \hbox{\WCircle}\rightarrow\begin{pmatrix} 1 \cr 0 \end{pmatrix} \qquad\qquad \hbox{\BCircle}\rightarrow\begin{pmatrix} 0 \cr 1 \end{pmatrix}\;.
 \]
 and the inner product of these state vectors is
 \[
 \begin{pmatrix} 1 \cr 0 \end{pmatrix}\cdot\begin{pmatrix} 0 \cr 1 \end{pmatrix}=1\times 0+0\times 1=0\;.
 \]
We see that these two states are indeed orthogonal.

~

As another example, let's show that \WBCircleSquare is orthogonal to \hbox{\BBCircleSquare\!\!.} Their state vectors are
\[
\hbox{\WBCircleSquare}\rightarrow\begin{pmatrix}
    0 \cr 1 \cr 0 \cr 0
\end{pmatrix}\qquad\qquad\hbox{\BBCircleSquare}\rightarrow\begin{pmatrix}
    0 \cr 0 \cr 0 \cr 1
\end{pmatrix}\;,
\]
and the inner product is
\[
\begin{pmatrix}
    0 \cr 1 \cr 0 \cr 0
\end{pmatrix}\cdot\begin{pmatrix}
    0 \cr 0 \cr 0 \cr 1
\end{pmatrix}=0\times 0+1\times0+0\times0+0\times 1=0\;,
\]
confirming that these states are orthogonal.

~

As a final example, let's check whether \WCircle is orthogonal to \hbox{\WmBCircle\!\!.} The state vectors are
\[
\hbox{\WCircle}\rightarrow\begin{pmatrix}
    1 \cr 0
\end{pmatrix}\qquad\qquad\hbox{\WmBCircle}\rightarrow\begin{pmatrix}
    1/\sqrt{2} \cr -1/\sqrt{2}
\end{pmatrix}\;,
\]
and so the inner product is
\[
\begin{pmatrix}
    1 \cr 0
\end{pmatrix}\cdot \begin{pmatrix}
    1/\sqrt{2} \cr -1/\sqrt{2}
\end{pmatrix}=1/\sqrt{2}\;.
\]
Since the result is not zero, we conclude that these two states are \emph{not} orthogonal, as we already knew from Chapter~\ref{ch:orthogonality}. Notice that if we had not normalized the state vector for \WmBCircle and instead used $\binom{1}{-1}$, we would have reached the same conclusion.

~

\exercise Use the vector inner product method to determine whether the following pairs of states are orthogonal.\\
(a)
\WmBCircle and \WBCircle \\
(b)
\WmBCircle and \WBBCircle \\
(c) 
\WBWBmBBCircleSquare and \WWBBCircleSquare \\

~

\exercise Use the vector inner product method to show that the four Bell states are all orthogonal to each other.

~

\section{From boxes to matrices}

Next we will see how we can input state vectors into gates and find the output state vectors without talking about mists. This requires rewriting boxes as \emph{matrices}, which are another common type of mathematical object in linear algebra. Let's see how they emerge from our pictorial formalism.

~

Let's begin by focusing on the example of a NOT gate. As we first saw back in Chapter~\ref{ch:superposition}, the NOT gate has the following truth table (or, equivalently, input/output rules):
\[
\hbox{NOT:}\qquad\WCircle\Rightarrow\BCircle\qquad\qquad
\BCircle\Rightarrow\WCircle
\]
Our goal is to summarize rules like these into a table of numbers called a \emph{matrix}. Like a vector, a matrix is a collection of numbers, except it contains two or more columns of numbers instead of just one. In general, the matrix corresponding to a single-qubit gate needs to contain four numbers, since we need four numbers to specify what the gate does. Two of these numbers are the two amplitudes in the output state we get when we input \hbox{\WCircle\!\!,} while the other two numbers are the amplitudes in the output when we input \hbox{\BCircle\!\!.} We will arrange the four numbers into two columns that each have two components. Such a matrix is called a $2\times2$ matrix (pronounced ``two-by-two").

~

Let's construct the matrix for the NOT gate.
We will list the two possible input configurations above the matrix, and we'll list the two possible configurations in the output to the left of the matrix:
\begin{center}
    \includegraphics[width=0.3\columnwidth]{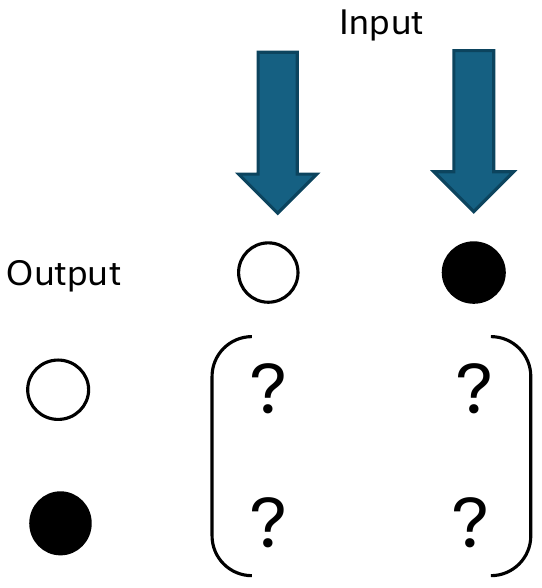}
\end{center}
The four question marks represent the four numbers we need to determine in order to construct the matrix for the NOT gate. We know that when we input \WCircle into the NOT gate, the amplitude for \WCircle in the output is zero, so we will put a zero in the upper left corner of the matrix:
\begin{center}
    \includegraphics[width=0.3\columnwidth]{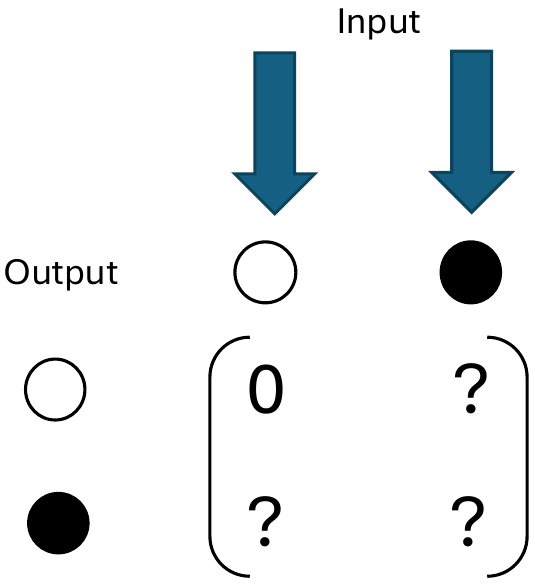}
\end{center}
On the other hand, when we input \hbox{\WCircle\!\!,} the amplitude for \BCircle in the output is 1, so we will insert a 1 in the lower-left corner of the matrix:
\begin{center}
    \includegraphics[width=0.3\columnwidth]{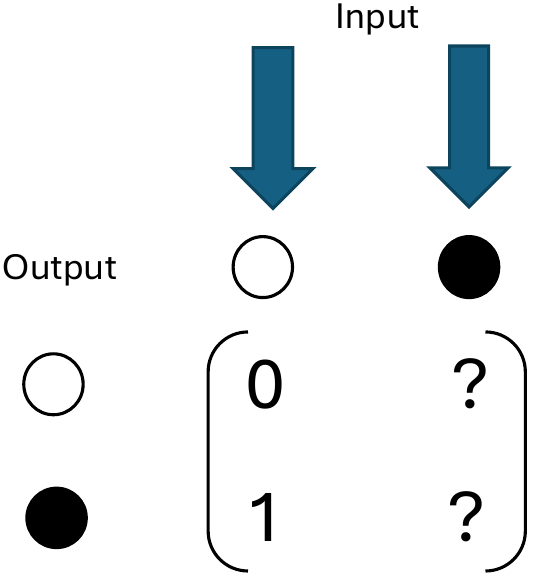}
\end{center}
Next, we turn to the case where we input \BCircle into the NOT gate. The amplitude to obtain \BCircle in the output is zero, so we put zero in the lower right of the matrix:
\begin{center}
    \includegraphics[width=0.3\columnwidth]{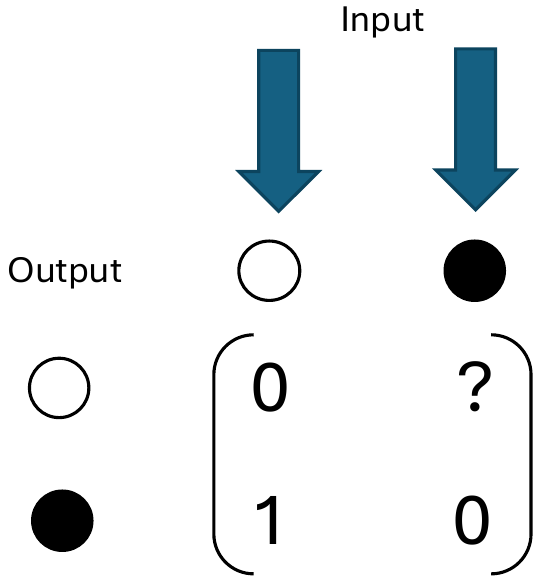}
\end{center}
And since the amplitude for \WCircle is 1 when we input \hbox{\BCircle\!\!,} we will put a 1 in the upper right corner:
\begin{center}
    \includegraphics[width=0.3\columnwidth]{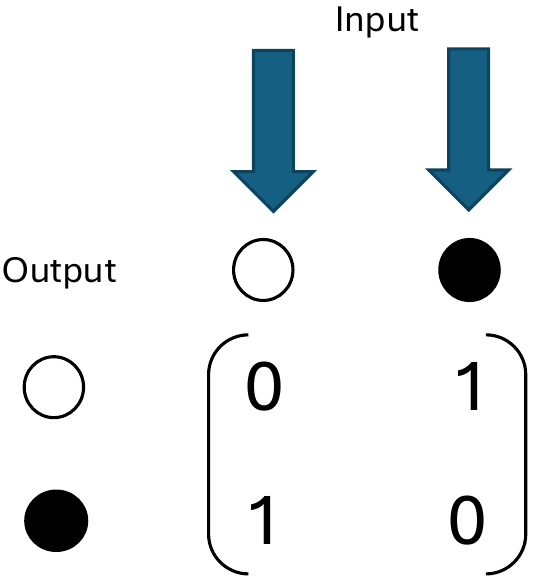}
\end{center}
Therefore we conclude that the matrix for the NOT gate is
\[
\hbox{NOT}\rightarrow \begin{pmatrix}0 & 1 \cr 1 & 0\end{pmatrix}\;.
\]
Notice that each column is just the state vector for the output state when we input the configuration associated with that column. The left column is the state vector for \hbox{\BCircle\!\!,} which is the output when we input \hbox{\WCircle\!\!,} while the right column is the state vector for \hbox{\WCircle\!\!,} which is the output when we input \hbox{\BCircle\!\!.} The matrix for any gate always has this property that the columns are the possible output state vectors. Note that each column must be normalized.

~

Next, let's construct the matrix for the two-qubit CNOT gate that has the circle qubit as the control and the square qubit as the target. This time we have four possible configurations, and so the matrix has 16 different components:
\begin{center}
    \includegraphics[width=0.4\columnwidth]{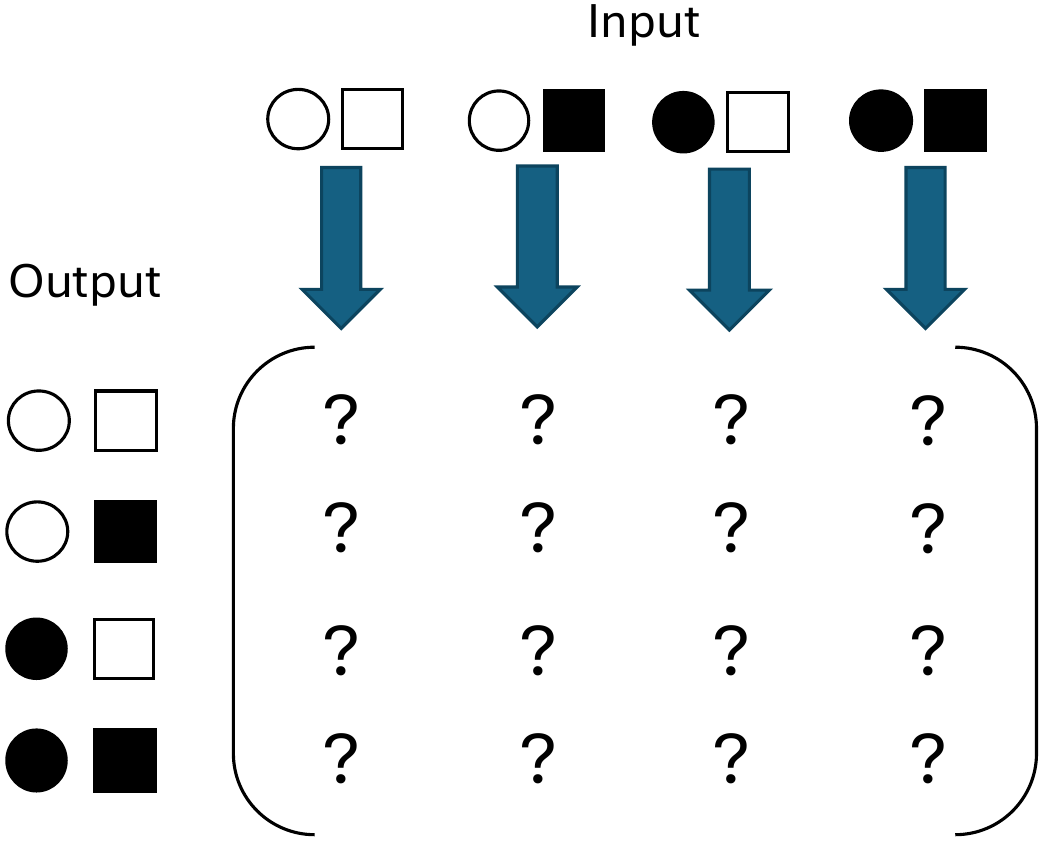}
\end{center}
We need to find all 16 numbers that make up this matrix. Instead of finding them one-by-one, let's use what we learned from the previous example, namely that the columns are the output state vectors for each possible input configuration. When we input \WWCircleSquare into the CNOT, the output is {\WWCircleSquare\!\!,} and so we need to write down the state vector for \WWCircleSquare in the first column of the matrix:
\begin{center}
    \includegraphics[width=0.4\columnwidth]{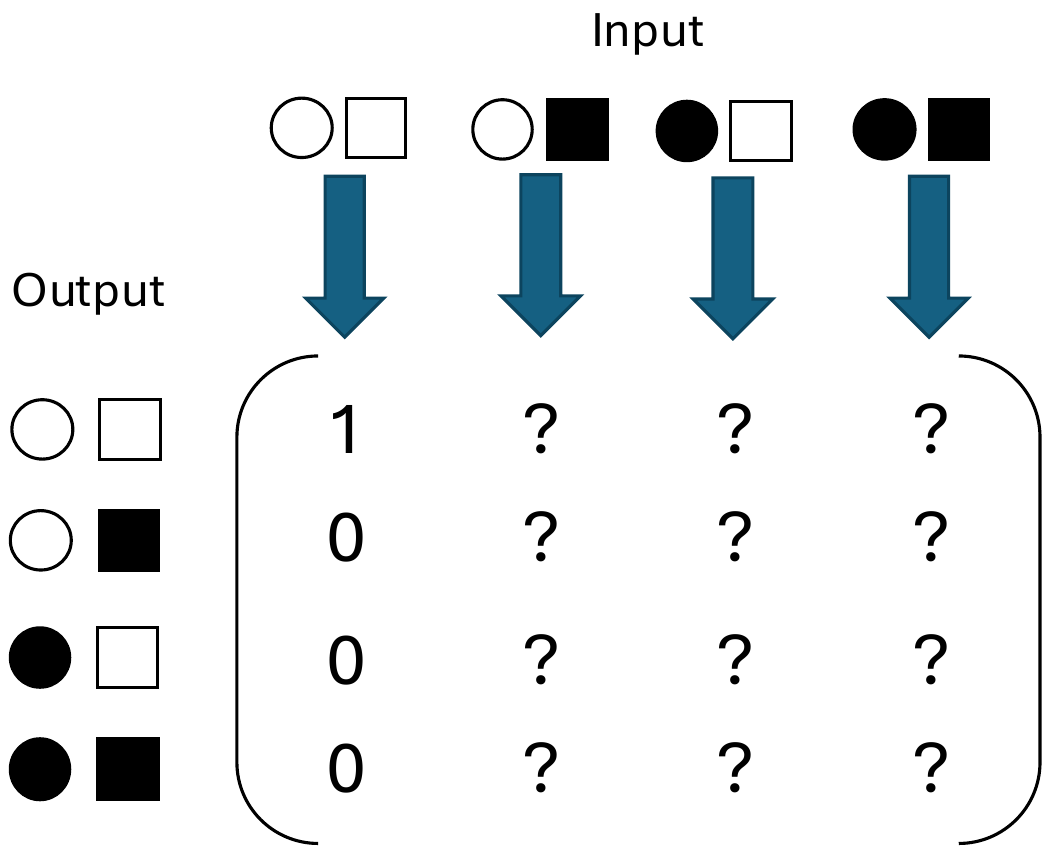}
\end{center}
Similarly, because the output is \WBCircleSquare when we input \hbox{\WBCircleSquare\!\!,} we can readily fill in the second column:
\begin{center}
    \includegraphics[width=0.4\columnwidth]{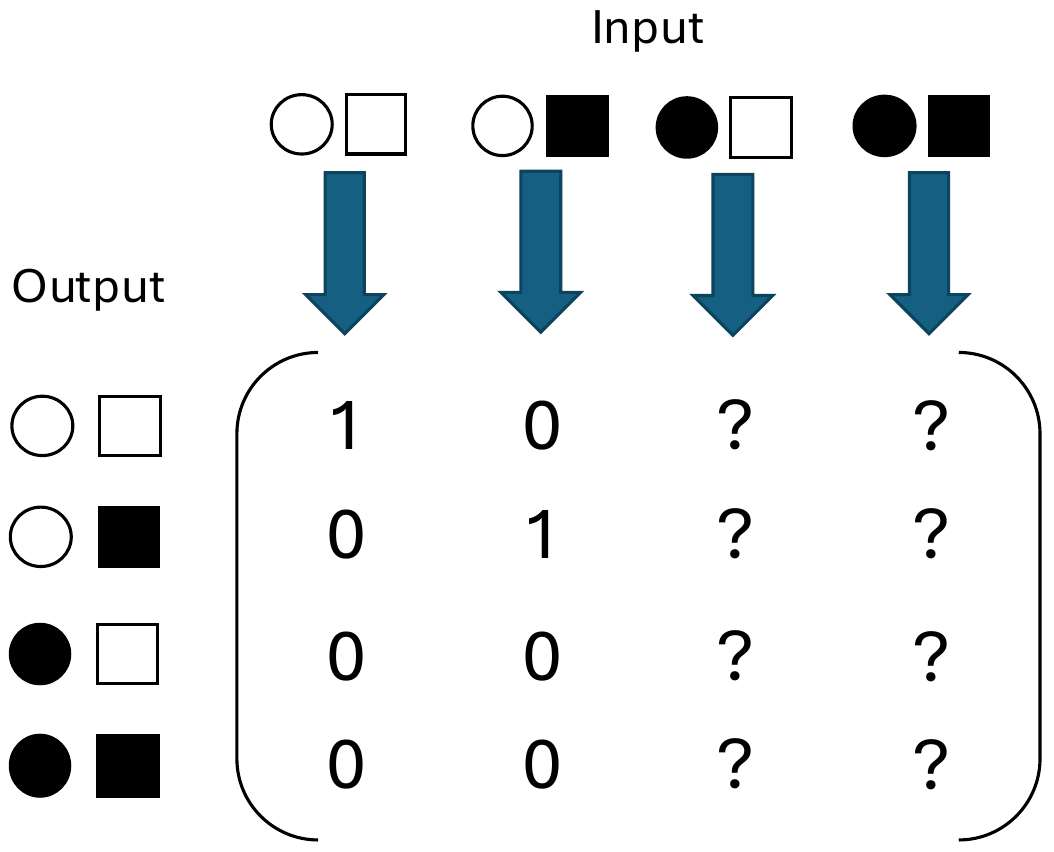}
\end{center}
On the other hand, when we input \BWCircleSquare the CNOT is activated, and the output is \hbox{\BBCircleSquare\!\!,} and so we need to write down the state vector for \BBCircleSquare in the third column:
\begin{center}
    \includegraphics[width=0.4\columnwidth]{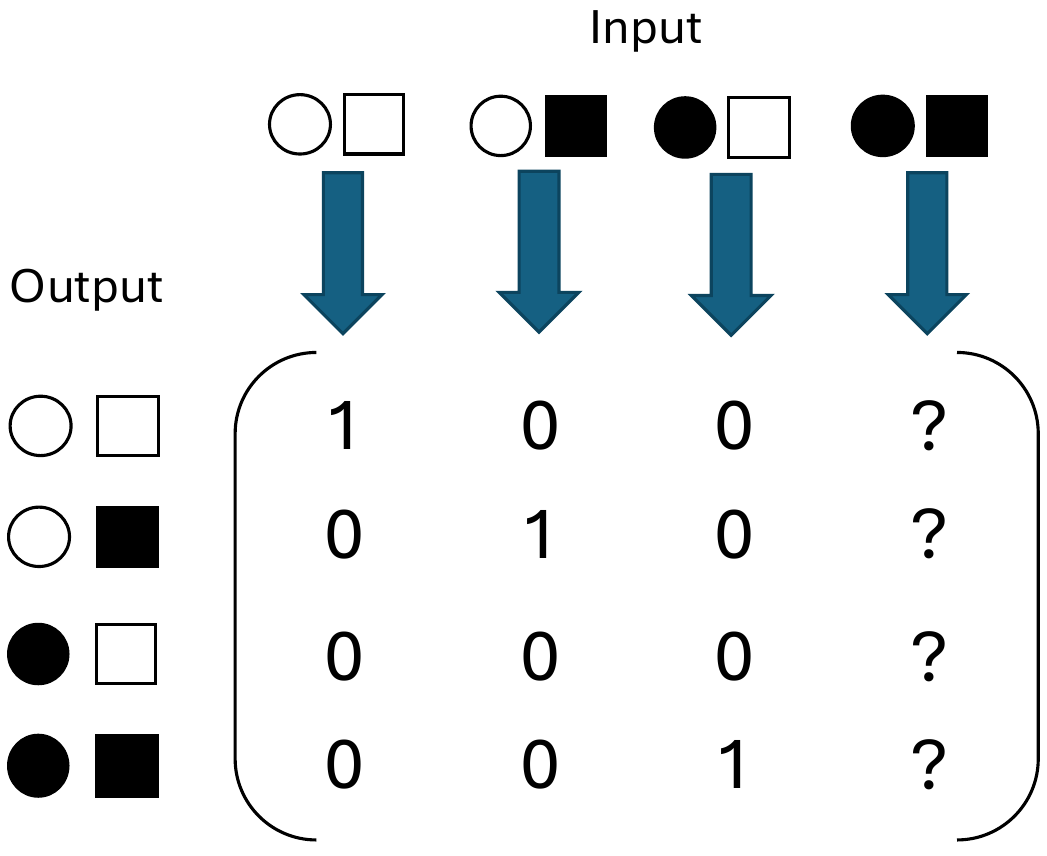}
\end{center}
Conversely, the output is \BWCircleSquare when we input \hbox{\BBCircleSquare\!\!,} and so the last column should be the state vector for \hbox{\BWCircleSquare\!\!:}
\begin{center}
    \includegraphics[width=0.4\columnwidth]{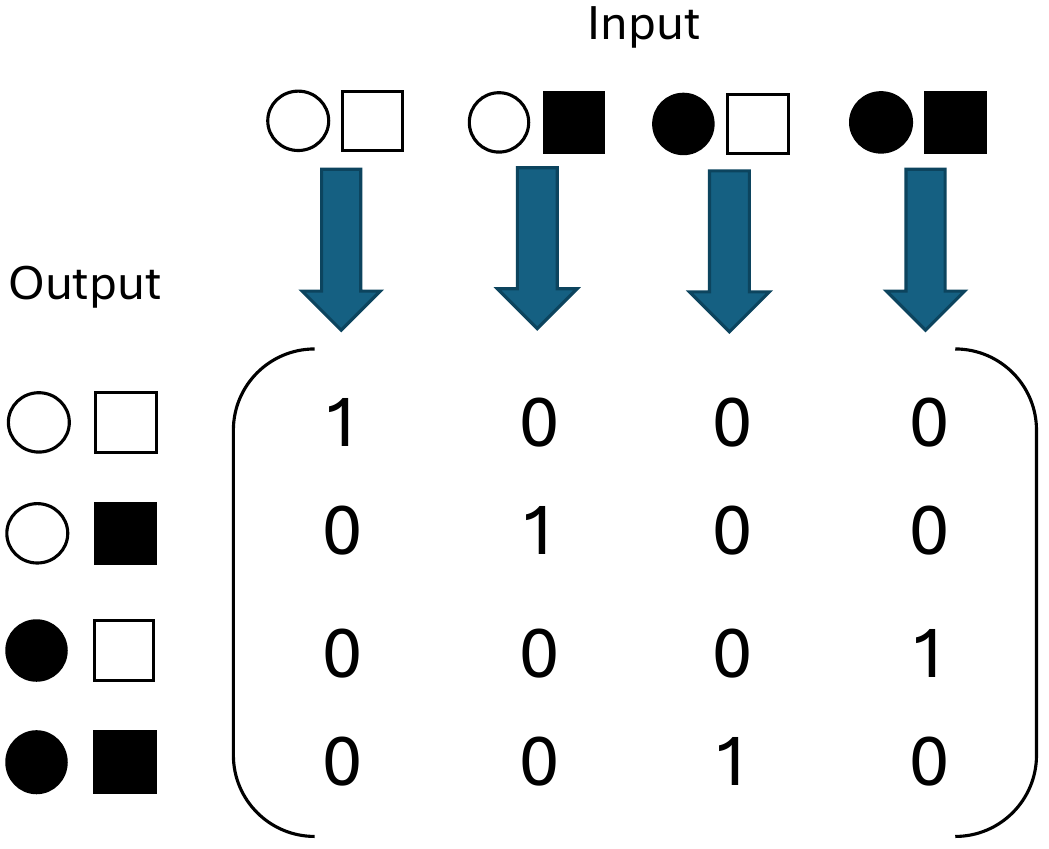}
\end{center}
In conclusion, we find that the matrix for this version of the CNOT gate is
\[
\hbox{CNOT}\rightarrow\begin{pmatrix} 1 & 0 & 0 & 0 \cr 0 & 1 & 0 & 0 \cr 0 & 0 & 0 & 1 \cr 0 & 0 & 1 & 0 \end{pmatrix}\;.
\]

~

\exercise Construct the matrix for the Hadamard gate following the procedure we used above for the NOT gate matrix. \emph{Hint: Remember that the output state vector should be normalized such that $\binom{1}{0}\Rightarrow\binom{1/\sqrt{2}}{1/\sqrt{2}}$.}

~

\exercise Construct the matrix for the alternate CNOT gate for which the square qubit is the control and the circle qubit is the target.

~

\exercise\label{exercise:matrix_for_SWAP} Construct the matrix for the SWAP gate.

~

\exercise Construct the matrix for the CZ gate.

~

\exercise Find the $4\times4$ matrices for each of the following circuits:
\begin{center}
    \includegraphics[width=\columnwidth]{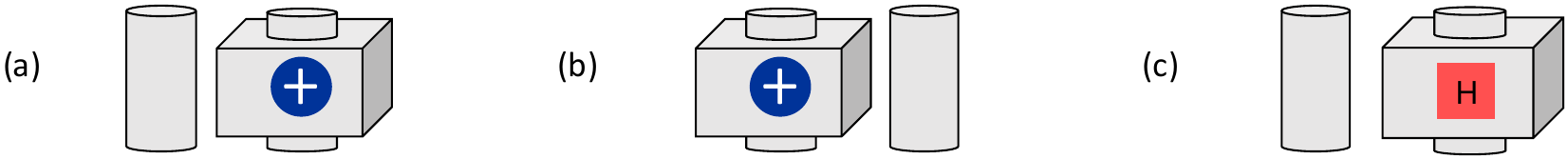}
\end{center}

~

\section{Gate operations as matrices acting on state vectors}

Now let's see how we can find the outputs of gates using vectors and matrices instead of mists and boxes. In the previous section, we saw that the columns of a matrix are just the output state vectors when we input the configuration corresponding to that column. For example, we saw above that the matrix for one version of the CNOT gate (where the first qubit is the control, and the second qubit is the target) is
\[
\hbox{CNOT}\rightarrow\begin{pmatrix} 1 & 0 & 0 & 0 \cr 0 & 1 & 0 & 0 \cr 0 & 0 & 0 & 1 \cr 0 & 0 & 1 & 0 \end{pmatrix}\;.
\]
The first column corresponds to inputting \WWCircleSquare into the CNOT, and since the output in this case is again \hbox{\WWCircleSquare\!\!,} the first column is the state vector for \hbox{\WWCircleSquare\!\!,} which has a 1 for the first component, while the rest are zero. On the other hand, when the input is \hbox{\BWCircleSquare\!\!,} which corresponds to the third column of the CNOT matrix, the output is \hbox{\BBCircleSquare\!\!,} and so the third column is the state vector for \hbox{\BBCircleSquare\!\!.} 

Given the matrix version of a gate, we can obtain the output of the gate by writing the input configuration as a state vector and then \emph{multiplying} this vector with the matrix for the gate. Matrix-vector multiplication is a mathematical operation in which we multiply a matrix and a vector together to obtain a new vector. Matrices that describe logic gates are always \emph{square} matrices, meaning that the number of rows is equal to the number of columns. This means that the vector that emerges from the multiplication always has the same number of components as the vector we started with. This procedure is completely equivalent to passing mists through boxes.

~

To see how this works in practice, let's multiply a generic $2\times2$ matrix with a generic 2-component vector $\binom{e}{f}$:
\[
\begin{pmatrix} a & b \cr c & d\end{pmatrix}\begin{pmatrix} e \cr f\end{pmatrix}\quad=\quad ?
\]
We construct the resulting 2-component vector as follows. We begin by computing the inner product of the input vector $\binom{e}{f}$ with the vector $\binom{a}{b}$, whose components are the entries of the first \emph{row} of the matrix. The result is $a\times e+b\times f$. This result becomes the first component of the output vector. Next we compute the inner product of the second row of the matrix with the input vector to obtain $c\times e+d\times f$. This is the second component of the output vector. Since the matrix only has two rows, we are done, and so we have
\[
\begin{pmatrix} a & b \cr c & d\end{pmatrix}\begin{pmatrix} e \cr f\end{pmatrix}\quad=\quad \begin{pmatrix}a\times e+b\times f \cr c\times e+d\times f\end{pmatrix}\;.
\]
In general for matrices and vectors of any size, we calculate the inner product of the input vector with each row of the matrix until we have gone through all the rows, and all the resulting inner products form the output vector.

~

Matrix-vector multiplication is precisely what we need to do in order to find the state vector output from a gate. Suppose we input \WCircle into the NOT gate. This means we need to multiply the matrix for the NOT gate with the input vector $\binom{1}{0}$:
\[
\begin{pmatrix} 0 & 1 \cr 1 & 0\end{pmatrix}\begin{pmatrix} 1 \cr 0 \end{pmatrix}=\begin{pmatrix} 0\times 1+1\times 0 \cr 1\times 1+0\times 0\end{pmatrix}=\begin{pmatrix}0 \cr 1\end{pmatrix}\rightarrow\hbox{\BCircle}\;.
\]
We see that the output is \BCircle as it should be. Similarly, we can try inputting the state vector for \hbox{\BCircle\!\!:}
\[
\begin{pmatrix} 0 & 1 \cr 1 & 0\end{pmatrix}\begin{pmatrix} 0 \cr 1 \end{pmatrix}=\begin{pmatrix} 0\times 0+1\times 1 \cr 1\times 0+0\times 1\end{pmatrix}=\begin{pmatrix}1 \cr 0\end{pmatrix}\rightarrow\hbox{\WCircle}\;.
\]
Again, we find the right result.

~

We can take a closer look to understand better why matrix-vector multiplication describes the process of inputting states into gates. Recall from the previous section that the state vectors for individual configurations like \WCircle or \BWCircleSquare are vectors that have one component equal to 1, while the rest are zero. If we multiply such a vector by a matrix, we obtain one of the columns of the matrix---precisely the column corresponding to that input configuration. Here's an example:
\[
\begin{pmatrix} a_1 & b_1 & c_1 & d_1 \cr a_2 & b_2 & c_2 & d_2 \cr a_3 & b_3 & c_3 & d_3 \cr a_4 & b_4 & c_4 & d_4 \end{pmatrix}\begin{pmatrix} 0 \cr 0 \cr 1 \cr 0\end{pmatrix}=\begin{pmatrix} c_1 \cr c_2 \cr c_3 \cr c_4\end{pmatrix}\;. 
\]
In this example, we see that when the 1 is in the third component of a 4-component vector (which corresponds to the \BWCircleSquare configuration of two qubits), then multiplying this vector by a matrix results in the third column of the matrix. We already saw previously that each column of a matrix is one of the possible outputs of the corresponding gate, and so this is why matrix-vector multiplication describes the outputs of logic gates. 

~

\exercise Use matrix-vector multiplication to find the output of a CNOT gate for each possible input configuration (\hbox{\!\WWCircleSquare\!\!,} \hbox{\WBCircleSquare\!\!,} \hbox{\BWCircleSquare\!\!,} \hbox{\BBCircleSquare\!\!)}. Do the same for the SWAP gate using your result from Exercise~\ref{exercise:matrix_for_SWAP}.

~

Now let's see how we can use matrix-vector multiplication to find the output state when we input a superposition state. First of all, recall from Chapter~\ref{sec:mists_vectors} that we can think of a superposition state as a sum of vectors, where each vector in the sum corresponds to one of the possible configurations, and where we multiply each vector by the amplitude for that configuration. For example,
\[
    \hbox{\WBWBmBBCircleSquare} \rightarrow \begin{pmatrix} 0 \cr 2/\sqrt{5} \cr 0 \cr -1/\sqrt{5} \end{pmatrix}=\frac{2}{\sqrt{5}}\begin{pmatrix}0 \cr 1 \cr 0 \cr 0\end{pmatrix}-\frac{1}{\sqrt{5}}\begin{pmatrix}
        0 \cr 0 \cr 0 \cr 1
    \end{pmatrix}\;.
\]
Next, notice that if we multiply a matrix with a sum of vectors, then the result is just the sum of the results we obtain when we multiply the matrix by each vector separately (and also multiply by the amplitude associated with that vector). For example,
\begin{align}
&\begin{pmatrix} a_1 & b_1 & c_1 & d_1 \cr a_2 & b_2 & c_2 & d_2 \cr a_3 & b_3 & c_3 & d_3 \cr a_4 & b_4 & c_4 & d_4 \end{pmatrix} \begin{pmatrix} 0 \cr 2/\sqrt{5} \cr 0 \cr -1/\sqrt{5} \end{pmatrix}\nonumber\\&=\frac{2}{\sqrt{5}}\begin{pmatrix} a_1 & b_1 & c_1 & d_1 \cr a_2 & b_2 & c_2 & d_2 \cr a_3 & b_3 & c_3 & d_3 \cr a_4 & b_4 & c_4 & d_4 \end{pmatrix}\begin{pmatrix}0 \cr 1 \cr 0 \cr 0\end{pmatrix}-\frac{1}{\sqrt{5}}\begin{pmatrix} a_1 & b_1 & c_1 & d_1 \cr a_2 & b_2 & c_2 & d_2 \cr a_3 & b_3 & c_3 & d_3 \cr a_4 & b_4 & c_4 & d_4 \end{pmatrix}\begin{pmatrix}
        0 \cr 0 \cr 0 \cr 1
    \end{pmatrix}\nonumber
    \\&=\frac{2}{\sqrt{5}}\begin{pmatrix}
        b_1 \cr b_2 \cr b_3 \cr b_4
    \end{pmatrix}-\frac{1}{\sqrt{5}}\begin{pmatrix}
        d_1 \cr d_2 \cr d_3 \cr d_4
    \end{pmatrix}=\frac{1}{\sqrt{5}}\begin{pmatrix}
        2b_1-d_1 \cr 2b_2-d_2 \cr 2b_3-d_3 \cr 2b_4-d_4
    \end{pmatrix}\;.\nonumber
\end{align}
We see that when we separate out a superposition state vector into a sum of vectors for individual configurations and then multiply the matrix by each individual vector, this is precisely like passing each configuration of the input mist through the box, one-by-one, and then collecting all the results into one big mist in the output. In mathematics, this property is called \emph{linearity}.

~

\exercise Using matrix-vector multiplication, find the output state when the state
\[
\begin{pmatrix}
    1/\sqrt{10} \cr -3/\sqrt{10}
\end{pmatrix}
\]
is input into a Hadamard gate. Next, write the full circuit (including the input and output states) in pictorial notation.

~

\exercise Using matrix-vector multiplication, find the output state when the state
\[
\begin{pmatrix}
    1/\sqrt{2} \cr 0 \cr 1/\sqrt{2} \cr 0
\end{pmatrix}
\]
is input into a CNOT gate with the left qubit as the control, and the right qubit as the target. Write the full circuit (including the input and output states) in pictorial notation.

~

\section{Quantum circuits as matrices}

In the previous sections, we have seen how to represent quantum states as vectors, how to represent quantum logic gates as matrices, and how to input states into gates using matrix-vector multiplication. It remains to ask how we can describe collections of gates, i.e., quantum circuits, using the ingredients of linear algebra, namely vectors and matrices.

~

Consider the following circuit consisting of one NOT gate followed by a Hadamard:
\begin{center}
    \includegraphics[width=0.1\columnwidth]{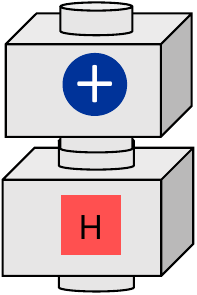}
\end{center}
One way to compute the output using vectors and matrices is to first multiply the matrix for NOT with the input state vector and then multiply the matrix for the Hadamard gate with the vector output from the NOT gate. Let's work this out for the case in which the input is \hbox{\WCircle\!\!.} First let's write down the vector for the input state and the matrices for the NOT and Hadamard gates:
\[
\hbox{\WCircle}\rightarrow\begin{pmatrix}
    1 \cr 0
\end{pmatrix}
\qquad
\hbox{NOT}\rightarrow\begin{pmatrix}
    0 & 1 \cr 1 & 0
\end{pmatrix}
\qquad
\hbox{Hadamard}\rightarrow\begin{pmatrix}
    \frac{1}{\sqrt{2}} & \frac{1}{\sqrt{2}} \cr \frac{1}{\sqrt{2}} & -\frac{1}{\sqrt{2}}
\end{pmatrix}\;.
\]
Next, let's find the output of the NOT gate:
\[
\begin{pmatrix}
    0 & 1 \cr 1 & 0
\end{pmatrix}\begin{pmatrix}
    1 \cr 0
\end{pmatrix}=\begin{pmatrix}
    0 \cr 1
\end{pmatrix}\;.
\]
This is of course the state vector for \hbox{\BCircle\!\!.} Inputting this into the Hadamard, we find
\[
\begin{pmatrix}
    \frac{1}{\sqrt{2}} & \frac{1}{\sqrt{2}} \cr \frac{1}{\sqrt{2}} & -\frac{1}{\sqrt{2}}\end{pmatrix}\begin{pmatrix}
    0 \cr 1
\end{pmatrix}=\begin{pmatrix}
    \frac{1}{\sqrt{2}}\cr -\frac{1}{\sqrt{2}}
\end{pmatrix}\;.
\]
This is the state vector for \hbox{\WmBCircle\!\!.} So we conclude that this is the output we obtain when we input \WCircle into the NOT-Hadamard circuit.

~

Another way to solve this problem is to first write down a single matrix for the entire circuit and then multiply this matrix with the input state vector. In other words, suppose we think of the NOT-Hadamard circuit as a single gate:
\begin{center}
    \includegraphics[width=0.35\columnwidth]{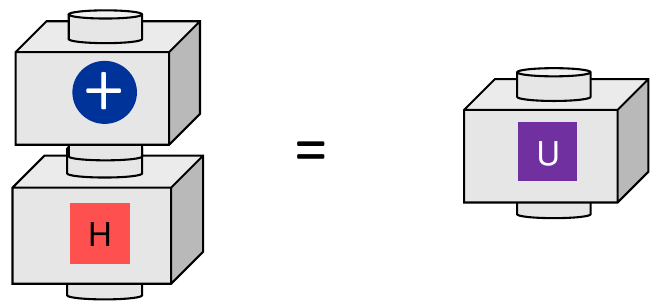}
\end{center}
How can we find the matrix corresponding to the single-qubit gate U? One option is to work out the input/output rules for U and then use these to form the matrix for U. An alternative approach enabled by the linear algebra machinery is to multiply the matrix for NOT with the matrix for Hadamard. This matrix-matrix multiplication is defined similarly to matrix-vector multiplication, except now we multiply one matrix by each column of the other. For the NOT-Hadamard example, we must perform the following matrix multiplication:
\begin{center}
\hspace{-6cm}
\begin{overpic}[width=0.1\textwidth]{figures/NOT_Hadamard_circuit.pdf}
     \put(85,45){$\rightarrow\begin{pmatrix}
    \frac{1}{\sqrt{2}} & \frac{1}{\sqrt{2}} \cr \frac{1}{\sqrt{2}} & -\frac{1}{\sqrt{2}}\end{pmatrix}\begin{pmatrix}
    0 & 1 \cr 1 & 0
\end{pmatrix}=\quad?$}  
  \end{overpic}
  \end{center}
Notice that the matrix for the top box goes on the right, and the matrix for the bottom box on the left. This is because the right-most matrix acts on the input vector first.
The result gives us the matrix that represents the circuit U:
\[
\hbox{U}\rightarrow\begin{pmatrix}
    \frac{1}{\sqrt{2}} & \frac{1}{\sqrt{2}} \cr \frac{1}{\sqrt{2}} & -\frac{1}{\sqrt{2}}\end{pmatrix}\begin{pmatrix}
    0 & 1 \cr 1 & 0
\end{pmatrix}=\begin{pmatrix}
    \frac{1}{\sqrt{2}} & \frac{1}{\sqrt{2}} \cr -\frac{1}{\sqrt{2}} & \frac{1}{\sqrt{2}}\end{pmatrix}\;.
\]
The first column of the output matrix was obtained by taking the first column $\binom{0}{1}$ of the right matrix (the NOT matrix in this example) and computing its inner product with each row of the left matrix (the Hadamard matrix in this example). This is just like matrix-vector multiplication, where here the first column of the right matrix plays the role of the vector. We similarly obtained the second column of the output matrix by computing inner products of the second column of the right matrix $\binom{1}{0}$ with each row of the left matrix.
With this matrix version of U in hand, we can now easily find the output for any given input. If we again input \WCircle into U, we find
\[
\begin{pmatrix}
    \frac{1}{\sqrt{2}} & \frac{1}{\sqrt{2}} \cr -\frac{1}{\sqrt{2}} & \frac{1}{\sqrt{2}}\end{pmatrix}\begin{pmatrix}
        1 \cr 0
    \end{pmatrix}=\begin{pmatrix}
    \frac{1}{\sqrt{2}} \cr -\frac{1}{\sqrt{2}}
\end{pmatrix}\;,
\]
which agrees with what we found earlier.
On the other hand, if we input \hbox{\BCircle\!\!,} we get
\[
\begin{pmatrix}
    \frac{1}{\sqrt{2}} & \frac{1}{\sqrt{2}} \cr -\frac{1}{\sqrt{2}} & \frac{1}{\sqrt{2}}\end{pmatrix}\begin{pmatrix}
        0 \cr 1
    \end{pmatrix}=\begin{pmatrix}
    \frac{1}{\sqrt{2}} \cr \frac{1}{\sqrt{2}}
\end{pmatrix}\;,
\]
and so we see that the output is \WBCircle in this case.

~

Just to make sure the procedure for matrix-matrix multiplication is clear, let's consider a general example in which we multiple two arbitrary $2\times2$ matrices together:
\[
\begin{pmatrix}
    a & b \cr c & d
\end{pmatrix}
\begin{pmatrix}
    e & f \cr g & h
\end{pmatrix}\quad=\quad \begin{pmatrix}
    ? & ? \cr ? & ?
\end{pmatrix}\;.
\]
The upper-left component of the output matrix is obtained by calculating the inner product of the first \emph{row} of the matrix on the left (which is the vector $\binom{a}{b}$) with the first column of the matrix on the right (which is $\binom{e}{g}$):
\[
\begin{pmatrix}
    a & b \cr c & d
\end{pmatrix}
\begin{pmatrix}
    e & f \cr g & h
\end{pmatrix}\quad=\quad \begin{pmatrix}
    a\times e+b\times g & ? \cr ? & ?
\end{pmatrix}\;.
\]
Just as with matrix-vector multiplication, we move on to the next row of the left matrix (the vector $\binom{c}{d}$ and compute its inner product with the first column of the right matrix $\binom{e}{g}$ to fill out the first column in the output:
\[
\begin{pmatrix}
    a & b \cr c & d
\end{pmatrix}
\begin{pmatrix}
    e & f \cr g & h
\end{pmatrix}\quad=\quad \begin{pmatrix}
    a\times e+b\times g & ? \cr c\times e+d\times g & ?
\end{pmatrix}\;.
\]
The second column of the output is obtained similarly, but now we compute inner products between the rows of the left matrix and the right column $\binom{f}{h}$ of the right matrix:
\[
\begin{pmatrix}
    a & b \cr c & d
\end{pmatrix}
\begin{pmatrix}
    e & f \cr g & h
\end{pmatrix}\quad=\quad \begin{pmatrix}
    a\times e+b\times g & a\times f+b\times h \cr c\times e+d\times g & c\times f+d\times h
\end{pmatrix}\;.
\]
You should confirm that this result gives the right answer for the matrix for U (the NOT-Hadamard circuit above). This procedure works for two square matrices of any size. Note also that we can use the procedure to calculate matrices for circuits containing three or more gates as well by first multiplying pairs of matrices and then multiplying the results.

~

A very important property of matrix-matrix multiplication is that it is not \emph{commutative} in general. This means that if you switch the order of the matrices in the multiplication, you get a different result. We can check this explicitly for the product of two $2\times2$ matrices that we worked out above. Here is what we get when we switch the order:
\[
\begin{pmatrix}
    e & f \cr g & h
\end{pmatrix}
\begin{pmatrix}
    a & b \cr c & d
\end{pmatrix}
=\begin{pmatrix}\begin{pmatrix}e\cr f\end{pmatrix}\cdot\begin{pmatrix}a\cr c\end{pmatrix} & \begin{pmatrix}e\cr f\end{pmatrix}\cdot\begin{pmatrix}b\cr d\end{pmatrix} \cr \begin{pmatrix}g\cr h\end{pmatrix}\cdot\begin{pmatrix}a\cr c\end{pmatrix} & \begin{pmatrix}g\cr h\end{pmatrix}\cdot\begin{pmatrix}b\cr d\end{pmatrix}\end{pmatrix}=\begin{pmatrix}
    e\times a+f\times c & e\times b+f\times d \cr g\times a+h\times c & g\times b+h\times d
\end{pmatrix}\;.
\]
For example, notice that for the original ordering of the two matrices, the first entry in the result is $a\times e+b\times g$, whereas when the order is reversed, the first entry becomes $e\times a+f\times c$, which is not the same in general. The other three entries in the resulting matrix also differ between the two orderings.

~

\exercise Compute the $2\times2$ matrix that corresponds to this circuit:
\begin{center}
    \includegraphics[width=0.1\columnwidth]{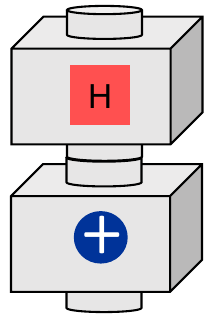}
\end{center}
Compare the result to what we found for the circuit U above (which has the NOT gate first and then the Hadamard).

~

For larger matrices, the procedure for matrix-matrix multiplication is similar. For example, if we want to multiply two $4\times4$ matrices, then we need to compute inner products between each row of the left matrix with each column of the right matrix. For example, suppose we want to compute this matrix product:
\[
\begin{pmatrix}
    1 & 0 & 0 & 0 \cr 0 & 0 & 1 & 0 \cr 0 & 1 & 0 & 0 \cr 0 & 0 & 0 & 1
\end{pmatrix}
\begin{pmatrix}
    1 & 0 & 0 & 0 \cr 0 & 1 & 0 & 0 \cr 0 & 0 & 0 & 1 \cr 0 & 0 & 1 & 0
\end{pmatrix}\quad=\quad?
\]
The first column of the resulting $4\times4$ matrix is obtained by computing the inner products of each row of the left matrix with the first column of the right matrix:
\[
\begin{pmatrix}
    1 \cr 0 \cr 0 \cr 0
\end{pmatrix}
\cdot
\begin{pmatrix}
    1 \cr 0 \cr 0 \cr 0
\end{pmatrix}=1,\quad 
\begin{pmatrix}
    0 \cr 0 \cr 1 \cr 0
\end{pmatrix}
\cdot
\begin{pmatrix}
    1 \cr 0 \cr 0 \cr 0
\end{pmatrix}=0,\quad 
\begin{pmatrix}
    0 \cr 1 \cr 0 \cr 0
\end{pmatrix}
\cdot
\begin{pmatrix}
    1 \cr 0 \cr 0 \cr 0
\end{pmatrix}=0,\quad 
\begin{pmatrix}
    0 \cr 0 \cr 0 \cr 1
\end{pmatrix}
\cdot
\begin{pmatrix}
    1 \cr 0 \cr 0 \cr 0
\end{pmatrix}=0\;.
\]
We compute the second column of the output matrix by computing the inner products of each row of the left matrix with the second column of the right matrix:
\[
\begin{pmatrix}
    1 \cr 0 \cr 0 \cr 0
\end{pmatrix}
\cdot
\begin{pmatrix}
    0 \cr 1 \cr 0 \cr 0
\end{pmatrix}=0,\quad 
\begin{pmatrix}
    0 \cr 0 \cr 1 \cr 0
\end{pmatrix}
\cdot
\begin{pmatrix}
    0 \cr 1 \cr 0 \cr 0
\end{pmatrix}=0,\quad 
\begin{pmatrix}
    0 \cr 1 \cr 0 \cr 0
\end{pmatrix}
\cdot
\begin{pmatrix}
    0 \cr 1 \cr 0 \cr 0
\end{pmatrix}=1,\quad 
\begin{pmatrix}
    0 \cr 0 \cr 0 \cr 1
\end{pmatrix}
\cdot
\begin{pmatrix}
    0 \cr 1 \cr 0 \cr 0
\end{pmatrix}=0\;.
\]
These results form the second column of the output matrix.
Finally, we repeat this procedure for the third and fourth columns of the right matrix to obtain the last two columns of the output matrix:
\[
\begin{pmatrix}
    1 \cr 0 \cr 0 \cr 0
\end{pmatrix}
\cdot
\begin{pmatrix}
    0 \cr 0 \cr 0 \cr 1
\end{pmatrix}=0,\quad 
\begin{pmatrix}
    0 \cr 0 \cr 1 \cr 0
\end{pmatrix}
\cdot
\begin{pmatrix}
    0 \cr 0 \cr 0 \cr 1
\end{pmatrix}=0,\quad 
\begin{pmatrix}
    0 \cr 1 \cr 0 \cr 0
\end{pmatrix}
\cdot
\begin{pmatrix}
    0 \cr 0 \cr 0 \cr 1
\end{pmatrix}=0,\quad 
\begin{pmatrix}
    0 \cr 0 \cr 0 \cr 1
\end{pmatrix}
\cdot
\begin{pmatrix}
    0 \cr 0 \cr 0 \cr 1
\end{pmatrix}=1,\quad 
\]
\[
\begin{pmatrix}
    1 \cr 0 \cr 0 \cr 0
\end{pmatrix}
\cdot
\begin{pmatrix}
    0 \cr 0 \cr 1 \cr 0
\end{pmatrix}=0,\quad 
\begin{pmatrix}
    0 \cr 0 \cr 1 \cr 0
\end{pmatrix}
\cdot
\begin{pmatrix}
    0 \cr 0 \cr 1 \cr 0
\end{pmatrix}=1,\quad 
\begin{pmatrix}
    0 \cr 1 \cr 0 \cr 0
\end{pmatrix}
\cdot
\begin{pmatrix}
    0 \cr 0 \cr 1 \cr 0
\end{pmatrix}=0,\quad 
\begin{pmatrix}
    0 \cr 0 \cr 0 \cr 1
\end{pmatrix}
\cdot
\begin{pmatrix}
    0 \cr 0 \cr 1 \cr 0
\end{pmatrix}=0, 
\]
Collecting all these results into a matrix, we obtain
\[
\begin{pmatrix}
    1 & 0 & 0 & 0 \cr 0 & 0 & 1 & 0 \cr 0 & 1 & 0 & 0 \cr 0 & 0 & 0 & 1
\end{pmatrix}
\begin{pmatrix}
    1 & 0 & 0 & 0 \cr 0 & 1 & 0 & 0 \cr 0 & 0 & 0 & 1 \cr 0 & 0 & 1 & 0
\end{pmatrix}\quad=\quad
\begin{pmatrix}
1 & 0 & 0 & 0 \cr 0 & 0 & 0 & 1 \cr 0 & 1 & 0 & 0 \cr 0 & 0 & 1 & 0
\end{pmatrix}\;.
\]

~

\exercise Using matrix-matrix multiplication, find a single $4\times4$ matrix that represents the following circuit:
\begin{center}
    \includegraphics[width=0.2\columnwidth]{figures/3_CNOT_circuit.pdf}
\end{center}
What well-known two-qubit gate does the matrix you found represent?

~

\section{The structure of multi-qubit state vectors}

Recall the state vectors for the possible configurations for one and two qubits that we discussed in Chapter~\ref{sec:mists_vectors}:
\[
\hbox{\WCircle}\rightarrow\begin{pmatrix}
    1 \cr 0
\end{pmatrix}\qquad\hbox{\BCircle}\rightarrow\begin{pmatrix}
    0 \cr 1
\end{pmatrix}\;,
\]
\[
\hbox{\WWCircleSquare}\rightarrow \begin{pmatrix} 1 \cr 0 \cr 0 \cr 0 \end{pmatrix}\qquad \hbox{\WBCircleSquare}\rightarrow \begin{pmatrix} 0 \cr 1 \cr 0 \cr 0 \end{pmatrix}\qquad \hbox{\BWCircleSquare}\rightarrow \begin{pmatrix} 0 \cr 0 \cr 1 \cr 0 \end{pmatrix}\qquad \hbox{\BBCircleSquare}\rightarrow \begin{pmatrix} 0 \cr 0 \cr 0 \cr 1 \end{pmatrix}\;.
\]
How can we construct the state vector for \WWCircleSquare from the state vectors for \WCircle and \hbox{\WSquare\!\!?} For example, the two-qubit state vector for \WWCircleSquare is
\[
\begin{pmatrix}
    1 \cr 0 \cr 0 \cr 0
\end{pmatrix}\;.
\]
So how we can get this from \WCircle$\rightarrow\binom{1}{0}$ and \WSquare$\rightarrow\binom{1}{0}$? We need to somehow combine the components of these two single-qubit state vectors together to make the two-qubit vector that describes their combined state \hbox{\WWCircleSquare\!\!.} The way we do this is to use the \emph{tensor product}. In short, the tensor product amounts to multiplying each of the components of one vector with all the components of the other. For example, the tensor product of two generic single-qubit vectors is the following two-qubit vector:
\[
\begin{pmatrix}
    a \cr b
\end{pmatrix}\otimes\begin{pmatrix}
    c \cr d
\end{pmatrix}=\begin{pmatrix}
    a\times c \cr a\times d \cr b\times c \cr b\times d
\end{pmatrix}\;.
\]
The number of components in the result is the product of the numbers of components of the vectors involved in the tensor product. Notice that the tensor product is very different from the inner product: The inner product takes two equal-sized vectors and produces a \emph{single number}, whereas we can calculate the tensor product of any two vectors (regardless of whether they have the same size or not), and the result is another \emph{vector} that is larger than the original two vectors. Using the above general result for the tensor product of two single-qubit vectors, we can readily confirm that
\[
\begin{pmatrix}
    1 \cr 0
\end{pmatrix}\otimes\begin{pmatrix}
    1 \cr 0
\end{pmatrix}=\begin{pmatrix}
    1 \cr 0 \cr 0 \cr 0
\end{pmatrix}\;.
\]
In the pictorial formalism, this is equivalent to putting \WCircle next to \WSquare to form the two-qubit state \hbox{\WWCircleSquare\!\!.}

~

\exercise Find the tensor product of the following pairs of state vectors.\\
(a) \[\begin{pmatrix}
    1 \cr 0
\end{pmatrix}\otimes\begin{pmatrix}
    0 \cr 1
\end{pmatrix}\quad=\quad?\]
(b)\[\begin{pmatrix}
    0 \cr 1
\end{pmatrix}\otimes\begin{pmatrix}
    1/\sqrt{2} \cr -1/\sqrt{2}
\end{pmatrix}\quad=\quad?\]
(c)\[\begin{pmatrix}
    1 \cr 0
\end{pmatrix}\otimes\begin{pmatrix}
    1/\sqrt{2} \cr 0 \cr -1/\sqrt{2} \cr 0
\end{pmatrix}\quad=\quad?\]

\section{Dirac notation}

Although using vectors instead of shapes and mists to represent quantum states can save us from doing a lot of drawing, it can still be cumbersome to write down state vectors when we have several qubits. For example, even for a three qubit state like \BBWCircleSquareTriangle\!\!, we have to write a big 8-component vector:
\[
\hbox{\BBWCircleSquareTriangle}\rightarrow\begin{pmatrix}
    0 \cr 0 \cr 0 \cr 0 \cr 0 \cr 0 \cr 1 \cr 0
\end{pmatrix}\;.
\]
This motivates the use of a notation that combines the best features of the pictorial and vector representations. This is called Dirac notation.

~

In Dirac notation, quantum states are represented by ``kets". Here is what they look like for one- and two-qubit configurations:
\[
\ket{0}=\begin{pmatrix}
    1 \cr 0
\end{pmatrix}=\WCircle\qquad \ket{1}=\begin{pmatrix}
    0 \cr 1
\end{pmatrix}=\BCircle\;,
\]
\[
\ket{00}=\begin{pmatrix}
    1 \cr 0 \cr 0 \cr 0
\end{pmatrix}=\WWCircleSquare\qquad\qquad\ket{01}=\begin{pmatrix}
    0 \cr 1 \cr 0 \cr 0
\end{pmatrix}=\WBCircleSquare\;,
\]
\[
\ket{10}=\begin{pmatrix}
    0 \cr 0 \cr 1 \cr 0
\end{pmatrix}=\BWCircleSquare\qquad\qquad\ket{11}=\begin{pmatrix}
    0 \cr 0 \cr 0 \cr 1
\end{pmatrix}=\BBCircleSquare\;.
\]
Notice that here we are essentially writing down the bit values that correspond to \hbox{\WWCircleSquare\!\!,} \hbox{\WBCircleSquare\!\!,} etc., and putting `$|$' and `$\rangle$' around them. 

~

How do we write down superposition states in Dirac notation? We can do this using the above Dirac notation for non-superposition states together with the fact that superpositions can be expressed as sums of state vectors. Here's an example for a single-qubit state:
\[
\begin{pmatrix}
    1/\sqrt{2} \cr 1/\sqrt{2}
\end{pmatrix}=\frac{1}{\sqrt{2}}\underbrace{\begin{pmatrix}
    1 \cr 0
\end{pmatrix}}_{\ket{0}}+\frac{1}{\sqrt{2}}\underbrace{\begin{pmatrix}
    0 \cr 1
\end{pmatrix}}_{\ket{1}}=\frac{1}{\sqrt{2}}\ket{0}+\frac{1}{\sqrt{2}}\ket{1}\;.
\]
Similarly, if there is a minus sign on the second component, we have
\[
\begin{pmatrix}
    1/\sqrt{2} \cr -1/\sqrt{2}
\end{pmatrix}=\frac{1}{\sqrt{2}}\underbrace{\begin{pmatrix}
    1 \cr 0
\end{pmatrix}}_{\ket{0}}-\frac{1}{\sqrt{2}}\underbrace{\begin{pmatrix}
    0 \cr 1
\end{pmatrix}}_{\ket{1}}=\frac{1}{\sqrt{2}}\ket{0}-\frac{1}{\sqrt{2}}\ket{1}\;.
\]

~

We can also just go directly from the mist to Dirac notation, although to avoid making mistakes, we should first write the mist in the version where the occurrences are properly normalized. Here's a two-qubit example:
\begin{center}
    \includegraphics[width=\columnwidth]{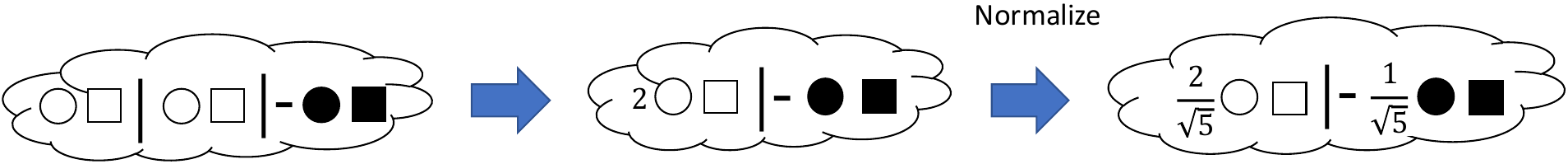}
\end{center}
Once the occurrences are normalized, we can write down the same state in Dirac notation by replacing each configuration by its Dirac expression, erasing the mist, and replacing vertical bars by `+':
\[
\Rightarrow \frac{2}{\sqrt{5}}\ket{00}-\frac{1}{\sqrt{5}}\ket{11}\;.
\]
In this way, we can avoid drawing mists and shapes and instead write down the bit values and amplitudes for each configuration in the mist that has a nonzero amplitude. This is also essentially like writing down only the components of a state vector that are not zero.

~

\exercise Write down the four Bell states using Dirac notation.

~

\exercise Write the following state in Dirac notation:
\begin{center}
    \includegraphics[width=0.7\columnwidth]{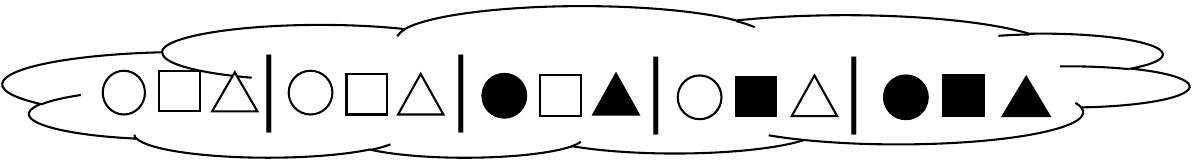}
\end{center}

~

\exercise Write down an example of a three-qubit entangled state in Dirac notation.

~

\exercise Write down an example of a three-qubit separable state in Dirac notation.

\section{A brief note on complex amplitudes}

Before concluding, it is worth mentioning that the quantum states and gates we have explored in this book represent a subset of all those allowed by quantum mechanics. In particular, we have worked with states whose amplitudes are real numbers, which can be positive or negative. In the general mathematical description of quantum mechanics, amplitudes can also be complex numbers, which involve the imaginary number ($i$), defined by ($i^2=-1$). Such amplitudes allow for a much wider range of relative phases between the different parts of a superposition. In this more general setting, the probability associated with an amplitude is given by its squared magnitude (also known as squared complex modulus or absolute value squared), rather than simply its square. Although we have not explored complex amplitudes here, the fundamental principles of quantum mechanics introduced in this book remain valid, and both the pictorial rules and the linear algebra framework can be extended to accommodate complex amplitudes and the more general quantum states and operations they describe. To learn more about this and many other more advanced aspects of Quantum Information Science, we refer the reader to the seminal textbook \emph{Quantum Computation and Quantum Information} by Nielsen and Chuang (Ref.~\cite{NielsenChuang2010}).

\bibliographystyle{unsrt}
\bibliography{refs}
\end{document}